\PassOptionsToPackage{super,sort&compress}{natbib}
\documentclass[webpdf,contemporary,large]{oup-authoring-template}
\usepackage{xcolor} %
\usepackage[mathlines]{lineno}
\usepackage{mathtools,flafter}
\usepackage{booktabs,tabularx,needspace,listings}
\usepackage{xurl,accsupp}
\usepackage{etoolbox}
\makeatletter
\patchcmd{\NAT@citesuper}
  {\if*#3*\else\NAT@spacechar#3\fi}
  {\if*#3*\else\NAT@spacechar(#3)\fi}
  {}{\PackageError{wp0215}{Cannot format superscript citation locators}{}}
\newcommand{\wp@hideplaceholder}{\patchcmd{\@maketitle}
  {\color{black!20}\rule{45pt}{55pt}}
  {\phantom{\rule{45pt}{55pt}}}{\wp@hideplaceholder}{}}
\wp@hideplaceholder
\newcommand{\wp@patchall}[3]{\patchcmd{#1}{#2}{#3}{\@tempswatrue\wp@patchall{#1}{#2}{#3}}{}}
\newcommand{\wp@mustpatch}[4]{\@tempswafalse\wp@patchall{#1}{#2}{#3}%
  \if@tempswa\else\PackageError{wp0215}{#4}{}\fi}
\wp@mustpatch{\@maketitle}
  {\@journaltitle,\rm\ \@copyrightyear, pp. \thepage--\thelastpage}{\@journaltitle}
  {Cannot drop the year and page range from the title header}
\wp@mustpatch{\@maketitle}{doi: \@DOI}{\@DOI}
  {Cannot free the DOI slot of the title header}
\wp@mustpatch{\ps@opening}
  {Published by Oxford University Press. All rights reserved. For permissions, please e-mail: journals.permissions@oup.com}
  {Preprint, not peer reviewed.}
  {Cannot replace the publisher line of the page-1 footer}
\renewcommand\paragraph{\@startsection{paragraph}{4}{\z@}
  {6\p@ plus 2\p@ minus 1\p@}{-1em}{\normalfont\normalsize\bfseries}}
\renewcommand\normalsize{%
  \@setfontsize\normalsize{9bp}{11.5pt}%
  \abovedisplayskip 11\p@ \@plus2\p@ \@minus5\p@
  \abovedisplayshortskip \z@ \@plus3\p@
  \belowdisplayshortskip 6\p@ \@plus3\p@ \@minus3\p@
  \belowdisplayskip \abovedisplayskip
  \let\@listi\@listI}
\renewcommand\small{%
  \@setfontsize\small{8bp}{10pt}%
  \abovedisplayskip 10\p@ minus 3\p@
  \belowdisplayskip \abovedisplayskip
  \abovedisplayshortskip \z@ plus 2\p@
  \belowdisplayshortskip 4\p@ plus 2\p@ minus2\p@
  \def\@listi{\topsep 4.5\p@ plus 2\p@ minus 1\p@
    \itemsep \parsep
    \topsep 4\p@ plus 2\p@ minus 2\p@}}
\renewcommand\footnotesize{%
  \@setfontsize\footnotesize{8bp}{10pt}%
  \abovedisplayskip 6\p@ minus 3\p@
  \belowdisplayskip\abovedisplayskip
  \abovedisplayshortskip \z@ plus 3\p@
  \belowdisplayshortskip 6\p@ plus 3\p@ minus 3\p@
  \def\@listi{\topsep 3\p@ plus 1\p@ minus 1\p@
    \parsep 2\p@ plus 1\p@ minus 1\p@\itemsep \parsep}}
\def\scriptsize{\@setfontsize\scriptsize{7bp}{9pt}}
\normalsize
\wp@mustpatch{\@figurecaption}{\fontsize{6bp}{9pt}\selectfont}{\fontsize{8bp}{10pt}\selectfont}
  {Cannot raise the figure caption size}
\wp@mustpatch{\@tablecaption}{\fontsize{7pt}{9pt}\selectfont}{\fontsize{8bp}{10pt}\selectfont}
  {Cannot raise the table caption size}
\wp@mustpatch{\@maketitle}{\fontsize{6.5bp}{9.5}}{\fontsize{8bp}{10}}
  {Cannot raise the affiliation and correspondence lines}
\wp@mustpatch{\@maketitle}{\fontsize{6.5bp}{8}\selectfont}{\fontsize{8bp}{10}\selectfont}
  {Cannot raise the masthead notes}
\wp@mustpatch{\ps@opening}{\fontsize{6.5}{8}\fontshape{n}}{\fontsize{8}{10}\fontshape{n}}
  {Cannot raise the page-1 footer}
\pretocmd{\@tablecaption}{\vspace{5pt}}{}{
  \PackageError{wp0215}{Cannot add spacing before table captions}{}}
\makeatother
\newcolumntype{Y}{>{\raggedright\arraybackslash}X}
\usetikzlibrary{positioning,arrows.meta,calc,decorations.pathmorphing}
\definecolor{bcomblue}{HTML}{002878}
\definecolor{bcomcoral}{HTML}{FF6657}
\definecolor{ink}{HTML}{183C4A}
\definecolor{muted}{HTML}{53616B}
\definecolor{coral}{HTML}{FF6657}

\theoremstyle{thmstyleone}

\theoremstyle{thmstylethree}

\newtheoremstyle{wpstatement}{4pt plus 1pt minus 1pt}{4pt plus 1pt minus 1pt}{\itshape\interlinepenalty=10000 }{0pt}{\bfseries}{.}{.5em}{}
\theoremstyle{wpstatement}
\newtheorem*{premiseHzero}{Premise H0}
\newtheorem{resultMinimal}{Proposition}
\newtheorem*{hypHone}{Hypothesis H1}
\newtheorem*{conjCone}{Conjecture C1}
\newtheorem*{hypHtwo}{Hypothesis H2}
\theoremstyle{thmstylethree}
\makeatletter
\newcommand{\wpepigraph}[2]{%
  \par\nobreak\vspace{1pt}%
  {\small\parindent=0pt\leftskip=0.1\columnwidth\noindent #1\par
   \nobreak\vspace{1pt}\raggedleft #2\par}%
  \vspace{5pt}\@afterindentfalse\@afterheading}
\makeatother

\usepackage{xr}
\begin{document}
\nolinenumbers  %
\journaltitle{\textup{Preprint}}
\DOI{}
\copyrightyear{2026}
\pubyear{2026}
\access{Not peer reviewed}
\appnotes{Research Article}
\firstpage{1}
\title[What Must a Brain Simulation Retain to Preserve Experience?]{What Must a Brain Simulation Retain to Preserve Experience?}
\author[1,2,3,$\ast$]{Giulio Ruffini}
\authormark{Ruffini}
\address[1]{\orgname{Barcelona Computational Foundation (BCOM)}, \orgaddress{Barcelona, \country{Spain}}}
\address[2]{\orgname{Neuroelectrics}, \orgaddress{Barcelona, \country{Spain}}}
\address[3]{\orgname{Starlab}, \orgaddress{Barcelona, \country{Spain}}}
\corresp[$\ast$]{Corresponding author. BCOM, Passeig del Mare Nostrum 15, 08039 Barcelona, Spain. \href{mailto:giulio.ruffini@bcom.one}{giulio.ruffini@bcom.one}}

\abstract{
Does phenomenal experience depend only on the function a brain computes, or also on how it is computed? We take experience as fundamental and assume that its structure corresponds to realized mathematical structure. We hypothesize that systems share an experiential feature exactly when they realize its constitutive mathematical organization. A brain emulator therefore has experiential features, and the question is which of them it may share with a biological brain. We compare the two through coarse-grainings, reduced descriptions whose dynamics are exactly or approximately \mbox{self-contained}. If two deterministic systems agree on declared content under every sequence of inputs and interventions, they have a common minimal organization: the coarsest closed coarse-graining that retains that content, unique up to relabeling of states. We show that an agent that tracks world data generated by symmetries realizes a monoid (a set closed under composition) with a compressive symmetry-group core, and that a sufficiently accurate finite-state emulator of the agent must contain a group mapping onto that core. We propose that internal reporting is a central element of the experience of agents such as humans, and we define it as the content-sensitive use of representations of earlier inputs or agent states. We conjecture that human brain dynamics admit a scientifically accessible coarse-graining that retains the organization necessary and sufficient for targeted experiential features, as reported to oneself or to others. The algorithmic agent provides a candidate architecture: world- and self-models with internal reporting, valuation, and planning. Proposed organizations can be tested in humans by combining first- and third-person observations with neural measurements under matched protocols. Under our hypothesis, what holds in humans extrapolates to other systems: an emulator that realizes the supported constitutive organization under some coarse-graining shares those features, whatever its remaining details. Emulation or mind uploading aimed at human experience must therefore begin by reconstructing this human organization from such measurements, including its update monoid across modeling, valuation, and planning.  }

\maketitle

\section{Introduction: the preservation problem}\label{sec:introduction}
\wpepigraph{The objects and theorems of mathematics are as objective and independent of our free choice and our creative acts as is the physical world.}{Kurt G\"odel, Gibbs Lecture, 1951\citep[p.~312, n.~17]{Godel1951Gibbs}}

In what sense do artificial systems have experience, and how might that experience resemble our own? Large language models (LLMs), which learn to predict token sequences from records of human language \citep{brownFewShot2020}, have made rapid progress in emulating human behavior. Their fluency has prompted assessments of possible AI experience \citep{chalmersCouldLLMConscious2023,butlinConsciousnessArtificialIntelligence2023,SethBlockTononi2026AIConsciousness}. More realistic neural network models, including detailed or ``lumped'' whole-brain models (WBMs) that couple regional neural dynamics through a structural connectome \citep{decoDynamicBrainSpiking2008,Deco2011RestingState}, may deliver another architecture for AI \citep{SandbergBostrom2008WBE,suarezLearningFunctionStructure2021,xiongDigitalTwinBrain2023}. This raises the \emph{preservation problem}: what must a simulation of a brain retain for a given feature of its experience to be preserved? 

Matching a brain’s behavior and other measurements does not by itself tell us which of the brain's internal relations an emulator preserves, or which of those relations matter for experience. In this paper, we develop a framework for identifying shared mathematical organization and testing its proposed experiential significance in humans. Our aim is to determine what an emulator must retain, and what may differ, to preserve specified experiential features.

Beyond the prospect of new artificial sentience, the preservation problem has practical relevance to neuroprostheses that restore or augment brain function \citep{GuptaNeuroprosthetics2023}. Closed-loop interfaces have bridged damaged cortical pathways in animals and improved memory encoding in humans \citep{GuggenmosNeuralProsthesis2013,HampsonMemoryProsthesis2018}. As a conceptual extension, larger interfaces may allow replacing a damaged hemisphere or extending the cortex in other ways. Brain-to-brain communication \citep{grauConsciousBraintobrainCommunication2014,ruffiniConsciousBraintobrainCommunication2016} and mind uploading \citep{ChalmersSingularity2010} pose related questions: which aspects of a person's mental life could such technologies communicate, retain, or extend?

\begin{figure*}[t]
\centering
\includegraphics[width=\textwidth]{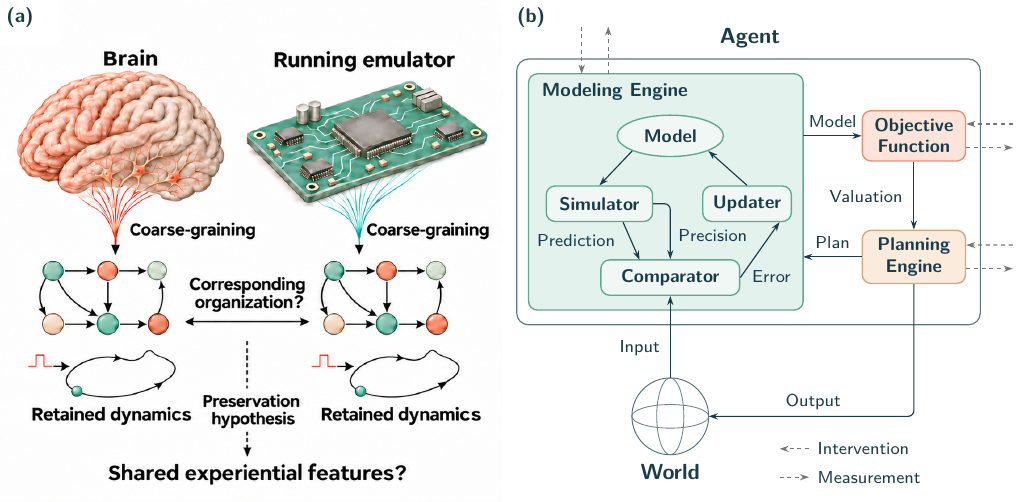}
\caption{\textbf{Brain emulation and algorithmic-agent organization.}
(a) A brain and a running emulator, digital (as shown) or analog, are compared through coarse-grainings. Nodes represent retained variables; trajectories and pulses indicate evolution under matched input and intervention protocols. The preservation hypothesis concerns the organization supporting a specified  feature of structured experience, including its relevant state or history; other experiential aspects may differ.
(b)  The algorithmic-agent model, applied here at the boundary of the brain, provides a high-level computational architecture that couples modeling (teal), valuation (coral), and planning (peach). Within the Modeling Engine (ME), the simulator generates predictions and precision estimates, which weight their comparison with input; the resulting errors guide model updates. The Objective Function (OF) evaluates the current model state, and the Planning Engine (PE) uses these valuations to plan and act. Internal reports, where present, are part of the model state. Solid arrows connect the agent and world through input and output (sensors and effectors). Dashed arrows crossing the agent boundary point inward for interventions on its modules and outward for measurements of their states. 
}
\label{fig:emulation-overview}
\end{figure*}

LLMs and whole-brain models describe human activity at different \emph{grains}, or levels of detail. Each comes with a coarse-graining that specifies which variables are retained, at what spatial and temporal resolution, over what domain, and with which interactions. Part of the preservation question is whether token-level predictive structure or population dynamics suffice for a given experiential feature, or whether the feature needs neuronal, molecular, or finer relations.

The same description can also be implemented in different ways. LLMs can, in principle, use digital, analog, or hybrid hardware \citep{brownFewShot2020,zhouHundredLayerPhotonic2025,chenALBERTAnalog2025}. For WBMs built from coupled oscillatory populations, networks of physical oscillators offer a natural route to analog realization. Oscillatory computation has a wider scope: coupled-oscillator networks can support other neural and computational models, either simulated digitally or realized directly in hardware \citep{rietman_analog_2003,csaba_coupled_2020,todri-sanialComputingOscillatorsTheoretical2024}. Cultured human neurons and brain organoids---a biological substrate stimulated and read through electrode arrays---are also being trained to perform tasks and offered as computing devices \citep{kaganVitroNeuronsLearn2022,smirnovaOrganoidIntelligence2023,reardonNeuronsDish2026}.  Sensory and motor interactions with real or virtual worlds add a further comparison: which of these relations must be retained in emulation?
Figure~\ref{fig:emulation-overview}a summarizes the comparison between a brain and a running emulator through their respective coarse-grainings.

The search for a biological basis of experience has focused on the neural correlates of consciousness, the minimal neural mechanisms that are jointly sufficient for a particular experience \citep{kochNeuralCorrelatesConsciousness2016}. We extend this inquiry to \textit{algorithmic isomorphs of experience}. We ask which mathematical structure different realized computational organizations have in common, and whether preserving that structure preserves a specified experiential feature.

In the comparison of brains and emulators, we distinguish dynamical closure, retained organization, and experiential preservation. 
Here, content means the outputs and measurement readouts chosen for comparison. As we discuss below,  if deterministic systems agree on the content selected for comparison after every allowed sequence of inputs and interventions, they share a common mathematical organization. Merging states that no such experiment can distinguish gives each system its \textit{coarsest coarse-graining}. The reachable states of these descriptions then correspond one to one, with matching transitions \citep{Moore1956SequentialMachines,Nerode1958,hartmanisStearns1966}.
The shared organization carries the labeled updates, content, and initial state. Details on algorithmic, storage, dependency, and timing relations require further comparisons.

Computationalism holds that the right computation suffices for experience in any substrate \citep{Chalmers1995}. Implementationism holds instead that experience depends on how the computation is physically realized, as in integrated information theory and biological naturalism \citep{tononiConsciousnessHereThere2015,searle1980minds,SethStuffMatters2026}. 
Our position is that experience depends on the organization a system realizes, whatever the substrate. The function a system computes fixes only part of that organization \citep{Yanofsky2017}. Systems share the experiential features constituted by the organization they have in common, which includes at least this coarsest organization when their responses agree. Their other experiential features may differ.
 For human experience, we conjecture a finite grain, defined in part by what is reported and testable through reports, at which those differences stop mattering (Sections~\ref{sec:reporting-grain} and~\ref{sec:conclusions}).

At a high level, 
the algorithmic-agent framework organizes the comparison around an architecture that couples the roles of modeling, valuation, and planning  \citep{ruffiniAlgorithmicAgentPerspective2024,ruffiniStructuredDynamicsEntropy2025} (Figure~\ref{fig:emulation-overview}b; Section~\ref{sec:agent-relations}).
Following earlier work \citep{ruffiniStructuredDynamicsEntropy2025,ruffiniCompositionalSymmetry2025}, the Modeling Engine tracks a represented world configuration, and its only admitted inputs are a group of world symmetries, which transform that configuration, and observations, which overwrite it. 
At the coarsest coarse-graining retaining this content, \emph{a tracking agent realizes a monoid whose reversible core is a symmetry group}: its updates, a set closed under composition, are precisely the induced symmetries and irreversible writes (Section~\ref{sec:tracking-symmetry-core}).
This applies directly to digital and ordinary differential equation (ODE) models, without assuming digital approximation. At this coarsest grain, exact emulators share this monoid even when their algorithms and implementing mechanisms differ.

As an example of shared mathematical structure, we recover a common limiting ODE from compiled implementations of different numerical methods within a restricted arithmetic program class. Supplementary Sections~\ref{app:closure}--\ref{app:evidence} accompany Sections~\ref{sec:implementation}--\ref{sec:twins} in the same order, with formal statements, proofs, worked examples, and technical details. %

In the next section, we state the hypotheses underlying the experiential comparison. We then develop the structural comparison, examine internal reporting and learned models, and address biological and computational objections before presenting empirical tests.

\section{Hypotheses}\label{sec:hypotheses}
Kolmogorov Theory (KT) proposes that phenomenal \emph{experience} is foundational and that mathematics is its structural aspect \citep{ruffiniAlgorithmicESP2026,ruffiniAlgorithmicInformationTheory2017,ruffiniAITFoundationsStructured2022}. A mathematical description of observed brain or computer dynamics does not require matter to be fundamental \citep[pp.~400--401]{Russell1927}. %
The experiential interpretation of a mathematical comparison depends on explicit assumptions. We distinguish the proposed correspondence between organization and experience, the conjecture that human brain dynamics admit a scientifically accessible description retaining the required organization, and the possibility of digital approximation. Separating these commitments makes their different roles in the preservation argument clear. Section~\ref{sec:is_bio_necessary} considers objections to this philosophical starting point.

\subsection{Structured experience from mathematical organization}
\begin{premiseHzero}
 \emph{Structured Experience} (SE) corresponds to realized mathematical organization, including its relevant state or history. A system realizes one organization for each admissible coherent coarse-graining at each system boundary. Each has experiential aspects, and none has exclusive status.  
 \end{premiseHzero}
Here, a coarse-graining is \emph{coherent} when its retained state, together with the declared inputs and interventions, determines its evolution, either exactly or within stated error bounds over a declared domain and horizon (Section~\ref{sec:closure}). We then say that the coarse-grained system is \textit{dynamically closed}. A closed description can still leave out distinctions that an experiential feature needs. An \emph{admissible} realization also supports the selected states, operations, readouts, and internal clock correspondence through the running system's own dynamics (Section~\ref{sec:closure}).

A system's \emph{mathematical organization} at a coarse-graining has two parts. Its \emph{law} comprises the retained states, the content, and the relations declared for the comparison, together with the updates that admitted inputs and interventions induce on the states. Its \emph{realized dynamics} is the state the system occupies or the history it follows, which a deterministic law fixes once the initial conditions and inputs are given. In an exactly closed deterministic description, the updates generate a \emph{monoid}, a set of maps that includes the identity (doing nothing) and is closed under composition. Organizations can nest: the initial conditions at one grain can configure a system so that, at a coarser grain, it realizes a further law with its own monoid, as a stored program does in a computer. KT describes a related hierarchy in world tracking: constraints at successive grains, compatible with one another, each with its associated symmetries \citep{ruffiniStructuredDynamicsEntropy2025}.

\begin{figure}[t]
\centering
\input{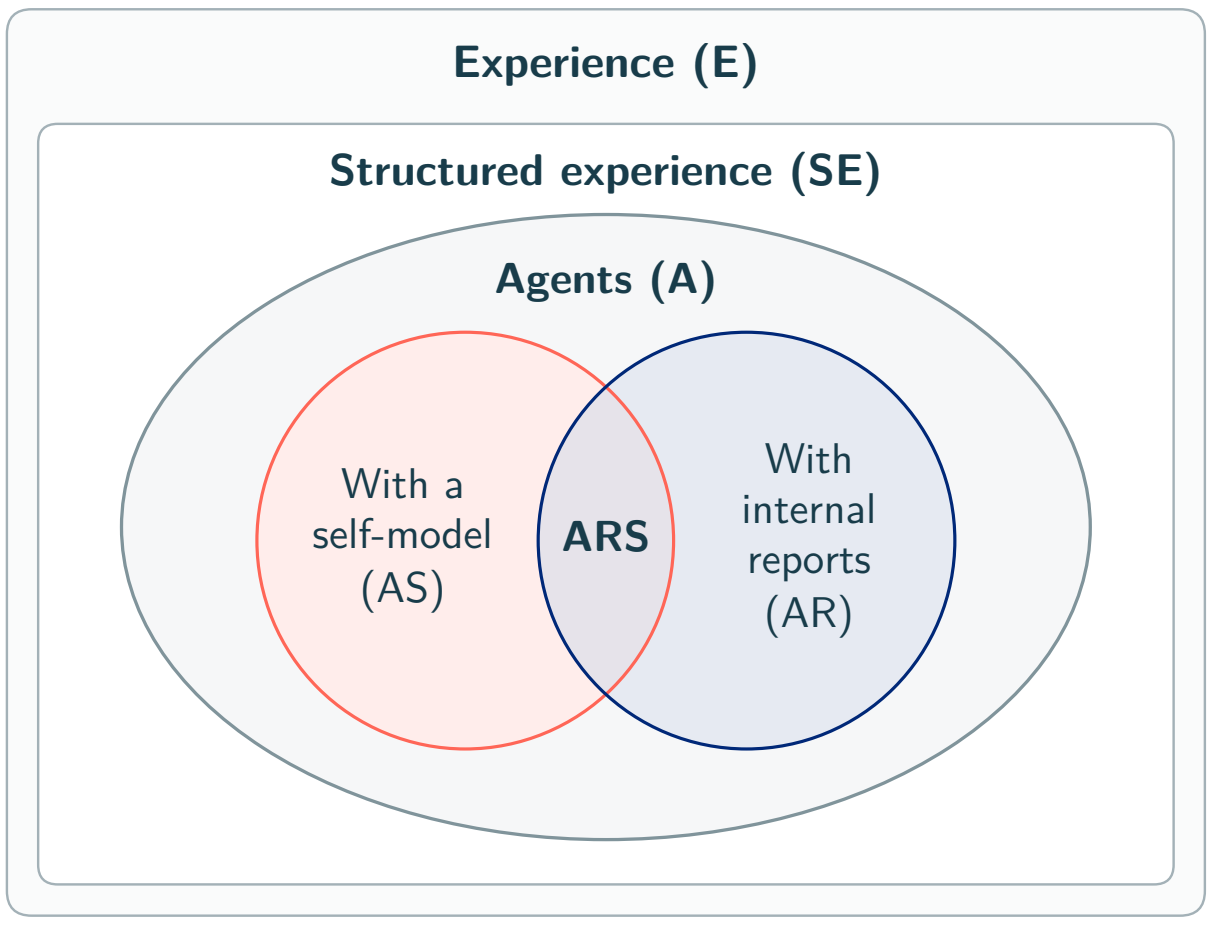}
\caption{Experience, agents, internal reports, and self-models in KT. Structured experience (SE) lies within (pure) experience (E). Within SE, the labels denote experience associated with agents (A), agents with internal reports (AR), agents with a self-model (AS), and agents with both ($\mathrm{ARS}=\mathrm{AR}\cap\mathrm{AS}$). The human organization proposed under C1 lies within ARS. 
}
\label{fig:experience-forms}
\end{figure}

Figure~\ref{fig:experience-forms} distinguishes experience, agentic organization, reporting, and self-modeling. Under H0, a biological brain and a running simulation both have experiential aspects, although their structures may differ. The question is which experiential features they share.

To compare a brain with an emulator, we describe each through its states, laws of evolution, and interactions with its surroundings. System boundaries select which processes to include, while coarse-graining selects which distinctions to retain. Different choices of boundaries and coarse-grainings can identify overlapping organizations represented by a single dynamical system. For example, a human being can be studied at the level of single cells, organs, or the entire body.  

\subsection{Structural preservation}
\begin{hypHone}
There is a one-to-one correspondence between a specified experiential feature and the mathematical organization that constitutes it, up to isomorphism and including its relevant state or history. Admissible realizations share that feature exactly when they realize isomorphic constitutive organizations in corresponding states or histories, irrespective of their carriers.
\end{hypHone}
Preserving that organization in another realization therefore preserves the feature.
The comparison concerns selected mathematical relations under admitted inputs and interventions, with the declared clock relations; other experiential aspects may differ.
When emulation is approximate, preservation also requires that the experiential feature be stable under the allowed emulation errors.

H1 adds a feature-specific converse to Chalmers's organizational invariance \citep{Chalmers1995}. Related approaches include implementation comparisons, intrinsic computational functionalism, and neurophenomenal structuralism \citep{Ozkural2012BrainSimulation,Lyre2022Structuralism,MaKanai2026,KanaiMa2026,FinkKobLyre2021}. KT's account, based on algorithmic information theory (AIT), associates experience with the organization of the models that agents build and run, and it distinguishes that internal organization from input--output behavior at the boundary \citep{ruffiniAlgorithmicInformationTheory2017,ruffiniAlgorithmicStructureExperience2022}. %

One function can be computed by different algorithms, and each algorithm can be implemented by different programs \citep{Yanofsky2017}. To compare a brain with an emulator, we have to identify their shared structure at each level of this hierarchy (Section~\ref{sec:yanofsky}).
\subsection{The reporting-grain conjecture}\label{sec:reporting-grain}

Under H0, the organization realized at each admissible coherent coarse-graining has experiential aspects. What, then, must an emulator retain to share the human experience we report to ourselves and others? We propose that the answer lies partly in internal reporting. We call the compressed representations of past inputs and agent states that enter our current model \textit{reports}.

We hypothesize that using such records helps constitute the experience of continuity through time. Reports also give us access to aspects of our own experience and, when we can communicate them, partial access to one another's. Experience beyond either route remains \emph{experiential dark matter} relative to us (Section~\ref{sec:consciousness-disconnect}). To find the reporting grain, we ask which distinctions the brain itself retains and uses. Exact closure is an idealization for the coarse-grainings a brain uses. Details omitted at a given grain can still influence what happens next \citep{ruffiniAlgorithmicEmergence2026}. From what it senses and remembers, the brain builds approximate stories about itself and its world and uses them to predict and act \citep{ruffiniPatternPersistWP0216_2026}. We propose that to share the experiential features a person reports, an emulator must mirror the imperfect coarse-grainings through which that person constructs and uses these stories. Such an emulator can follow a different trajectory from the brain, just as repeated trials in one person can diverge from the same retained state. 

\begin{samepage}
\begin{conjCone}
At a suitable system boundary, human brain dynamics admit a coherent, scientifically accessible coarse-graining that retains the organization necessary and sufficient for preserving the targeted features of human agentic experience. This includes the relevant admitted inputs and interventions and organizational state or history.
\end{conjCone}
\end{samepage}
The name reflects a double role: the coarse-graining must be fine enough to retain what the system reports to itself and to others (Section~\ref{sec:sufficiency}), and these reports also provide evidence for testing a candidate. The retained description must capture how the retained contents are produced, updated, and used, and how those processes respond to declared inputs and supported interventions. By \emph{scientifically accessible} we mean that feasible experiments can identify and test the retained variables, their dynamics, and the relevant relations, to a stated accuracy over a declared domain and horizon. The existence of an exactly closed description guarantees neither this accessibility nor the identification of the organization constituting the targeted experience.

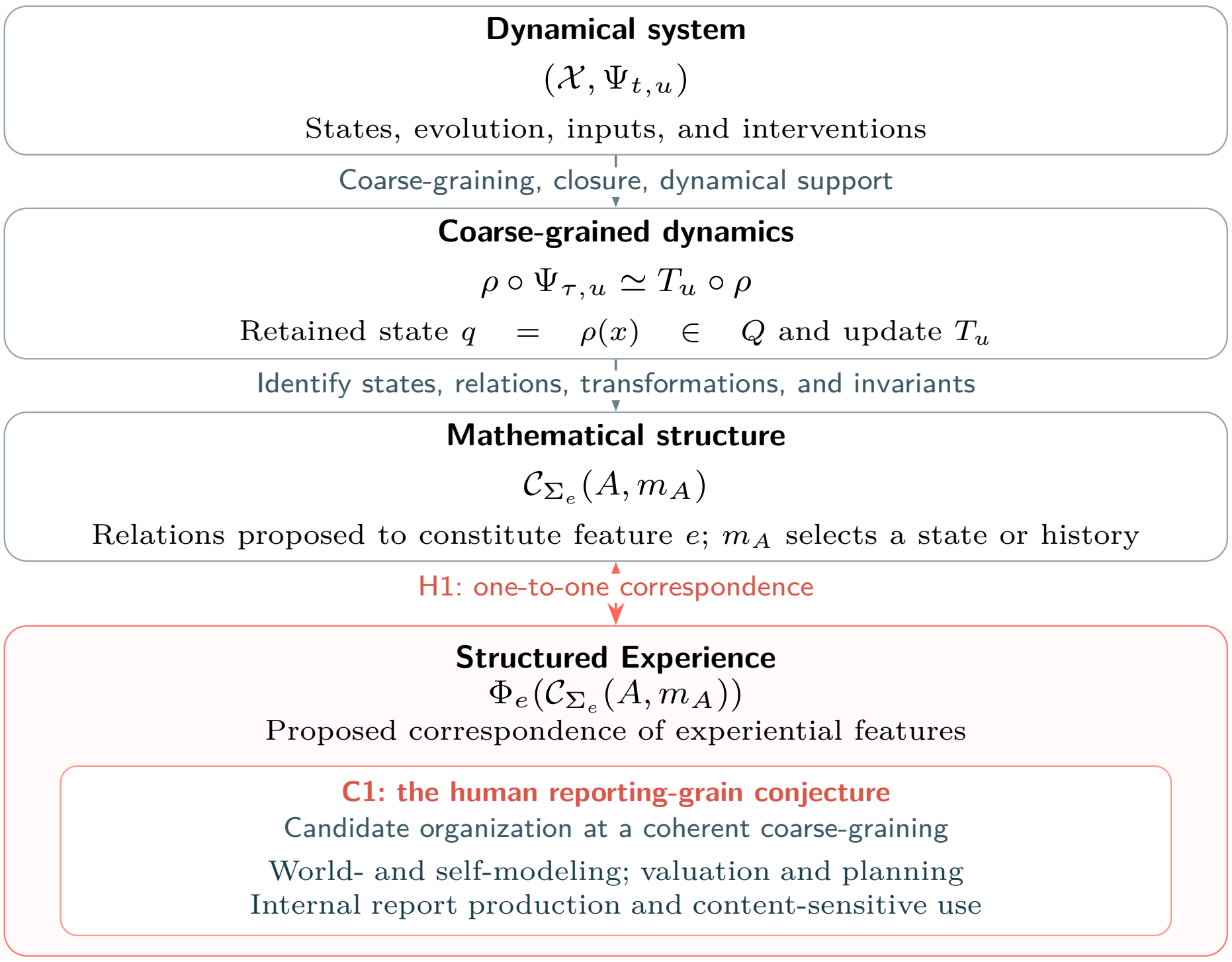
\begin{figure*}[!t]
\centering
\resizebox{0.72\textwidth}{!}{\begin{tikzpicture}[
  stage/.style={draw=ink!45,rounded corners=2mm,fill=white,
    text width=10.7cm,minimum height=1.15cm,align=center,inner sep=1mm},
  flow/.style={-{Stealth[length=2mm]},line width=.6pt,draw=ink!65},
  flowlabel/.style={font=\fontsize{7.3}{8.8}\selectfont\sffamily,text=ink!85,fill=white,inner sep=.15mm,align=center}]
\node[stage] (dynamics) at (0,0) {
  {\fontsize{8}{9.6}\selectfont\bfseries\sffamily Dynamical system}\\[1pt]
  {\fontsize{8.5}{10.2}\selectfont\mbox{$(\mathcal X,\Psi_{t,u})$}}\\[1pt]
  {\fontsize{7.3}{8.8}\selectfont States, evolution, inputs, and interventions}};
\node[stage] (realization) at (0,-1.81) {
  {\fontsize{8}{9.6}\selectfont\bfseries\sffamily Coarse-grained dynamics}\\[1pt]
  {\fontsize{8.5}{10.2}\selectfont\mbox{$\rho\circ\Psi_{\tau,u}\simeq T_u\circ\rho$}}\\[1pt]
  {\fontsize{7.3}{8.8}\selectfont Retained state $q=\rho(x)\in Q$ and update $T_u$}};
\node[stage] (structure) at (0,-3.62) {
  {\fontsize{8}{9.6}\selectfont\bfseries\sffamily Mathematical structure}\\[1pt]
  {\fontsize{8.5}{10.2}\selectfont\mbox{$\mathcal C_{\Sigma_e}(A,m_A)$}}\\[1pt]
  {\fontsize{7.3}{8.8}\selectfont Relations proposed to constitute feature $e$; $m_A$ selects a state or history}};
\node[draw=coral!85,fill=coral!3,rounded corners=2mm,
  minimum width=10.9cm,minimum height=2.94cm,anchor=north,inner sep=0pt]
  (experience) at (0,-4.855) {};
\node[font=\fontsize{8}{9.6}\selectfont\bfseries\sffamily]
  at (0,-5.16) {Structured Experience};
\node[font=\fontsize{8.5}{10.2}\selectfont]
  at (0,-5.48) {$\Phi_e\!\left(\mathcal C_{\Sigma_e}(A,m_A)\right)$};
\node[font=\fontsize{7.3}{8.8}\selectfont]
  at (0,-5.81) {Proposed correspondence of experiential features};

\draw[draw=coral!65,fill=white,rounded corners=1.5mm]
  (-4.95,-6.11) rectangle (4.95,-7.62);
\node[font=\fontsize{7.3}{8.8}\selectfont\bfseries\sffamily,text=coral!85!black]
  at (0,-6.36) {C1: the human reporting-grain conjecture};
\node[font=\fontsize{7.2}{8.6}\selectfont\sffamily,text=ink!85]
  at (0,-6.68) {Candidate organization at a coherent coarse-graining};
\node[font=\fontsize{7.2}{8.6}\selectfont,align=center,text width=9.2cm,text=ink]
  at (0,-7.21) {World- and self-modeling; valuation and planning\\
  Internal report production and content-sensitive use};

\draw[flow] (dynamics.south) -- (realization.north);
\node[flowlabel] at (0,-.905) {Coarse-graining, closure, dynamical support};
\draw[flow] (realization.south) -- (structure.north);
\node[flowlabel] at (0,-2.715) {Identify states, relations, transformations, and invariants};
\draw[flow,{Stealth[length=2mm]}-{Stealth[length=2mm]},draw=coral] (structure.south) -- (experience.north);
\node[flowlabel,text=coral!85!black] at (0,-4.525) {H1: one-to-one correspondence};
\end{tikzpicture}}
\caption{From dynamical organization to experiential comparisons. In a running system $A$, a source state $x\in\mathcal X$ evolves with chosen clock coordinate $t$; $\Psi_{t,u}$ is evolution under protocol $u$, and $\rho$ identifies retained states. The retained state is $q=\rho(x)\in Q$, with update $T_u$ over a declared interval $\tau$; $\simeq$ denotes an approximation with a specified discrepancy, domain, horizon, and bound, with exact equality as a special case. A signature $\Sigma_e$ declares the relations proposed to constitute experiential feature $e$, and $m_A$ selects a retained state ($m_A=q$) or a relevant history. The map $\Phi_e$ expresses the hypothesized one-to-one correspondence with its constitutive marked structure $\mathcal C_{\Sigma_e}$, up to isomorphism. The bidirectional final arrow states H1. C1 conjectures that a scientifically accessible human coarse-graining retains the organization necessary and sufficient for the targeted experiential features; the inset lists a candidate organization within ARS. 
}
\label{fig:backbone}

\end{figure*}

Figure~\ref{fig:backbone} follows the comparison from source dynamics through retained organization to the experiential features proposed under H1 and C1.

The candidate coarse-graining of human brain dynamics retains world- and self-models, valuation, planning, and the production and content-sensitive use of internal reports, at the level of detail required for the targeted experiential features. The algorithmic agent model provides a reference architecture for this human case  (Figure~\ref{fig:experience-forms}) \citep{ruffiniAlgorithmicAgentPerspective2024,ruffiniStructuredDynamicsEntropy2025}. 
Validation of an organization requires successful tests of closure, preservation of the targeted experiential features as omitted details vary, and predicted experiential effects of interventions  (Section~\ref{sec:twins}). 

A \textit{self-model} can take the form of model content that the agent uses internally and that represents selected properties of the agent, such as its body, resources, or capabilities. Such content can inform predictions, valuations, or plans that involve those properties, and it can be distributed and nonverbal. Representing the agent's own modeling, valuation, and planning is a richer case. The robot in \citet{bongardResilientMachinesContinuous2006}, for example, inferred aspects of its bodily structure from action--sensation relationships, used that model for locomotion, and revised it after damage. A broader informational criterion also admits implicit cases, in which the self need not be represented explicitly.

Within the agentic class A (Figure~\ref{fig:experience-forms}), AR denotes agents with internal reports, AS agents with self-models, and ARS their intersection. Humans provide an experimentally accessible reference through first-person descriptions and shared communication. A cat, cockroach, plant, cell, or digital system may also qualify as an ARS agent at its own grain, with its own contents and timescales (Section~\ref{sec:consciousness-disconnect}).

\subsection{From neural dynamics to digital emulation}

Before asking what a digital brain emulator might experience, we must
establish which neural dynamics it can reproduce. This connects the
present framework to the Church--Turing thesis, which identifies
effective calculability with Turing computability. Extending this idea
to the simulation of physical processes introduces a further claim
about nature \citep{Piccinini2011PhysicalCT}. \citet{Deutsch1985} made this
physical question explicit by proposing that a universal computing
device could perfectly simulate any finitely realizable physical
system. Here we
adopt a related physical working hypothesis, restricted to Turing
approximation of the retained neural dynamics:

\begin{hypHtwo}
A uniform algorithm can approximate the relevant retained neural
dynamics to any requested finite accuracy from effective data, over
declared domains and finite time horizons, under admitted inputs and interventions.
\end{hypHtwo}

H2 requires a single procedure that produces increasingly accurate approximations on request, given sufficiently precise effective inputs. It concerns computability in principle; practical efficiency is a separate question. Nor does it imply H1: a biological naturalist can accept that neural dynamics are computable and still dispute that reproducing them digitally suffices for experience \citep{SethStuffMatters2026}. Even if the dynamics can be approximated, we must still identify which mathematical organization the running emulator shares with its target, and whether that correspondence satisfies the preservation conditions of H1.

\section{From dynamical closure to experiential preservation}\label{sec:implementation}\label{sec:structured}\label{sec:discussion}

Comparing systems requires deciding what level of description to retain and whether the retained variables support dynamics of their own.  
We call the reference dynamical system the \emph{brain}. Its boundary may be drawn to include the body and its interactions, and human first-person experience anchors the experiential feature of interest. A \emph{simulation} is a running model, and an \emph{emulator} is a system intended to realize the brain's selected organization. Each system has its own coarse-graining.
For example, we may wish to emulate the human brain at the level of cortical patches, columns, cells, or even at a subcellular level. The emulator, in turn, may be described through discrete memory states.
 We formalize next what emulator and brain must share and state the further assumptions needed for experiential preservation under exact or approximate emulation.

\subsection{Retained variables determine their own evolution when closure holds}\label{sec:closure}

Retained variables support exact dynamics of their own when the retained present determines their future under the chosen experimental protocol \citep{ruffiniAlgorithmicEmergence2026,rosasSoftwareNaturalWorld2024}. Let $\mathcal X$ be the source state space and $\rho$: $\mathcal X\to Q$ a coarse-graining onto the retained state space $Q$.  For example, the state space may be real or integer valued (digital). Distinct source states can have the same retained state. 

Dynamics is often described as evolution with respect to a time
parameter, but it is more properly formulated relationally, through changes
in one observable relative to another \citep{RovelliPartialObservables2002}.
A \textit{clock} is a dynamical system whose readings provide a
temporal reference for other processes; it may be external to the
system of interest or realized within it.
For example, an autonomous limit-cycle oscillator admits a phase
that advances uniformly under its unperturbed dynamics, providing
a supported periodic clock
\citep{castaldoRosettaStone2026,MauroyMezic2012}.
Counting completed cycles extends this reference beyond a single
period.
An \textit{internal clock} is such a clock realized within a brain
or emulator.
\emph{Timing} below means the order of events and the intervals between them. Under H0, the timing relevant to experience is internal: the temporal relations realized within the chosen system. Under H1, an emulator must preserve the timing relevant to the feature. Ticks of an external clock can affect the agent's records or its own rhythms if the agent receives them as inputs.

Choose a dynamically supported clock, let $\tau$ be its reading increment, and write $\Psi_{\tau,u}$ for source evolution over that interval under the input and intervention protocol $u$. Exact \emph{closure} requires an update $T_u:Q\to Q$ satisfying
\begin{equation}
\rho\circ\Psi_{\tau,u}=T_u\circ\rho.
\label{eq:implementation}
\end{equation}
Such an update exists precisely when
\begin{equation}
\begin{gathered}
\rho(x)=\rho(x')\ \Longrightarrow\
\rho(\Psi_{\tau,u}(x))=\rho(\Psi_{\tau,u}(x'))\\
\end{gathered}
\label{eq:closure-fibers}
\end{equation}
for all admitted $x,\, x'$, and $u$.
Source states with the same retained present must have the same retained future under the same protocol. The update is unique on $Q$, and repeated updates require trajectories to remain in the comparison domain \citep{HorstmeyerAtay2016,wolpertWhatDoesMean2026}.

An \emph{experiment} specifies the inputs supplied, the interventions applied, and the outputs and measurements recorded. By \emph{input} and \emph{output} we mean the agent's ordinary sensory and behavioral channels. An \emph{intervention}, such as brain stimulation, changes internal states or couplings outside the ordinary input channel. A \emph{measurement}, such as a neural recording, reads internal variables outside the ordinary output channel. Figure~\ref{fig:emulation-overview}b draws the input--output loop with solid arrows and the interventions and measurements with dashed ones. The label $u$ specifies the input and intervention protocol for an update, and the selected content includes the output and measurement readouts chosen for preservation. If a measurement affects the system, that effect must also enter the update. Matching input--output behavior alone does not establish agreement on these internal tests.

We use \emph{coarse-graining} for both the state map $\rho$ and the reduced description it gives. Dynamical closure alone does not fix a comparison: the description must also declare the retained relations, the clock and sampling interval, the comparison domain, and the experimental protocols. Every admitted input, intervention, measurement, or output must have a supported counterpart in the running system. The retained states and relations, so declared, belong to the organization; the readouts give the selected output and measurement values. An emulator must match this whole declared organization, not only its closed dynamics.

A digital computer illustrates these definitions. Its  \textit{hardware} is a physical dynamical system of some $10^{25}$ nuclei and more than $10^{26}$ electrons, and its underlying dynamics may be continuous. A digital coarse-graining may retain only discrete memory and control states and their supported transitions between successive ticks of the machine clock subsystem. In a present-day laptop these states amount to some $10^{13}$ bits, carried by the collective charges of many electrons. Many microscopic configurations realize the same digital state. The coarse-graining is coherent when, for the same input, all those configurations within the operating range give the same digital state at the next tick of the machine clock. Even here exact closure is an idealization, since an uncorrected bit flip from a particle strike can eventually take the laptop off the trajectory its program predicts.

 The retained description is a discrete dynamical system that can be modeled by a Turing machine, with unbounded storage as the idealization. At the start of execution, a stored \textit{program} forms part of the computer's initial physical state. Changing the program changes these initial conditions while leaving the machine's evolution law fixed, including in an ODE description. The hardware--software distinction is therefore relative to the chosen description and operating convention.

\subsection{The coarsest coarse-graining fixes what exact emulators share}\label{sec:minimal-organization}
Suppose we fix the selected content, the clock, and the admitted operations, that is, the inputs and supported interventions. An \emph{input sequence} below is a finite sequence of these operation labels. Among the exactly closed coarse-grainings of a deterministic system that retain the content, there is a coarsest one. It merges two states exactly when no admitted input sequence distinguishes them. We call it the system's \emph{minimal organization} for that content:
\begin{resultMinimal}[Many implementations, one minimal organization]
\leavevmode\phantomsection\label{prop:main-minimal}Fix the admitted operations and the selected content, with the input and content correspondences. Every deterministic system that reproduces that content after every finite input sequence, from corresponding initial states, carries the same minimal organization as a quotient of its reachable states, unique up to relabeling.
\end{resultMinimal}
This is the classical state-minimization result, restated for this comparison \citep{Moore1956SequentialMachines,Nerode1958,hartmanisStearns1966}; Supplementary Proposition~\ref{prop:coarsest-content} and Corollary~\ref{cor:shared-minimal} give the proof. Implementations differ in what this quotient discards: further states, component dependencies, timing within an update, and mechanism. Agreement over all finite sequences is required: a recurrent system unfolded into a feedforward one over a fixed horizon reproduces the responses only up to that horizon. The admitted updates must preserve the comparison domains. The shared organization carries the content, input-labeled updates, and initial state.

The same closure condition can be expressed through observables: under each admitted input, every function of the retained state must evolve as a function of that state alone. This is invariance under the Koopman operators \citep{Koopman1931,Kreidler2019}. The selected content and its responses to all admitted input sequences determine which source states remain distinguishable.

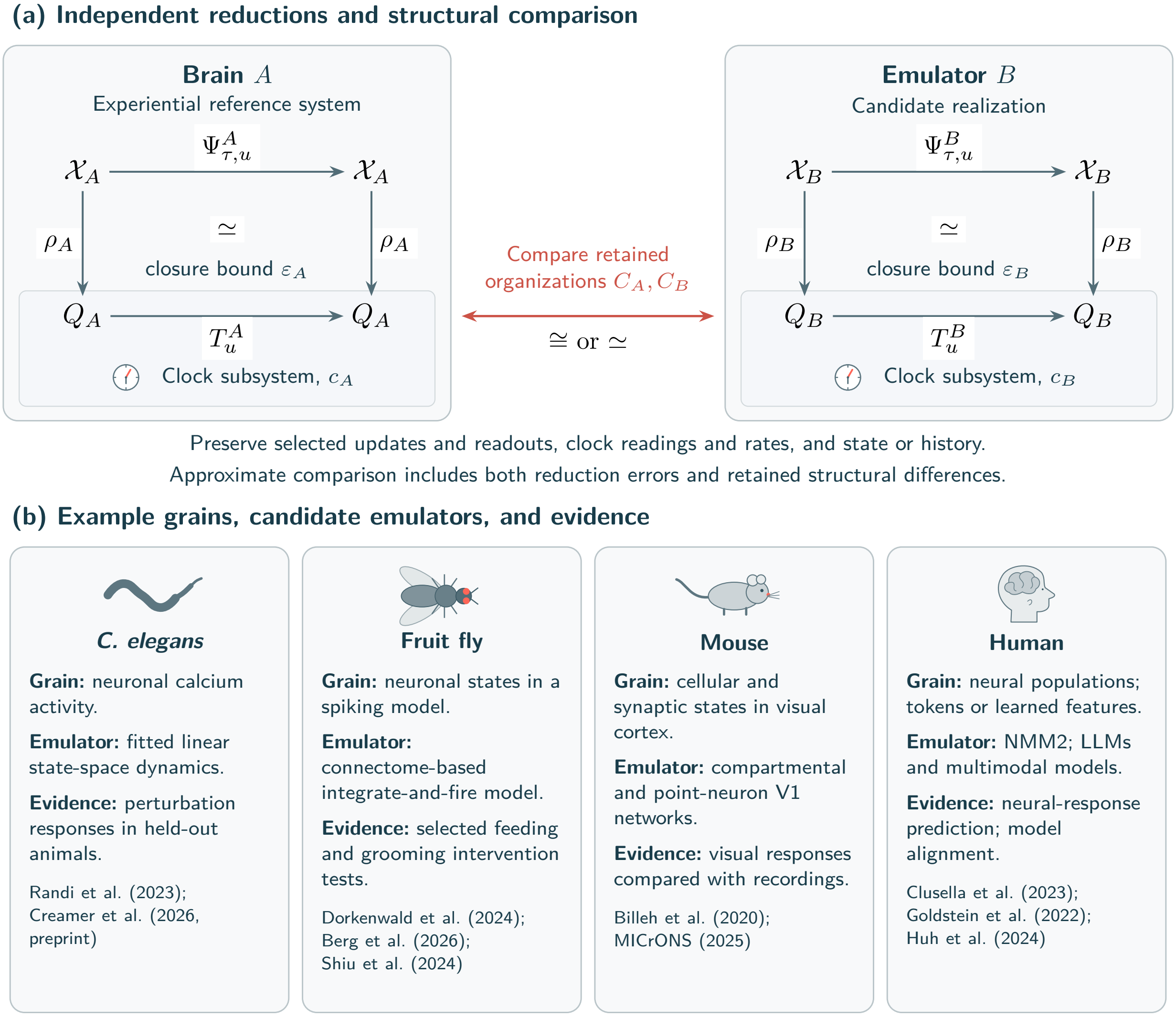
\begin{figure*}[t]
\centering
\tikzset{
  beclock/.pic={
    \fill[white,draw=ink!70,line width=.5pt] (0,0) circle (0.27);
    \foreach \a in {0,90,180,270} \draw[line width=.45pt,draw=ink!70] (\a:0.21) -- (\a:0.27);
    \draw[line width=.7pt,line cap=round,draw=coral] (0,0) -- (60:0.19);
    \draw[line width=.5pt,line cap=round,draw=ink!80] (0,0) -- (-90:0.13);
    \fill[ink!80] (0,0) circle (0.025);
  },
  beworm/.pic={
    \draw[line width=3.4pt,line cap=round,draw=ink!70] plot[smooth,tension=0.9]
      coordinates {(-0.80,0.02) (-0.50,0.24) (-0.15,0.02) (0.20,-0.22) (0.50,-0.04)};
    \draw[line width=2.0pt,line cap=round,draw=ink!70] (0.50,-0.04) .. controls (0.66,0.06) .. (0.80,0.20);
    \draw[line width=1.0pt,line cap=round,draw=ink!70] (0.80,0.20) .. controls (0.90,0.30) .. (1.00,0.34);
  },
  befly/.pic={
    \begin{scope}[shift={(0.05,0)},rotate=32]
      \fill[ink!12,draw=ink!45,line width=.35pt] (-0.50,0) ellipse (0.50 and 0.17);
    \end{scope}
    \begin{scope}[shift={(0.05,0)},rotate=-32]
      \fill[ink!12,draw=ink!45,line width=.35pt] (-0.50,0) ellipse (0.50 and 0.17);
    \end{scope}
    \foreach \a in {55,90,125} {
      \draw[line width=.5pt,draw=ink!70] (0.05,0) -- ++(\a:0.42);
      \draw[line width=.5pt,draw=ink!70] (0.05,0) -- ++(-\a:0.42);
    }
    \fill[ink!55,draw=ink!80,line width=.35pt] (-0.38,0) ellipse (0.40 and 0.21);
    \fill[ink!65,draw=ink!80,line width=.35pt] (0.08,0) circle (0.21);
    \fill[ink!75,draw=ink!85,line width=.35pt] (0.42,0) circle (0.15);
    \fill[coral] (0.47,0.09) circle (0.065);
    \fill[coral] (0.47,-0.09) circle (0.065);
    \draw[line width=.45pt,draw=ink!80] (0.54,0.04) -- (0.70,0.16);
    \draw[line width=.45pt,draw=ink!80] (0.54,-0.04) -- (0.70,-0.16);
  },
  bemouse/.pic={
    \draw[line width=1.0pt,line cap=round,draw=ink!70] (-0.52,-0.02) .. controls (-0.95,-0.08) and (-1.05,0.30) .. (-1.25,0.36);
    \fill[ink!22,draw=ink!70,line width=.4pt] (0,0) ellipse (0.56 and 0.30);
    \fill[ink!22,draw=ink!70,line width=.4pt] (0.50,0.08) circle (0.24);
    \fill[ink!10,draw=ink!70,line width=.4pt] (0.40,0.34) circle (0.12);
    \fill[ink!10,draw=ink!70,line width=.4pt] (0.58,0.36) circle (0.10);
    \fill[ink!90] (0.60,0.12) circle (0.035);
    \fill[coral] (0.74,0.03) circle (0.04);
    \draw[line width=.3pt,draw=ink!60] (0.72,0.01) -- (0.98,0.10);
    \draw[line width=.3pt,draw=ink!60] (0.72,-0.01) -- (0.98,-0.06);
    \draw[line width=.3pt,draw=ink!60] (0.72,0.00) -- (0.98,0.02);
    \draw[line width=.9pt,line cap=round,draw=ink!70] (-0.22,-0.28) -- (-0.22,-0.40);
    \draw[line width=.9pt,line cap=round,draw=ink!70] (0.26,-0.26) -- (0.26,-0.40);
  }
}

\tikzset{behuman/.pic={
  \fill[ink!10,draw=ink!70,line width=.4pt,line join=round]
    (-.30,-.50) -- (-.29,-.27)
    .. controls (-.51,-.14) and (-.62,.14) .. (-.48,.37)
    .. controls (-.37,.61) and (.10,.66) .. (.29,.45)
    .. controls (.36,.35) and (.32,.23) .. (.36,.16)
    -- (.53,.04)
    .. controls (.57,-.01) and (.47,-.04) .. (.43,-.05)
    -- (.43,-.17)
    .. controls (.43,-.27) and (.30,-.31) .. (.20,-.30)
    -- (.20,-.50) -- cycle;
  \fill[ink!25,draw=ink!65,line width=.35pt,line join=round]
    (-.33,.07)
    .. controls (-.46,.10) and (-.44,.24) .. (-.34,.26)
    .. controls (-.37,.39) and (-.21,.50) .. (-.11,.43)
    .. controls (-.02,.51) and (.13,.47) .. (.15,.37)
    .. controls (.29,.34) and (.27,.18) .. (.18,.14)
    .. controls (.15,.01) and (-.01,.04) .. (-.08,.08)
    .. controls (-.17,.02) and (-.29,.01) .. (-.33,.07) -- cycle;
  \draw[ink!65,line width=.3pt,line cap=round]
    (-.11,.43) .. controls (-.21,.31) and (.02,.29) .. (-.09,.16);
  \draw[ink!65,line width=.3pt,line cap=round]
    (-.34,.26) .. controls (-.15,.30) and (-.31,.12) .. (-.20,.10);
  \draw[ink!65,line width=.3pt,line cap=round]
    (.15,.37) .. controls (.02,.32) and (.18,.23) .. (.08,.15);
  \draw[ink!65,line width=.3pt,line cap=round]
    (.02,-.10) .. controls (.11,-.01) and (.13,-.15) .. (.05,-.17);
  \fill[ink!85] (.31,.13) circle (.018);
}}
\begin{tikzpicture}[
 font=\fontsize{9}{11}\selectfont\sffamily,
 frame/.style={draw=ink!30,fill=ink!3,rounded corners=2mm,line width=.55pt},
 head/.style={font=\fontsize{10}{12}\selectfont\sffamily\bfseries,text=ink},
 lab/.style={font=\fontsize{8.5}{10.5}\selectfont\sffamily,text=ink,align=center},
 ml/.style={font=\fontsize{10}{12}\selectfont,inner sep=1mm,fill=white},
 st/.style={font=\fontsize{11}{13}\selectfont,inner sep=1mm},
 flow/.style={-{Stealth[length=2.1mm]},draw=ink!75,line width=.75pt},
 compare/.style={{Stealth[length=2.1mm]}-{Stealth[length=2.1mm]},draw=coral!80!black,line width=.9pt},
 example/.style={draw=ink!25,fill=white,rounded corners=1.5mm,text width=3.45cm,
 minimum height=2.9cm,inner sep=1.5mm,align=center}]
\node[head,anchor=west] at (-2.8,4.15) {(a) Independent reductions and structural comparison};
\draw[frame] (-2.8,-1.45) rectangle (3.4,3.75);
\draw[frame] (7.2,-1.45) rectangle (13.4,3.75);
\draw[draw=ink!20,fill=bcomblue!4,rounded corners=1mm] (-2.58,-1.25) rectangle (3.18,.35);
\draw[draw=ink!20,fill=bcomblue!4,rounded corners=1mm] (7.42,-1.25) rectangle (13.18,.35);
\node[head] at (.3,3.35) {Brain $A$};
\node[lab] at (.3,2.92) {Experiential reference system};
\node[head] at (10.3,3.35) {Emulator $B$};
\node[lab] at (10.3,2.92) {Candidate realization};
\node[st] (xa0) at (-1.7,2) {$\mathcal X_A$};
\node[st] (xa1) at (2.3,2) {$\mathcal X_A$};
\node[st] (qa0) at (-1.7,0) {$Q_A$};
\node[st] (qa1) at (2.3,0) {$Q_A$};
\draw[flow] (xa0)--node[ml,above] {$\Psi^A_{\tau,u}$}(xa1);
\draw[flow] (qa0)--node[ml,below] {$T^A_u$}(qa1);
\draw[flow] (xa0)--node[ml,left] {$\rho_A$}(qa0);
\draw[flow] (xa1)--node[ml,right] {$\rho_A$}(qa1);
\node[ml] at (.3,1.2) {$\simeq$};
\node[lab] at (.3,.65) {closure bound $\varepsilon_A$};
\node[st] (xb0) at (8.3,2) {$\mathcal X_B$};
\node[st] (xb1) at (12.3,2) {$\mathcal X_B$};
\node[st] (qb0) at (8.3,0) {$Q_B$};
\node[st] (qb1) at (12.3,0) {$Q_B$};
\draw[flow] (xb0)--node[ml,above] {$\Psi^B_{\tau,u}$}(xb1);
\draw[flow] (qb0)--node[ml,below] {$T^B_u$}(qb1);
\draw[flow] (xb0)--node[ml,left] {$\rho_B$}(qb0);
\draw[flow] (xb1)--node[ml,right] {$\rho_B$}(qb1);
\node[ml] at (10.3,1.2) {$\simeq$};
\node[lab] at (10.3,.65) {closure bound $\varepsilon_B$};
\pic[scale=.65] at (-1.1,-.85) {beclock};
\node[lab,anchor=west] at (-.72,-.85) {Clock subsystem, $c_A$};
\pic[scale=.65] at (8.9,-.85) {beclock};
\node[lab,anchor=west] at (9.28,-.85) {Clock subsystem, $c_B$};
\draw[compare] (3.55,0)--(7.05,0);
\node[lab,text=coral!80!black,text width=3.3cm] at (5.3,.65)
 {Compare retained\\organizations $C_A,C_B$};
\node[ml] at (5.3,-.35) {$\cong$ or $\simeq$};
\node[lab,text width=15.7cm] at (5.3,-2.0)
 {Preserve selected updates and readouts, clock readings and rates, and state or history.\\[2pt]
 Approximate comparison includes both reduction errors and retained structural differences.};

\node[head,anchor=west] at (-2.8,-2.8) {(b) Example grains, candidate emulators, and evidence};
\foreach \x in {-.775,3.275,7.325,11.375} {
  \draw[frame] (\x-1.93,-3.2) rectangle (\x+1.93,-9.65);
}
\pic[scale=.72] at (-.775,-3.88) {beworm};
\pic[scale=.72] at (3.275,-3.88) {befly};
\pic[scale=.64] at (7.325,-3.88) {bemouse};
\pic[scale=.72] at (11.375,-3.88) {behuman};
\node[head,font=\fontsize{9}{11}\selectfont\sffamily\bfseries] at (-.775,-4.52) {\emph{C.\ elegans}};
\node[head,font=\fontsize{9}{11}\selectfont\sffamily\bfseries] at (3.275,-4.52) {Fruit fly};
\node[head,font=\fontsize{9}{11}\selectfont\sffamily\bfseries] at (7.325,-4.52) {Mouse};
\node[head,font=\fontsize{9}{11}\selectfont\sffamily\bfseries] at (11.375,-4.52) {Human};
\tikzset{cardtext/.style={font=\fontsize{8bp}{10}\selectfont\sffamily,text=ink,
 text width=3.35cm,align=left,anchor=north west,inner sep=0pt,execute at begin node={\raggedright\hyphenpenalty=10000\exhyphenpenalty=10000}}}
\def\cardrefs#1{\par\vspace{6pt}{\fontsize{7bp}{9bp}\selectfont #1\par}}
\node[cardtext] at (-2.45,-4.94) {
 \textbf{Grain:} neuronal calcium activity.\\[4pt]
 \textbf{Emulator:} fitted linear state-space dynamics.\\[4pt]
 \textbf{Evidence:} perturbation responses in held-out animals.
 \cardrefs{Randi et al.\ (2023);\\Creamer et al.\ (2026,\\preprint)}};
\node[cardtext] at (1.60,-4.94) {
 \textbf{Grain:} neuronal states in a spiking model.\\[4pt]
 \textbf{Emulator:} connectome-based integrate-and-fire model.\\[4pt]
 \textbf{Evidence:} selected feeding and grooming intervention tests.
 \cardrefs{Dorkenwald et al.\ (2024);\\Berg et al.\ (2026);\\Shiu et al.\ (2024)}};
\node[cardtext] at (5.65,-4.94) {
 \textbf{Grain:} cellular and synaptic states in visual cortex.\\[4pt]
 \textbf{Emulator:} compartmental and point-neuron V1 networks.\\[4pt]
 \textbf{Evidence:} visual responses compared with recordings.
 \cardrefs{Billeh et al.\ (2020);\\MICrONS (2025)}};
\node[cardtext] at (9.70,-4.94) {
 \textbf{Grain:} neural populations; tokens or learned features.\\[4pt]
 \textbf{Emulator:} NMM2; LLMs and multimodal models.\\[4pt]
 \textbf{Evidence:} neural-response prediction; model alignment.
 \cardrefs{Clusella et al.\ (2023);\\Goldstein et al.\ (2022);\\Huh et al.\ (2024)}};
\end{tikzpicture}
\caption{Brain--emulator comparison and candidate grains. (a) Source states in $\mathcal X$ evolve under $\Psi$ and reduce through $\rho$ to retained states in $Q$ with update $T$ (subscripts $A,B$ distinguish the systems). Each square commutes within its closure bound $\varepsilon$, with zero giving exact closure. Each clock is a dynamical subsystem of the retained organization (shaded); $c_A,c_B$ are its readings. Operation labels $u$ and increments $\tau$ use matched coordinates. The middle arrow compares marked structures $C_A,C_B$ with the declared relations. Exact isomorphism ($\cong$) concerns realized retained organization. Approximate correspondence ($\simeq$) accounts for reduction errors and retained structural differences; experiential preservation also requires H1 and experiential stability (Section~\ref{sec:approx-preservation}). (b) The examples concern different targets, from neuronal dynamics to linguistic and perceptual organization, with different anatomical coverage and validation \citep{CookWholeAnimalConnectomes2019,RandiSignalPropagation2023,CreamerConnectomeActivity2026,Dorkenwald2023-ms,BergMaleCNS2026,ShiuComputationalBrain2024,BillehMouseV1Model2020,MICrONSFunctionalConnectomics2025,clusellaComparisonExactHeuristic2023,goldstein2022shared,huhPlatonicRepresentationHypothesis2024}.}
\label{fig:brain-emulator}
\end{figure*}

This common quotient need not retain the organization that constitutes a target feature. With sufficiently rich content and inputs it can be the full system, and it need not be finite or computable. Scientifically accessible reductions typically close only approximately, with errors assessed over a declared domain and horizon (Section~\ref{sec:approx-preservation}).
Figure~\ref{fig:brain-emulator}a compares the retained organizations of the brain and emulator. Panel (b) illustrates candidate grains developed in Section~\ref{sec:comparison-targets}.

\subsection{Mechanical and neural examples illustrate exact closure}\label{sec:examples}
Exact closure preserves macrostate equivalence: microstates that share a macrostate continue to share one as they evolve under the same inputs, although that macrostate may change.  As an example, 
consider two equal masses $m$ at positions $x_1,x_2$, joined by a spring of stiffness $k$ and rest length $\ell$, without external forces. On an interval with $x_2>x_1$, the extension is $r=x_2-x_1-\ell$ and Newton's equations are
\begin{equation}
m\ddot x_1=kr,\qquad m\ddot x_2=-kr.
\label{eq:spring-forces-main}
\end{equation}
Retaining the center-of-mass position $R=(x_1+x_2)/2$ and velocity $V=(\dot x_1+\dot x_2)/2$ cancels the internal forces and gives
\begin{equation}
\dot R=V,\qquad \dot V=0.
\label{eq:spring-closure-main}
\end{equation}
The same initial $(R,V)$ therefore gives the same center-of-mass motion, whatever the omitted vibration. %
Translation symmetry conserves total momentum $P$. Since $P=M\dot R$, with total mass $M$, the center-of-mass dynamics close for any number of particles with positive masses and a translation-invariant potential.
Such invariances can facilitate economical representations in which one law describes many microscopic realizations, connecting coherent coarse-graining with algorithmic compression \citep{ruffiniCompositionalSymmetry2025,ruffiniAlgorithmicEmergence2026}.

The Montbrió--Pazó--Roxin reduction gives a neural example of closure \citep{montbrioMacroscopicDescriptionNetworks2015}. With uniform all-to-all coupling and common input, quadratic integrate-and-fire (QIF) neurons receive the same population synaptic signal. 
In the continuum limit, we retain the firing rate $r$, measured in spikes per neuron per unit time, and the mean voltage $v$, defined by a symmetric principal value in the ideal reset model. These observables give $\rho(p_t)=(r(t),v(t))$ for the population density state $p_t$. Two-variable closure additionally requires Lorentzian-distributed excitabilities of center $\bar\eta$ and half-width $\Delta>0$, and the invariant Lorentzian conditional-density family under the reduction's analyticity conditions. Their dynamics in normalized units are
\begin{equation}
\dot r=\frac{\Delta}{\pi}+2rv,\qquad
\dot v=v^2+\bar\eta+Jr+I(t)-\pi^2r^2.
\label{eq:nmm2}
\end{equation}
Here $J$ is the coupling strength and $I(t)$ the common input. The right-hand sides depend only on the retained pair and the input. If we kept $r$ alone, closure would generally fail, because at the same positive rate different values of $v$ give different $\dot r$. Exact closure concerns this continuum model on the stated family, and finite populations approximate the limit. These equations form the population core of next-generation neural mass models (NMM2). Models with synaptic dynamics also retain the synaptic state variables \citep{clusellaComparisonExactHeuristic2023,castaldoRosettaStone2026}.

\subsection{A closed reduction can lose selected content}
\label{sec:feature-invariance}

\begin{figure}[t]
\centering
\resizebox{0.9\columnwidth}{!}{%
\begin{tikzpicture}[s/.style={circle,draw=bcomblue,minimum size=8mm,font=\small},a/.style={-{Stealth[length=2mm]},bcomblue,thick}]
\node[s] (a0) at (0,1) {$0$}; \node[s] (a1) at (1.8,1) {$1$};
\node[s] (a2) at (1.8,-.8) {$2$}; \node[s] (a3) at (0,-.8) {$3$};
\draw[a] (a0)--(a1);\draw[a] (a1)--(a2);\draw[a] (a2)--(a3);\draw[a] (a3)--(a0);
\node[s] (b0) at (6,1) {$0$};\node[s] (b1) at (6,-.8) {$1$};
\draw[a] (b0) to[bend left=30] (b1);\draw[a] (b1) to[bend left=30] (b0);
\draw[a] (2.8,.1)--node[above,font=\small] {$\rho(i)=i\bmod2$} (4.8,.1);
\node[font=\small,align=center] at (.9,-1.65) {Four-state phase\\output: parity};
\node[font=\small,align=center] at (6,-1.65) {Two-state phase\\output: state};
\end{tikzpicture}}
\caption{The parity quotient preserves every tick and output while identifying states $0$ with $2$, and $1$ with $3$. Four-state phase remains an additional implemented distinction.}
\label{fig:counters}
\end{figure}
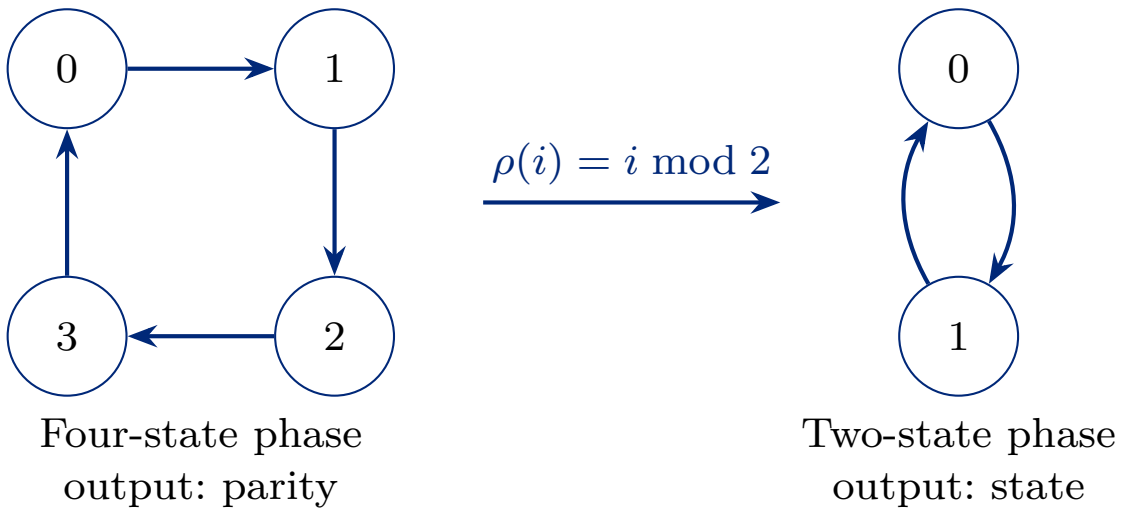

Consider a counter that cycles through $0\to1\to2\to3\to0$. Its even/odd description is closed, since parity alternates at each tick, and it is the coarsest coarse-graining that retains parity. But the reduction merges $0$ with $2$ and $1$ with $3$, so the four-state phase is lost (Figure~\ref{fig:counters}).

The reduced state determines selected content exactly when the source states it merges agree on that content. If merged states differ in an agent's current model or valence, retaining that content requires a coarse-graining that distinguishes them. The operations that update and use the content must still be checked separately (Section~\ref{sec:admissibility}).

\subsection{Realization must preserve responses to inputs and interventions}\label{sec:admissibility}

A brain and an emulator agree under their declared coarse-grainings when a supported correspondence between their retained states preserves the outcomes of specified experiments to the stated accuracy, from every pair of corresponding initial states in the domain.
We fix the coarse-graining rule and the input, output, intervention, and measurement protocols before testing, together with the domain, the clock, the accuracy, and the training or update rules of any learned or adaptive mappings.
Agreement on one recorded trajectory is then not enough: the emulator must also reproduce the brain's responses to admitted inputs and interventions that were not used to build or fit it. For stochastic descriptions, we compare the joint probability laws of the retained states and selected readouts.

Adversarial images, which are constructed to mislead deep-network image classifiers, provide an example of a mismatch in behavior between an emulator and a human. A perturbation can leave the human-reported object category unchanged and yet change the category a classifier assigns under a fixed readout mapping \citep{Ilyas2019}. 
Networks trained only on sharp images rely on fine-scale image features to which human report is largely insensitive. Training on blurred images, that is, spatially coarse-grained ones, aligns network behavior more closely with human perception \citep{JangTong2024Blur}, and a fixed front end modeled on primary visual cortex makes networks more robust to adversarial perturbations \citep{Dapello2020VOneNet}.  

\subsection{Preserving a declared organization yields a shared experiential core}
\label{sec:sufficiency}\label{sec:plurality}

H1 applies to a declared pair: an experiential feature and the organization proposed to constitute it, with the relevant state or history (Figure~\ref{fig:backbone}). The feature may be, for example, perceived orientation, valence, or internal elapsed time from an event. An emulator shares the feature with the brain exactly when it realizes the same constitutive organization up to isomorphism. 
For example, a particular experienced red requires the realization of its constitutive organization. Relations among experiences, such as similarity distances and composition rules, involve pairs or tuples of states, and the comparison must specify them as well \citep{KleinerLudwigStructure2024,kawakitaMyRedYour2025}. %

A shared ODE supplies a candidate description for the comparison when its states, evolution, and declared relations exhaust the proposed organization. The law describes the possible trajectories, and the comparison also selects a particular state or history. If the feature depends on timing within an update, on component interventions, or on memory access, we must include those as well. 
Under H1, preserving this organization gives a common experiential core. %

Under H0, the organization we select for comparison has no exclusive experiential status. Cellular, circuit, and whole-brain organizations and structured experiences can coexist, as can several organizations of a running simulation. 
The grain of interest depends on the targeted feature. A feature may need cellular or sub-cellular resolution if a coarser description loses its relations, although another level may still realize them. 

The distinctions an agent reports, internally or externally, verbally or otherwise, plausibly set a lower bound on the effective resolution of the organization that generates them, and closure may require variables beyond those the reports fix.

\begin{figure*}[t]
\centering
\resizebox{\textwidth}{!}{\begin{tikzpicture}[
 font=\sffamily\fontsize{9.5}{11.5}\selectfont,
 head/.style={font=\sffamily\bfseries\fontsize{10}{12}\selectfont,text=ink,align=center,text width=2.95cm,inner sep=0pt},
 box/.style={draw=ink!30,fill=ink!3,rounded corners=2pt,line width=.55pt,align=center,inner sep=5pt,minimum height=9mm},
 arrow/.style={-{Stealth[length=1.8mm,width=1.25mm]},draw=ink!70,line width=.7pt}
]
\node[head] (hs) at (1.1,3.15) {System};
\node[head] (hg) at (4.1,3.15) {Coherent coarse-grainings};
\node[head] (ht) at (7.5,3.15) {ODEs and evolution};
\node[head] (ha) at (10.8,3.15) {Algorithms};
\node[head] (hp) at (14.4,3.15) {Programs};
\node[head] (hl) at (18.1,3.15) {Lower-level programs};
\node[box,text width=1.8cm,minimum height=16mm] (source) at (1.1,0)
 {States $x$\\[5pt]$\Psi_{\tau,u}$};
\node[box,text width=2.1cm,minimum height=12mm] (g1) at (4.1,1.5)
 {Grain 1\\[4pt]$q_1=\rho_1(x)$};
\node[box,text width=2.1cm,minimum height=12mm] (g2) at (4.1,-1.5)
 {Grain 2\\[4pt]$q_2=\rho_2(x)$};
\node[box,draw=bcomblue,fill=bcomblue!5,text width=2.85cm,minimum height=14mm] (f1) at (7.5,1.5)
 {$\dot q_1=f_1(q_1,u)$\\[5pt]Evolution $\Phi^u_{1,t}$};
\node[box,draw=bcomblue,fill=bcomblue!5,text width=2.85cm,minimum height=14mm] (f2) at (7.5,-1.5)
 {$\dot q_2=f_2(q_2,u)$\\[5pt]Evolution $\Phi^u_{2,t}$};
\node[box,text width=1.25cm] (a11) at (10.8,2.1) {$\mathcal A_{11}$};
\node[box,text width=1.25cm] (a12) at (10.8,.9) {$\mathcal A_{12}$};
\node[box,text width=1.25cm] (a21) at (10.8,-.9) {$\mathcal A_{21}$};
\node[box,text width=1.25cm] (a22) at (10.8,-2.1) {$\mathcal A_{22}$};
\node[box,text width=2.7cm] (p11) at (14.4,2.1) {$P_{11}^{(1)},\ P_{11}^{(2)},\ldots$};
\node[box,text width=2.7cm] (p12) at (14.4,.9) {$P_{12}^{(1)},\ P_{12}^{(2)},\ldots$};
\node[box,text width=2.7cm] (p21) at (14.4,-.9) {$P_{21}^{(1)},\ P_{21}^{(2)},\ldots$};
\node[box,text width=2.7cm] (p22) at (14.4,-2.1) {$P_{22}^{(1)},\ P_{22}^{(2)},\ldots$};
\node[box,text width=2.5cm] (l11) at (18.1,2.1) {$P'_{11},\ P''_{11},\ldots$};
\node[box,text width=2.5cm] (l12) at (18.1,.9) {$P'_{12},\ P''_{12},\ldots$};
\node[box,text width=2.5cm] (l21) at (18.1,-.9) {$P'_{21},\ P''_{21},\ldots$};
\node[box,text width=2.5cm] (l22) at (18.1,-2.1) {$P'_{22},\ P''_{22},\ldots$};
\draw[arrow] ([yshift=3mm]source.east)--(g1.west);
\draw[arrow] ([yshift=-3mm]source.east)--(g2.west);
\draw[arrow] (g1)--(f1); \draw[arrow] (g2)--(f2);
\draw[arrow] ([yshift=2mm]f1.east)--(a11.west);
\draw[arrow] ([yshift=-2mm]f1.east)--(a12.west);
\draw[arrow] ([yshift=2mm]f2.east)--(a21.west);
\draw[arrow] ([yshift=-2mm]f2.east)--(a22.west);
\draw[arrow] (a11)--(p11); \draw[arrow] (a12)--(p12);
\draw[arrow] (a21)--(p21); \draw[arrow] (a22)--(p22);
\draw[arrow,dashed] (p11)--(l11); \draw[arrow,dashed] (p12)--(l12);
\draw[arrow,dashed] (p21)--(l21); \draw[arrow,dashed] (p22)--(l22);
\end{tikzpicture}}
\caption{Alternative coarse-grainings retain different dynamics; they need not be nested. For differentiable retained dynamics, a source state $x$ maps to $q_i=\rho_i(x)$ with vector field $f_i$ and evolution function $\Phi^u_{i,t}$ at modeled time $t$ under input $u$. Under H2, algorithm classes $\mathcal A_{ij}$ approximate each target to a stated accuracy, and programs $P_{ij}^{(k)}$ express each algorithm. Programs can be nested: each can be implemented by lower-level programs $P'_{ij}, P''_{ij},\ldots$ (dashed arrows), in digital computers down to machine language. Programs beneath one law share that dynamical target; those beneath one algorithm additionally share its stage organization. Further relations can identify narrower program families.}
\label{fig:levels}
\end{figure*}
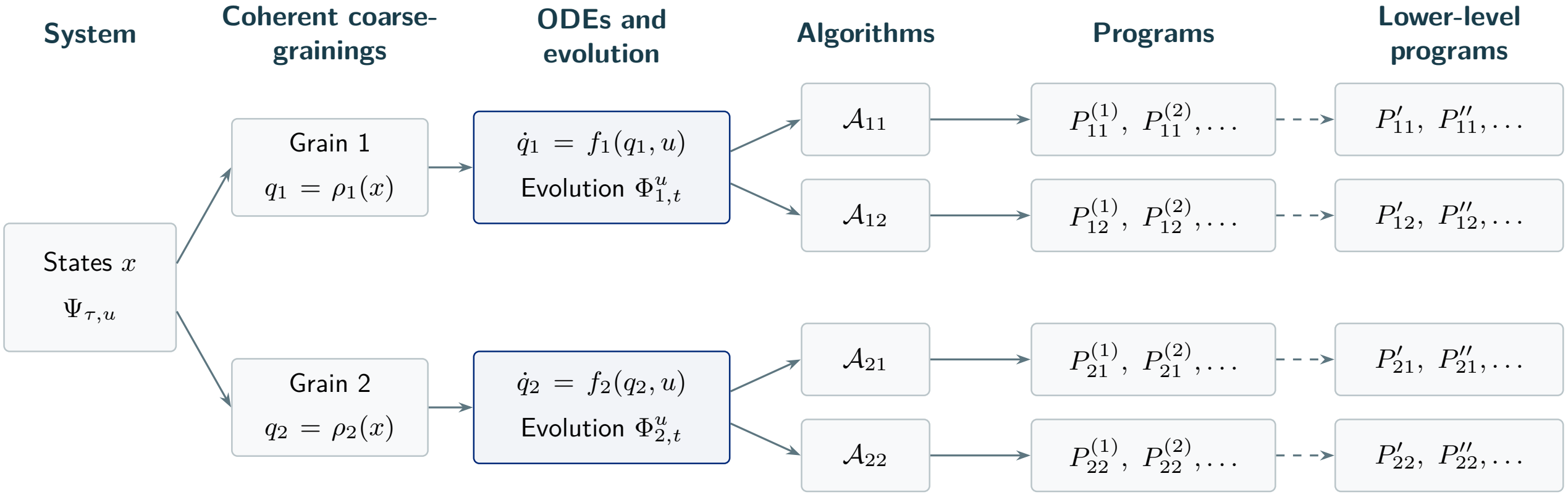

\subsection{Approximate dynamics and experiential stability require separate bounds}
\label{sec:compressive-pair}\label{sec:approx-preservation}

The information that a coarse-graining omits can affect the retained future even when an approximate law remains useful. Some model in the declared class must meet a specified one-step prediction-error bound over the admitted states and inputs, and the failure of one fit does not rule out another. The accumulated error depends on the horizon and on the stability of the dynamics.

For deterministic systems, approximate agreement on content can determine the exact transitions of the target's minimal organization if that organization's states can be distinguished despite the content error.
\begin{resultMinimal}[Approximately matched content can determine exact transitions]
\leavevmode\phantomsection\label{prop:main-margin}Fix a distance between values of the selected content. Suppose a deterministic emulator and a deterministic target start in corresponding states, and after every finite input sequence their content values differ by at most $\delta$. Suppose also that, for any two distinct states of the minimal organization of the target's reachable states (Proposition~\ref{prop:main-minimal}), some input sequence, applied from each of the two, leads to content values more than $2\delta$ apart. Then a unique map sends the emulator's reachable states onto the states of that organization, preserving the initial state and every input-labeled update.
\end{resultMinimal}
If a brain and its emulator each approximate the same idealized target under these conditions, they share its transitions even if neither matches its content exactly. Setting $\delta=0$ recovers Proposition~\ref{prop:main-minimal} (Supplementary Proposition~\ref{prop:tracking-margin} gives the proof).

A distribution over omitted variables can make retained
outcomes effectively random even when microscopic dynamics
are deterministic. Eliminating variables can also introduce
memory, so replacing their effects with memoryless noise
requires justification \citep{Zwanzig1961}. Stochastic closure
requires the retained state to determine the conditional
transition law under the admitted inputs and interventions; additional
variables or history may be needed
\citep{shaliziComputationalMechanicsPattern2001,ShaliziMoore2025,
rosasSoftwareNaturalWorld2024}.  Finding the representation and its law is a joint problem.

Consider a grain at which the brain does not close. When an experiment is repeated from the same retained state, the brain varies, whereas a deterministic whole-brain model that closes exactly at this grain repeats itself. If the brain's next retained states on two such trials are a distance $d$ apart, the model is wrong by at least $d/2$ on one of them (Supplementary Proposition~\ref{prop:fixed-grain-error}). Such a model needs a source of variability: noise, or hidden variables that start differently on each trial. Noise terms already contribute to resting-state activity in large-scale models \citep{Deco2011RestingState}. They stand for the omitted variables, as in the projected dynamics of statistical mechanics \citep{mori1965,Zwanzig1961}, and we should fit their statistics to the brain's variability across repeated trials.

How much does an experiential feature change when its constitutive organization changes slightly? Reduction and emulation both introduce error, and bounding the resulting dynamical discrepancies does not itself bound experiential differences. Approximate comparisons therefore rest on additional assumptions of \emph{experiential stability}: if the structural discrepancy between the compared organizations is at most $\varepsilon$, the discrepancy in the feature $e$ is at most $\delta_e(\varepsilon)$, with this bound specified in advance over the declared domain and horizon. Differences between updates measure one aspect of structural discrepancy, and the other retained relations and the selected states or histories need measures of their own. The discrepancy in the feature has its own measure. For perceived-angle error we can use circular angular distance, whereas a category in an experiential report can stay unchanged within a margin from its decision boundary. %

\section{Shared structure across programs and implementations}\label{sec:shared}
What is the shared mathematical structure between two systems? 
Agreement on a function does not determine the algorithm, program, or mechanism that produces it. We examine how structure can nevertheless be identified across these levels, using the operations of a world tracker and the common limiting differential law recovered from different numerical programs as concrete examples.

\subsection{Levels of agreement distinguish functions, algorithms, and programs}\label{sec:yanofsky}

The brain's outputs and measurements of its internal mechanisms constrain a model at the chosen grain; inputs and interventions test whether it captures the retained dynamics. Translating that model into numerical algorithms and programs raises the question of which of the brain's relations survive. The same program can be implemented in many ways. A computation can be described by a hierarchy of programs, each hiding the workings of the one below: an algorithm can be written as a program in a high-level language, which is translated into a program in machine language in digital computers \citep{Feynman2023Computation}. The machine-language program specifies how bits in memory are moved, and the processor's circuits execute it. Each level describes the computation at a coarser grain than the one below. What it takes as a single step, the level below may carry out in many, with variables of its own: where a program multiplies in one operation, a routine can form the product by repeated addition, keeping a running sum that the program never sees. Agreement at one level leaves the finer ones open: a shared function does not fix the algorithm, a shared algorithm does not fix the program, and a shared program does not fix the implementing mechanism. Which finer relations two implementations share depends on the admitted operations.

For each coarse-graining (Figure~\ref{fig:levels}), admitted transformations in a digital emulator determine algorithm classes, as formalized by Yanofsky's quotient \citep{Yanofsky2017,Blass2009}.
 A well-posed ODE with a readout defines a function from the initial state and admitted input history to later retained states and outputs.  Different programs can implement the same algorithm for computing a function while differing in their intermediate operations, memory use, and the timing of their steps. Programs can themselves be nested: each can be implemented by lower-level programs, in digital computers down to machine language, and these can differ in the same ways.
Under H1, program details must therefore enter a comparison if the proposed experiential feature depends on them; under H0, they belong to an organization with experiential aspects of its own.

\begin{figure*}[t]
\centering
\includegraphics[width=\textwidth]{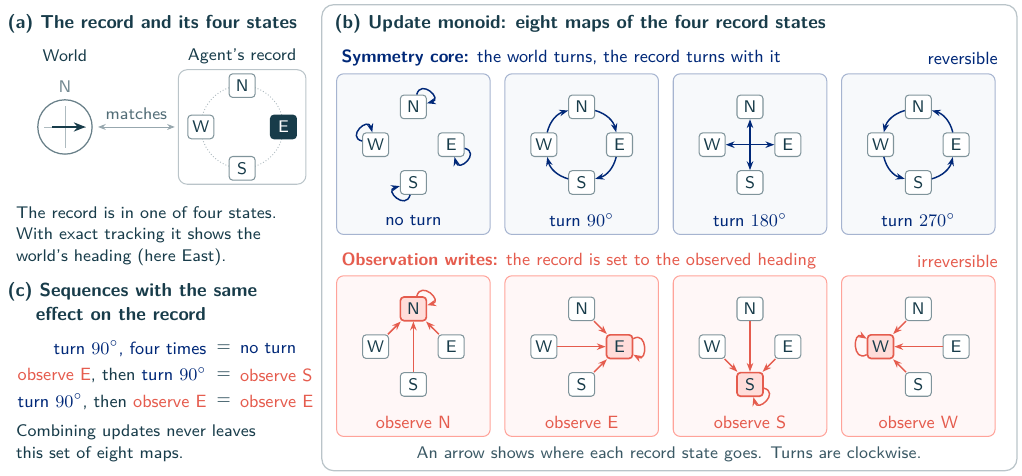}
\caption{\textbf{The update monoid of a heading tracker.}
(a) The record has four states and, under exact tracking, matches the world.
(b) Each update sends every record state to a record state: turns rearrange the states
and can be undone; observations send all of them to the observed heading and cannot.
(c) Any sequence of updates acts on the record as one of these eight maps. Overwritten
information may persist elsewhere. The general result also applies to infinite state
spaces.}
\label{fig:tracking-monoid}
\end{figure*}

In a program that tracks a heading (Figure~\ref{fig:tracking-monoid}), instructions rotate a stored heading or overwrite it with an observed one. With the program fixed, these operations apply to every starting heading and generate the tracker's update monoid (Section~\ref{sec:tracking-symmetry-core}); the starting heading and the inputs select the history. Two trackers can share this monoid, part of their law, and reach different headings, their realized dynamics; H0 concerns both. Under H1, the states or histories relevant to a shared feature must correspond as well.

\subsection{A tracking agent realizes a monoid whose reversible core is a symmetry group}
\label{sec:tracking-symmetry-core}

The algorithmic agent's Modeling Engine and its world tracking provide a central example of mathematical structure.  Earlier work characterized classification through the orbits of class-preserving automorphisms \citep{ruffiniModelsNetworksAlgorithmic2016}. Here, exact tracking realizes world transformations as reversible updates of the represented configuration, while observations add irreversible writes.

The underlying structure belongs to any deterministic dynamical system. Under a closed coarse-graining, each admitted input or intervention updates the retained state. Updates applied in sequence give a further update, and doing nothing is the identity. The retained updates and all their finite compositions therefore form a monoid, the system's \emph{update monoid}.  

A monoid is a group without the requirement of inverses: its elements compose associatively and include an identity, and those that do have inverses form a group, here the group of reversible updates. ODEs and deterministic computations share this compositional structure of state evolution. Lovelace's notes on the Analytical Engine already separate the operations from the objects they act on, and describe a block of operations repeated as a cycle \citep{Menabrea1843}. For a system described by ODEs, these maps are its sampled evolution under admitted inputs, together with any admitted state-setting operations; no Turing or finite-state approximation is assumed. Preserving these updates also preserves their finite compositions, so distinct realizations can share this monoid.
When the ODE has unique solutions for all positive and negative times, and both directions are admitted, its evolution forms a group. Rounding at finite resolution, or overwriting a stored value, can merge distinct states and so remove invertibility.

Consider an agent that exactly tracks at least two represented world configurations. Its only admitted inputs are a group of world symmetries and observations that overwrite the record with any of these configurations, and tracking holds from every state in an invariant comparison domain. For a tracked heading, rotations update the retained heading reversibly between observations, and an observed heading replaces the earlier estimate. Observations here supply world information to the agent; they are distinct from measurements of its internal state.

At the coarsest graining retaining this record, every update in the tracker's update monoid 
is either a member of the represented symmetry group or an irreversible overwrite  \citep{RuffiniWP0004v060}. The group of symmetries permutes the tracked configurations and observations act as constant maps. Compositions of group actions remain symmetries.  Figure~\ref{fig:tracking-monoid} illustrates the monoid structure in a simple example with four tracked navigation headings.  

In the fruit fly's central complex, a heading signal follows turns in darkness but gradually drifts. It can persist when the fly stops and realign when a visual landmark shifts \citep{SeeligJayaraman2015}. Landmarks can thus correct the error that builds up in darkness. The model represents a turn by a rotation, a pause by the identity, and a landmark correction by an overwrite when the cue fully determines the new heading record. Bumble bees appear to encode heading similarly, suggesting a second system in which to test for the same tracking monoid \citep{chittkaBumbleBeeCognition2026}.

The monoid's reversible group is the agent's \emph{symmetry core}; its transformations are symmetries when they preserve the world model's defining constraints \citep{ruffiniStructuredDynamicsEntropy2025,ruffiniCompositionalSymmetry2025}. 

An overwrite erases the previous content from the retained record: different earlier values lead to the same new value. This connects the irreversible part of the retained update monoid to the accounts of erasure and reconstruction and Landauer's principle   \citep{Landauer1961,ruffiniGoodRegulator2026,ruffiniPatternPersistWP0216_2026}. In a complete reversible realization, the lost distinctions remain in complementary degrees of freedom or correlations. %

A general agent has further groups at its writes. An \emph{idempotent write}, such as the tracker's observation overwrite, makes no further change when repeated: it can overwrite a record with content computed from source variables that it leaves unchanged. Each such write has a local group of reversible operations on the states it retains, possibly only its identity. Every finite-state emulator preserving the declared states and operations exactly must contain groups mapping onto each of the target's groups.

For the tracker, these include its symmetry core. Thus, an exact finite-state emulator of a nontrivial cyclic counter over all input sequences must have a nontrivial group in the update monoid of the whole controlled system, including induced feedback operations. If the symmetry core is infinite, no finite-state emulator can preserve it exactly. 

Krohn–Rhodes theory provides tools for dissecting computational organization: any finite-state deterministic system can be emulated by a cascade of reversible group actions and irreversible reset operations \citep{KrohnRhodes1965}.   
Such decompositions expose algebraic components and their hierarchical coupling. Our tracking result identifies the entire retained action directly, even when the configuration space is infinite. 
The same holds for approximate emulation under the conditions of Proposition~\ref{prop:main-margin}: the update monoid of a finite-state deterministic emulator contains a group mapping onto the tracker's symmetry core.

\subsection{Integration algorithms share one law, recoverable from their code}\label{sec:recovery-method}\label{sec:recovery}

It seems intuitive that, regardless of implementation, a function has a mathematical structure of its own that is shared by every program that computes it. In suitable program classes this structure can be recovered from the code. For a numerical emulator, the function is the time evolution of the retained state. For example,  Euler and fourth-order Runge--Kutta (RK4) programs can approximate it through different finite-step updates. In real arithmetic, their first-order change per unit of modeled time gives the same differential law.

Let program $P$ advance a retained state $q\in Q\subseteq\mathbb R^d$, of dimension $d$, by a step $h\geq0$ of modeled time, $q\mapsto F_P(h,q,a)$, where $a$ collects auxiliary inputs omitted from the retained state, such as a counter or buffer value. Suppose that a zero step leaves the state unchanged, $F_P(0,q,a)=q$, and that the first-order change per unit time,
\begin{equation}
f(q)=\lim_{h\downarrow0}\frac{F_P(h,q,a)-q}{h},
\label{eq:main-generator}
\end{equation}
exists and is independent of $a$ throughout the comparison domain. Then $f$ is the vector field, or \emph{generator}, of the law $\dot q=f(q)$. Under the usual existence and uniqueness conditions, this law determines a flow, and the programs approximate that flow under uniform consistency and stability.

Every consistent integration method for this law gives the same $f$, whatever its order or stage organization. Programs that differ as algorithms therefore share the law and its flow. In Koopman theory terms, they share the infinitesimal evolution of observables \citep{Koopman1931}. The recovered law also makes further shared structure explicit: the equilibria, conserved quantities, and symmetries of the evolution are properties of $f$, although finite-step updates need not preserve them exactly. 

Recovery requires a declared \emph{state and step interface} (the slots carrying $q$, the step argument and its units, and the boundaries of one completed update) and a program class in which the limit is computable. In Supplementary Section~\ref{app:recovery}, we recover the same field from compiled Euler and RK4 implementations.

\section{Internal reporting and human structured experience}\label{sec:reports}

The structural comparisons leave open which organization supports the human experiential features targeted by C1. The algorithmic agent supplies a candidate architecture through coupled modeling, valuation, and planning, and the use of internal reports. We propose that internal reporting differentiates the experience of agents such as humans from that of other systems. 
We examine how model contents and reports are produced and used, and how these relations may support valuation, temporal experience, and subjective time.  Incomplete closure also matters, because omitted influences can enter the agent's own models, predictions, and choices.

\label{sec:report-preservation}

\subsection{Agent roles connect modeling, valuation, and action}\label{sec:agent-relations}

The algorithmic-agent account links experiential aspects to the organization that couples modeling, valuation, and planning \citep{ruffiniAlgorithmicInformationTheory2017,ruffiniAITFoundationsStructured2022}.
A Modeling Engine (ME) constructs, updates, and runs models that capture regularities in the world and in the agent. It shortens data descriptions (compression) as the route to improved generalization and prediction. Its self-model, if it has one, may represent bodily state, capabilities, or relations to the environment. KT associates model structure with experiential structure \citep{ruffiniAlgorithmicInformationTheory2017}. The ME's Comparator uses discrepancies between prediction and input to guide model updates; a feeling of \textit{presence} is the proposed experiential counterpart of a successful match \citep{ruffiniStructuredDynamicsEntropy2025}. An Objective Function (OF) evaluates and ranks current or predicted states, and its proposed experiential counterpart is affective valence \citep{ruffiniAlgorithmicAgentPerspective2024}. A Planning Engine (PE) uses modeling and valuation to select actions. Its experiential counterpart is affective \textit{arousal}, which we hypothesize to reflect readiness for a foreseen action and its anticipated intensity. ME, OF, and PE name executable roles, which are distinct from the current models, the evaluated values, and the selected actions.

A WBM specifies neural dynamics, and a numerical solver approximates their evolution. We hypothesize that the agent's internal world model, valence, and arousal operate within those dynamics. Recovering the solver's ODE therefore leaves a further task: identifying the operations that model, evaluate, and select actions.
The roles can be implicit in biological or artificial neural networks; OF and PE may be realized together without separable modules. We call this \emph{as-if} behavior: the system's function can be expressed through agent modules \citep{ruffiniPatternPersistWP0216_2026,ruffiniGoodRegulator2026}. Such a decomposition supplies a candidate organization; its realized states, couplings, and responses to inputs and interventions must also be identified.

In an LLM-based agent, coordinating software can make these roles explicit by repeatedly calling the network, evaluating alternatives against objectives, and selecting actions. Prompts can specify goals; tools, retrieval, and files provide observations and memory. A persona and supporting records may contribute a self-model. Interventions test whether changing valuations or retained content alters subsequent planning. This organization may share large-scale relations with a biological brain while differing in finer mathematical structure.

\subsection{Internal reports are compressed representations}\label{sec:internal-use}

A \emph{report} is a compressed representation of past inputs or agent states that is retained or transmitted for subsequent use and that is live at the declared (sufficient) grain: the agent constructs it from the variables retained at that grain. Within the agent, it is part of the current model maintained by the ME. It may represent a slice of an earlier world- or self-model, a valuation, or a planning result. A retained forecast, for example, reports an earlier model output about a future event. Reports can be verbal or nonverbal, and they can concern the world, the self, valence, or contemplated actions. A report shares algorithmic information with the state or history it represents: describing them together takes fewer bits than describing them separately. An agent can transmit a report externally or keep it internal. It can use the report immediately, or retain it across stages as a \emph{persistent internal record} for later retrieval and reuse.

 To preserve an experiential feature that depends on internal reporting, an emulator must preserve these content--report relations and operations, including production, transmission, access, use, and their timing. Encoding and physical carriers may differ if these relations are preserved.
A log that an investigator can read counts as an internal report only if the system itself uses its content, as a language model does when it uses retained chain-of-thought text. Internal reports can also take non-verbal forms such as latent-space states. Outward reports communicate model content through a shared interpretation protocol, in speech, writing, art, or other forms. Translation protocols are necessary for communication across systems, but may not exist if the systems are very different.
For C1's human candidate, these relations must preserve the distinctions used in modeling, valuation, and planning. 
Outward reports provide evidence about the experiential assignment: which experiential features these relations support.

Connections with workspace, higher-order, self-model, and attention-schema theories concern specific content and access mechanisms.

\subsection{Retained estimates guide subsequent modeling and action}\label{sec:thermostat}

Thermostats illustrate what a record adds to current valuation and action.
An idealized memoryless thermostat chooses a heating command from the current difference between the sensed and target temperatures, so the same reading and target give the same command regardless of history. The agent account applies in a limiting form: the ME passes on current temperature, the OF penalizes deviation from the setpoint, and a fixed switching rule supplies the PE. In this memoryless description, the ME contains no setpoint or other controller-specific parameter, and the comparison signal retains no representation of past inputs or outcomes. 
Under our coding conventions, such a thermostat has neither internal reports nor an informational self-model.

A more sophisticated thermostat can retain recent sensor readings to estimate warming or cooling rates and adjust heating power. 
A Kalman filter likewise combines satellite positioning data with inertial sensor data, retaining and updating position and velocity estimates and their error covariance. Past information supports navigation through the current estimates, a compressed ``past model slice'', without archiving every observation.

\subsection{Temporal experience and subjective duration}\label{sec:subjective-duration}
An agent has access to the past only through records in its current model. From compressed representations of earlier states of self or world, it constructs a past to which it can relate its present. 
We hypothesize (T1) that temporal experience, in the sense of \textit{continuing to be}, requires at minimum that the agent use such records internally. Barbour's \textit{time capsules} motivate this proposal. A present configuration can contain mutually consistent records, or \emph{fossils}, that represent a past \citep{barbourEndTime1999}. From them the agent can infer the idea of time by constructing a temporal model that explains their relations more simply \citep{ruffiniKolmogorovManifesto2007}. The represented past need not be a verified history, and the records need not be verbal or outwardly expressed. The same model can simulate an action and retain a report of its predicted consequences, giving the agent a possible future to consider before it acts. Severe amnesia can disrupt autobiographical recollection while sparing other past-directed information, so it constrains T1 without showing that all relevant records are absent. %

Subjective duration is how much time seems to separate two represented events. We further hypothesize that it depends on the records of intervening change held in the current model, including the reports created, the model contents updated, and any retained count or trace of the simulations and planning loops needed to select each action. If stress increases the number of planning loops whose trace the model retains, an interval under stress should seem longer, with other contributions held fixed. One candidate measure is a count of report-creation events. A broader one weights changes in modeled content and the number of internally used counterfactual evaluations. Accumulated perceptual change predicts human duration judgments \citep{roseboomPerceptualClassificationTime2019,shermanSubjectiveTimeBrain2022}, although these results test neither T1 nor a contribution from planning. Under H1, extra solver steps or more elapsed time on an external clock do not lengthen the agent's subjective duration as long as its relevant internal history and interactions are unchanged. An external clock matters only when its coupling to the agent changes that history.

\subsection{Incomplete closure and inferred randomness}\label{sec:leaky-agency}
When closure is approximate, omitted influences can enter the agent's own modeling, valuation, planning, and records (Section~\ref{sec:approx-preservation}). The agent's choices among represented alternatives may then seem unpredictable to it, even though the underlying dynamics are deterministic. Such choices may contribute to experienced randomness or to the sense of an open future, and thus to perceived free will. A probabilistic description can itself close exactly while individual outcomes remain uncertain \citep[Sections~6--7 therein]{ruffiniAlgorithmicEmergence2026}.  Quantum measurement is the standard example: the description of system and apparatus fixes the outcome probabilities, and no retained variable fixes the outcome. Whether that uncertainty reflects omitted variables depends on the interpretation of quantum mechanics.

Even with exact closure, finite resources limit timely prediction, and some open-ended questions about computable dynamics remain undecidable \citep[Section~8.1 therein]{ruffiniAlgorithmicEmergence2026}. Under H1, preserving the experiential features supported by these relations requires an emulator to retain the relevant resource limitations and the dependencies through which unresolved influences affect the agent's operations.

\section{Emulation targets and sources of structure}
\label{sec:comparison-targets}

Models differ both in the organization they target and in how they acquire it. Targeted structures range from neuronal and population dynamics to linguistic and perceptual relations (Figure~\ref{fig:brain-emulator}b). We compare neuronal and whole-brain models with language and multimodal systems to examine which relations they retain and how shared structure can arise from prescribed dynamics and learning.

Whole-brain models incorporate principles distilled from earlier measurements of neuronal responses (``mechanisms"), synaptic interactions, and network organization. Further data then calibrate or revise them, as in personalized digital twins. Artificial neural network architectures such as transformers, in contrast, specify operations whose detailed predictive organization develops through training. Both combine prior knowledge with learning, in different proportions. Hybrids retain specified dynamical laws and learn unknown terms or interactions \citep{elgazzar2025ude,lopezmontero2026hybrid}.

Neuron-resolved models describe dynamics and connectivity more finely than population (neural-mass or mean-field) reductions. Reconstructing the whole human brain remains an active goal, and a recent roadmap addresses the methods and resources it would require \citep{HelmstaedterHumanConnectome2026}.
Anatomy constrains the candidate dynamics, and stimulus responses and perturbations test their predictions. In the worm, measured signal propagation departs from predictions based on anatomy \citep{RandiSignalPropagation2023}, while a connectome-constrained linear model fitted to perturbation recordings predicts responses in held-out animals \citep{CreamerConnectomeActivity2026}. In the fly, an integrate-and-fire emulator reproduces selected effects of sensorimotor interventions \citep{ShiuComputationalBrain2024}, and a visual-circuit ODE trained on optic flow, with no fitting to neural activity, reproduces measured response properties \citep{LappalainenConnectomeConstrained2024}. Chittka and Heinze suggest that a complete wiring diagram of the bumble bee's fewer than a million neurons may come within reach in a decade \citep{chittkaBumbleBeeCognition2026}. A neuron-resolved emulator could then be tested on how a remembered goal guides action and how an unexpected reward biases later choices. Neuronal and synaptic states, input couplings, and evolution laws are to be assessed by the closure and realization criteria of Section~\ref{sec:implementation}.

\subsection{Dynamical profiles specify partial comparison targets}\label{sec:neural-invariants}

A \emph{dynamical profile} provides a partial comparison target: selected attractors, transients, symmetries, geometry, or topology, together with the relevant state or history. Different laws can share this mathematical structure. Trajectory-space accounts of experience motivate these comparisons \citep{FeketeEdelman2011,FeketeVanLeeuwenEdelman2016}. Neural rings and tori, and low-dimensional modes generating movement, provide measurable partial structures \citep{chaudhuriIntrinsicAttractorManifold2019,gardnerToroidalTopologyPopulation2022,gallego2017,fortunato2023}. A circle, however, can support stationary retention or continuous rotation: the maps, timing, and stability must accompany its geometry. Dynamical similarity analysis compares temporal structure beyond geometry \citep{ostrow2023}; manifold analysis compares neural activity in health and disease \citep{mitchellHeggs2023}. The choice of grain for this analysis is again an empirical question.

\subsection{Learning can acquire shared mathematical structure}\label{sec:predictive-organization}

Modeling the world amounts to discovering symmetries and invariances that support compression and prediction \citep{ruffiniStructuredDynamicsEntropy2025}. Learning these regularities can give agents shared organization across architectures and encodings, allowing learned relations to be reused in transformed situations. Sensorimotor algorithms can recover the dimensions of spatial transformation groups from motor--sensory relations, and topology and metric from displacements the agent can compensate, within the limits of available sensors and actions \citep{philipona2003,philipona2004,laflaquiere2018}. Pooling transformed templates can yield invariant representations; LieGG extracts approximate symmetry generators from trained networks \citep{anselmiUnsupervisedInvariant2016,Moskalev2022-qf}.

Prediction can also yield shared structure without an explicitly identified symmetry. LLMs learn from tokenized text or transcribed speech, a coarse-graining of human activity that merges neural, bodily, and motor histories. Pooled records need not define a reduction of any one brain's dynamics. Predictions of neural responses constrain the comparison further \citep{schrimpf2021neural,goldstein2022shared}. To predict continuations, a model may need a predictive state that goes beyond the current token and can be updated recursively. Average training loss does not establish that this state is sufficient or that predictions are uniformly accurate over admitted histories.

Histories with the same conditional distribution of future observations form a causal state \citep{shaliziComputationalMechanicsPattern2001}. Any exactly sufficient predictive representation of the same process on the same admitted histories determines these states, so two such representations share structure without having to be identical. In controlled tasks, transformers represent belief states of known hidden processes, and interventions on learned representations change predictions \citep{shaiBeliefStateGeometry2024,liEmergentWorldRepresentations2023}.
Multimodal systems extend the comparison: LLaVA links vision and language through a learned projection, while ImageBind embeds several modalities in a shared space \citep{LiuVisualInstructionTuning2023,GirdharImageBind2023}. Tokens can carry nonlinguistic content, such as a visible collision aligned with its sound. The comparison concerns object identities, spatial and temporal relations, and the roles these play in prediction, valuation, or action.

The Platonic Representation Hypothesis makes a related proposal: independently trained models can acquire shared representational structure \citep{huhPlatonicRepresentationHypothesis2024,ruffiniStructuredDynamicsEntropy2025}. Symmetry in the training data offers one mechanism for such convergence. Symmetries in language statistics determine the geometry of learned representations, provably in word embeddings and empirically in LLMs, so the shared structure is set by the data rather than by the architecture \citep{karkadaSymmetryLanguageStatistics2026}. Representational similarity analysis tests for such correspondence by comparing, across brains and models, the relations among responses to matched inputs \citep{kriegeskorte2008}. Transferred concept-steering interventions test whether corresponding changes produce corresponding behavioral effects \citep{huangCrossModelTransferability2025}. 
To identify shared structure, we can analyze relations among representations and how the systems use them. Their numerical encoding can differ
 \citep{balestrieroPlatonicRepresentationTheorem2026}. A geometric comparison must specify how distances are measured and adjust that rule consistently when the encoding changes. %

\subsection{Neural models can realize and test the proposed agent organization}\label{sec:neurosynthetic-ai}

Artificial agents constructed from biologically grounded brain models, including WBMs, allow the proposed modeling, valuation, and action roles to be studied together. We use \emph{neurosynthetic AI} for these agents, extending our earlier usage \citep{ruffiniStructuredDynamicsEntropy2025}. Spaun (Semantic Pointer Architecture Unified Network) provides a functional precedent: a model of 2.5 million spiking neurons receives visual images and draws responses with a simulated arm, coordinating perception, memory, and action in digit recognition, sequence recall, and reasoning \citep{Eliasmith2012Spaun}.

For human experience, the construction target is neural dynamics that realize the human reporting organization proposed as a candidate under C1 (Section~\ref{sec:reports}), with sensory and motor interfaces that support interaction with a real or virtual environment at that grain. The sensorimotor approach links perceptual experience to mastery of the laws relating action and sensation \citep{oreganNoe2001}; for these features, the laws and their timing must be preserved. Recurrent coupling, plasticity, neuromodulation, and internal timescales enter where the target operations require them.

The algorithmic-agent account of major depressive disorder (MDD) links mathematical model structure to structured experience and objective-function valuation to valence, with modeling, valuation, and planning tentatively assigned to distributed cortical and subcortical systems \citep{ruffiniAlgorithmicAgentPerspective2024}. The Rosetta Stone hypothesis likewise derives conditional phenomenological predictions from proposed belief--experience relations \citep{DaCostaRosettaPhenomenology2026}. These hypotheses guide the construction of agents for matched interventions in neural and artificial systems, combined with first-person observations (Section~\ref{sec:twins}).

\section{Biological and computational objections}
\label{sec:simulation}
\label{sec:biology}

Biological and computational objections challenge different parts of the preservation argument \citep{Chalmers1995,SethBlockTononi2026AIConsciousness}. We distinguish claims that biology is necessary for any experience, claims about the organization a particular experiential feature requires and its realization in another system, and objections to digital approximation. Separating them identifies which hypothesis or comparison criterion each challenges and what evidence would bear on it. Figure~\ref{fig:objections} places each objection on the comparison of a brain with an analog and a digital emulator.

\begin{figure*}[t]
\centering
\newcommand{\objsec}[2]{\ref{#1}}
\providecommand{\objsec}[2]{#2}
\colorlet{objc}{coral!68!black}
\tikzset{
  omhuman/.pic={
    \fill[ink!10,draw=ink!70,line width=.4pt,line join=round]
      (-.30,-.50) -- (-.29,-.27)
      .. controls (-.51,-.14) and (-.62,.14) .. (-.48,.37)
      .. controls (-.37,.61) and (.10,.66) .. (.29,.45)
      .. controls (.36,.35) and (.32,.23) .. (.36,.16)
      -- (.53,.04)
      .. controls (.57,-.01) and (.47,-.04) .. (.43,-.05)
      -- (.43,-.17)
      .. controls (.43,-.27) and (.30,-.31) .. (.20,-.30)
      -- (.20,-.50) -- cycle;
    \fill[ink!25,draw=ink!65,line width=.35pt,line join=round]
      (-.33,.07)
      .. controls (-.46,.10) and (-.44,.24) .. (-.34,.26)
      .. controls (-.37,.39) and (-.21,.50) .. (-.11,.43)
      .. controls (-.02,.51) and (.13,.47) .. (.15,.37)
      .. controls (.29,.34) and (.27,.18) .. (.18,.14)
      .. controls (.15,.01) and (-.01,.04) .. (-.08,.08)
      .. controls (-.17,.02) and (-.29,.01) .. (-.33,.07) -- cycle;
    \draw[ink!65,line width=.3pt,line cap=round]
      (-.11,.43) .. controls (-.21,.31) and (.02,.29) .. (-.09,.16);
    \draw[ink!65,line width=.3pt,line cap=round]
      (-.34,.26) .. controls (-.15,.30) and (-.31,.12) .. (-.20,.10);
    \draw[ink!65,line width=.3pt,line cap=round]
      (.15,.37) .. controls (.02,.32) and (.18,.23) .. (.08,.15);
    \fill[ink!85] (.31,.13) circle (.018);
  },
  omanalog/.pic={
    \omchipbody
    \draw[ink!85,line width=.7pt,line cap=round]
      plot[domain=-.26:.26,samples=40,smooth] (\x,{.15*sin(\x*692.3)});
  },
  omdigital/.pic={
    \omchipbody
    \draw[ink!85,line width=.7pt,line cap=round,line join=miter]
      (-.26,-.13)--(-.26,.13)--(-.09,.13)--(-.09,-.13)--(.09,-.13)--(.09,.13)--(.26,.13)--(.26,-.13);
  }
}
\newcommand{\omchipbody}{%
  \foreach \t in {-.2,0,.2} {
    \draw[ink!70,line width=.6pt,line cap=round] (\t,.36)--(\t,.50);
    \draw[ink!70,line width=.6pt,line cap=round] (\t,-.36)--(\t,-.50);
    \draw[ink!70,line width=.6pt,line cap=round] (.36,\t)--(.50,\t);
    \draw[ink!70,line width=.6pt,line cap=round] (-.36,\t)--(-.50,\t);
  }
  \fill[ink!10,draw=ink!70,line width=.4pt,rounded corners=.8pt] (-.36,-.36) rectangle (.36,.36);
}
\begin{tikzpicture}[
 font=\fontsize{9}{11}\selectfont\sffamily,
 frame/.style={draw=ink!30,fill=ink!3,rounded corners=2mm,line width=.55pt},
 head/.style={font=\fontsize{10}{12}\selectfont\sffamily\bfseries,text=ink},
 lab/.style={font=\fontsize{8.5}{10.5}\selectfont\sffamily,text=ink,align=center},
 sub/.style={font=\fontsize{7.5}{9}\selectfont\sffamily,text=ink!75,align=center},
 ml/.style={font=\fontsize{10}{12}\selectfont,inner sep=1mm,text=ink},
 box/.style={draw=ink!30,fill=white,rounded corners=1.5mm,line width=.55pt,
   text width=3.1cm,minimum height=1.05cm,align=center,inner sep=1.5mm,
   font=\fontsize{8.5}{10.5}\selectfont\sffamily,text=ink},
 org/.style={box,fill=bcomblue!6,draw=bcomblue!40},
 flow/.style={-{Stealth[length=2.1mm]},draw=ink!75,line width=.75pt},
 both/.style={{Stealth[length=2.1mm]}-{Stealth[length=2.1mm]},draw=ink!75,line width=.75pt},
 opin/.style={circle,fill=objc,text=white,draw=white,line width=.9pt,inner sep=0pt,
   minimum size=4.6mm,font=\fontsize{8.5}{9}\selectfont\sffamily\bfseries},
 tag/.style={font=\fontsize{8}{9.5}\selectfont\sffamily\bfseries,text=objc,inner sep=1pt,align=center}]

\def\ya{4.6}\def\yb{2.5}\def\yc{.4}
\node[head,anchor=west] at (-2.8,6.15) {(a) Each objection addresses particular links of the comparison};
\draw[frame] (-2.8,-.8) rectangle (13.4,5.75);

\pic[scale=.62] at (-2.0,\ya+.22) {omhuman};
\node[lab] at (-2.0,\ya-.38) {Brain $A$};
\pic[scale=.6] at (-2.0,\yb+.3) {omanalog};
\node[lab] at (-2.0,\yb-.26) {Emulator $B$};
\node[sub] at (-2.0,\yb-.58) {analog};
\pic[scale=.6] at (-2.0,\yc+.3) {omdigital};
\node[lab] at (-2.0,\yc-.26) {Emulator $C$};
\node[sub] at (-2.0,\yc-.58) {digital};

\node[box] (da) at (.65,\ya) {\textbf{Brain dynamics}\\$\mathcal X_A,\ \Psi^A_{\tau,u}$};
\node[org] (ca) at (5.95,\ya) {\textbf{Retained organization}\\$Q_A,\ T^A_u$, clock};
\node[box] (ea) at (11.25,\ya) {\textbf{Experiential feature} $e$\\in the brain};
\node[box] (db) at (.65,\yb) {\textbf{Analog dynamics}\\$\mathcal X_B,\ \Psi^B_{\tau,u}$};
\node[org] (cb) at (5.95,\yb) {\textbf{Retained organization}\\$Q_B,\ T^B_u$, clock};
\node[box] (eb) at (11.25,\yb) {\textbf{Experiential feature} $e$\\in the analog emulator};
\node[box] (dc) at (.65,\yc) {\textbf{Digital dynamics}\\$\mathcal X_C,\ \Psi^C_{\tau,u}$};
\node[org] (cc) at (5.95,\yc) {\textbf{Retained organization}\\$Q_C,\ T^C_u$, clock};
\node[box] (ec) at (11.25,\yc) {\textbf{Experiential feature} $e$\\in the digital emulator};

\draw[flow] (da)--(ca); \draw[flow] (ca)--(ea);
\draw[flow] (db)--(cb); \draw[flow] (cb)--(eb);
\draw[flow] (dc)--(cc); \draw[flow] (cc)--(ec);
\draw[both] (ca)--(cb); \draw[both] (cb)--(cc);
\draw[both,dashed] (ea)--(eb); \draw[both,dashed] (eb)--(ec);

\node[ml] at (3.3,\ya+.42) {$\rho_A$};
\node[ml] at (3.3,\yb+.42) {$\rho_B$};
\node[ml] at (3.3,\yc+.42) {$\rho_C$};
\node[lab] at (8.6,\ya+.4) {H0};
\node[lab] at (8.6,\yb+.4) {H0};
\node[lab] at (8.6,\yc+.4) {H0};
\node[ml,anchor=east] at (5.6,3.55) {$\cong$ or $\simeq$};
\node[ml,anchor=east] at (5.6,1.45) {$\cong$ or $\simeq$};
\node[lab,anchor=east] at (10.95,3.55) {preserved (H1)};
\node[lab,anchor=east] at (10.95,1.45) {preserved (H1)};

\node[opin] at (8.6,\yb) {1};
\node[tag] at (8.6,\yb-.52) {any\\experience};
\node[opin] at (8.6,\yc) {1};
\node[tag] at (8.6,\yc-.52) {any\\experience};
\node[opin] at (3.3,\ya) {2};
\node[tag] at (3.3,\ya-.4) {grain};
\node[opin] at (3.3,\yb) {3};
\node[tag] at (3.3,\yb-.4) {realization};
\node[opin] at (3.3,\yc) {3};
\node[tag] at (3.3,\yc-.4) {realization};
\node[opin] at (5.95,1.45) {4};
\node[tag,anchor=west] at (6.3,1.45) {computability};

\node[head,anchor=west] at (-2.8,-1.35) {(b) The objections and the framework's replies};
\tikzset{
 rowhead/.style={font=\fontsize{9}{11}\selectfont\sffamily\bfseries,text=ink,anchor=north west,inner sep=0pt},
 rowsub/.style={font=\fontsize{7bp}{9bp}\selectfont\sffamily,text=ink!75,anchor=north west,inner sep=0pt,
   align=left,text width=2.75cm},
 colhead/.style={font=\fontsize{8.5}{10.5}\selectfont\sffamily\bfseries,anchor=west,inner sep=0pt},
 rowtext/.style={font=\fontsize{8bp}{10}\selectfont\sffamily,text=ink,align=left,anchor=north west,inner sep=0pt,
   execute at begin node={\raggedright\hyphenpenalty=10000\exhyphenpenalty=10000}}}
\node[colhead,text=objc] at (1.0,-1.87) {Objection};
\node[colhead,text=bcomblue] at (6.6,-1.87) {Reply};

\newcommand{\objrow}[8]{%
  \draw[frame] (-2.8,#1) rectangle (13.4,#1-1.38);
  \node[opin] at (-2.42,#1-.42) {#2};
  \node[rowhead] at (-2.05,#1-.24) {#3};
  \node[rowsub] at (-2.05,#1-.66) {Section \objsec{#4}{#5}\\Concerns #6};
  \node[rowtext,text width=5.2cm] at (1.0,#1-.24) {#7};
  \node[rowtext,text width=6.55cm] at (6.6,#1-.24) {#8};
}
\objrow{-2.1}{1}{Any experience}{sec:is_bio_necessary}{7.1}{H0}
 {Without biology there is no experience of any kind.}
 {Identify the biological property, explain why experience is absent without it, and specify the evidence. Organizational requirements fall under~2.}
\objrow{-3.6}{2}{Biological grain}{sec:biological-grain}{7.2}{C1}
 {A feature depends on metabolism, bodily regulation, ionic rhythms, or timing.}
 {Retain those relations through added variables, a wider system boundary, or clock relations. The required grain is empirical.}
\objrow{-5.1}{3}{Realization}{sec:constitutive-biology}{7.3}{admissibility}
 {Reproducing transitions can leave the constitutive causal relations absent.}
 {Each emulator's own dynamics must give corresponding responses to matched inputs and interventions on the retained states.}
\objrow{-6.6}{4}{Computability}{sec:computability}{7.4}{H2}
 {An analog substrate is essential: no digital procedure can approximate the relevant dynamics, even in principle.}
 {This requires hypercomputation. Identify the retained evolution beyond uniform Turing approximation and the assumption it violates.}
\end{tikzpicture}
\caption{Objections located on the comparison of a brain with an analog and a digital emulator. (a) In each system, running dynamics reduce through $\rho$ to a retained organization, which H0 associates with experiential features; under H1 a feature is preserved when the constitutive organizations correspond. Numbered markers show the links each objection addresses: markers 1 and 3 apply to both emulators, marker 4 to the digital one. (b) Each objection, the hypothesis or condition it concerns, and the framework's reply.}
\label{fig:objections}
\end{figure*}

\subsection{Requiring biology for any experience denies H0} \label{sec:is_bio_necessary}

The claim that biology is necessary for \emph{any} experience must identify the required biological properties, explain why experience would be absent without them, and specify evidence for that necessity \citep{KleinerBiologicalNaturalism2026}. Organizational requirements fit our framework; the disagreement is whether they concern particular experiential features or experience at all. Excluding another substrate that faithfully realizes them needs a further, explicit condition. Calling experience ``emergent'' does not explain its connection to organization \citep{ChalmersFacingUp1995}. 

KT attributes structured experiential aspects to every admissibly realized coherent organization. First-person observations and matched interventions can test particular assignments (Section~\ref{sec:twins}), but cannot establish H0's universal attribution. Gradual neural replacement could probe substrate dependence through first-person comparisons (Section~\ref{sec:cross-system-tests}).

\subsection{Biological objections concerning particular experiential features}\label{sec:biological-grain}

An anesthetized brain, a brain shortly after death, and freshly homogenized brain tissue all retain many constituents of the awake brain, but they differ from it in organization and activity. Composition alone therefore does not specify what supports human structured experience and internal reporting. H0 still attributes experiential aspects to the remaining coherent organizations, whereas C1 concerns the organization that is necessary and sufficient for the targeted human experiential features. The biological question is which processes support that organization and what detail an emulator must retain (see Section~\ref{sec:consciousness-disconnect} on experience, internal reporting, and outward access).

Proposed dependencies span embodied inputs and thalamocortical integration \citep{AruLarkumShine2023}, ionic rhythms \citep{godfreysmith2026rhythms}, and neural, metabolic, and other physical interactions \citep{MilinkovicAru2026}. Seth emphasizes metabolism, bodily regulation, and self-maintenance \citep{sethConsciousArtificialIntelligence2025,SethStuffMatters2026}. On his account, inference about the body's condition and allostasis, the anticipatory regulation of bodily needs, contribute to feeling alive. The account permits suitable brain-like or life-like artificial systems and does not require carbon chemistry as such.

These dependencies can enter models of metabolic constraints on viability and of bodily influences on world- and self-models, valuation, and regulatory action. The operations may span neural, endocrine, and bodily processes. To retain the relevant hormonal or metabolic influences, population models may need additional variables or inputs, possibly at other anatomical scales. Features of bodily and affective experience may require these relations, while other features survive coarser descriptions.

The required resolution remains an empirical question. A cutoff below which finer dynamics no longer affect the modeled functions is a hypothesis \citep{SandbergBostrom2008WBE}. Checking whether microscopic histories improve the predictions made from the retained variables can reveal omitted influences \citep{BarnettSeth2023DynamicalIndependence,rosasSoftwareNaturalWorld2024}. These tests assess dynamical closure, not experiential sufficiency. Next-generation neural mass models (NMM2), for instance, close under their stated assumptions, but whether they suffice for a feature of human experience remains to be tested.

C1 fixes no anatomical level. If microtubule dynamics were indispensable to a targeted experiential feature or its supporting reporting organization, their relevant relations would have to be retained, possibly through neuronal or subcellular variables or a wider system boundary.

Timing is another retained relation. Seth distinguishes computational order from biological timing, arguing that an external clock adds to a bare algorithm \citep[Sect.~R3.6]{SethStuffMatters2026}. Our comparison includes internal timekeeping relative to sensory input, regulation, and memory, because the right sequence may still arrive too late in an unchanged environment. Uniformly slowing the agent and its (virtual) world preserves these relations if all relevant timing scales change together. Changing time units also preserves them. Whether an experiential feature requires continuously varying timing and how much timing error it tolerates are questions for the experiential assignment under H1.

\subsection{Realization objections concern which relations an emulator supports}\label{sec:constitutive-biology}\label{sec:exclusion}

The realization objection asks whether an emulator's own dynamics support the causal relations that its model describes. Seth argues that an emulator can reproduce neural transitions and still lack constitutive relations \citep[Sect.~R3.7]{SethStuffMatters2026}, and the simulation analogies in Searle and integrated information theory make the same distinction \citep{searle1980minds,tononiConsciousnessHereThere2015}. This is why our criterion requires corresponding retained-state responses to matched inputs and interventions (Section~\ref{sec:admissibility}).

For deterministic systems, agreement on declared content under every admitted operation sequence fixes an isomorphism between the reachable parts of their coarsest coarse-grainings. %
Biological objections may identify further relations to retain. If a targeted experiential feature requires autopoiesis (production and maintenance of components and boundaries), the coupling between regulation and its implementing processes must be realized; an objective function or modeled metabolic variables alone do not establish it \citep[Sect.~R3.7]{SethStuffMatters2026}. Maintaining an agent's modeled body and maintaining its host computer concern different organizational levels: virtual repair can meet the former \citep{Chalmers2022RealityPlus}. The experiential assignment must specify which matters. To exclude a candidate, one must identify a necessary relation that it lacks. To exclude a class, one must establish that absence throughout the class \citep{chalmersCouldLLMConscious2023}.

Integrated information theory (IIT) makes a particular proposal about which structural relations constitute experience. It identifies experiential quality with intrinsic cause--effect structure and quantity with its structure integrated information, $\Phi$. Its analysis explicitly considers spatial and temporal coarse-grainings, including macro components defined through their input--output behavior. Exclusion selects maximally irreducible complexes and their grains and rules out competing overlapping descriptions \citep{albantakisIntegratedInformation2023,Marshall2018,Hoel2016MacroMicro}. H0 differs explicitly on this point: no single system boundary or coarse-graining has exclusive experiential status.

Because IIT evaluates the interactions among a system's units, systems with the same behavior can receive different experiential assignments. Albantakis et al.\ illustrate this with three systems of three binary units, each counting input pulses and signaling every eighth (their Fig.~8) \citep{albantakisIntegratedInformation2023}. The eight internal states of the three systems correspond one to one and are visited in the same order, but each system encodes them in different patterns of unit values, so its units interact differently to produce the next state. IIT concludes that the three are not phenomenally equivalent. Likewise, a network and its stored-program simulation can receive different assignments despite functional equivalence \citep{Findlay2025}.

The three counting systems have isomorphic state-transition graphs, which connect complete states by updates, and different component-dependency graphs, which record whether changing one component can alter another's next value. Interventions on individual units expose relations absent from the shared graph. The action of updates on retained states is one comparison target; further component relations must be included whenever the targeted feature depends on them. Under H1, preserving the constitutive organization in corresponding states or histories preserves the targeted experiential feature. Approximate preservation also requires stability (Section~\ref{sec:approx-preservation}). An IIT assignment requires its own calculation.

In short, KT and IIT agree that experience depends on realized structure, not on behavior alone. They differ on which structure counts. IIT grants experience only to maximally irreducible complexes at their selected grain, by a criterion fixed for all experience. KT attributes experiential aspects to every admissible coherent organization (H0) and leaves the organization that constitutes each feature to be declared and tested (H1). IIT therefore denies that a stored-program simulation shares a brain's experience \citep{tononiConsciousnessHereThere2015,Findlay2025}, whereas under H1 an emulator shares each experiential feature whose constitutive organization it realizes.

The unfolding argument starts from recurrent and feedforward realizations with identical input--output evidence and challenges the claim that differing experiential assignments to them can be distinguished empirically \citep{doerigUnfoldingArgumentWhy2019,herzogFirstpersonExperienceCannot2022}. A match in input--output behavior over a fixed interval may not survive a longer interaction or an internal intervention. A fixed-horizon unfolding reproduces the map only over its chosen horizon, whereas continued interaction needs a program that maintains state \citep{ruffiniAlgorithmicStructureExperience2022}. If internal interventions are added, the responses to them must be checked separately. A fixed-horizon unfolding is also not bound by the group requirement of Section~\ref{sec:tracking-symmetry-core}, which concerns exact finite-state emulation over all admitted sequences. Systems that agree over all sequences share the minimal organization of Section~\ref{sec:minimal-organization}, and they can differ in what they realize beyond it.

Causal integration also figures in earlier KT work, which proposes that short, encompassing generative models favor tightly interconnected causal organization: shared computations and dependencies account for heterogeneous data streams \citep{ruffiniAITFoundationsStructured2022}. This offers an algorithmic route to characterizing causal complexes, alongside other connections between compression and integrated information \citep{giulioIntegratedInformationTheory2012,maguireConsciousnessComputable2014,hernandezEspinosaEstimationsIntegrated2019}. Economy concerns the combined description of the model and unexplained data. The proposal does not establish a general relation between description length and $\Phi$, and the present framework defines no universal scalar measure of experience.

A separate KT proposal regarding agent dynamics and experience is that successful, economical accounts of sensorimotor data and prior experience support stronger \emph{presence}, the experienced reality of a modeled situation \citep{ruffiniRealitySimplicity2009,ruffiniAlgorithmicInformationTheory2017}. Preserving presence would therefore require the modeling and comparison relations through which the agent accounts for its data. The quantitative questions are which properties of these relations support presence, how disruption changes it, and whether causal-integration measures capture that dependence.

\subsection{An in-principle limit on digital approximation would require hypercomputation}\label{sec:computability}

One objection holds that an analog brain may resist digital approximation even with unlimited memory and time. The Turing approximation hypothesis (H2) asserts that one algorithm can approximate the retained neural dynamics to any requested accuracy over the declared states, experiments, and time interval. For a fixed experiment, continuous evolution on a compact domain of initial states and times admits a finite approximation at each accuracy. Such approximations can exist without one algorithm that produces them on request; H2 requires that algorithm.

For continuous ODEs, such an algorithm exists if the equations are computable and each declared initial state determines a unique solution. Here computable means that the rates of change can be evaluated to any requested accuracy. The algorithm uses increasingly accurate initial-state data to approximate the trajectory for as long as it exists \citep{CollinsGraca2008}. Smooth conductance-based and neural mass models satisfy the uniqueness condition. Chaos can increase the computational cost without defeating this result.

A physical exception requires \emph{hypercomputation}: retained evolution beyond uniform Turing approximation. Obtaining usable noncomputable answers is a further claim. Consider mechanisms with fixed local rules and effective preparation and readout. If each component has finitely many possible states, each answer takes finitely many steps, and the evolution is deterministic, then every task such a mechanism performs is computable \citep{ruffiniPhysicalComputationFiniteInformation2026}. Keeping the rules fixed and local, and preparation and readout effective, leaves unlimited local information, infinitely many steps before an answer, or indeterministic evolution as possible departures.

\emph{Infinite information.} Let $a$ be a noncomputable real number: no algorithm generates its successive digits. For $\dot x=a$ with $x(0)=0$, the state at time one is $a$, so no algorithm can approximate this trajectory to every requested accuracy. For $\dot x=0$ with $x(0)=a$, the equations are computable and the state retains the noncomputable information supplied initially: an algorithm can follow it only from increasingly accurate initial-state data. Neural network models can likewise exceed Turing limits by exploiting noncomputable weights as unlimited read-only memories, accessed at increasing precision \citep{SiegelmannSontag1994}.

Where applicable, known physical bounds exclude unlimited distinguishable information in a system of finite size and energy. Bekenstein's bound allows about $2.6\times10^{42}$ bits for the rest energy of 1.5~kg within a radius of 6.7~cm, comparable to a human brain \citep{Bekenstein1981}. Adding energy eventually produces a black hole, whose entropy is also finite \citep{Bousso2002}. These bounds constrain distinguishable information, without requiring a voltage to take only finitely many exact values. Its digits serve as memory only if they can reliably affect distinguishable events, including downstream neuronal activity. A continuum of exact values does not establish this capacity. For a fixed finite-dimensional quantum resource, effective finite-stage protocols with a fixed reliability margin yield only computable total decision tasks, even with noncomputable state amplitudes \citep{ruffiniPhysicalComputationFiniteInformation2026}.

\emph{Infinitely many steps.} An accelerating machine completes infinitely many steps before answering. If each step requires a fully distinguishable physical change, the Margolus--Levitin bound limits its rate at fixed energy above the ground state; infinitely many such steps in finite time require unbounded energy \citep{MargolusLevitin1998}.

\emph{Indeterminism.} Some computable ODEs have multiple solutions from a computable initial state, none computable \citep{PourElRichards1979}. The equations then leave the trajectory unspecified. If noise selects it, an unpredictable trajectory must be distinguished from a reliably computed answer. Probabilistic machines with computable transition probabilities cannot solve noncomputable decision tasks with a fixed success margin above chance \citep{deLeeuwMooreShannonShapiro1956}. A proposed deterministic selection law must instead be stated explicitly, with its information source and physical realization accounted for.

An objection to H2 must therefore identify the task, explain which computability assumption the brain violates, and show how its proposed mechanism produces reliable effects within the declared experiments \citep{Piccinini2011PhysicalCT}.

\section{Testing the structural preservation hypotheses}\label{sec:twins}

For each candidate human coarse-graining, we must test both its dynamics and its proposed connection to experience. Neural measurements constrain the retained organization, and first-person observations provide the experiential reference \citep{ChalmersFirstPerson1999,ruffiniAITFoundationsStructured2022}. A feature--structure assignment connects the two. If it is supported in humans, it specifies the organization that an emulator must independently realize. We distinguish tests of closure and retained organization from first-person tests of experiential preservation, using interventions on internal reports to probe the roles of content and access.

\subsection{Experiments test closure and retained organization}\label{sec:dimensions}

Whole-brain models can simulate candidate dynamics of the human brain \citep{SanzLeon2013}. An observation model links these dynamics to predicted measurements, as in dynamic causal modeling \citep{Friston2003DCM}. For a natural or artificial agent, a candidate coarse-graining and organization must specify the retained states, their couplings, and the operations that update, evaluate, and use model content. At this grain, the updates through which the brain models, evaluates, and plans generate its update monoid. The brain realizes this idealized structure noisily. An emulator must reproduce how the monoid acts on corresponding states.

To test closure, we compare preparations with the same retained state and different omitted details under matched inputs and interventions. We must account for uncertainty in the retained starting states and measured responses before attributing a discrepancy to the omitted details.  Spontaneous recordings constrain ongoing dynamics, while perturbations test how changes propagate.  We can estimate individual updates, compose them, and compare the prediction with how the brain and emulator respond to a new sequence. A single retained law must predict the trajectories, or their conditional distribution for a specified ensemble of preparations, within the declared error bounds over the tested domain and horizon. %
We also need evidence for retained content and supported operations, including the production and content-sensitive use of internal reports. %

\subsection{First-person experiments test the experiential correspondence}\label{sec:evidence}\label{sec:anchors}\label{sec:cross-system-tests}

In a human self-applied experiment, the investigator is also the participant. Under controlled inputs and interventions, they compare their own experience with neural measurements and model predictions for their own brain. Earlier work proposed drugs or brain stimulation for this purpose, with shared observations supporting inferential consensus \citep{ruffiniAlgorithmicStructureExperience2022}. The experiential change is accessible to the investigator personally, but its neural interpretation and the adequacy of the coarse-graining remain inferences. Replication across participants can test whether the results generalize.

Behavior alone does not reveal experience, and lack of report does not mean lack of experience. In the study by Sarasso and colleagues \citep{sarassoConsciousnessComplexityUnresponsiveness2015}, all volunteers were unresponsive under anesthesia. Under propofol or xenon, magnetic stimulation evoked a cortical response of low complexity. Under ketamine, the response resembled that of the waking brain. Only the ketamine group reported experiences on waking, describing long, vivid dreams. To use a neural or behavioral measure as evidence about experience, we need to know how it relates to first-person reports in people who can give them.

Brain activity can show that a person followed an instruction, and with an agreed code it can carry an answer. Patients with no behavioral response have followed imagery instructions in the scanner \citep{owenDetectingAwarenessVegetative2006,montiWillfulModulation2010}, another answered yes-or-no questions in this way \citep{montiWillfulModulation2010}, and a completely locked-in patient spelled words and phrases through implanted cortical electrodes \citep{chaudharySpellingInterfaceUsing2022}.

Color perception lets us test relations within experience. Light from a single green laser produced different colors depending on which cones it reached, including a blue-green beyond the natural gamut \citep{fongNovelColorStimulation2025}. A proposed assignment must link relations among receptor-activation patterns and downstream representations to experienced similarities and differences, assessed through color-similarity judgments \citep{kawakitaMyRedYour2025}. We can then test whether preserving the neural relations preserves the corresponding aspects of color experience.

To interpret these judgments, as with any report, we need a model of how they are generated \citep{herzogFirstpersonExperienceCannot2022}, because an intervention may change the experience, its outward expression, or both. Retention and content-sensitive access may themselves support the feature, so we cannot treat them solely as reporting confounds. No-report paradigms lower the demand for overt reports, but they do not show that internal reports are irrelevant \citep{tsuchiyaNoreportParadigmsExtracting2016}.

If two accounts predict identical outputs and measurements throughout the admitted experiments, that evidence cannot distinguish them \citep{kleinerFalsificationConsciousness2021}. For example, if an emulator's reports match a person's because it preserves the reporting mechanism, the match does not independently test which experience that mechanism supports.

A preservation test varies omitted details while holding the retained organization fixed. A change in experience challenges sufficiency only if we verify that the organization was preserved and distinguish a change in experience from a change in its assessment. For a structural discrepancy of at most $\varepsilon$, H1, the assignment, and experiential stability together predict an experiential discrepancy of at most $\delta_e(\varepsilon)$ (Section~\ref{sec:approx-preservation}). We must set both bounds in advance and assess measurement uncertainty separately. A failed preservation test challenges the candidate and its assumptions. It leaves open C1's claim that a suitable candidate exists. Adding a relation gives a new hypothesis requiring further tests.

Gradual neural replacement extends these preservation tests to changes of substrate \citep{Chalmers1995}. The participant would compare experience as neural circuits are replaced by artificial components, while measurements and interventions independently test whether the proposed organization is retained. Partial replacement would probe the necessity of particular biological mechanisms. Experience persisting through a complete transition to a nonbiological realization would challenge the claim that biology is necessary for any experience.

In a dependency test, we change retained states or dynamics and compare the resulting experience with the model's prediction. In the world-tracking account, coupling to inputs constrains the dynamics an agent explores \citep{ruffiniStructuredDynamicsEntropy2025,ruffiniGeometrodynamics2024}. An assignment that links a retained coordinate to perceived orientation may predict that holding the stimulus orientation fixed reduces variation in both. A stronger test shifts that coordinate selectively while the stimulus stays fixed, and the perceived rotation should then have the predicted direction and magnitude. These predictions depend on the model; fixed input need not suppress internally generated variation.

The AIT-based MDD account applies this logic to model structure, objective-function valuation, and experience (Section~\ref{sec:neurosynthetic-ai}) \citep{ruffiniAlgorithmicAgentPerspective2024}. Disturbances explaining similar symptoms can predict different experiential responses to intervention. An account attributing reduced anticipated pleasure to impaired reward valuation should predict increased anticipated pleasure when valuation is restored, with beliefs about reward availability held fixed.

The Algorithmic Neuropsychiatry (ANPSY) program applies this approach to mental health: personalized brain and agent models would be constrained by paired neural measurements, clinical assessments, and structured first-person reports \citep{CastaldoRuffiniAlgorithmicNeuropsychiatry2026}. Linked whole-brain models would forecast treatment-specific neural, behavioral, and experiential changes. Neural prediction, experiential prediction, and clinical benefit remain distinct tests: success on one does not establish the others.

\subsection{Record interventions test content and access}\label{sec:orientation-tests}\label{sec:records}

The orientation example can isolate the role of a past record. After a brief occlusion, an object reappears, and the participant judges it unchanged or rotated. Suppose the comparison uses an internal record of the object's last-seen orientation. Changing what the record represents should shift the angle that looks unchanged. Blocking access to the intact record should weaken its influence. These interventions distinguish content from access, as in the thermostat (Supplementary Section~\ref{app:thermostat}). The target is perceived match across the gap, distinct from correct recall or task performance. Unchanged experience counts against the dependency only if the pathway was engaged and perturbed, other pathways did not compensate, and assessment remained sensitive to the predicted change.

The temporal experience hypothesis (Section~\ref{sec:subjective-duration}) makes a stronger necessity claim: eliminating all relevant internally used reports of a represented past should eliminate the targeted sense of continuing to be. This concerns experienced continuity over a specified timescale, distinct from accurate episodic recall or duration estimation. Disabling one route is insufficient if another preserves or reconstructs the content. Complete elimination remains a demanding test condition, not an established protocol; assessment effects must be accounted for. If the sense of continuity persisted after validated elimination, that would challenge necessity. Selective loss and restoration would support dependency without establishing sufficiency.

In fruit flies, activating different groups of neurons that encode goal direction shifted the heading the animals maintained while walking, giving a behavioral readout of the intervention \citep{MussellsPires2024}. In artificial counterparts we can change content, intervene on access, and restore the original pathway afterward. In large language models, changing an intermediate representation can redirect the answer to a multistep task \citep{GurneeWorkspace2026}, and some models can detect that a concept has been injected into their activations \citep{LindseyIntrospectiveAwareness2026}, even when they cannot reliably identify which concept it was \citep{LedermanMahowaldIntrospection2026}. How subsequent modeling, valuation, or action depends on content constrains the organization available for comparison with humans. Its experiential interpretation still depends on the supported assignment and on H1.

\section{Discussion and conclusions}\label{sec:conclusions}

Under H0, a brain emulator already has experiential aspects, so the preservation question concerns which features it shares with the brain. %

Under the structural preservation hypothesis (H1), an emulator shares a brain's experiential feature exactly when it realizes an isomorphic constitutive organization, including the relevant state or history, responses to inputs and interventions, and clock relations. Our position is computationalist: two systems share the experiential features constituted by the organization they have in common. When they agree on declared content (reports) under every admitted sequence, that common organization includes at least the minimal organization. The systems can differ in the experiential features carried by whatever else they realize. This provides a profile of shared experiential features, with no single threshold for human likeness.

The mathematical comparisons identify the organization that the coarsest coarse-grainings of exact emulators retain. For the Modeling Engine's exact tracking model with record-overwriting observations, this structure is a monoid with a reversible symmetry group and irreversible writes. 
An emulator need not be exact to carry this monoid. If its content error is small enough in the sense of Proposition~\ref{prop:main-margin}, its update monoid maps onto the target's. 
Programs that use different numerical methods can also share a limiting differential law while differing in their finite-step updates. %

The symmetry core in the modeling engine links naturally to the notion of compression and its role in neural learning \citep{hinton1993keeping,schmidhuberDiscoveringNeuralNets1997,ruffiniKolmogorovManifesto2007,mingardOccamsRazor2025}. 
KT associates compressive modeling with the discovery of symmetries and invariances \citep{ruffiniModelsNetworksAlgorithmic2016,ruffiniStructuredDynamicsEntropy2025}; in the exact tracking model, the represented symmetries form the reversible core of the update monoid (Section~\ref{sec:tracking-symmetry-core}). 

Reporting-grain C1 conjectures that a suitable human boundary and scientifically accessible coarse-graining retain the organization necessary and sufficient for the targeted experience; human ARS provides a candidate. Under a supported assignment, finer differences that leave that organization unchanged need not be reproduced for those features. Humans provide an accessible first-person reference of clinical, ethical, and social importance, while the comparison extends to other systems at their own grains, with their own contents and internal uses. Several experiential organizations, some with reports of their own, may overlap in one underlying system.

When we attribute particular experiential features to an emulator, we extend the inference we already make about other minds, since only our own experience is directly accessible. Surveys of philosophers and consciousness researchers find high attribution rates for humans and familiar mammals, and lower rates for flies, plants, and then-current AI systems \citep{BourgetChalmers2023,Francken2022,PassosFerreiraChalmers2026}. KT gives this inference an explicit structural basis, and its preservation claims resemble those of computational functionalism. Experiments in humans constrain the feature--structure assignments. The emulator's structural correspondence, including matched responses to inputs and interventions, must be established independently of the experiential inference. The practical consequence is that emulation or mind uploading aimed at human experience needs this human organization, with its update monoid across modeling, valuation, and planning, as its specification. We must first construct that specification from neural measurements, interventions, and first-person reports. Without it, no one can say what a given emulator preserves.

\subsection{Experiential dark matter}\label{sec:consciousness-disconnect}

Internal reports make selected model contents available for immediate or later use. Other experiential aspects attributed by the framework may remain inaccessible to that reporting system. This \emph{consciousness disconnect} extends Block's distinction between phenomenal experience and cognitive access across systems and admissible coarse-grainings \citep{Block1995Confusion}.

A missing internal report may never have been produced, may have been lost, or may remain stored but inaccessible. For experiential features that depend on report production or content-sensitive use, disrupting those operations can change experience. But when outward expression or later recall fails, we cannot conclude that experience was absent. Anesthesia can affect experience, environmental connectedness, responsiveness, and memory differently \citep{Sanders2012Unresponsiveness}. Some patients followed commands shortly after tracheal intubation during intended general anesthesia and yet had no later explicit recall \citep{Sanders2017ConnectedConsciousness}. Missing reports are informative insofar as the proposed experience should have produced a detectable report.

Structured experience generally need not involve reporting.
Under T1, motivated by Barbour's time capsules, an agent whose current model loses access to all records of a represented past could still experience the present, but it would lose the sense of continuing through time. Internally used records are a proposed minimum requirement for this continuity and are probably insufficient by themselves (Section~\ref{sec:subjective-duration}).  In KT's valence assignment, valence ranking follows objective-function ranking; numerical zero and sign are conventional. Low valence and suffering can occur without persistent memory or further self-description, so the absence of later recall does not remove the ethical concern.

Humanly accessible experience samples only part of the diversity attributed to coherent organizations throughout the experiential universe. Other species, artificial agents, and organizations at unfamiliar grains may support experience, internal reports, and self-models without a usable path for their contents to reach us. Even causal interaction need not permit translation between reporting systems. Such organizations may remain permanently beyond recognition: \emph{experiential dark matter} relative to our means of access. The limits of communication and investigation do not define the extent of experience.

\subsection{Preservation depends on approximation and stability}\label{sec:digital-conclusions}

For digital preservation, we assume H2: uniform effective approximation of the retained neural dynamics over the declared domains and horizons, under admitted inputs and interventions. 
 An analog brain could resist digital approximation in principle only through hypercomputation (Section~\ref{sec:computability}). 
 Such a non-Turing organization could obstruct this route if its noncomputable content or operations were indispensable to preserving the targeted experiential features. Realizing such a capacity in a brain would, however, challenge current physical bounds on accessible information and computation within finite space, energy, and time.
 
The emulator must realize the required organization through its own states, transitions, and responses to admitted inputs and interventions, and it must retain the relevant biological and timing relations. Given such an admissible realization, and experiential stability under the approximation (Section~\ref{sec:approx-preservation}), the preservation hypothesis (H1) predicts that the digital emulator matches those features within the declared experiential tolerances.

Whole-brain models and artificial neural networks such as language models and multimodal systems offer comparison targets at different grains. Common-generator recovery and shared learned representations identify candidate organizations. World- and self-models, valence, and arousal supply experiential targets spanning percepts, memory, subjective pain, or duration, with mathematical descriptions of differing specificity. Preservation and dependency tests can then investigate which relations support each feature, which coarse-grainings retain them, and how much approximation error the feature tolerates. These tests combine first-person observations, neural measurements, and matched interventions, and AI tools can help analyze reports and other behavior. Structural models and report-generation models, calibrated independently, connect this evidence to the proposed experiential assignments.

\section*{Supplementary material}
Supplementary Sections~\ref{app:closure}--\ref{app:evidence} accompany Sections~\ref{sec:implementation}--\ref{sec:twins} in the same order. Supplementary Section~\ref{app:reading-guide} maps these sections and collects notation; Section~\ref{app:philosophy} states the philosophical starting point, and Section~\ref{app:verification} records verification and reproducibility. Accompanying code checks the finite examples, compiled-program recovery, and a predictive thermostat.

\section*{Acknowledgements}
I thank Francesca Castaldo for her careful proofreading and Greg Egan for his inspiring fiction, including Permutation City, Zendegi, “Learning to Be Me,” “Transition Dreams,” and “Wang’s Carpets.” 

The author used Claude (Anthropic; Fable 5.1, Fable 5.2, Opus 5.5) and Codex (OpenAI; GPT-6 Astra) for brainstorming, criticism, consistency checks, restructuring, editing, reference checks, and Lean~4 formalization, and GPT-6 Astra to generate Figure~\ref{fig:emulation-overview}(a). The author directed and reviewed all of this assistance and takes full responsibility for the content.

\section*{Funding}
This work has received internal funding for fundamental research from Neuroelectrics and the Barcelona Computational Foundation.

\section*{Author contributions}
G.R.: conceptualization, formal analysis, investigation, writing---original draft, and writing---review and editing.

\section*{Competing interests}
Giulio Ruffini is a co-founder and shareholder of Neuroelectrics and Starlab. He serves as Chief Scientific and Technology Officer at Neuroelectrics and CEO of Starlab.

\section*{Data availability}
No empirical data were collected. The code is public in two repositories. The Lean~4 proofs are in KTAIT, {\def\UrlBreaks{\do\/\do\-}\def\UrlBigBreaks{}\Urlmuskip=0mu\url{https://github.com/giulioruffini/KTAIT}}, at commit \href{https://github.com/giulioruffini/KTAIT/tree/c6c8b6f0861f43a734938ff2ffab838d2e6cba7a}{\texttt{c6c8b6f0861f}}. The executable checks and proof records are in the paper's companion repository, {\def\UrlBreaks{\do\/\do\-}\def\UrlBigBreaks{}\Urlmuskip=0mu\url{https://github.com/giulioruffini/WP0215-brain-simulation-preservation}} (commit \texttt{aa220e0406f0}); its \texttt{reproduce.py} reruns the checks, and its README lists the contents and software requirements. Supplementary Section~\ref{app:verification} states the coverage and assumptions of the formal verification.

\bibliographystyle{wp0215-compact}
\begingroup\raggedright
\bibliography{references}
\endgroup
\end{document}


\journaltitle{\textup{Preprint}}
\DOI{}
\copyrightyear{2026}
\pubyear{2026}
\access{Not peer reviewed}
\appnotes{Supplementary Material}
\firstpage{1}
\title[Supplementary material]{Supplementary Material for ``What Must a Brain Simulation Retain to Preserve Experience?''}
\author[1,2,3,$\ast$]{Giulio Ruffini}
\authormark{Ruffini}
\address[1]{\orgname{Barcelona Computational Foundation (BCOM)}, \orgaddress{Barcelona, \country{Spain}}}
\address[2]{\orgname{Neuroelectrics}, \orgaddress{Barcelona, \country{Spain}}}
\address[3]{\orgname{Starlab}, \orgaddress{Barcelona, \country{Spain}}}
\corresp[$\ast$]{Corresponding author. BCOM, Passeig del Mare Nostrum 15, 08039 Barcelona, Spain. \href{mailto:giulio.ruffini@bcom.one}{giulio.ruffini@bcom.one}}
\abstract{Section~\ref{app:reading-guide} provides a reading guide and notation table; Section~\ref{app:philosophy} states the philosophical starting point. Sections~\ref{app:closure}--\ref{app:evidence} accompany main Sections~\ref{sec:implementation}--\ref{sec:twins}, following the same sequence: closure and representations; shared structure across implementations; reporting and agency; comparison targets; biological and computational objections; and tests. Section~\ref{app:verification} records verification and reproducibility. Equation and proposition numbers prefixed with S refer to this document; unprefixed numbers refer to the main text.}
\maketitle

\clearpage
\nolinenumbers
\section*{Contents}
\begingroup\small
\makeatletter
\def\l@paragraph#1#2{}
\def\l@subparagraph#1#2{}
\@starttoc{toc}
\makeatother
\endgroup
\clearpage

\section{Reading guide and notation}\label{app:guide}
\label{app:reading-guide}

Section~\ref{app:philosophy} outlines the philosophical stance of KT. Sections~\ref{app:closure}--\ref{app:evidence} provide formal results, worked examples, and controls for main Sections~\ref{sec:implementation}--\ref{sec:twins}, in the same order. Section~\ref{app:verification} separates formal implications, executable checks, and paper proofs from physical and experiential hypotheses, and records code provenance. Table~\ref{tab:notation} collects recurring notation; example-specific symbols are defined locally. Numbers prefixed with S refer to this supplement.

\begingroup\small
\begin{longtable}{@{}p{0.25\linewidth}p{0.55\linewidth}p{0.14\linewidth}@{}}
\caption{Recurring notation. ``Main'' refers to the article; S-numbers refer to this supplement. Local uses of the same letters are defined with their examples.}\label{tab:notation}\\
\toprule
Notation & Meaning & Defined in\\\midrule
\endfirsthead
\multicolumn{3}{@{}l}{\tablename~\thetable\ (continued)}\\
\toprule
Notation & Meaning & Defined in\\\midrule
\endhead
\bottomrule
\endfoot
E; SE & Experience; structured experience. & Main~\ref{sec:hypotheses}\\
A; AR; AS; ARS & Agents; agents with internal reports; agents with self-models; agents with both. Figure~\ref{fig:experience-forms} uses these labels for their associated experience. & Main~\ref{sec:hypotheses}, Fig.~\ref{fig:experience-forms}\\
ME; OF; PE & Modeling Engine, Objective Function, Planning Engine: modeling, valuation, and action-selection roles. & Main~\ref{sec:agent-relations}\\
$\mathcal X,x$; $Q,q$ & Source state space and state; retained state space and state. & Main~\ref{sec:closure}\\
$\rho:\mathcal X\to Q$ & Coarse-graining map onto the retained states. & Main~\ref{sec:closure}\\
$u$, $\Psi_{\tau,u}$ & Input protocol and source evolution over clock increment $\tau$. & Main~\ref{sec:closure}\\
$T_u$, $T_{M,u}$ & Retained update; the second notation makes the reduced model $M$ explicit. & Main~\ref{sec:closure}; \ref{app:approximate-closure}\\
$t$, $\tau$, $h$ & Time coordinate or sampled index, clock-reading increment, and numerical step in modeled time. The step $h$ is not hardware execution time. & Main~\ref{sec:closure}, \ref{sec:recovery}\\
$\iota$, $\omega(\iota)$ & Corresponding system and reduced operations (inputs or interventions). & Section~\ref{app:intervention-support}\\
$c$, $\bar c$ & Selected-content descriptors on source and retained states; exact retention $c=\bar c\circ\rho$ means content is recoverable from retained state. & Section~\ref{app:structure}\\
$\rho_*$, $Q_*$, $M_*$ & Coarsest coarse-graining map, its quotient state set, and the update monoid generated by its retained updates. & \ref{prop:coarsest-content}, \ref{app:canonical-action}\\
$M_Q$, $e$, $G_e$ & Update monoid on $Q$, idempotent write, and units of its local monoid $eM_Qe$. Here $e$ denotes a write, not an experiential-feature index. & \ref{app:semigroup-core}\\
$\mathcal W$, $\chi$, $G_{\mathcal W}$ & Represented configurations, tracking readout, and induced permutation group. & \ref{prop:semigroup-tracking}\\
$\Sigma$, $\Struct$ & A signature declaring relations, operations, and constants; a mathematical structure interpreting it. & \ref{app:structure}\\
$A,B$; $m_A,m_B$ & Running systems and markings selecting the relevant states or histories. & \ref{app:h1-formal}\\
$\Sigma_e$, $\mathcal C_{\Sigma_e}(A,m_A)$ & Signature proposed for experiential feature $e$, and the corresponding realized marked structure. & \ref{app:h1-formal}\\
$e$, $\Phi_e$ & Experiential feature assignment and its hypothesized dependence on the realized structure. & \ref{app:h1-formal}\\
$\epsilon_t$, $\varepsilon$ & Prediction residual at time $t$; a declared error tolerance. & \ref{app:approximate-closure}\\
$d_Q$, $d_{\mathcal C}$, $d_e$ & Retained-state distance, structural discrepancy, and experiential-feature discrepancy. & \ref{app:approximate-closure}\\
$\delta_e(\varepsilon)$ & Bound on experiential error when structural error is at most $\varepsilon$. & \ref{app:feature-stability}\\
$P$, $F_P(h,q,a)$ & Program and its one-step update, with step $h$, retained state $q$, and auxiliary input $a$. & Main~\ref{sec:recovery}\\
$f(q)$ & Step derivative of $F_P$ at $h=0$, independent of $a$, after checking that a zero step leaves state unchanged: $F_P(0,q,a)=q$. & Main~\ref{sec:recovery}\\
$\mathcal K_u$, $\mathcal A_\rho$ & Koopman operator for an admitted update and the algebra of functions of retained state. & \ref{app:koopman-closure}\\
$\mathcal L_f$ & Koopman generator acting on observables by the Lie derivative along the vector field $f$. & \ref{app:koopman-generator}\\
$K(x\mid C)$ & Length in bits of a shortest prefix-free program producing $x$ given background $C$, for a fixed optimal machine and encoding. & \ref{app:programfamilies}\\
$I_K(x:y\mid b)$ & Conditional mutual algorithmic information: the description-length saving from describing $x,y$ jointly, given background $b$. & \ref{app:self-models}, \ref{app:reports}\\
$\operatorname{SM}_{g,b,\epsilon}(A)$ & Statement that agent $A$ meets the informational self-model criterion at grain $g$, relative to background $b$ and coding tolerance $\epsilon$. & \ref{app:self-models}\\
\end{longtable}
\endgroup

\Needspace{12\baselineskip}
\section{Philosophical starting point}
\label{app:philosophy}

The philosophical stance of KT is called \emph{Experiential Structural Platonism} (KT--ESP) and is described in detail elsewhere \citep{ruffiniAlgorithmicESP2026}. We touch on it briefly here.

KT begins from the first-person datum: \emph{I have structured experience}. Its varied types and degrees of organization motivate a distinction between experience itself and the distinctions it carries. Abstracting from those distinctions, we infer \emph{pure experience}: an experiential ground considered without structure. This is a philosophical inference. KT takes mathematics as experience's structural aspect: distinction, relation, symmetry, and composition. KT thus treats experience and mathematics as indispensable aspects of one reality, with no further fundamental constituent. Physical concepts such as matter and energy describe its organization; brains, computers, and environments enter experience through their realized mathematical organization \citep{ruffiniAlgorithmicInformationTheory2017,ruffiniAlgorithmicESP2026}.

Russell argued that physics reveals the structure of the physical world without settling its intrinsic nature, and treated matter as a system of events \citep[pp.~400--401]{Russell1927}. KT--ESP makes a further ontological commitment: matter, including any physical substrate, is stable mathematical organization within experiential reality. Physical theories model this organization through laws, symmetries, and invariants \citep{ruffiniKolmogorovManifesto2007,ruffiniRealitySimplicity2009}. Classical conservation of mass, for example, expresses persistence through changes of shape or arrangement, while inertia describes resistance to acceleration. On this view, the experienced tangibility of matter reflects the stable relations through which objects persist and respond to our actions. A physical substrate belongs to the organization being compared; a claim that it is necessary for an experiential feature must specify the relations on which that claim depends.

The exact tracking model gives this account an algebraic expression. With world symmetries and complete overwriting observations as its only operations, the model's updates, taken at the coarsest coarse-graining that retains the tracked configuration, form a monoid: a set of updates closed under composition and containing the identity. For at least two represented configurations, its reversible updates form a symmetry group core, and its irreversible updates are observation writes (Proposition~\ref{prop:tracking-symmetry-core}). In the KT interpretation, matter's persistent identity is represented through this core's action on configurations and the relations it preserves; writes record the current configuration. This connects to \emph{Structured Dynamics in the Algorithmic Agent}, where the symmetries of a world model constrain the dynamics of the system tracking it \citep{ruffiniStructuredDynamicsEntropy2025}.

This account of matter as persistent organization connects to \emph{Pattern, Persist!}, which studies \emph{persistent patterns}, recognizable across change at a declared grain \citep{ruffiniPatternPersistWP0216_2026}. Their \emph{agency profiles} characterize modeling, valuation, action selection, memory, and the distribution of regulatory support within and beyond the pattern. Persistence and agency vary in degree and organization. In KT, these differences carry experiential significance: world- and self-models, valence,  arousal, internal reports, and subjective time are associated with particular realized structures. Agency and reportability distinguish forms of structured experience without being prerequisites for experience generally. Preservation asks which relations an emulator must retain to share the experiential aspect being compared.

\section{From dynamical closure to experiential preservation}
\label{app:closure}

Closure, retained content, and support for operations impose different conditions on a coarse-graining. Together they specify the retained organization and its realization for the brain--emulator comparison.

This section restates standard closure results at the level of sets, including inputs and interventions, in the form used by the closure criterion in main Section~\ref{sec:closure}. Closure of a partition under a map is the substitution property of Hartmanis and Stearns for finite automata \citep{hartmanisStearns1966}, lumpability for Markov chains \citep{burkeRosenblatt1958,kemenySnell1976}, and exact lumpability for vector fields \citep{liRabitz1989,tomlinLiRabitzToth1997,HorstmeyerAtay2016}; the closed orbit partition of a symmetry group is reduction by symmetry \citep{olver1993,golubitskyStewart2002,marsdenRatiu1999}. That a closed partition need not be the orbit partition of any symmetry group is known in coupled-cell networks, whose synchrony subspaces are not all fixed-point subspaces of symmetries \citep{stewartGolubitskyPivato2003}; for finite automata, the automorphism group and its orbit partitions were studied by Fleck and by Hartmanis and Stearns \citep{fleck1962,hartmanisStearns1966}. Macrostates as dynamically consistent partitions are discussed by Shalizi and Moore and by Pfante and co-authors \citep{ShaliziMoore2025,pfante2014}. The specific application here is to formulate the closure requirement for realization under declared inputs, give the paired-indicator form, and supply executable and Lean checks.

\subsection{Structures and their isomorphisms}
\label{app:structure}

A signature specifies the relations, operations, and distinguished elements that structural agreement must preserve. We use the standard model-theoretic notion of a structure for a signature \citep{Doets1996}:
\begin{equation}
\Struct=(D,\{R_i\}_{i\in I},\{g_j\}_{j\in J},\{c_k\}_{k\in I_c}).
\label{eq:structure}
\end{equation}
Here $D$ is the domain, and $I$, $J$, and $I_c$ index the relations, operations, and constants. A \emph{signature} $\Sigma$ declares their symbols and numbers of arguments: $R_i\subseteq D^{n_i}$, $g_j:D^{m_j}\to D$, and $c_k\in D$, where $n_i$ and $m_j$ are the numbers of arguments. Thus the structure records a set of objects together with the relationships, rules, and distinguished objects chosen for comparison. Separate domains can be used for states, inputs, observations, or durations. Temporal order, similarity, and locality can enter as explicit relations.

For a second structure with domain $D'$, primes denote its corresponding relations, operations, and constants, and $d_1,d_2,\ldots$ are arbitrary elements of $D$. An isomorphism $h:D\to D'$ is a bijection transporting every declared relation and operation:
\begin{equation}
\begin{aligned}
R_i(d_1,\ldots,d_{n_i})&\Longleftrightarrow R_i'(h(d_1),\ldots,h(d_{n_i})),\\
h(g_j(d_1,\ldots,d_{m_j}))&=g_j'(h(d_1),\ldots,h(d_{m_j})),
\end{aligned}
\label{eq:isomorphism}
\end{equation}
with $h(c_k)=c_k'$. Relabeling preserves which objects are related, and applying an operation before relabeling gives the same result as applying its counterpart afterward. The biconditional preserves both satisfaction and failure of each declared relation. Merging states or forgetting a relation weakens this comparison.

\paragraph{Formal statement of H1.}
\label{app:h1-formal}
Let $A,B$ be running systems and $m_A,m_B$ their \emph{markings},
selecting relevant states or histories. Write $e(A,m_A)$ for the value
of experiential feature $e$ in system $A$ at marking $m_A$. A signature $\Sigma_e$
declares the relations and operations proposed to constitute the
feature; $\mathcal C_{\Sigma_e}(A,m_A)$ is the realized structure
retaining them. The isomorphism must also carry the selected state or
corresponding history from $m_A$ to $m_B$ \citep{Doets1996}.
The feature, candidate signature, and admitted comparison class are
fixed before evaluating the preservation claim.

H1 asserts that each specified experiential feature admits a constitutive signature for which the following equivalence holds throughout the admitted comparison class:
\begin{equation}
\mathcal C_{\Sigma_e}(A,m_A)\cong\mathcal C_{\Sigma_e}(B,m_B)
\ \Longleftrightarrow\ e(A,m_A)=e(B,m_B).
\label{eq:identity}
\end{equation}
Here $\cong$ denotes an isomorphism preserving the marking as well as the declared structure. H1 says that two admitted systems have the same feature value exactly when their proposed constitutive marked organizations agree in this sense. Equivalently, an isomorphism-invariant feature map $\Phi_e$ satisfies
$e(A,m_A)=\Phi_e(\mathcal C_{\Sigma_e}(A,m_A))$
and is injective on the realized isomorphism classes within the admitted comparison class. Each experiential feature value thus corresponds to one constitutive marked organization up to isomorphism. A candidate description may retain relations beyond this organization; preserving the richer description is sufficient, but its surplus relations are not required for that value.

The feature value in Eq.~\eqref{eq:identity} is distinct from a coarse report label. Verbal categories such as ``red'' or ``high valence'' may group different experienced values and their constitutive organizations. Equality of those labels therefore does not imply equality of the exact experiential values or isomorphism of their constitutive organizations. The correspondence in H1 is an experiential hypothesis, whereas the state-minimization result below determines a quotient from declared content and responses, not which organization constitutes an experience.

For the parity comparison, the retained structure comprises two parity states, their fixed $0/1$ content readout, and the update that swaps them; the marking identifies the current parity. The readout distinguishes the parity values, which the unlabeled two-state cycle alone does not. Relabeling preserves this marked structure when the update, readout,
and marking are transported with the states.

\paragraph{Closure and retained content.}
Let $\mathcal X$ and $Q$ be the source and retained state spaces, $x$ a source state, and $\Psi_{\tau,u}$ the source evolution over clock interval $\tau$ under input protocol $u$. For an onto map $\rho:\mathcal X\to Q$, define the retained update by $T_u(\rho(x))=\rho(\Psi_{\tau,u}x)$. Equation~\eqref{eq:closure-fibers} makes this independent of the representative $x$, giving the unique update in Eq.~\eqref{eq:implementation}; conversely, that equation implies the fiber condition.

The selected-content descriptor $c:\mathcal X\to\mathcal V$, with content-value space $\mathcal V$, includes the output and measurement readouts chosen for preservation. Diagnostic measurements of omitted details need not be retained. Exact retention means that $c=\bar c\circ\rho$ for some $\bar c:Q\to\mathcal V$. Such a map exists if and only if
\begin{equation}
\rho(x)=\rho(x')\ \Longrightarrow\ c(x)=c(x')
\qquad\text{for all }x,x'\in\mathcal X.
\label{eq:descent}
\end{equation}
Two source states may be merged only if their selected contents agree; the reduced readout $\bar c$ can then recover that content from retained state alone. The same representative-independence argument defines $\bar c(\rho(x))=c(x)$; the converse follows from factorization. The operations that update and use this content require separate support.

\paragraph{Selected content determines the coarsest coarse-graining with exact closure.}
For fixed deterministic updates and selected content, states can be identified exactly when no admitted input sequence distinguishes their content. The resulting quotient supplies the retained states of the coarsest coarse-graining. Its quotient map assigns each source state to its equivalence class. We restate the output-preserving operational quotient of \citet{RuffiniWP0004v060} in the notation of inputs and content used here. It is the state-minimization construction of Moore and Nerode, expressed through the substitution-property partitions of Hartmanis and Stearns \citep{Moore1956SequentialMachines,Nerode1958,hartmanisStearns1966}; the formulation below uses arbitrary state sets. The same quotient is the unique minimal sufficient refinement of the content partition \citep{Weinstein2022Enactivist}. Here $\ker c$ denotes the relation pairing states with equal content, $[x]$ the equivalence class of $x$, and $\mathcal X/{\sim}$ the set of these classes. The identity map $\mathrm{id}_{\mathcal X}$ leaves every state unchanged.

\begin{definition}[Indistinguishable states]
\label{def:content-indistinguishable}
Fix a state domain $\mathcal X$, a set $\mathcal U$ of input labels (ordinary input protocols or interventions), a clock increment $\tau$, total deterministic updates $\Psi_{\tau,u}:\mathcal X\to\mathcal X$ for $u\in\mathcal U$, and a content descriptor $c:\mathcal X\to\mathcal V$. For a finite input sequence $s=(u_1,\ldots,u_n)$, let $\Psi_s=\Psi_{\tau,u_n}\circ\cdots\circ\Psi_{\tau,u_1}$; for the empty sequence, let $\Psi_s=\mathrm{id}_{\mathcal X}$. States $x,x'$ are \emph{indistinguishable}, written $x\sim x'$, when
\begin{equation}
c(\Psi_s x)=c(\Psi_s x')\qquad\text{for every finite input sequence }s.
\label{eq:content-indistinguishability}
\end{equation}
The empty sequence includes equality of present content.
\end{definition}

\begin{proposition}[Coarsest coarse-graining with closure and selected-content retention]
\label{prop:coarsest-content}
Indistinguishability is an equivalence relation preserved by every admitted update and contained in $\ker c$. Its quotient map $\rho_*:\mathcal X\to Q_*=\mathcal X/{\sim}$ therefore satisfies Eqs.~\eqref{eq:implementation} and \eqref{eq:descent}.

More generally, any relation $R$ satisfying
\[
R(x,x')\Longrightarrow R(\Psi_{\tau,u}x,\Psi_{\tau,u}x')
\quad\text{and}\quad
R(x,x')\Longrightarrow c(x)=c(x')
\]
for all admitted states and inputs is contained in $\sim$. Consequently, for every surjective closed, content-preserving coarse-graining $\rho:\mathcal X\to Q$, there is a unique map $g:Q\to Q_*$ with $\rho_*=g\circ\rho$. This map carries the reduced updates and content to those on $Q_*$. Thus $\rho_*$ is the coarsest coarse-graining with these properties, unique up to relabeling of retained states.
\end{proposition}
\begin{proof}
Equality in Eq.~\eqref{eq:content-indistinguishability} is reflexive, symmetric, and transitive. Prepending an input $u$ to any continuation shows that $x\sim x'$ implies $\Psi_{\tau,u}x\sim\Psi_{\tau,u}x'$. The empty sequence gives $c(x)=c(x')$, so the update and content descend to the quotient.

For the second claim, induction on the sequence length propagates $R$ through every sequence; content equality then gives indistinguishability. Apply this to $R(x,x')$ defined by $\rho(x)=\rho(x')$. The map $g(\rho(x))=[x]$ is well defined, and surjectivity makes it unique. Both routes through each update give $[\Psi_{\tau,u}x]$, and both content readouts give $c(x)$. Applying the factorization in both directions proves uniqueness up to isomorphism.
\end{proof}

\begin{corollary}[Additional tests refine the quotient]
\label{cor:content-refinement}
Enlarging the admitted input set, while keeping the existing updates, can only refine indistinguishability. The same holds when replacing $c$ by a finer descriptor $d:\mathcal X\to\mathcal W$, meaning $c=h\circ d$ for some map $h:\mathcal W\to\mathcal V$.
\end{corollary}
\begin{proof}
Every previous input sequence remains admitted. Equality of the finer descriptor implies equality of the original one after every sequence.
\end{proof}

\begin{corollary}[Equal marked responses determine a shared quotient]
\label{cor:shared-minimal}
Let two systems have the same input set and content value space, after any fixed input and content correspondences have been applied. If marked initial states $m_A,m_B$ give equal content after every input sequence, the reachable parts of their indistinguishability quotients are isomorphic. The isomorphism preserves each input update, content, and the initial marking.
\end{corollary}
\begin{proof}
This is uniqueness of the reachable minimal realization in state minimization \citep{Moore1956SequentialMachines,Nerode1958,hartmanisStearns1966}. Map the class reached from $m_A$ by a sequence $s$ to the class reached from $m_B$ by the same sequence. Two sequences reach the same quotient state exactly when every continuation gives equal content. Equality of the marked responses makes this condition the same in both systems, so the map is well defined and bijective. Appending an input preserves updates; the empty continuation preserves content, and the empty sequence preserves the marking.
\end{proof}

These results give a concrete interpretation of minimality: any other closed description retaining the same content can distinguish more states, but cannot merge states that this quotient separates. Additional tests or finer readouts can split its classes but cannot merge them. Two systems whose marked initial states give equal content after every admitted input sequence (Corollary~\ref{cor:shared-minimal}) share this minimal reachable description, even when their microscopic states differ.

\paragraph{Remark: scope of the quotient.}
The result concerns exact deterministic updates on a common invariant domain, at the declared sampling interval and with the declared input protocols. Approximate indistinguishability need not be transitive, so an error tolerance alone does not give the same quotient construction. The quotient is set-level: it need not be finite, computable, smooth, or smaller than the original state space. Section~\ref{app:realization-hypotheses} states hypotheses for smooth realization results. Component readouts and supported interventions can refine indistinguishability by adding tests, but an intrinsic component factorization or dependency graph requires additional declared structure or a reconstruction argument. A past history that must be retained belongs in the state or content specification. These statements do not identify the experiential assignment or the scientifically accessible grain conjectured in C1.

\paragraph{Closure as an invariant algebra of observables.}
\label{app:koopman-closure}
The same state reduction can be expressed through the evolution of functions of state. For a real observable $a:\mathcal X\to\mathbb R$, define the Koopman operator $\mathcal K_u a=a\circ\Psi_{\tau,u}$ \citep{Koopman1931}. For an onto coarse-graining $\rho:\mathcal X\to Q$, the algebra
\[
\mathcal A_\rho=\{\phi\circ\rho:\phi:Q\to\mathbb R\}
\]
contains all real functions of the retained state. Exact closure is equivalent to $\mathcal K_u\mathcal A_\rho\subseteq\mathcal A_\rho$ for every admitted input. Indeed, closure gives
\[
\mathcal K_u(\phi\circ\rho)=(\phi\circ T_u)\circ\rho.
\]
Conversely, under invariance, every real function of the next retained state takes the same value on source states with the same retained present. Indicator functions on $Q$ distinguish different retained states, so Eq.~\eqref{eq:closure-fibers} follows. Equivalently, the pullback $J_\rho\phi=\phi\circ\rho$ intertwines the source and reduced Koopman operators: $\mathcal K_u^{\mathcal X}J_\rho=J_\rho\mathcal K_u^Q$. The pullback expresses a retained observable $\phi$ as a source observable. With $\mathcal K_u^{\mathcal X}=\mathcal K_u$ and $\mathcal K_u^Q\phi=\phi\circ T_u$, this identity says that evolving an observable and expressing it in source coordinates can be done in either order. This is the labeled state action expressed on observables. Closure means that predicting any retained observable still requires only retained state. Invariance of the algebra permits its individual observables to change; a conserved observable is the special case fixed by evolution. For continuous maps on compact Hausdorff spaces, the corresponding factor description uses invariant norm-closed unital self-adjoint subalgebras of complex continuous functions \citep{Kreidler2019}.

The future-content maps $c\circ\Psi_s$, over all finite admitted input sequences $s$, determine exactly the fibers of Proposition~\ref{prop:coarsest-content}. If scalar observables are required, compose these maps with scalar functions separating the content values. The algebra they generate has the same distinguishing power, but need not contain every function on the quotient. For example, with identity dynamics on $\mathbb R$ and content $c(x)=x$, the polynomial algebra generated by $c$ distinguishes every state without containing all functions of $x$. The quotient is therefore determined by future observables; it is not identified with an unspecified generated function algebra.

\paragraph{Supported inputs and interventions.}
\label{app:intervention-support}

Let $\rho:\mathcal X\to Q$ be the coarse-graining. For an admitted system operation $\iota$ (an input protocol or an intervention), let $\omega(\iota)$ be its counterpart in the retained description, with evolution maps $\Psi_\tau^\iota$ and $T^{\omega(\iota)}$, respectively. Exact agreement requires
\begin{equation}
\rho\circ\Psi_\tau^\iota
=
T^{\omega(\iota)}\circ\rho
\label{eq:interventions}
\end{equation}
for every admitted initial state and operation. Acting on the source and then retaining its state must agree with retaining the state first and applying the corresponding reduced operation. Every admitted reduced operation must have a supported system counterpart, with state preparation, compositions, and readouts preserving the correspondence. Each running system is related to its retained description through its own coarse-graining; in a brain--emulator comparison, the two retained descriptions must then correspond. A measurement's effect on the system belongs in its declared update, while its returned value belongs in the readout.

Causal abstraction and earlier implementation accounts formalize related requirements \citep{Rubenstein2017,BeckersHalpern2019,Chalmers1996Rock,Chalmers2011,KanaiMa2026}.

\subsection{Two closed spring descriptions and a failed average}
\label{app:spring}

The same spring system supports closed descriptions of translation and vibration, while a weighted average need not close. Consider two equal masses $m>0$ moving along a line, joined by a spring of stiffness $k>0$ and natural length $\ell>0$, with no external force. Write their positions as $x_1,x_2$ and velocities as $v_1,v_2$. The microscopic state is $x=(x_1,x_2,v_1,v_2)$; dots denote derivatives with respect to time $t$. On a time interval with $x_2>x_1$, the spring extension is $r=x_2-x_1-\ell$ and Newton's equations are
\begin{equation}
\dot x_1=v_1,\qquad \dot x_2=v_2,\qquad
\dot v_1=\frac{k}{m}r,\qquad \dot v_2=-\frac{k}{m}r.
\label{eq:spring-micro}
\end{equation}
Each mass moves at its velocity and accelerates under the spring force, with equal and opposite forces on the pair. The center-of-mass position and velocity,
$R=(x_1+x_2)/2$ and $V=(v_1+v_2)/2$, obey
\begin{equation}
\dot R=V,\qquad \dot V=0.
\label{eq:spring-com}
\end{equation}
The spring forces cancel, so $(R,V)$ predicts its future independently of the omitted extension and relative velocity. Retaining $R$ alone fails closure because its derivative requires $V$.

Now form weighted averages with coefficients $2/3$ and $1/3$: $Y=(2x_1+x_2)/3$ and $W=(2v_1+v_2)/3$. Then
\begin{equation}
\dot Y=W,\qquad \dot W=\frac{k}{3m}r.
\label{eq:spring-bad}
\end{equation}
The hidden extension remains. With both velocities zero, positions $(0,\ell)$ and $(-a,\ell+2a)$ give the same $(Y,W)=(\ell/3,0)$ but different $\dot W$, namely $0$ and $ka/m$ for any $a>0$. Thus no deterministic first-order law on $(Y,W)$ covers both preparations. The weighted average is a valid observation, but it is an incomplete state.

Internal vibration gives another closed description: retaining $(r,w)$, with $w=v_2-v_1$, gives $\dot r=w$ and $\dot w=-2kr/m$. This description omits the center of mass, just as $(R,V)$ omits vibration. Each predicts a different part of the motion; neither is an invertible change of coordinates of the other.

\paragraph{Selected position determines the required state.}
Proposition~\ref{prop:coarsest-content} identifies how much state must accompany a position readout. For this comparison fix a positive sampling interval $\tau$ and take the autonomous tick as the sole admitted input. Write $\omega=\sqrt{2k/m}$ for the angular vibration frequency and restrict the ordered branch to the invariant domain $r^2+(w/\omega)^2<\ell^2$, which prevents the masses from meeting. For content $c=R$, the samples are $R(n\tau)=R+n\tau V$. The first two determine $(R,V)$, and these variables determine every later sample. Thus $(R,V)$ labels exactly the indistinguishability classes for center-of-mass position.

For the weighted position $c=Y$, the sample at integer tick $n\geq0$ instead satisfies the following relation, where $R,V,r,w$ denote initial values and $\theta$ is the phase advanced per tick:
\begin{equation}
Y(n\tau)+\ell/6
=R+n\tau V-\frac r6\cos(n\theta)-\frac{w}{6\omega}\sin(n\theta),
\qquad \theta=\omega\tau.
\label{eq:spring-content-samples}
\end{equation}
The sampled position combines steady center-of-mass motion with an oscillation determined by the initial extension and relative velocity. The coefficient matrix for $(R,V,r,w)$ at $n=0,1,2,3$ has determinant
\[
\frac{\tau}{9\omega}\sin\theta\,(1-\cos\theta)^2.
\]
When $\theta\notin\pi\mathbb Z$, so the tick is not an integer multiple of a half-period, these samples recover the full state, so no two distinct states on this domain are indistinguishable. The coarsest coarse-graining with exact closure retaining $Y$ therefore retains the full state. Sampling is part of the claim: at a whole vibration period, all samples depend only on $(Y,V)$, while at an odd half-period they determine $(R,V,r)$ and omit $w$.

\paragraph{Exchange preserves the retained state.}
Exchanging the particle states by $\sigma(x_1,x_2,v_1,v_2)=(x_2,x_1,v_2,v_1)$ leaves $\rho(x)=(R,V)$ fixed. Thus $\sigma$ belongs to the representative-change group $\Gamma_\rho$ defined in Section~\ref{app:symmetry-closure}. To include both particle orderings, write the spring potential as $U=\tfrac{k}{2}(|x_2-x_1|-\ell)^2$. This potential and the equal-mass kinetic energy are exchange invariant; Eq.~\eqref{eq:spring-micro} describes the branch $x_2>x_1$. On an exchange-invariant domain of trajectories that never reach coincidence, exchange commutes with the flow and gives the closed orbit description of Proposition~\ref{prop:symmetry-quotient}. The unequal-weight average $Y$ does not respect the exchange.

An exchange orbit contains two states, whereas fixed $(R,V)$ allows continuous variation of separation and relative velocity. The center-of-mass description therefore makes a further reduction, whose closure requires the representative invariance of Proposition~\ref{prop:fiber-relabeling}. Momentum conservation supplies it through Eq.~\eqref{eq:symmetry-com}. Nonzero spatial translations change $R$ and are not members of $\Gamma_\rho$: their role is to conserve momentum. The QIF example below likewise distinguishes removal of neuron labels from the further reduction to rate and mean voltage.

A finite symmetry yields a weak coarse graining by removing labels. Given an orbit and an enumeration of its members, selecting a representative requires at most $\lceil\log_2|G|\rceil$ bits in a fixed-length index, since the orbit has at most $|G|$ members. This is conditional coding of the representative, not an unconditional complexity bound. For a finite group acting smoothly on a manifold, the quotient preserves local dimension on its regular part, although fixed points can produce singularities. The spring's exchange quotient is the pair of particle states with their labels forgotten, and its reduced law is exact for every exchange-symmetric update. For identical particles, forgetting these labels underlies the Gibbs factor.

Continuous symmetry quotients can reduce dimension. For a manifold $M$ with a free proper action of a Lie group $G$, the regular quotient has dimension $\dim(M/G)=\dim M-\dim G$: identifying each group orbit removes as many independent coordinates as the group has dimensions. Actions with stabilizers can also reduce dimension, with the orbit type affecting the quotient. Restriction to an invariant set selects initial conditions and differs from taking a quotient. These constructions do not exhaust dimension reduction: general closed factors can also discard continuous variables.

\paragraph{Mass weighting extends the reduction.}
For two unequal masses, exchange no longer fixes the center of mass $R=(m_1x_1+m_2x_2)/M$, where $M=m_1+m_2$. Nevertheless, with $V=(m_1v_1+m_2v_2)/M$, the equal and opposite internal forces still give $\dot R=V$ and $\dot V=0$. If these forces are $F$ and $-F$, the weighted position $Y_\lambda=\lambda x_1+(1-\lambda)x_2$ has acceleration
\[
\ddot Y_\lambda=\frac{\lambda m_2-(1-\lambda)m_1}{m_1m_2}\,F.
\]
Only $\lambda=m_1/M$ removes dependence on a varying internal force. Particle exchange illustrates a symmetry of the equal-mass example; it is not required for center-of-mass closure.

The same closure test applies to finite systems. Let two bits update as $a'=1-a$ and $b'=b$. Retaining $a$ gives an alternator, while retaining $b$ gives a memory. Their Boolean OR fails closure: $01$ and $10$ both map to $1$, but their successors $11$ and $00$ have different OR values. Like the spring's failed weighted average, this observation merges states with different retained futures. The source bundle independently checks these exact examples.

\subsection{Symmetries provide a sufficient route to closure}
\label{app:symmetry-closure}

Symmetries commuting with the dynamics supply closed orbit descriptions. Closure more generally requires independence from the microscopic representative, whether or not the identified states are related by such a symmetry. These statements explain when omitted distinctions can remain omitted under evolution; the coding consequences require an effective description of the reduction.

\paragraph{Closure is invariance under changes of representative.}
Let $\rho:\mathcal X\to Q$ be onto and let $F:\mathcal X\to\mathcal X$ be an admitted evolution map. Define
\begin{equation}
\Gamma_\rho=\{\sigma:\mathcal X\to\mathcal X\text{ bijective}:\rho\circ\sigma=\rho\}.
\label{eq:fiber-permutation-group}
\end{equation}
These transformations exchange microscopic representatives of the same retained state. They concern the chosen description; they need not preserve the full microscopic dynamics.

\begin{proposition}[Closure and representative invariance]
\label{prop:fiber-relabeling}
There is a unique $\bar F:Q\to Q$ satisfying $\rho F=\bar F\rho$ if and only if
\begin{equation}
\rho F\sigma=\rho F\qquad(\sigma\in\Gamma_\rho).
\label{eq:fiber-relabeling-invariance}
\end{equation}
If $\Psi_t$ is a globally defined flow of bijections for all $t\in\mathbb R$, closure for every $t$ is equivalent to
\begin{equation}
\Psi_t\Gamma_\rho\Psi_{-t}=\Gamma_\rho\qquad(t\in\mathbb R).
\label{eq:closure-normalizer}
\end{equation}
\end{proposition}
\begin{proof}
Closure gives $\rho F\sigma=\bar F\rho\sigma=\bar F\rho=\rho F$. Conversely, two points in the same fiber can be exchanged by a transposition in $\Gamma_\rho$. Equation~\eqref{eq:fiber-relabeling-invariance} therefore makes $\bar F(\rho(x))=\rho(F(x))$ independent of the representative; surjectivity gives uniqueness. For a bijection $F$, the same equation is equivalent to $F\Gamma_\rho F^{-1}\subseteq\Gamma_\rho$. Applying this inclusion to both $\Psi_t$ and $\Psi_{-t}$ gives equality. Conversely, equality gives representative invariance and hence closure.
\end{proof}

In Eq.~\eqref{eq:fiber-relabeling-invariance}, composition is read from right to left and $\bar F$ is the reduced update. The condition states that changing only the microscopic representative cannot change the next retained state. In Eq.~\eqref{eq:closure-normalizer}, $\Psi_{-t}$ is the inverse evolution and $\Psi_t\Gamma_\rho\Psi_{-t}$ is the set of all maps $\Psi_t\sigma\Psi_{-t}$ with $\sigma\in\Gamma_\rho$. Evolving backward, changing representative, and evolving forward again must give exactly another retained-state-preserving change. Evolution may therefore carry a representative change into a different one. This set-level statement uses all fiber-preserving bijections; restricting them to smooth or physically available transformations requires additional assumptions. Equation~\eqref{eq:fiber-relabeling-invariance} applies separately to each admitted input or intervention and, unlike the normalizer formula, needs no inverse.

\paragraph{Closure preserves equivalence between evolving states.}
Two microscopic preparations sharing a retained state must continue to share one under the same inputs, although their common macrostate may change. Define the co-membership indicator, equal to one when the two retained states agree and zero otherwise,
\[
I_\rho(x,x')=\mathbf{1}_{\{\rho(x)=\rho(x')\}}.
\]
For the surjective reduction $\rho$ and an admitted update $F$, three conditions on the pair are related as follows. (i) Forward closure, the existence of $\bar F$ with $\rho F=\bar F\rho$, is equivalent to
\[
I_\rho(Fx,Fx')\geq I_\rho(x,x')\qquad\text{for every }x,x'.
\]
An initially shared macrostate remains shared; initially distinct classes may merge. (ii) Conservation of the indicator,
\[
I_\rho(Fx,Fx')=I_\rho(x,x')\qquad\text{for every }x,x',
\]
is equivalent to forward closure with an injective reduced update $\bar F$: distinct macrostates remain distinct. It is a condition on the reduced law, and it holds or fails whether or not $F$ itself is invertible. (iii) When $F$ is a bijection, (ii) is equivalent to closure of both $F$ and $F^{-1}$, and then $\bar F$ is a bijection with $\rho F^{-1}=\bar F^{-1}\rho$.

Statement (i) is Proposition~\ref{prop:fiber-relabeling} restated for pairs. For (ii), equality adds to (i) that $\rho(Fx)=\rho(Fx')$ forces $\rho(x)=\rho(x')$, which is injectivity of $\bar F$; conversely, forward closure with injective $\bar F$ gives both inequalities. For (iii), closure of $F^{-1}$ with reduced map $\bar G$ gives $\bar F\bar G\rho=\rho FF^{-1}=\rho$, hence $\bar F\bar G=\mathrm{id}$ because $\rho$ is onto, and likewise $\bar G\bar F=\mathrm{id}$; conversely, an injective $\bar F$ is onto because $\rho F$ is, and $\bar G=\bar F^{-1}$ satisfies $\rho F^{-1}=\bar G\rho$. Applied to every map of the two-sided flow in Proposition~\ref{prop:fiber-relabeling}, (iii) gives
\[
I_\rho(\Psi_t x,\Psi_t x')=I_\rho(x,x')
\qquad\text{for every }x,x',t,
\]
and the reduced maps form a flow with $\bar\Psi_{-t}=\bar\Psi_t^{-1}$. Thus $I_\rho$ is a conserved quantity of the paired dynamics $(x,x')\mapsto(\Psi_t x,\Psi_t x')$.

Statement (iii) concerns reversibility at the two levels. For reversible microscopic dynamics, two-sided closure is the same as reversibility of the reduced law: the indicator is conserved exactly when the macroscopic update loses no distinction between macrostates. The two reversibilities are otherwise independent. A reversible microscopic update can have an irreversible reduced law, as when the retained state forgets the past. Consider the invertible shift on bi-infinite binary sequences, with the future tail retained. It is forward closed with the one-sided shift as reduced update, and two sequences that differ only in the present bit occupy distinct macrostates that merge at the next step. An irreversible microscopic update can have a reversible reduced law, when every merger of microstates happens inside a fiber.

This connects coherent coarse-graining with the solution-label account in \emph{Structured Dynamics} \citep[Sect.~3.2 and Appendices~E--F]{ruffiniStructuredDynamicsEntropy2025}. Symmetries organize solutions into families described by reference trajectories and transformations between them. Once shifts along a trajectory are factored out, its label is conserved during evolution. Transformations that leave a reference trajectory unchanged must also be identified when assigning a unique label. Smooth trajectory-label coordinates are generally local. Here the conserved quantity is explicit: it records whether two evolving states belong to a common macrostate, without requiring that macrostate to remain fixed.

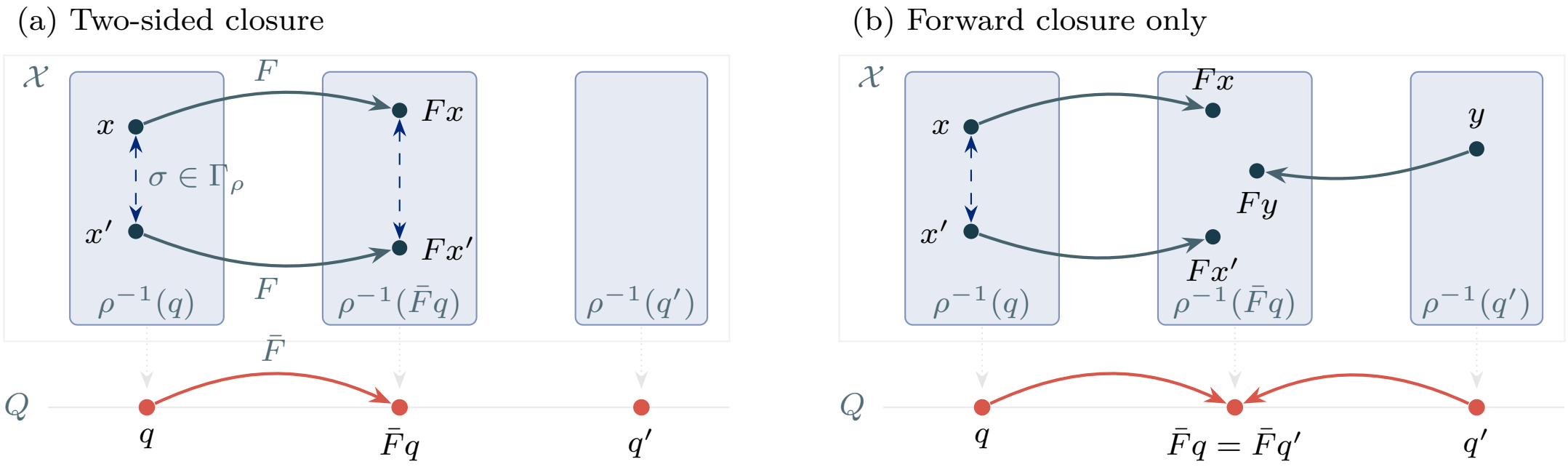
\begin{figure}[htbp]
\centering
\begin{tikzpicture}[x=1cm,y=1cm,
  fib/.style={fill=bcomblue!10,draw=bcomblue!50,rounded corners=2pt},
  pt/.style={circle,fill=ink,inner sep=1.4pt},
  flow/.style={-{Stealth[length=2mm]},ink!80,thick},
  rep/.style={{Stealth[length=1.6mm]}-{Stealth[length=1.6mm]},bcomblue,dashed},
  rho/.style={-{Stealth[length=1.6mm]},gray!70,densely dotted},
  mac/.style={circle,fill=coral!85!black,inner sep=1.5pt},
  lab/.style={font=\fontsize{8bp}{10pt}\selectfont},
  slab/.style={font=\fontsize{8bp}{10pt}\selectfont,text=ink!75}]
\begin{scope}
\node[lab,anchor=west] at (-0.3,3.45) {(a) Two-sided closure};
\draw[gray!40] (-0.3,0.55) rectangle (6.3,3.15);
\node[slab,anchor=south west] at (-0.25,2.75) {$\mathcal X$};
\draw[fib] (0.3,0.7) rectangle (1.7,3.0);
\draw[fib] (2.6,0.7) rectangle (4.0,3.0);
\draw[fib] (4.9,0.7) rectangle (6.1,3.0);
\node[slab] at (1.0,0.9) {$\rho^{-1}(q)$};
\node[slab] at (3.3,0.9) {$\rho^{-1}(\bar F q)$};
\node[slab] at (5.5,0.9) {$\rho^{-1}(q')$};
\node[pt,label={[lab]left:$x$}] (x) at (0.9,2.5) {};
\node[pt,label={[lab]left:$x'$}] (xp) at (0.9,1.55) {};
\node[pt,label={[lab]right:$Fx$}] (fx) at (3.3,2.65) {};
\node[pt,label={[lab]right:$Fx'$}] (fxp) at (3.3,1.4) {};
\draw[rep] (x) -- node[slab,right] {$\sigma\in\Gamma_\rho$} (xp);
\draw[flow] (x) to[bend left=18] node[slab,above] {$F$} (fx);
\draw[flow] (xp) to[bend right=18] node[slab,below] {$F$} (fxp);
\draw[rep] (fx) -- (fxp);
\draw[rho] (1.0,0.68) -- (1.0,0.12);
\draw[rho] (3.3,0.68) -- (3.3,0.12);
\draw[rho] (5.5,0.68) -- (5.5,0.12);
\node[slab,anchor=east] at (0.05,-0.05) {$Q$};
\draw[gray!60] (0.1,-0.05) -- (6.3,-0.05);
\node[mac,label={[lab]below:$q$}] (q) at (1.0,-0.05) {};
\node[mac,label={[lab]below:$\bar F q$}] (fq) at (3.3,-0.05) {};
\node[mac,label={[lab]below:$q'$}] (qp) at (5.5,-0.05) {};
\draw[flow,coral!85!black] (q) to[bend left=25] node[slab,above] {$\bar F$} (fq);

\end{scope}
\begin{scope}[xshift=7.6cm]
\node[lab,anchor=west] at (-0.3,3.45) {(b) Forward closure only};
\draw[gray!40] (-0.3,0.55) rectangle (6.3,3.15);
\node[slab,anchor=south west] at (-0.25,2.75) {$\mathcal X$};
\draw[fib] (0.3,0.7) rectangle (1.7,3.0);
\draw[fib] (2.6,0.7) rectangle (4.0,3.0);
\draw[fib] (4.9,0.7) rectangle (6.1,3.0);
\node[slab] at (1.0,0.9) {$\rho^{-1}(q)$};
\node[slab] at (3.3,0.9) {$\rho^{-1}(\bar F q)$};
\node[slab] at (5.5,0.9) {$\rho^{-1}(q')$};
\node[pt,label={[lab]left:$x$}] (x) at (0.9,2.5) {};
\node[pt,label={[lab]left:$x'$}] (xp) at (0.9,1.55) {};
\node[pt,label={[lab]above:$y$}] (y) at (5.5,2.3) {};
\node[pt,label={[lab]above:$Fx$}] (fx) at (3.1,2.65) {};
\node[pt,label={[lab]below:$Fx'$}] (fxp) at (3.1,1.5) {};
\node[pt,label={[lab]below:$Fy$}] (fy) at (3.5,2.1) {};
\draw[rep] (x) -- (xp);
\draw[flow] (x) to[bend left=18] (fx);
\draw[flow] (xp) to[bend right=18] (fxp);
\draw[flow] (y) to[bend left=14] (fy);
\draw[rho] (1.0,0.68) -- (1.0,0.12);
\draw[rho] (3.3,0.68) -- (3.3,0.12);
\draw[rho] (5.5,0.68) -- (5.5,0.12);
\node[slab,anchor=east] at (0.05,-0.05) {$Q$};
\draw[gray!60] (0.1,-0.05) -- (6.3,-0.05);
\node[mac,label={[lab]below:$q$}] (q) at (1.0,-0.05) {};
\node[mac,label={[lab]below:$\bar F q=\bar F q'$}] (fq) at (3.3,-0.05) {};
\node[mac,label={[lab]below:$q'$}] (qp) at (5.5,-0.05) {};
\draw[flow,coral!85!black] (q) to[bend left=25] (fq);
\draw[flow,coral!85!black] (qp) to[bend right=25] (fq);

\end{scope}
\end{tikzpicture}
\caption{Closure preserves macrostate equivalence. Shaded bands are fibers of $\rho$; dashed arrows change representatives within a fiber, solid dark arrows show microscopic evolution, dotted arrows project to $Q$, and red arrows show the reduced update. (a) For an invertible update closed in both directions, two states share a macrostate before evolution if and only if they do afterward. Their common macrostate may change. (b) Forward closure preserves equivalent states but permits distinct classes to merge, here $\bar Fq=\bar Fq'$.}
\label{fig:macrostate-equivalence}
\end{figure}

Figure~\ref{fig:macrostate-equivalence} contrasts two-sided preservation with forward-only merging.

\paragraph{Dynamical symmetries supply closed orbit descriptions.}
When a group acts on current states and commutes with evolution, its orbits provide a closed description. The orbit $Gx=\{gx:g\in G\}$ contains all states obtained by applying the group transformations to $x$, and $\mathcal X/G$ is the set of these orbits. States related by a group element evolve into states related by that same element, so each orbit is mapped into an orbit. Distinct orbits may merge under a noninvertible update.

\begin{proposition}[Symmetry quotient]
\label{prop:symmetry-quotient}
Let a group $G$ act on $\mathcal X$ by bijections and suppose $F(gx)=gF(x)$ for every $g\in G$ and $x\in\mathcal X$. The orbit projection $\rho_G:\mathcal X\to\mathcal X/G$ is closed, with update $\bar F(Gx)=G F(x)$.
\end{proposition}
\begin{proof}
If $x'=gx$, then $F(x')=gF(x)$ lies in the same orbit as $F(x)$. The proposed quotient update is therefore independent of its representative.
\end{proof}

The retained state is now an orbit rather than an individual source state. The commuting state action is an additional condition: a transformation of initial conditions can instead induce a time-dependent state map. The result applies to each admitted operation that respects the action. For a smooth quotient manifold one also needs geometric conditions; a free proper smooth action with equivariant dynamics suffices \citep[Proposition~13]{HorstmeyerAtay2016}. At the set level no such regularity is required. A closed description can exist even when no group of commuting symmetries has exactly its fibers as orbits. For an invertible update, a commuting group action gives closure for the inverse as well, so the orbit indicator is conserved; a forward-closed description of invertible dynamics whose reduced update merges classes is therefore never an orbit quotient by dynamical symmetries.

For example, let $\mathcal X=\{1,\ldots,6\}$, partition it into $\{1,2,3\}$ and $\{4,5,6\}$, and define, in cycle notation,
\begin{equation}
F=(1\ 4\ 2\ 5)(3\ 6).
\label{eq:closed-nonsymmetry-example}
\end{equation}
The first cycle sends $1$ to $4$, $4$ to $2$, $2$ to $5$, and $5$ back to $1$; the second exchanges $3$ and $6$. Both blocks exchange under $F$, so their two-state description closes. The fiber-preserving permutations commuting with $F$ are only the identity and $(1\ 2)(4\ 5)$. Their orbits are $\{1,2\}$, $\{3\}$, $\{4,5\}$, and $\{6\}$. Every commuting group with the proposed blocks as its orbits would be contained in this two-element group, which is not transitive on either block. Thus this closed reduction is not an orbit quotient by dynamical symmetries, although $F$ normalizes its full representative-change group.

\paragraph{Translation symmetry and collective motion.}
For $N$ particles with positions $x_i$, momenta $p_i$, and masses $m_i>0$, consider the Newtonian Hamiltonian $H$ (total energy), with potential energy $U$ invariant under every common displacement $a$:
\begin{equation}
H=\sum_{i=1}^N\frac{p_i^2}{2m_i}+U(x_1,\ldots,x_N),
\qquad U(x_1+a,\ldots,x_N+a)=U(x_1,\ldots,x_N).
\label{eq:symmetry-newtonian}
\end{equation}
Differentiating the translation identity in $a$ gives $\sum_i\partial U/\partial x_i=0$. With total mass $M=\sum_i m_i$, total momentum $P=\sum_i p_i$, and center of mass $R=M^{-1}\sum_i m_i x_i$, Hamilton's equations therefore give
\begin{equation}
\dot P=0,\qquad \dot R=P/M.
\label{eq:symmetry-com}
\end{equation}
Thus total momentum stays fixed and the center of mass moves at the constant velocity $P/M$. Momentum conservation is the Noether consequence of translation symmetry \citep{kosmannSchwarzbach2011}; closing the pair $(R,P)$ also uses the Newtonian kinetic energy. A translation-invariant Hamiltonian of the form $H=P^2/(2M)+P\cdot f(\xi)+H_{\mathrm{rel}}(\xi,p_\xi)$, where $\xi,p_\xi$ are relative coordinates and momenta and $f$ is nonconstant, still conserves $P$ but gives $\dot R=P/M+f(\xi)$. The omitted relative state now affects collective motion. For the two-mass Newtonian spring on the ordered branch, quotienting phase space by spatial translations retains $(P,r,w)$; the further relative description $(r,w)$ closes because its evolution decouples from $P$. These are different reductions.

The mass weights also characterize the linear averages that cancel every zero-total internal-force family. For a weighted position $Y_\lambda=\sum_i\lambda_i x_i$ with fixed weights $\lambda_i$ summing to one, internal forces $F_i$ cancel from its acceleration precisely when $\sum_i(\lambda_i/m_i)F_i=0$ whenever $\sum_iF_i=0$. Taking opposite forces on any two particles makes all $\lambda_i/m_i$ equal, hence $\lambda_i=m_i/M$. A particular interaction law may admit additional closed averages if its force families are more restricted.

For potentials depending only on pairwise distances, the equal-mass exchange has an unequal-mass counterpart: reflect every particle through the center of mass, $x_i\mapsto2R-x_i$ and $v_i\mapsto2V-v_i$. This fixes $(R,V)$ and reverses all relative positions and velocities. In canonical center-of-mass and relative coordinates it preserves the kinetic energy and reverses relative positions and momenta together, so it is canonical; pairwise distances, and hence the potential, are unchanged. It therefore commutes with the flow on a reflection-invariant domain. For two equal masses it is exactly their exchange. Geometrically, $R$ is the projection onto the common translation direction in the mass metric $\langle a,b\rangle_m=\sum_i m_i a_i b_i$ for configuration displacements $a,b$: $\sum_i m_i(x_i-R)=0$. This reflection fixes each macrostate, whereas translations move it. Neither reflection invariance nor particle exchange is needed for the closure in Eq.~\eqref{eq:symmetry-com}.

With external forces, the same calculation gives $M\dot V=\sum_i F_i^{\mathrm{ext}}$, where $V=\dot R$. The pair $(R,V)$ remains closed when the total force depends only on that pair and the declared inputs. A uniform field and a common-frequency harmonic trap meet this condition. Spatial variation alone need not destroy closure: any affine field $g(x)=a+bx$, with fixed coefficients $a,b$, gives $\sum_i m_i g(x_i)=M(a+bR)$. Nonlinear variation generally introduces dependence on the internal configuration.

\paragraph{Effective symmetries permit reusable descriptions.}
\label{app:symmetry-compression}

Symmetry supports compression by allowing one rule or template to describe several cases. \emph{Structured Dynamics} and \emph{Compositional Symmetry} develop this use of transformation generators in agent models \citep{ruffiniStructuredDynamicsAlgorithmic2023,ruffiniStructuredDynamicsEntropy2025,ruffiniCompositionalSymmetry2025}. A dynamical symmetry additionally supports a closed orbit quotient. The following finite construction separates the two conclusions and makes the coding assumptions explicit. Here $K(F\mid D)$ is the minimum bit length of a prefix program describing $F$ when the finite presentation $D$ is supplied; $\lceil\log_2 n\rceil$ is the number of bits needed for one of $n$ state indices. The term $O(1)$ bounds a fixed decoder cost independent of the particular table, its state count, and its orbit count.

\begin{proposition}[Orbit tables describe equivariant updates]
\label{prop:symmetry-coding}
Let a finite group $G$ act on a nonempty finite state space $\mathcal X$ with $n$ states and $k$ orbits. Let $D$ be an effective finite presentation of the states, action, orbit representatives, and coding conventions. If $F:\mathcal X\to\mathcal X$ commutes with every element of $G$, then $F$ is determined by its values on one representative of each orbit. Consequently there are at most $n^k$ such updates and, for a fixed optimal conditional prefix machine,
\begin{equation}
K(F\mid D)\le k\lceil\log_2 n\rceil+O(1).
\label{eq:symmetry-table-code}
\end{equation}
The induced update on the $k$ orbit labels has a table description of at most $k\lceil\log_2 k\rceil+O(1)$ bits under the same condition.
\end{proposition}

\begin{proof}
Choose an ordered representative $x_q$ of each orbit $q$. Record the $k$ images $F(x_q)$ as fixed-width state indices. For any $x=gx_q$, equivariance gives $F(x)=gF(x_q)$, so the presentation and recorded images recover the complete update. Different choices of $g$ agree because they recover the same equivariant map. There are $n^k$ possible image tables; only some need define equivariant maps. The decoder knows their length from $D$, giving a conditional prefix code. Recording the successor orbit of each representative gives the quotient-table bound.
\end{proof}

An unrestricted update table uses $n\lceil\log_2 n\rceil$ bits in the same literal encoding. Only one successor state per orbit needs to be recorded; symmetry recovers the remaining entries. The presentation $D$ must itself be supplied or charged, and actual savings must be assessed against a baseline for the same target, as in Eq.~\eqref{eq:paircost} \citep{ruffiniAlgorithmicEmergence2026}.

The orbit label omits the position within the orbit; recovering the microstate requires that residual information too. Symmetry therefore supports both reuse in a generative description and omission in an invariant description, depending on the target. Closure makes the omission dynamically consistent. It does not guarantee a short retained law: any finite retained-state update $T$ occurs in the closed symmetry quotient of $(q,b)\mapsto(T(q),b)$, with retained state $q$, obtained by forgetting the binary coordinate $b$. Conversely, a short record on one trajectory does not establish closure across other admitted states. The two-bit OR example above supplies this failure.

\subsection{Smooth reduction and history coordinates}

For smooth dynamics, closure requires equal projected velocities at source states assigned the same retained state. Time-dependent and history-based maps additionally contribute clock and memory structure. Let $f$ be the source vector field, $z=\rho(x)$ the retained state in $\mathcal Z$, and $g$ its proposed vector field. Given $\dot x=f(x)$ and a smooth surjective submersion $\rho:\mathcal X\to\mathcal Z$, the retained state has smooth autonomous dynamics $\dot z=g(z)$ precisely when
\begin{equation}
D\rho_xf(x)=g(\rho(x))\quad\text{for every }x\in\mathcal X.
\label{eq:vector-closure}
\end{equation}
Here $D\rho_x$ is the derivative (Jacobian in coordinates) of the retention map at $x$. Projecting the source velocity must give the velocity prescribed at the retained state, independently of omitted coordinates. The chain rule gives necessity. Conversely, when $D\rho_xf(x)$ takes one value on each fiber $\rho^{-1}(z)$, the right side defines $g$, and under the stated smoothness it generates the projected trajectories with locally unique evolution. This is exact smooth lumpability \citep{HorstmeyerAtay2016}. For a source matrix $A$ defining linear dynamics $\dot x=Ax$ and a full-row-rank retention matrix $R$ defining $z=Rx$, the condition becomes $RA=BR$ for some reduced generator $B$. Its failure can be witnessed by an omitted direction $d$ with $Rd=0$ but $RAd\ne0$.

The rates of change of the retained observables must themselves be functions of those observables. In Koopman terms, the generator is the Lie derivative $\mathcal L_f a=Da\,f$, the rate of change of an observable $a$ along the source vector field $f$. Starting with selected content, its successive derivatives can reveal additional variables needed for closure. This is the observation-space construction of nonlinear observability theory, whose smooth local reductions require regularity and rank hypotheses \citep{HermannKrener1977}. It need not terminate in a finite set of coordinates or determine a global smooth quotient.

For the spring, $\mathcal L_fR=V$ and $\mathcal L_fV=0$, so the chain closes at $(R,V)$. The failed grain $(Y,W)$, with $W=\dot Y$, instead requires the omitted extension and its rate. In the QIF law on the invariant continuum family below, let $r$ denote firing rate, $v$ mean voltage, and $\Delta$ the excitability-distribution half-width. Then $\dot r=\Delta/\pi+2rv$ requires the mean voltage: at $r>0$, $v=(\dot r-\Delta/\pi)/(2r)$. The resulting pair closes for the displayed instantaneous-coupling model; filtered synapses add their state variables. These derivative calculations concern continuously resolved evolution on the stated domain. The fixed-sampling quotient can be coarser, as the spring's exceptional sampling intervals in Eq.~\eqref{eq:spring-content-samples} show. The QIF calculation uses the invariant family; it does not derive that family from the rate alone.

For Hamiltonian dynamics with Hamiltonian $H$ and Poisson bracket $\{\cdot,\cdot\}$, the closure condition is $\{\rho_i,H\}=g_i(\rho)$ for each retained observable $\rho_i$. Here $g_i$ is its reduced rate. The Hamiltonian rate of each retained coordinate must depend only on retained coordinates. Conserved quantities are the special case with zero rates: a description made only of them has frozen dynamics. A reduced Hamiltonian or Poisson description additionally requires compatibility of the brackets and Hamiltonian; Marsden--Weinstein reduction supplies such conditions through symmetry and momentum maps \citep{MarsdenWeinstein1974,Marle2014}. On the ordered branch of the spring system,
\[
H=mV^2+\frac{m}{4}w^2+\frac{k}{2}r^2.
\]
Both the translation and vibration factors close. Energy alone also closes, with $\dot H=0$, while losing their positions and phases.

At the set level, a reversible reduced flow partitions its state space into trajectories. Each trajectory has a conserved label, while position along it evolves. Away from stationary points, a smooth flow has local coordinates consisting of labels of trajectory segments and a clock coordinate, as in Appendix~F of \emph{Structured Dynamics}. Recurrence, periodic motion, and singular points can prevent a global coordinate system of this form. In the one-dimensional spring reduction with $V\ne0$, the conserved velocity labels the center-of-mass trajectory and $R$ advances along it at that velocity. At $V=0$, each value of $R$ specifies a distinct stationary trajectory.

\paragraph{Phase as a retained clock.}
An autonomous flow can retain a uniformly advancing phase even when the full trajectory is not periodic. Let $\phi$ be a nonvanishing complex observable satisfying $\mathcal L_f\phi=i\omega\phi$, with imaginary unit $i$ and nonzero real angular frequency $\omega$. Along the flow $\Psi_t$, the relation $\phi(\Psi_t x)=e^{i\omega t}\phi(x)$ makes $\phi/|\phi|$ a closed rotation on the circle. Its phase supplies a periodic clock reading \citep{MauroyMezic2012,castaldoRosettaStone2026}. For an attracting limit cycle with an asymptotic phase, the fundamental phase eigenfunction labels its isochrons; higher harmonics can merge distinct phases. Distinguishing repeated cycles requires a cycle count or an unwrapped history. Under admitted inputs, the same clock relation must remain valid, possibly after including the clock and its driving dynamics in an autonomous augmented state. Phase alone does not reconstruct transverse motion toward the cycle.

Allowing the representation to depend on time changes what the map contributes. For $z=\rho_t(x)$, the derivative is
\[
\dot z=\partial_t\rho_t(x)+D\rho_{t,x}f(x).
\]
The first term is change introduced by the representation itself; the second comes from the moving source state, with $D\rho_{t,x}$ its derivative in $x$. For an invertible source flow $\Phi_t$, a trajectory starting at $x_0$ has $x(t)=\Phi_t(x_0)$. Applying $\rho_t=\Phi_{-t}$ returns $x_0$, so the retained variable is constant. The map supplies the solution operator and the clock. Eliminating time from such trajectory labels is a separate step and need not yield globally single-valued, smooth, or computationally accessible coordinates. The map's accessibility and computational cost therefore enter the realization claim.

History-based representations retain memory as part of the comparison. For a readout sampled at unit intervals of the chosen clock, write $y_t=h_0(x_t)$ with integer $t$. Delay coordinates $(y_t,\ldots,y_{t-d})$, with integer $d\geq0$, retain $d+1$ observations; their predictive sufficiency and the physical location of this memory require assessment. More generally, for a history operator $\mathcal R$, let $\theta_\tau$ shift a source history by $\tau$ and $\sigma$ shift a target history by one update. Time consistency requires $\mathcal R\circ\theta_\tau=\sigma\circ\mathcal R$ on the declared history domain: shifting the source history before transforming it must agree with shifting the transformed history afterward. A current transformed value still needs its own closure or predictive-sufficiency test; online realization also requires causal access to the observations used.

\subsection{The QIF reduction combines symmetry with an invariant density family}
\label{app:qif-structure}

The quadratic integrate-and-fire (QIF) reduction illustrates how symmetry can remove irrelevant labels without yet producing a low-dimensional law. In normalized units, a population with uniform all-to-all coupling obeys
\begin{equation}
\dot V_i=V_i^2+\eta_i+Js(t)+I(t),\qquad i=1,\ldots,N,
\label{eq:qif-micro}
\end{equation}
where $N$ is population size, $t$ is time, $V_i$ is neuron $i$'s voltage, $\eta_i$ is its fixed excitability, $J$ is coupling strength, $I(t)$ is a common input, and $s(t)$ is the population synaptic signal. Voltage changes through its intrinsic quadratic term, fixed excitability, recurrent population drive, and external input. The ideal spike reset identifies $V=+\infty$ with $V=-\infty$; the phase coordinate $\theta=2\arctan V$ on the circle makes this passage continuous. Permuting the pairs $(\theta_i,\eta_i)$ leaves the law unchanged. Their empirical distribution, together with the complete synaptic state, therefore has a closed evolution whenever the microscopic evolution is well posed. This quotient applies to common inputs and permutation-compatible interventions. It removes neuron labels while retaining the population configuration; it does not close the firing rate and mean voltage by itself. For a nonuniform network held fixed, permissible swaps must preserve its connectivity; arbitrary relabeling would also require relabeling the connection matrix.

Further reduction uses an invariant family of densities in the continuum limit $N\to\infty$ \citep{montbrioMacroscopicDescriptionNetworks2015}. At each excitability $\eta$, write the conditional voltage density as
\begin{equation}
p(V\mid\eta,t)=\frac{a(\eta,t)}{\pi\BeginAccSupp{method=escape,ActualText={[}}\bigl[\EndAccSupp{}(V-b(\eta,t))^2+a(\eta,t)^2\BeginAccSupp{method=escape,ActualText={]}}\bigr]\EndAccSupp{}},
\qquad w(\eta,t)=a(\eta,t)+i b(\eta,t).
\label{eq:qif-lorentzian-family}
\end{equation}
Here $p(V\mid\eta,t)$ is the voltage probability density conditional on excitability $\eta$ at time $t$; $a>0$ is its width, $b$ its center, and $i$ the imaginary unit. The complex variable $w$ packages these two real density parameters; $a=0$ is understood as a point-mass limit. The continuity equation preserves this Lorentzian form and gives
\begin{equation}
\partial_t w=i\BeginAccSupp{method=escape,ActualText={[}}\bigl[\EndAccSupp{}\eta+Js(t)+I(t)-w^2\BeginAccSupp{method=escape,ActualText={]}}\bigr]\EndAccSupp{}.
\label{eq:qif-conditional-width-center}
\end{equation}
This complex equation evolves the distribution's width and center together under the same excitability, synaptic drive, and input as the neurons. The underlying structure is visible in phase coordinates: the velocity field lies in the span of $1$, $\cos\theta$, and $\sin\theta$, so its flow at fixed $\eta$ acts by M\"obius transformations. These transformations preserve the Poisson-kernel family on the circle, corresponding to the Lorentzian family on the voltage line \citep{MarvelMirolloStrogatz2009}. This step restricts the dynamics to an invariant family; it is not another quotient by neuron relabeling. There remains a width and center for every excitability class.

A Lorentzian excitability distribution $g(\eta)$ with center $\bar\eta$ and half-width $\Delta>0$ permits the final reduction. Let $r$ be the firing rate and $v$ the principal-value mean voltage. Under the analytic-continuation and contour-decay conditions of the reduction,
\begin{equation}
W(t):=\pi r(t)+iv(t)
=\int_{\mathbb R}g(\eta)w(\eta,t)\,d\eta
=w(\bar\eta-i\Delta,t).
\label{eq:qif-residue-projection}
\end{equation}
The complex population variable $W$ combines firing rate and mean voltage. Averaging the conditional density parameters over excitabilities equals evaluating their analytic continuation at the single complex point $\bar\eta-i\Delta$. Evaluating Eq.~\eqref{eq:qif-conditional-width-center} at this pole gives the rate--voltage law in Eq.~\eqref{eq:nmm2}, with $Js$ in place of $Jr$ for filtered synapses. The filter's own state must then be retained; a second-order synapse requires two additional state variables.

The rate--voltage law is exact on this continuum family. Approach to these macroscopic dynamics from other initial densities is a separate, asymptotic result with regularity and parameter-distribution assumptions \citep{PietrasDaffertshofer2016}. A Gaussian excitability distribution lacks this single-pole reduction, although the conditional Lorentzian family remains invariant. The example thus separates removal of redundant labels, restriction to an invariant family, and projection through an analytically tractable distribution. Relabeling symmetry supplies the first step; M\"obius geometry supports the second. The final closure also depends on the excitability law.

\subsection{Driven, approximate, and stochastic reductions}

A retained description can be driven by supplied inputs, accurate without exact closure, or closed at the level of probability laws. Forces $u_1,u_2$ on the spring's masses give $\dot V=(u_1+u_2)/(2m)$, which is closed once the total force is supplied. A force depending on the hidden separation requires a richer state or interface: every input needed to predict the retained variables must be supplied.

\paragraph{Approximate closure.}
\label{app:approximate-closure}
Let $\mathcal X$ be the source state space and
$\rho:\mathcal X\to Q$ its coarse-graining, with vector-valued retained
state $q_t=\rho(x_t)$ for source state $x_t$. Write $\Psi_{\tau,u}$ for
source evolution over the chosen clock interval $\tau$ under input
protocol $u$. A candidate model $M$ in the declared class of reduced
models predicts the retained evolution through $T_{M,u}:Q\to Q$.
With input $u_t$ applied over the next interval, write
\begin{equation}
q_{t+\tau}=T_{M,u_t}(q_t)+\epsilon_t.
\label{eq:model-residual}
\end{equation}
Here $\epsilon_t$ is the model's prediction residual: the actual next retained state equals the model prediction plus its error.

Let $d_Q$ be the retained-state metric and $\mathcal D$ the declared set
of admitted source-state--input pairs. One-step accuracy $\varepsilon$
requires some model $M$ in the declared class to satisfy
\begin{equation}
\sup_{(x,u)\in\mathcal D}
d_Q(\rho(\Psi_{\tau,u}(x)),T_{M,u}(\rho(x)))
\leq\varepsilon.
\label{eq:approx-closure}
\end{equation}
Even the largest one-step error over the declared state--input pairs must not exceed the nonnegative tolerance $\varepsilon$; $\sup$ takes this worst-case bound. Failure of one fit does not rule out another model in that class.
Accumulated-error claims additionally specify the comparison horizon
and depend on dynamical stability. Iterated comparisons require the
admitted trajectories to remain within the comparison domain.

Consider two preparations that agree on the retained state and input but differ in omitted details. A deterministic model makes one prediction for both. If their next retained states are a distance $d$ apart, the triangle inequality makes the two prediction errors add to at least $d$, so the larger is at least $d/2$. If the two next retained states are real numbers, predicting their midpoint attains this bound whenever the midpoint is itself a retained state. The proposition below treats any set of possible next retained states in a metric space.

\begin{proposition}[Prediction error at a fixed coarse-graining]
\label{prop:fixed-grain-error}
For each admitted pair of a retained state $q$ and an input $u$, let $S_{q,u}$ be the set of possible next retained states $\rho(\Psi_{\tau,u}x)$ over all admitted preparations with $\rho(x)=q$. The smallest worst-case error achievable by a deterministic reduced law, in the sense of an infimum over all maps $T_u:Q\to Q$, is
\begin{equation}
e_*=\inf_T\sup_{(x,u)\in\mathcal D}
d_Q(T_u(\rho(x)),\rho(\Psi_{\tau,u}x))
=\sup_{q,u}\ \inf_{z\in Q}\ \sup_{s\in S_{q,u}} d_Q(z,s).
\label{eq:fixed-grain-radius}
\end{equation}
The supremum on the right runs over admitted pairs with nonempty successor sets. If $D$ is the supremum of their diameters, then $D/2\le e_*\le D$.
\end{proposition}
\begin{proof}
All preparations with the same $q,u$ receive the same prediction $z=T_u(q)$. The infimum of its worst-case error is the radius of the successor set with centers in $Q$. Conversely, for any tolerance above the supremum of the radii, one can choose a prediction meeting it at each pair $(q,u)$. This gives the equality without requiring an optimal center. By the triangle inequality, two successors a distance $d$ apart force an error of at least $d/2$ on one of them. Choosing any successor as the prediction bounds the error by the diameter.
\end{proof}
This is the radius-of-information result applied to one-step prediction \citep[Theorem~4.2]{NovakWozniakowski2008}. Restricting the allowed model class can raise the error floor. Two matched preparations with different successors can therefore rule out a proposed accuracy at this grain, once preparation and measurement uncertainties have been accounted for. If the two preparations agree on the retained state and input and their true successors are at least $d_{\min}$ apart after accounting for measurement error, no deterministic law can attain a worst-case error below $d_{\min}/2$. An experiment can instead target the distribution of outcomes across a specified ensemble of preparations. The weak-coupling example below ends by showing how a model can reproduce that distribution and the correlations between successive retained updates.

When omitted variables continue to influence the retained state, stability can nevertheless make a reduced law accurate. Let $z_t$ be a retained real state and $y_t$ a hidden real state at integer tick $t\geq0$, obeying
\begin{equation}
z_{t+1}=a z_t+\eta y_t,\qquad y_{t+1}=b y_t,
\quad |a|<1,\quad |b|\leq1,\quad |y_0|\leq Y,
\label{eq:weak-coupling}
\end{equation}
where $a,b$ are fixed update coefficients, $\eta>0$ is the coupling strength, and $Y>0$ bounds the initial hidden state. Retaining only $z$ fails exact closure: equal $z$ with different $y$ can have different successors. Nevertheless, the reduced model $\widetilde z_{t+1}=a\widetilde z_t$, initialized with $\widetilde z_0=z_0$, obeys
\begin{equation}
|z_t-\widetilde z_t|\leq\eta Y\frac{1-|a|^t}{1-|a|}.
\label{eq:weak-error}
\end{equation}
The error stays bounded by the size of the hidden drive times a geometric accumulation factor; because $|a|<1$, its bound approaches $\eta Y/(1-|a|)$ rather than growing indefinitely. The hidden state is $y_t=b^t y_0$. From equal initial retained states, the error is
\[
z_t-\widetilde z_t=\eta\sum_{j=0}^{t-1}a^{t-1-j}b^j y_0.
\]
Taking absolute values and using $|b|\leq1$ proves Eq.~\eqref{eq:weak-error}. The sum adds the hidden contribution at each earlier tick $j$, propagated through the retained dynamics to tick $t$. More generally, if a reduced update is $L$-Lipschitz, with $L$ bounding amplification of state differences, and its one-step discrepancy is at most $\varepsilon$ on an invariant comparison domain, then its accumulated state error from equal initial states is at most $\varepsilon\sum_{j=0}^{t-1}L^j$. The bound applies to the chosen state metric, with the same admitted inputs and trajectories remaining in the comparison domain. In unstable systems the error can grow; even a small error can change a threshold-based readout. The tolerated error for a decision or experiential feature must therefore be specified separately.

The two preparations $y_0=\pm Y$ reach opposite deviations about $a^t z_0$. Their common absolute deviation is the exact worst-case error at tick $t$ for a predictor initialized from $z_0$ alone. Consequently Eq.~\eqref{eq:weak-error} is sharp at every tick for $b=1$ and $0\le a<1$. At $b=1$, an emulator that samples the hidden drive once per trial from the preparation ensemble reproduces the entire retained trajectory law. Resampling the drive independently at each tick preserves its single-tick distribution but can change the correlations between successive retained updates.

\paragraph{Stability of experiential features.}
\label{app:feature-stability}
Both the retained description and its emulation can introduce
approximation. A closure residual or discrepancy between realized
structures is not itself an experiential discrepancy. Let $C_A,C_B$
denote the retained marked structures of the compared running systems,
including their selected states or histories, and let $e_A,e_B$ be their
proposed values of the experiential feature being compared. Let
$d_{\mathcal C}$ measure structural discrepancy and $d_e$ feature
discrepancy. The additional \emph{feature-stability assumption} extends
the preservation direction of H1 to approximate comparisons over a declared domain and horizon:
\begin{equation}
d_{\mathcal C}(C_A,C_B)\leq\varepsilon
\quad\Longrightarrow\quad
d_e(e_A,e_B)\leq\delta_e(\varepsilon).
\label{eq:approx-preservation}
\end{equation}
Here $\varepsilon$ is the permitted structural error and
$\delta_e(\varepsilon)$ is a bound on experiential error specified in advance
for all admitted comparisons within that domain and horizon. The assumption says that making the realized structures sufficiently close also bounds how different the specified experiences can be.

The tolerance here concerns marked structures, whereas the tolerance
in Eq.~\eqref{eq:approx-closure} concerns one-step retained-state error
in $d_Q$; the two error quantities apply to different objects. With
coordinates, clocks, and inputs identified, a supremum of update
differences, as in Eq.~\eqref{eq:approx-closure}, measures one structural
discrepancy. Other retained relations and state or history markings
require their own measures.

The exact biconditional in Eq.~\eqref{eq:identity} does not itself imply continuity in either direction. Uniform experiential stability requires $\delta_e(\varepsilon)\to0$ as
$\varepsilon\downarrow0$: arbitrarily accurate structural matching must then give arbitrarily accurate feature matching. Kanai and Ma assume the stronger Lipschitz
condition \citep{KanaiMa2026}.

\paragraph{Observable closure and projection memory.}
Closure of the algebra of functions of retained variables permits nonlinear reduced dynamics. A finite-dimensional Koopman-invariant linear span instead gives linear evolution of its observable coordinates. The finite-dictionary linear closure sought in extended dynamic mode decomposition is therefore a stronger requirement \citep{BruntonKoopman2016}. A fit on sampled trajectories alone does not establish invariance on the declared domain.

Let $\Pi$ project onto all functions of the retained variables within the chosen observable space, with the generator and projection defined on the observables considered. For each differentiable resolved observable $\phi\circ\rho$, exact closure for the continuous flow gives $(I-\Pi)\mathcal L_f(\phi\circ\rho)=0$, where $I$ is the identity operator. Thus the instantaneous rate of a retained observable has no component outside the space of retained-state functions. Both the Mori--Zwanzig memory term and the orthogonal-dynamics term then vanish; the latter carries unresolved initial information and is often called noise \citep{Zwanzig1961,mori1965,Gouasmi2017}. A zero memory kernel alone does not establish closure. For example, eliminating $z$ from $\dot q=z$, $\dot z=0$ gives $\dot q(t)=z(0)$, with no memory integral but dependence on omitted initial state. Projection onto a smaller observable span can also introduce unresolved terms when the retained variables obey a closed nonlinear law. Such influences may require additional state coordinates or a statistical model.

For such statistical descriptions, closure concerns the probability law rather than a unique next outcome. For a finite state space $\mathcal X$, let $P_u(x,z)$ be the probability of moving from source state $x$ to source state $z$ under input $u$. For retained states $q'\in Q$, strong lumpability \citep{kemenySnell1976} requires
\begin{equation}
\sum_{z:\rho(z)=q'}P_u(x,z)=\sum_{z:\rho(z)=q'}P_u(x',z)
\quad\text{if }\rho(x)=\rho(x'),\qquad q'\in Q.
\label{eq:symmetry-strong-lumpability}
\end{equation}
Starting from any two source states assigned the same retained state must give the same total probability of reaching each retained destination $q'$. The sums collect all source destinations $z$ assigned to that destination. Their common values define the quotient transition matrix for every initial distribution. For a fixed partition, these equalities are linear in the transition probabilities and express invariance of the next retained-state law under a change of representative. The deterministic normalizer formula in Eq.~\eqref{eq:closure-normalizer} relies on invertibility; this probability condition is its replacement for a general Markov transition. Weak lumpability instead depends on the initial distribution. An exactly closed law can still permit several outcomes, so uncertainty is not itself a closure error. Computational mechanics instead groups pasts with the same conditional future distribution, potentially requiring unbounded histories \citep{shaliziComputationalMechanicsPattern2001,ShaliziMoore2025}. Attributing this history to the source requires evidence of storage and access. Rosas and colleagues further distinguish informational, causal, and computational closure: prediction of observations alone does not establish intervention responses \citep{rosasSoftwareNaturalWorld2024}.

The pattern-persistence analysis separates a reusable pattern model from the residual code needed to complete retained data \citep{ruffiniPatternPersistWP0216_2026}. This information residual differs from the state discrepancy in Eq.~\eqref{eq:model-residual}: small numerical error need not mean little residual information.

Approximate and stochastic closure have their own literatures, and the mechanisms used here are theirs: strong and weak lumpability \citep{kemenySnell1976,buchholz1994}, quasi-lumpability with bounds on the aggregation error \citep{franceschinisMuntz1994}, nearly completely decomposable systems \citep{simonAndo1961,courtois1977}, approximate lumpability from local symmetries with a divergence-rate error \citep{khudabukhsh2019}, approximate bisimulation with metrics \citep{girardPappas2007}, balanced truncation with error bounds \citep{moore1981,glover1984}, and the memory terms of projection-operator elimination \citep{Zwanzig1961,mori1965}. The bound in Eq.~\eqref{eq:weak-error} and the contraction-plus-additive-error statements of Section~\ref{app:thermostat} are of the kind used in these works.

\subsection{Coordinate changes and transformations in time}
\label{app:coordinates-time}
\label{sec:transformations}

Representations can recode states, discard distinctions, or change the time description. For a source evolution map $\Psi$, an invertible state recoding $h$ transports evolution to $h\circ\Psi\circ h^{-1}$: decode the new coordinates, evolve the source, and encode the result. Every claimed relation must be transported too; a many-to-one map needs a closure or approximation guarantee. Table~\ref{tab:transformations} separates these cases.

The clock can itself be included in the source state. In the smooth case, let $x\in\mathcal X$ be the joint state of the clock and the system under study, with $dx/d\lambda=V(x,u)$ for a vector field $V$, trajectory parameter $\lambda$, and admitted input $u$. Let smooth maps $q=\rho_S(x)$ and $c=\chi(x)$ retain the system state and a scalar clock reading. Wherever $D\chi(x)V(x,u)\ne0$, the chain rule gives
\begin{equation}
\frac{dq}{dc}
=\frac{D\rho_S(x)V(x,u)}{D\chi(x)V(x,u)}.
\label{eq:relational-clock}
\end{equation}
Here $D$ denotes differentiation with respect to $x$. Change of retained state per unit of clock reading is its rate of change divided by the clock's rate of change along the same trajectory. A closed equation $dq/dc=F(q,c,u)$ exists exactly when this ratio takes one value on each fiber of $x\mapsto(q,c)$ for every admitted input. Regularity of $F$ and the comparison domain must support the claimed evolution. A smooth orientation-preserving reparameterization of $\lambda$ rescales the numerator and denominator together, leaving the ratio unchanged; input time courses are transported along the same trajectory. The clock reading can therefore parameterize the reduced dynamics without identifying $\lambda$ with an observable absolute time \citep{RovelliPartialObservables2002}.

\begin{figure}[htbp]
\centering
\includegraphics[width=\textwidth]{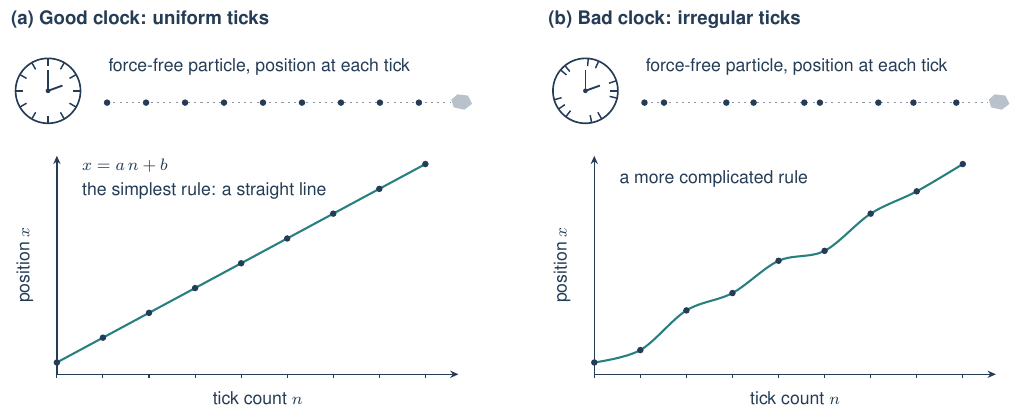}
\caption{A good clock simplifies the law of motion. Dots mark the positions of the same force-free particle at successive ticks. (a) With a good clock, whose ticks are uniform, position is a straight line in the tick count $n$, $x=a\,n+b$ with constants $a$ and $b$: the simplest rule. (b) With a bad clock, predicting position also requires describing the irregular tick intervals, so the same motion needs a longer description. Choosing the clock that makes the laws of motion simplest is the criterion by which duration is defined \citep{PoincareMesureTemps1898,BarbourNatureTime2009}, and the Kolmogorov Manifesto connects this criterion to compression \citep{ruffiniKolmogorovManifesto2007}. Schematic; no data.}
\label{fig:clock-simplicity}
\end{figure}

This construction applies on a domain where the clock derivative stays nonzero. For a cyclic clock, a running reading can require an unwrapped phase or a retained cycle count, whose storage and readout belong to the realization \citep{PratiClockTime2011}. Clock choice alone does not establish closure: dependence of the ratio on omitted variables must be removed, retained, or included in the inputs. Among usable clocks, we favor those permitting compact, predictively reliable laws for several processes (Figure~\ref{fig:clock-simplicity}) \citep{PoincareMesureTemps1898,BarbourNatureTime2009,ruffiniKolmogorovManifesto2007}. Simplicity concerns the joint clock--readout--model description, so an elaborate clock map cannot hide the cost of describing the dynamics.

Temporal sampling discards distinctions even when the state coordinates are unchanged. Sampling every $k$ updates retains $T^k$, the $k$-fold iteration of $T$, while omitting intervening events. Such timing correspondences and hidden steps are standard in execution refinement \citep{Lamport1996}. A general space-time operator $\mathcal R$ must similarly specify its window, memory, supplied information, and alignment with evolution.

An interpreting map can also supply the attributed dynamics. Counting measurements of a constant source generates an alternator, but the counter belongs to the extractor unless the source supports its states and alternatives (Section~\ref{app:handoff}). A constant state map instead gives a valid one-state factor by discarding every distinction.

\begin{table}[t]
\centering\small
\renewcommand{\arraystretch}{1.12}
\begin{tabularx}{\textwidth}{@{}>{\raggedright\arraybackslash}p{.26\textwidth}YY@{}}
\toprule
Transformation & Retains & Closure or support to check \\
\midrule
Invertible coordinates & Complete state distinctions & Transport dynamics and all claimed relations. \\
Collective variables & Selected averages or combinations & Bound or eliminate influence of hidden variation. \\
Selected spatial modes & Specified spectral components & Check coupling to discarded modes and inputs. \\
Temporal sampling & States at a slower clock & State the omitted events and interactions. \\
History coordinates & Earlier readouts and the present & Establish sufficiency and locate storage. \\
Tracking or adaptive coordinates & Organization with changing support & Specify adaptation; test state transfer and closure. \\
Symmetry quotient & Orbits of allowed transformations & Dynamics, inputs, and readouts must respect it. \\
Learned or wavelet coordinates & Encoded variables or coefficients & Distinguish recoding from reduction; include map cost and test closure. \\
\bottomrule
\end{tabularx}
\caption{Transformations retain different relations. Exact closure, or a specified approximation guarantee, must be combined with physical support.}
\label{tab:transformations}
\end{table}

\subsection{Fourier coordinates preserve dynamics but change apparent parts}
\label{sec:fourier}

Fourier coordinates show why preserving dynamics need not preserve an apparent division into parts. Consider $n\ge3$ sites on a ring. Let $x_j(t)$ be the real state and $u_j(t)$ the supplied input at site $j$ and integer tick $t$, and let $a$ be the nearest-neighbor coupling weight. Periodic indices identify site $n$ with site $0$. The linear update is
\begin{equation}
x_j(t+1)=(1-2a)x_j(t)+a x_{j-1}(t)+a x_{j+1}(t)+u_j(t),
\quad 0<a<\tfrac12.
\label{eq:ring}
\end{equation}
Each next site value is a weighted combination of its own state and its two neighbors, plus its input. For site index $j$ and mode index $k$ in $0,\ldots,n-1$, with $\mathrm{i}$ the imaginary unit, the invertible spatial transform $z_k=n^{-1/2}\sum_jx_j\exp(-2\pi\mathrm{i}jk/n)$ gives
\begin{equation}
z_k(t+1)=\lambda_k z_k(t)+\widehat u_k(t),\qquad
\lambda_k=1-2a+2a\cos(2\pi k/n).
\label{eq:modes}
\end{equation}
Here $z_k$ is the amplitude of spatial Fourier mode $k$, $\lambda_k$ its one-step multiplier, and $\widehat u_k$ the same transform of the input. Each mode evolves from its own current amplitude and supplied modal input. Real states impose the usual conjugacy constraint on modes. All modes retain the full dynamics; selected modes, closed under conjugation, also close here when their projected inputs are supplied. Nonlinear couplings generally make discarded modes matter again.

The local interaction among sites now appears as independent modal evolution. Yet a site intervention changes many modes, and setting one real modal coordinate generally requires a distributed intervention on sites. Physical locality and partitions must be transported as relations if the comparison claims to preserve them. The spring's collective and relative coordinates are the simplest mechanical version of this lesson.

\subsection{State transfer and decoder support}
\label{app:handoff}

A fixed state map can track a computation across changing physical carriers, but it cannot attribute an observer's additional memory to the source. A fixed representation rule may locate a moving reaction region or follow state transferred between components. For a flame, position, chemical composition, temperature, and flow are candidate variables to test under stated inputs. An adaptive tracker must specify its update rule and retain any tracking variables needed for closure.

A finite example makes state transfer explicit. Let $x=(s,a,b)$ contain a one-bit selector $s$ and two one-bit registers $a,b$; $s=0$ selects $a$ and $s=1$ selects $b$. The retained bit is $z=\rho(x)=(1-s)a+sb$. With binary input $u$, a handoff updates the active bit by exclusive OR, denoted $\oplus$, writes it to the other register, clears the old register, and changes the selector:
\begin{equation}
\Psi_u(s,a,b)=
\begin{cases}
(1,0,a\oplus u),&s=0,\\
(0,b\oplus u,0),&s=1.
\end{cases}
\qquad \rho(\Psi_u(x))=\rho(x)\oplus u.
\label{eq:handoff}
\end{equation}
The map is fixed and the retained update is closed, although the active carrier alternates. Over all eight source states $(s,a,b)\in\{0,1\}^3$ and both inputs of Eq.~\eqref{eq:handoff}, the successor's active register contains $a\oplus u$ when $s=0$ and $b\oplus u$ when $s=1$. Thus $\rho\Psi_u=T_u\rho$ with $T_u(z)=z\oplus u$ in every case, and the identity iterates for every finite input sequence. Flipping only the active register realizes the retained-state intervention $z\mapsto1-z$; flipping the inactive register leaves the retained update unchanged. A device that instead resets both registers, $\widehat\Psi_u(s,a,b)=(1-s,0,0)$, matches the all-zero run with $u=0$ but disagrees whenever $\rho(x)\oplus u=1$, so it fails this counterfactual test. It is an operational model of a handoff: a physical implementation must also realize the selector, the writes, and the clearing, whose cost and microscopic dynamics the finite model omits.

Moving a conversation between devices can likewise preserve the agent's organization when the relevant state or history, operations, and clock relations are transported.

For a contrasting case, let a source have one state $x_*$ with identity dynamics, and let an extractor keep a counter $c$, increment it at each measurement, and output $z=c\bmod2$. The output alternates under a short closed rule, yet no fixed state map takes $\{x_*\}$ onto the two-state alternator, since commutation would require $\rho(x_*)=1-\rho(x_*)$. On the enlarged source $(x_*,c)$ the map $\widetilde\rho(x_*,c)=c\bmod2$ does commute: the counter is the added support. A history-length or explicit-time rule hides the same dependence without attributing an alternator to the one-state source. The obstruction persists when the extractor is fixed, causal, and autonomous, so a bound on decoder length alone cannot establish where a computation is realized. Any information or computation supplied by the interpreting apparatus must be included in the realization account. A short interpreting program can still perform substantial computation \citep{Millhouse2019,horsman_when_2014}.

\subsection{The cost of a representation--model pair}
\label{app:pair-cost}

Description economy depends on both the representation and its model: simplifying the update can transfer descriptive work to the map. Fix a frame $C=(O,B_0)$, consisting of a finite observer $O$ and its supplied coding, modeling, and admissibility resources $B_0$. A finite encoding of this frame supplies the condition $C$ below. The algorithmic-emergence analysis studies a pair $(\rho,M)$: a representation $\rho$ retaining task-relevant distinctions and a reusable model $M$ of the retained observations \citep{ruffiniAlgorithmicEmergence2026}. Joint or alternating discovery can identify an organization's boundary, continuity, and update. The spring's failed average illustrates the need: a candidate law can reveal a missing variable, while a new representation can expose a simpler law.

The organization described by $M$ differs from its execution. Serial and cached routines can specify the same interacting dynamics. Writing $T_{M,u}$ for the modeled update, the claim $\rho\Psi_{\tau,u}=T_{M,u}\rho$ concerns that organization; it does not automatically describe the processor's architecture. For an exact model, the retained update $T_{M,u}$ supplied by $M$ under input $u$ agrees with projected source evolution. Approximate models state their unresolved dependence and accuracy, and additional relations need separate realization claims.

A computable invertible recoding $h$, with computable inverse under fixed encodings, gives
\begin{equation}
\rho'=h\circ\rho,\qquad T'_{M,u}=h\circ T_{M,u}\circ h^{-1}.
\label{eq:pair-recoding}
\end{equation}
The primed maps are the recoded representation and update: decoding, applying the old update, and recoding reproduces the same retained evolution in new coordinates. A simpler update may require a more elaborate representation. The representation--model certificate therefore charges the acquired code of the pair together with the information needed to complete the retained data:
\begin{equation}
L_{\rm keep}=|\langle\rho,M\rangle|_C+
L_M(\boldsymbol\theta_b\mid\mathbf u_b,C).
\label{eq:paircost}
\end{equation}
Here $L_{\rm keep}$ is the total description length in bits, $\langle\rho,M\rangle$ is an encoded representation--model pair, $|A|_C$ is the code cost of an encoded object $A$ beyond the supplied frame $C$, and $L_M$ is the length of a valid completion code under model $M$; $\boldsymbol\theta_b$ contains the parameters, initial conditions, framing, and corrections reconstructing the retained blocks $\mathbf Y_b^\rho$ given conditions $\mathbf u_b$, with block index $b$. In words, charge both the rule and representation acquired and whatever additional information is needed to reconstruct the retained observations; a short update alone does not establish a short total description. The certificate compares $L_{\rm keep}$ with a predeclared baseline code length $B_\rho$ for the same data \citep{ruffiniAlgorithmicEmergence2026}.
Further savings must then hold on new data with the pair fixed and shared history treated equally. A useful model can precede repayment of its acquisition cost.

Closure gives retained variables their own dynamics; compression measures the economy of a model of their data. Discarding task-required content fails relevance regardless of compression. Under finite computable encodings, invertible Fourier recoding preserves ideal complexity up to its description and inverse costs, while exposing regularity to a restricted model family. Short code need not run quickly, and compression is not a condition for Structured Experience.

Discovery of economical pairs depends on the admitted class. The algorithmic-emergence analysis rules out uniform discovery guarantees over specified unbounded families, including periodic blocks with a supplied representation; extending those barriers to additional admissibility constraints requires checking that hard instances remain. Restricted classes admit constructive reductions, as coarse-grained cellular automata illustrate \citep{israeliCoarsegrainingCellularAutomata2006}. The parity example supplies a simple pair: a fixed alternating-output model compresses a sufficiently long parity record, while a task requiring four-state phase rejects the reduction before compression is assessed.

\subsection{Neural prostheses and coupled organizations}
\label{app:prostheses}

A neural prosthesis provides an intermediate comparison between a biological reference and a separate emulator. The candidate system comprises the remaining biological organization, the device, and their coupling. Its interface specifies the signals read, the interventions delivered, and their timing. The retained description must support the operations required by the proposed experiential feature, including responses to changes in interface content or timing. Acting on microscopic variables does not itself violate closure: the resulting retained evolution must be determined to the declared accuracy by the retained state and admitted intervention. A replacement claim additionally requires correspondence with the reference's marked organization. Adding a device can change that organization, so structural inclusion alone does not establish preservation.

Existing prostheses supply partial precedents. Human work used CA3--CA1 ensemble models to guide hippocampal stimulation that facilitated memory performance \citep{HampsonMemoryProsthesis2018}. This establishes task-specific functional effects, not replacement of the full hippocampal organization or preservation of a specified experience. Sensory prostheses provide more direct experiential comparisons: somatosensory microstimulation evokes touch localized to the hand \citep{Flesher2016}, and dynamic stimulation sequences across visual cortex can evoke recognizable forms \citep{Beauchamp2020}. These results constrain an interface's contribution to experience in the coupled system.

Population interfaces illustrate how useful signals can survive changes in recorded units. Aligning low-dimensional neural activity stabilized online cursor control in nonhuman primates despite recording instabilities \citep{Degenhart2020}. This supports a task-relevant correspondence without establishing closure or experiential sufficiency at that grain. An external resource can also participate through existing sensory and motor channels \citep{ClarkChalmers1998}. Whether such coupling constitutes an experiential feature is a further question. \citet{Clark2009} emphasizes constraints on information access, integration, and timing while considering possible extension through sufficiently fast, broad interfaces. These constraints concern particular couplings rather than a universal anatomical boundary.

Participants have first-person access to experience during a prosthetic comparison; other investigators infer it from reports and measurements. Proposed brain--machine integration experiments \citep{Watanabe2022} likewise concern the coupled organization. A report of integrated experience can motivate a structural comparison, but does not by itself establish which relations the device realizes or which features it supports in isolation. Under H1, the preservation claim concerns the independently specified supporting organization of the coupled system, with experiential stability required for approximate correspondence.

\paragraph{Slicing and independently evolving copies.}\label{app:slicing}
When a system is divided, experiential attribution follows
the coherent organizations its parts support. The slicing
thought experiment separates a computational system into
independently functioning copies without substantially
increasing its material substrate
\citep{GomezEmilssonPercy2022Slicing}. The causal organization
nevertheless changes: the copies can respond independently
to different inputs or interventions \citep{Bostrom2006Quantity}.
If the original is an ARS agent and each copy preserves the
required organization in a corresponding state or history,
KT predicts two ARS agents. They initially share experiential
features, but their memories, self-models, and experiences
can diverge as their inputs and dynamics differ. Bacterial
division likewise produces two independently evolving
descendants from one functioning organization.

\section{Shared structure across programs and implementations}\label{app:shared}

Programs can share task responses, a limiting law, or an implemented update while differing internally. Section~\ref{app:information} bounds program families and reconstruction costs; Section~\ref{app:recovery} recovers a generator from declared arithmetic programs; Section~\ref{app:unfolding} compares finite unfolding and implementing architectures.

\subsection{Levels of agreement and description bounds}
\label{app:information}
\label{app:definitions}

Description length bounds the multiplicity and reconstruction costs of programs sharing a task; their operational structures require a separate equivalence \citep{RuffiniWP0004v060}. The bounds follow the companion analysis of equivalent programs \citep{ruffiniNearMinimalEquivalentPrograms2026}. For implementation $N$, task $\mathcal T$, and supplied frame $C$, the \emph{functional core complexity} minimizes the program length needed to reproduce every admitted task response. With a universal prefix machine $U$, whose valid program codes are self-delimiting, define
\begin{equation}
\kappa_{\mathcal T}(N\mid C)=
\min\{|p|:U(p,\langle x,\mathcal T,C\rangle)=F_N^{\mathcal T}(x)
\text{ for all admissible }x\}.
\label{eq:core}
\end{equation}
Here $|p|$ is program length in bits, $F_N^{\mathcal T}$ is $N$'s task behavior, and $x$ ranges over the admissible inputs of task $\mathcal T$. If no such program exists, set $\kappa_{\mathcal T}(N\mid C)=\infty$; finite-description bounds require an effectively computable task behavior.

Unlike the representation--model certificate of Section~\ref{app:pair-cost}, this quantity minimizes over programs for the task behavior rather than charging a specified model and its data. Response equivalence must first be distinguished from internal structure.

\subsubsection{Boundary agreement without internal isomorphism}
\label{app:counter-proof}

The function $n\mapsto n\bmod2$ has a two-state and a four-state realization: complete tick-by-tick output agreement need not identify the internal state structure. Let $Q_4=\{0,1,2,3\}$ and $Q_2=\{0,1\}$, with successor operations $T_4(i)=i+1\bmod4$ and $T_2(j)=j+1\bmod2$. Both start at zero, receive a tick as their only input, and output their current parity (main Figure~\ref{fig:counters}). The parity map $\rho(i)=i\bmod2$ satisfies $\rho\circ T_4=T_2\circ\rho$, giving a closed reduction that retains parity but loses the four-state phase. For parity content, Proposition~\ref{prop:coarsest-content} gives exactly the classes $\{0,2\}$ and $\{1,3\}$: equal parity remains equal after every tick, and unequal parity is distinguished immediately. Taking the four-state phase itself as content gives four singleton classes. The two counters therefore share the same reachable minimal parity quotient by Corollary~\ref{cor:shared-minimal}, although their original reachable structures differ.

\Needspace{10\baselineskip}
\begin{proposition}[Boundary equality without internal isomorphism]
\label{prop:boundary}
Two finite deterministic systems can have identical outputs after every input sequence while their reachable transition structures are not isomorphic.
\end{proposition}
\begin{proof}
After $n$ ticks the counters above have states $n\bmod4$ and $n\bmod2$, and both output $n\bmod2$. All four and both states, respectively, are reachable. An internal isomorphism would require a bijection between reachable sets of different cardinalities.
\end{proof}

\subsubsection{Ordering admissible content-preserving equivalences}
\label{app:equivalence-order}

Exact closure and selected-content retention determine a coarsest coarse-graining; further admissibility restrictions can exclude it. Let $\mathcal X$ be the source state space and let $c:\mathcal X\to\mathcal V$ describe selected state-dependent content, with value space $\mathcal V$. Let $\mathfrak E_C$ be the declared family of physically admissible equivalence relations on $\mathcal X$ in frame $C$; $C$ supplies the descriptive and admissibility resources of Section~\ref{app:pair-cost}. Each member requires a representation satisfying the appropriate support and evolution conditions for the admitted operations; an arbitrary grouping is not automatically admitted. Define
\begin{equation}
\ker c=\{(x,x'):c(x)=c(x')\},\qquad
\mathfrak E_{C,c}=\{R\in\mathfrak E_C:R\subseteq\ker c\}.
\label{eq:admissible-feature-equivalences}
\end{equation}
Here $\ker c$ is the relation pairing states with the same selected content, and $\mathfrak E_{C,c}$ collects admissible relations $R$ that merge only such states. Thus a permitted simplification may discard other distinctions, but cannot merge different selected contents. Coarser equivalences identify more pairs. A \emph{greatest (coarsest)} member contains every other member of $\mathfrak E_{C,c}$ and is unique if it exists. A \emph{maximal} member has no strictly larger member in the family; several incomparable maximal members can exist. When admissibility consists of exact closure under fixed deterministic updates and content retention, $\mathfrak E_{C,c}$ has the greatest member $\sim$ of Proposition~\ref{prop:coarsest-content}. Combining identifications means taking the equivalence relation generated by their union; closure and content equality both survive this operation. Further restrictions on the retained representation or supported operations need not survive this operation, so a greatest member is not assured. A nonempty family on a finite state set always has a maximal member; arbitrary infinite families need not. With content retention alone, $\ker c$ is greatest, but it need not support a reduced evolution law.

\subsubsection{Program-family counts and reconstruction bounds}
\label{app:programfamilies}

Fix a universal conditional prefix machine $U$, finite supplied context $C$, finite output $F$, and nonnegative integer excess $\delta$ above the shortest program length. Conditional complexity $K(a\mid b)$ is the length in bits of the shortest self-delimiting description of $a$ given $b$. We use $|A|$ for the number of elements of a set $A$. An $O(r)$ term is bounded in magnitude by a constant times $r$ under fixed coding conventions; a subscript names additional allowed dependence. Proposition~\ref{prop:nearprograms} bounds the finite-output family's multiplicity by $2^{\delta+O(1)}$ and mutual reconstruction cost by $\delta+O(\log(\delta+2))$, with constants independent of the output's length or complexity.

For a total computable function $f$, fix an optimal prefix-coded evaluator $V(p,x)$ and any common context. Its compiler property requires every fixed effective interpreter for a prefix-free description language to compile into $V$ with constant length overhead, uniformly in input $x$. Write $\mathbb B^*$ for finite binary strings, take inputs and outputs in $\mathbb B^*$, and let $k=K_{\mathrm{fun}}(f)$ be the shortest implementation length. Let $\mathcal P_\delta(f)$ contain every program computing $f$ whose length is at most $k+\delta$. The unrestricted total-function count gives
\begin{equation}
\log_2|\mathcal P_\delta(f)|\leq\delta+O(\log(k+\delta+2)).
\label{eq:wholeprogramcount}
\end{equation}
The logarithm measures how many bits are needed to index the family: at most the allowed excess plus $O(\log(k+\delta+2))$ bits, so the family's size grows at most exponentially with the excess. No proof of equivalence is required for this count. Under a fixed execution convention and signature $\Sigma$ specifying the relations to compare, assign each program its operational structure $\mathcal C_\Sigma(p)$. Write $\cong_\Sigma$ for isomorphism preserving those relations and $[\mathcal C_\Sigma(p)]_{\cong_\Sigma}$ for the resulting isomorphism class. The number of classes represented by this family obeys
\begin{equation}
\bigl|\{[\mathcal C_\Sigma(p)]_{\cong_\Sigma}:p\in\mathcal P_\delta(f)\}\bigr|
\leq|\mathcal P_\delta(f)|.
\label{eq:structurefamily}
\end{equation}
There cannot be more represented structural classes than programs: each program contributes one class, and several may contribute the same class. Minimality bounds this number without determining how many programs belong to any one class. The same bound covers subsets reached through admissible representations of a physical system. Choices of grain and physical realization must be counted separately. Minimality is not a condition of physical admissibility.

A further result concerns exact source reconstruction. Fix one sound computably enumerable equivalence relation $R$, such as equivalence provable in a fixed theory sound for the statements used. If $p\mathrel R q$ and both are within $\delta$ bits of the unrestricted shortest implementation of their common function, then
\begin{equation}
\max\{K(p\mid q),K(q\mid p)\}
\leq\delta+O_R(\log(k+\delta+2)).
\label{eq:wholeprogramdistance}
\end{equation}
Given either source, the other can therefore be specified with at most the excess $\delta$ plus a logarithmic overhead whose constant may depend on $R$. The certified result also covers partial functions when equivalence includes the domain. Proof search can recover the exact other source from a small enumerable family without bounds on proof length or reconstruction time. Here $R$ certifies function equality, whereas $\cong_\Sigma$ compares operational structures. Section~\ref{app:function-proofs} proves the result; Section~\ref{app:verification} records its checked constructions and named AIT premises.

\subsubsection{The common-semantics result and its assumptions}

Recovering one finite object from two descriptions gives a lower bound on their shared algorithmic information, under the coding assumptions below. For finite $x,y,z$, write $\K(x)$ for prefix complexity, $\K(x\mid y)$ for conditional complexity, and $\K(x,y)$ for pair complexity, in bits under fixed encodings. Set $\IK(x:y)=\K(x)+\K(y)-\K(x,y)$ and let $x^*$ be a selected shortest description of $x$. The bound assumes a nonnegative integer coding allowance $s$ and the following inequalities:
\begin{align}
  \IK(z:y)&\leq\IK(x:y)+\K(z\mid x^*)+s, \label{eq:dp}\\
  \K(x)-s&\leq\IK(x:x), \label{eq:self}\\
  \K(x,y)&\leq\K(y,x)+s. \label{eq:sym}
\end{align}
The three premises say, respectively: information shared with $y$ can increase on replacing $x$ by $z$ only by the cost of recovering $z$ from $x$'s shortest description, plus the allowance; an object shares its own description complexity with itself up to the allowance $s$; and coding the ordered pair costs no more than coding its reverse plus the allowance. The formal theorem takes these inequalities as premises. Applying it to prefix complexity requires coding bounds valid for the objects compared.

\begin{proposition}[Common-semantics bound]
\label{prop:common}
For finite $p,q,F$, suppose $\K(F\mid p^*)\leq c_1$ and $\K(F\mid q^*)\leq c_2$ for nonnegative integer budgets $c_1,c_2$. Under Eqs.~\eqref{eq:dp}--\eqref{eq:sym},
\[
  \IK(p:q)\geq\K(F)-c_1-c_2-4s.
\]
\end{proposition}
\begin{proof}
Self-information gives $\K(F)-s\leq\IK(F:F)$. Data processing through $q$ gives $\IK(F:F)\leq\IK(q:F)+c_2+s$. Pair symmetry gives $\IK(q:F)\leq\IK(F:q)+s$. Data processing through $p$ gives $\IK(F:q)\leq\IK(p:q)+c_1+s$. Adding these inequalities proves the bound.
\end{proof}

In words, if both descriptions recover the same complex finite object $F$ cheaply, they must share at least its complexity minus those recovery costs and coding allowances. Here $p$ and $q$ are the two descriptions, and $p^*,q^*$ their selected shortest descriptions, as for $x^*$ above. If also $\K(p),\K(q)\leq\K(F)+\delta$, $\min\{\K(p),\K(q)\}>0$, and $\K(F)\geq c_1+c_2+4s$, its normalized consequence is
\begin{equation}
\frac{\IK(p:q)}{\min\{\K(p),\K(q)\}}
\geq\frac{\K(F)-c_1-c_2-4s}{\K(F)+\delta}.
\label{eq:near-minimal-overlap}
\end{equation}
The left side measures shared information relative to the smaller description complexity. The numerator has a nonnegative lower bound and the positive denominator has the stated upper bound, which proves the inequality. Its right side approaches one when recovery costs, slack, and excess are negligible relative to $\K(F)$. This concerns information in finite descriptions, not execution time or an isomorphism of mechanisms. The normalization is checked by \ktait{normalized\_common\_semantics}.

For the finite-task application, require that $(\mathcal T,C)$ supplies a terminating list of admissible inputs, or their enumeration and cardinality, together with a fixed table encoding. Let $F$ be the implementation's complete output table on that list. Fixed evaluation and lookup interpreters then give
\[
 \kappa_{\mathcal T}(N\mid C)=\K(F\mid\mathcal T,C)+O(1).
\]
The constant is independent of $N$. Mere enumerability of a finite input set does not reveal when its list is complete. A table sampled from an unbounded domain specifies only its restriction to the sample. The shared table can witness represented relations, but its recovery from two descriptions does not supply a relation-preserving map between the implementations.

\subsubsection{The finite-output family}
\label{app:nearminimal}

For finite outputs, total program probability mass bounds multiplicity; an index into the bounded family then gives the reconstruction cost.

\begin{proposition}[Near-minimal finite-output programs]
\label{prop:nearprograms}
Fix a universal conditional prefix machine $U$. For a finite output $F$, finite condition $C$, and integer $\delta\geq0$, let
\[
\mathcal A_\delta(F\mid C)=\{p:U(p,C)=F,\ |p|\leq K(F\mid C)+\delta\}.
\]
There is a machine-dependent constant $c_U$ such that $|\mathcal A_\delta(F\mid C)|\leq2^{\delta+c_U}$. For any $p,q$ in this set,
\[
\max\{K(p\mid q,C),K(q\mid p,C)\}\leq\delta+O(\log(\delta+2)).
\]
The constants are independent of $F,C,\delta,p,q$ under the fixed conventions.
\end{proposition}
\begin{proof}
The conditional coding theorem bounds the halting-program mass by
\[
m_U(F\mid C)=\sum_{U(r,C)=F}2^{-|r|}
\leq 2^{-K(F\mid C)+c_U}.
\]
The condition is supplied to the machine; this is not a joint universal semimeasure divided by its marginal \citep{Vitanyi2013,LiVitanyi2019}. Each member of $\mathcal A_\delta$ contributes at least $2^{-K(F\mid C)-\delta}$, proving the count.

Given $q,C$, run $q$ to obtain $F$. Supply $\delta$ and the deficit $d=|q|-K(F\mid C)$ as self-delimiting integers, costing $O(\log(\delta+2))$ bits since $0\leq d\leq\delta$. They determine the cutoff $L=|q|-d+\delta$. Dovetail all programs of length at most $L$ on $C$, listing those that halt with output $F$ without repetitions. A fixed-width index of $\delta+c_U+O(1)$ bits selects $p$; the decoder stops when that entry appears. Reversing $p,q$ proves the other direction. The deficit is supplied as advice, and the decoder stops at the selected entry; it need not compute the deficit or recognize when the enumeration is complete.
\end{proof}

The family $\mathcal A_\delta(F\mid C)$ consists of programs that produce the same finite output with at most $\delta$ extra bits. The first bound limits how many such programs exist; the second limits the extra description needed to recover either one from the other when $C$ is supplied. In the proof, $m_U(F\mid C)$ is the summed probability weight of all halting programs producing $F$, with a program $r$ assigned weight $2^{-|r|}$.

At $\delta=0$, the same fixed index bound gives $K(p\mid F,K(F))=O(1)$ for any shortest unconditional program $p$ for $F$. Running $p$ and returning its output and length gives $K(F,K(F)\mid p)=O(1)$. Thus a shortest program and the pair consisting of its output and shortest length determine one another with a fixed description overhead. The constants do not depend on the output or the choice of shortest program.

The proposition constrains raw program length, which differs from source-string complexity; it neither finds a minimizer nor bounds reconstruction time. The whole-function extensions, Eqs.~\eqref{eq:wholeprogramcount} and~\eqref{eq:wholeprogramdistance}, are proved next. Their operational interpretation is addressed in Section~\ref{app:economy}.

\subsubsection{Whole-function counting and certified reconstruction}
\label{app:function-proofs}

For whole functions, common finite output prefixes bound multiplicity across an unbounded input domain; source reconstruction uses an enumerable equivalence relation. All logarithms below have base two. A nonnegative integer $a$ has a self-delimiting code of length $g(a)=2\lfloor\log_2(a+1)\rfloor+1$: write $\lfloor\log_2(a+1)\rfloor$ zeros, then the binary expansion of $a+1$. Header integers therefore cost $O(\log(a+2))$ bits.

\noindent\textbf{Unrestricted total-function count.}
Fix $L\geq k$ and let $N$ count source strings of length at most $L$ computing the total function $f$. Set $t=\lfloor\log_2 N\rfloor$. There are $M_L=2^{L+1}-1$ source strings within the cutoff, so $0\leq t\leq L$. Order all inputs effectively as $x_0,x_1,\ldots$. For each source, evaluate its inputs sequentially and concatenate the nonempty self-delimiting encodings $c(y)=1^{|y|}0y$ of completed outputs: $|y|$ one-bits, a zero delimiter, then the output string $y$. Dovetail these processes. Every source for $f$ produces the same infinite stream $\alpha_f=c(f(x_0))c(f(x_1))\cdots$; other streams may stop at an undefined input.

Enumerate a binary tree by admitting a finite word once at least $2^t$ distinct sources have produced it as an output prefix. Every prefix of $\alpha_f$ enters, because at least $2^t$ sources produce it. For any $w$ mutually incompatible admitted words, their contributing source sets are disjoint, so $w2^t\leq M_L<2^{L+1}$. Thus every antichain has fewer than $2^{L+1-t}$ nodes. The following labeling argument is the bounded-tree construction used in decision complexity \citep{ShenUspenskyVereshchagin2017}.

Insert nodes with ancestors first. Label the root; extending a leaf carries its label to its first child, while adding a second child creates a fresh label. Each label emits the path from the root to its current leaf. Labels never move to incompatible branches. At every stage the number ever created equals the number of leaves, so fewer than $2^{L+1-t}$ labels are created in total. Each change of label along an infinite path requires a new label. Hence one label eventually follows the entire path $\alpha_f$ and emits all its bits, including its initial prefix.

A descriptor supplies $L,t$ and the chosen label's index in $L+1-t$ bits. On input $x_n$, its interpreter waits for the first $n+1$ framed outputs and returns the last. The fixed compiler gives
\[
k\leq L+1-t+g(L)+g(t)+c_T,
\]
where $c_T$ is a fixed interpreter/compiler overhead independent of $f,L,t$. The inequality says that choosing one surviving output path gives an implementation of $f$, so its descriptor cannot be shorter than the shortest implementation $k$. Since $\log_2 N<t+1$ and $g(t)\leq g(L)$, this proves $\log_2 N\leq L-k+O(\log(L+2))$ and Eq.~\eqref{eq:wholeprogramcount} at $L=k+\delta$. The construction decides neither totality nor semantic equality. Totality ensures that the chosen stream contains every output; the argument does not give the same claim for arbitrary partial functions.

\noindent\textbf{Certified reconstruction.}
Fix the sound computably enumerable equivalence relation $R$ from Eq.~\eqref{eq:wholeprogramdistance}. For a source $p$ with $|p|\leq L$, let $S_R(p,L)=\{r:|r|\leq L,\ p\mathrel R r\}$, set $N=|S_R(p,L)|\geq1$, and again put $t=\lfloor\log_2N\rfloor$. Enumerate pairs in the full relation $R$, with a fixed finite stage schedule. Simultaneously visit every source of length at most $L$ repeatedly in round-robin order. Maintain permanent marks within this finite set. When visiting $r$, if at least $2^t$ currently unmarked sources in the set have appeared paired with $r$, emit $r$ and mark all those sources. Each event uses at least $2^t$ fresh marks, so fewer than $2^{L+1-t}$ events occur.

Every restricted $R$-class of size at least $2^t$ is reached. For a member $r$, all pairs with that finite class eventually appear. At its next visit, either one of its members was already marked by an emitted representative in the same class, or the event condition emits $r$. Transitivity ensures the first alternative remains within the class. The enumeration must be of the full equivalence relation: a generating chain through sources longer than $L$ must still certify its short endpoints.

One global descriptor supplies $L,t$ and the index of an event reaching $p$'s class, using $L+1-t$ index bits. The interpreter runs the selected representative on the external input. Soundness preserves the function, including the domain when partial. A local descriptor, given $p$, instead supplies $L,t$ and an index of $t+1$ bits in the enumeration of $S_R(p,L)$ without repetitions; it returns the exact selected source $q$. For related $p,q$ within the cutoff, both directions enumerate the same class. If $k$ is the unrestricted shortest implementation length and $d_I(p,q)=\max\{K(p\mid q),K(q\mid p)\}$, fixed compilation gives
\[
\begin{aligned}
k&\leq L+1-t+g(L)+g(t)+c_G,\\
d_I(p,q)&\leq t+1+g(L)+g(t)+c_I.
\end{aligned}
\]
Here $c_G,c_I$ are fixed compilation and decoding overheads, depending on the machines, encodings, and $R$. The first inequality bounds the shortest implementation by a descriptor selecting an equivalence class; the second bounds source reconstruction by an index within that class. A larger class makes its global selection cheaper but its local indexing more expensive. The integer headers fix the payload widths, making both descriptor languages prefix-free. An unused index may wait forever; no termination guarantee is asserted for such a descriptor. Adding the inequalities and using $g(t)\leq g(L)$ gives $d_I(p,q)+k\leq L+4g(L)+c_G+c_I+2$. Setting $L=k+\delta$ proves Eq.~\eqref{eq:wholeprogramdistance}. The supplied value of $t$ need not be computable from $p$.

\subsubsection{Hypotheses of the nonlinear-realization results}
\label{app:realization-hypotheses}

The following uniqueness results obtain coordinate correspondences from reachability, observability, and specified controls; their minimality concerns the realization class.

Jakubczyk's uniqueness statement concerns initialized realizations $(X,f,h,x_0)$ of the same input--output map for all piecewise-constant controls taking values in a common control set \citep{Jakubczyk1980}. Here $X$ is a finite-dimensional $C^k$ Hausdorff manifold without boundary, $k\geq2$, $x_0$ its initial state, $f(\cdot,u)$ complete vector fields for control value $u$ generating $C^k$ flows, and $h$ a $C^k$ output map; $C^k$ specifies $k$ continuous derivatives. Completeness includes both time directions for each fixed input value. Every state must be reachable from $x_0$ by allowed nonnegative-duration controls, and any two states must be distinguishable by a future output under some such control. Under these assumptions, two realizations are related by a $C^k$ diffeomorphism carrying the initial state, controlled dynamics, and readout together. The analytic variant uses weak reachability under signed-time control compositions. These are conditions on the realization class, not consequences of a finite data fit.

Sontag's network result concerns $\dot x=\tanh(Ax+Bu)$, $y=Cx$, with real state, input, and output vectors $x,u,y$, and componentwise $\tanh$ \citep{Sontag1997}. The real matrices $A,B,C$ specify recurrent coupling, input coupling, and output readout, respectively. The two initialized networks have common input and output spaces and are observable. Each row of each input matrix $B$ must be nonzero, and distinct rows must remain distinct after sign reversal. Input--output equivalence is required for all locally bounded measurable inputs and every finite duration. This equivalence then holds exactly when the two sets of matrices and initial states are related by one signed permutation of state coordinates. A signed permutation reorders coordinates and independently reverses their signs. These realization theorems use the stated observability and control assumptions; program-length minimality is a different restriction.

\subsubsection{Description economy and execution structure}
\label{app:economy}

Yanofsky's distinction between programs, algorithms, and functions makes explicit what description-length bounds leave open. Let $\mathcal P$ contain program descriptions and $\mathcal F$ their input--output meanings. An algorithmic equivalence $\sim_{\rm a}$ identifying only programs with the same meaning gives
\begin{equation}
\mathcal P\longrightarrow\mathcal P/{\sim_{\rm a}}\longrightarrow\mathcal F.
\label{eq:quotient}
\end{equation}
The first map groups programs by the chosen algorithmic criterion; the second assigns their common function. Algorithm classes therefore depend on the admitted transformations. The numerical comparison in the main text instead compares a common evolution target and error bound across different finite-precision functions. Yanofsky studies identifications in a primitive-recursive setting \citep{Yanofsky2017}; Blass, Dershowitz, and Gurevich likewise question a context-independent criterion of algorithm identity \citep{Blass2009}.

Preserving selected updates also preserves their finite compositions. The resulting action, together with state, control, content, and admitted access, supplies a further comparison developed in Section~\ref{app:semigroup-core} \citep{RuffiniWP0004v060}. Intermediate stages and dependencies specify algorithmic structure; storage and instruction relations refine it. A companion paper develops this hierarchy within Yanofsky's program-equivalence framework using extracted structures and maps that specify which distinctions are forgotten \citep{RuffiniWP0004v060,Yanofsky2017}. Algebraic decomposition and reversible-program equivalence supply constructive tools in restricted settings \citep{KrohnRhodes1965,Choudhury2022,EgriNagy2025}.

Table~\ref{tab:levels} lists the comparison targets of main Section~\ref{sec:yanofsky}: what agreement at each one requires, what it leaves undetermined, and an illustration. The first four rows are successive levels. The last row is a marking that applies at every level.

\begin{table}[t]
\centering\small
\renewcommand{\arraystretch}{1.12}
\begin{tabularx}{\textwidth}{@{}>{\raggedright\arraybackslash}p{.17\textwidth}YYY@{}}
\toprule
Comparison target & Agreement requires & Leaves undetermined & Illustration \\
\midrule
Function & Corresponding target evolution from initial states under the chosen inputs and clock & Numerical method, intermediate stages, program organization, and mechanisms & Euler and fourth-order Runge--Kutta (RK4) approximate, each to a stated accuracy, evolution under the same ordinary differential equation (ODE) \\
\addlinespace
Algorithmic structure & Selected stages, evaluations, and dependencies & Instruction and storage organization & Euler's single stage; RK4's four stages \\
\addlinespace
Program organization & Selected instruction, encoding, and storage relations & Supporting physical machinery & Vector and component-loop Euler \\
\addlinespace
Implementing mechanisms & Selected storage, causal mediation, timing, and interventions & Substrate relations outside the signature & Shared or dedicated processing of the three-bit update (Figure~\ref{fig:mechanisms}) \\
\midrule
Current state or history & Corresponding selected content or records & Operations governing that content & Same laws, different retained forecasts (main Section~\ref{sec:internal-use}) \\
\bottomrule
\end{tabularx}
\caption{Levels of agreement. Agreement concerns specified relations. For fixed retained states, agreement on additional relations narrows the sharing class; whether an experiential feature is then shared is the subject of H1, the structural-preservation hypothesis. State and history markings apply at every level.}
\label{tab:levels}
\end{table}

Dewdney's spaghetti sort illustrates agreement beyond an input--output function: rod lengths encode numbers, and aligning their bases and removing the longest rods first sorts them \citep{DewdneySpaghetti1984}. With fixed, resolvable length levels and a descending scan, remaining rods encode bucket contents, hand height identifies the current bin, and the removal sequence gives the output prefix. Lowering the hand advances the scan; removing rods at that height appends the corresponding bucket. This fixed correspondence identifies bucket-scan organization shared by physical and digital implementations. Brain--emulator comparisons likewise ask which states, operations, and relations survive implementation changes under the criteria of main Section~\ref{sec:admissibility}.

At the level of task behavior, equal responses give the same minimizing family and value of $\kappa_{\mathcal T}(N\mid C)$; equal minimum lengths can belong to different functions. A minimizing description need not correspond to a localized part of $N$.

The algorithmic-emergence analysis compares a Newtonian predictor, a variant also running an irrelevant Minecraft session, and a cached-answer variant \citep{ruffiniAlgorithmicEmergence2026}. All share predictions; the first two share a solver by construction. For these effectively executable predictors, $\kappa_{\mathcal T}(N\mid C)\leq|N|_C+O(1)$, where $|N|_C$ is the implementation's acquired code cost beyond the supplied frame. Extra code can support activity or acceleration whose experiential significance depends on the assigned structure.

Proposition~\ref{prop:common} concerns descriptions recovering a common finite object, whereas \"Ozkural compares complete physical descriptions \citep{Ozkural2012BrainSimulation}. A short compiler can insert idle steps, distinguished by a timing-sensitive equivalence but identified by a pause-insensitive one.

High mutual information need not yield an equally large object recoverable from both descriptions at small cost \citep{Razenshteyn2012CommonInformation}. Shortest finite-output programs satisfy the stronger reconstruction result in Section~\ref{app:nearminimal}, but their execution relations need separate conditions \citep{Bennett1998,LiVitanyi2019}. Output size also differs from description length: $K(\pi_{1:n}\mid n,C)=O(1)$ because a fixed short program generates the first $n$ digits of $\pi$.

Within restricted realization classes, minimality has stronger consequences. Minimal finite-dimensional, linear time-invariant realizations of one digital filter, including cascade and parallel forms, are related by an invertible state-coordinate change; minimality here counts state variables \citep{LessardUdell2026}. Section~\ref{app:realization-hypotheses} states the nonlinear hypotheses yielding coordinate equivalence \citep{Jakubczyk1980} or, for specified hyperbolic-tangent networks, signed permutations \citep{Sontag1997}. These results require exact input--output agreement for every admitted continuation, beyond a fit to sampled neural measurements or reports.

Operation count and step conventions distinguish other structures. Two multiplication chains can compute $x^{15}$ with the fewest multiplications but different operand-dependency graphs. Brent's specified Borwein and Gauss--Legendre recurrences give matching approximations to $\pi$ when one step of the former is compared with two of the latter, in exact arithmetic \citep{Brent2020}.

A comparison can instead target a shared factor: both counters map onto the two-state alternator but retain different phase distinctions. The factor must preserve the stated inputs, initial states, step granularity, and relevant operations. Processing, memory traffic, wiring, and latency need a separate cost model. A positive lower bound on avoiding a factor would force implementations within that margin to retain it, but requires constraints on instructions, locality, and permitted maps beyond the description-length results.

\subsubsection{Writes and reversible structure constrain emulation}
\label{app:semigroup-core}

Exact tracking constrains the reversible actions available within an update monoid, even when individual updates erase distinctions. The results below separate finite-emulator restrictions from a canonical classification valid without finiteness; formalizations and finite examples are supplied by \citet{RuffiniWP0004v060}.

\paragraph{Monoids and groups.}
\label{app:monoids-groups}
A \emph{monoid} is a group without the requirement of inverses: its elements compose
associatively and include an identity, and those that do have inverses form a group. This
group, the monoid's \emph{group of units}, always contains the identity and may contain
nothing else. A \emph{semigroup} drops the identity as well. The finite compositions of any
maps of a state set to itself, together with the do-nothing map, form a monoid: composition
of maps is associative, and the do-nothing map is the identity. They form a group exactly
when each of them can be undone by another. As every group can be realized by permutations of
a set, every monoid can be realized by maps of a set to itself. An element $e$ with
$e\circ e=e$ is an \emph{idempotent}. A group has a single idempotent, its identity; a monoid
can have many, and each has a group of its own (Proposition~\ref{prop:semigroup-corner}). On
a two-state record the four maps are the identity, the swap, and the two constants. The first
two form a group of order two. The constants are idempotent overwrites with no inverse, since
states that differed before an overwrite agree after it. This is the monoid of
Proposition~\ref{prop:tracking-symmetry-core} for a two-state world whose transformation is
the swap.

\paragraph{Updates and writes.}
Throughout this subsection, $Q$ is a retained state set, $\mathcal U$ is the set of
admitted operation labels, and $T_u:Q\to Q$ is the update with label $u\in \mathcal U$.
Their finite compositions, including the identity map $\mathrm{id}_Q$, form the update
monoid $M_Q$; in $a\circ b$, update $b$ acts first. An update is \emph{reversible} if its inverse belongs to $M_Q$;
the reversible updates form the group of units $\operatorname{Units}(M_Q)$. We use \emph{write} as the operational name for
an idempotent update $e\in M_Q$, meaning $e\circ e=e$: applying it again changes nothing. It retains and fixes
its image $e(Q)$, the set of states attainable immediately after the write. Overwriting a record with a function of unchanged
source variables is a write. A general correction or irreversible update
need not be idempotent, and the identity is the trivial write.

\paragraph{ODEs and computation as state updates.}\label{app:ode-computation}
For an autonomous first-order ODE, let $q(t)$ be the state at time $t$ in a chosen state space $Q$, let $q_0$ be its initial value, and let $f$ be the vector field:
\[
\dot q(t)=f(q(t)),\qquad q(0)=q_0.
\]
The equation specifies the instantaneous rate of state change. Assume that every initial state in $Q$ has a unique solution for all nonnegative times, remaining in $Q$. Define $\Phi_t(q_0)$ as the state reached after duration $t$. For nonnegative durations $s$ and $t$,
\[
\Phi_0=\mathrm{id}_Q,\qquad
\Phi_{t+s}=\Phi_t\circ\Phi_s.
\]
Here $\mathrm{id}_Q$ leaves states unchanged and $\circ$ denotes composition. Evolving for $s$ and then for $t$ agrees with evolving for $s+t$: autonomy and uniqueness ensure that restarting from an intermediate state is consistent. The solution maps therefore form a monoid \citep[Sections~6.1--6.2]{Teschl2012}. Local existence gives only local maps. If solutions exist uniquely in $Q$ for all positive and negative times, admitting both directions gives a group, with $\Phi_t^{-1}=\Phi_{-t}$: backward evolution undoes forward evolution.

For a deterministic program, the corresponding state records memory and execution position; specified inputs determine its next step \citep{Turing1937}. Holding terminal configurations fixed makes the step map total. Finite execution sequences then compose in the same way. For a controlled ODE, an operation specifies an input segment and its duration; explicit time dependence additionally requires the starting time \citep{Mironchenko2024}. The common monoid description does not supply smoothness, continuous dependence, or effective computability. Computing ODE solutions requires effective data and appropriate existence and uniqueness conditions \citep{CollinsGraca2008}.

\paragraph{Finite resolution and closure.}
Rounding after each update can merge distinguishable represented states, making that update noninvertible. A rounded observation of an exact trajectory raises a separate issue: two underlying states recorded identically may produce different later records, so the recorded state need not determine its own future. A deterministic rounded simulation and an exact closed coarse-graining are therefore different constructions. Finite resolution does not force irreversibility: finite-state permutations remain invertible. Moreover, an exact coarse-graining closed under both forward and backward evolution inherits inverse updates. The representation, admitted operations, and clock must therefore be specified when comparing an ODE with a computation.

\begin{proposition}[Finite irreversibility and rank]
\label{prop:semigroup-nonunits}
If $Q$ is finite, an element of $M_Q$ is reversible exactly when it is
bijective. Composing a nonbijective update with any other update, on either
side, gives a nonbijective update. Thus the irreversible elements form a
possibly empty two-sided ideal \citep[Appendix~A.2, p.~599]{RhodesSteinberg2009}. For $a,b\in M_Q$,
\[
 |(a\circ b)(Q)|\leq\min\{|a(Q)|,|b(Q)|\}.
\]
Every update $m:Q\to Q$ factors through the quotient identifying $q$ and
$q'$ when $m(q)=m(q')$, followed by an injection into $Q$.
\end{proposition}
\begin{proof}
If an update has an inverse in $M_Q$, it is bijective. Conversely, a
permutation $m$ of finite $Q$ has finite order: $m^n=\mathrm{id}_Q$ for
some integer $n\geq1$. Its inverse $m^{n-1}$ therefore belongs to $M_Q$.
For any $a,b:Q\to Q$, the image $a(b(Q))$ is contained in $a(Q)$ and
has at most $|b(Q)|$ elements. These observations give both rank bounds.
On finite $Q$, a nonbijective map has image smaller than $Q$, so either
composition with such a map is nonbijective. For the factorization,
let $q\sim_m q'$ mean $m(q)=m(q')$. The map $[q]\mapsto m(q)$ from
$Q/{\sim_m}$ to $Q$ is well defined and injective, and composing it
with the quotient map gives $m$.
\end{proof}

The rank $|m(Q)|$ counts distinct states remaining possible after update $m$. The bound says that a sequence cannot leave more distinct possibilities than either constituent update. Once two finite-system states have merged, composing further updates cannot make the full map reversible. The quotient in the last claim first groups inputs with the same outcome; the injection then assigns their distinct outcomes.

The factorization holds on arbitrary sets; the ideal conclusion requires
finiteness. On the nonnegative integers, the nonbijective maps
$r(n)=n+1$ and $\ell(n)=\max(n-1,0)$ satisfy
$\ell\circ r=\mathrm{id}$. Finite-state irreversibility therefore cannot be
applied to an emulator merely because its observed output has finite
resolution.

\paragraph{Groups at retained states.}
For a write $e$, its \emph{corner}, also called its local monoid, is
$eM_Qe=\{e\circ m\circ e:m\in M_Q\}$, with identity $e$. Denote its group
of units by $G_e$. Its inverse identities are relative to $e$, so these
inverses recover retained states rather than the state preceding the write.

\begin{proposition}[The group at a write]
\label{prop:semigroup-corner}
Every element of $eM_Qe$ maps $e(Q)$ into itself and is determined by its
restriction to $e(Q)$. The group $G_e$ acts faithfully by permutations on
$e(Q)$. Every subset of $M_Q$ that forms a group under inherited composition
lies in $G_e$ for exactly one idempotent $e$, its group identity. In
particular, $G_{\mathrm{id}}=\operatorname{Units}(M_Q)$.
\end{proposition}
\begin{proof}
Every $a\in eM_Qe$ satisfies $e\circ a=a=a\circ e$. The first identity
puts its image in $e(Q)$; the second shows that $a(q)=a(e(q))$, so
its restriction to $e(Q)$ determines it. The identity $e$ restricts
to the identity on $e(Q)$. Thus inverses in $G_e$ restrict to inverse
permutations, and the restriction action is faithful. If a subset
$J\subseteq M_Q$ is a group under composition with identity $f$,
then $f^2=f$ and every $a\in J$ satisfies $f\circ a=a=a\circ f$.
Its group inverse lies in $J$, so $J$ lies in the unit group of
$fM_Qf$. If $J\subseteq G_e$, its idempotent identity $f$ belongs
to the group $G_e$ and must equal $e$. This proves uniqueness.
Taking $e=\mathrm{id}_Q$ gives $G_{\mathrm{id}}=\operatorname{Units}(M_Q)$.
\end{proof}

Thus $G_e$ describes reversible rearrangements of the states left after the write, and faithfulness means that distinct group elements have different effects on those states. The units of the local monoid form the maximal group at $e$ \citep[Appendix~A.3]{RhodesSteinberg2009}; its faithful action on $e(Q)$ is the natural subsystem of \citet{NehanivEtAl2015}. This proposition does not require finite $Q$. A group at a nonidentity write
can be nontrivial even when the only globally reversible update is the
identity. For example, a rotation can erase an auxiliary variable while
remaining reversible on the ring of states that the write retains.

\paragraph{Equivariance transports records.}
Let a group $G$ act on the operation labels by $u\mapsto g\cdot u$ and on
$Q$ by permutations $\sigma_g$. Equivariance of the updates means
\begin{equation}
 \sigma_g\circ T_u\circ\sigma_g^{-1}=T_{g\cdot u}
 \qquad(g\in G,\ u\in \mathcal U).
 \label{eq:semigroup-equivariance}
\end{equation}
Here $g$ is a group transformation and $\sigma_g^{-1}$ its inverse state relabeling. The equation says that relabeling an update's states has the same effect as applying the update for the correspondingly transformed input label. The transformations $\sigma_g$ need not themselves be admitted updates.

\begin{proposition}[Equivariance transports writes and their groups]
\label{prop:semigroup-equivariance}
Under Eq.~\eqref{eq:semigroup-equivariance}, conjugation by $\sigma_g$ is
an automorphism of $M_Q$. It sends a write $e$ to
$e_g=\sigma_g\circ e\circ\sigma_g^{-1}$ and sends $G_e$ isomorphically onto
$G_{e_g}$. If $T_u$ is constant with value $q_u$, then $T_{g\cdot u}$ is
constant with value $\sigma_g(q_u)$.
\end{proposition}
\begin{proof}
Conjugation by $\sigma_g$ preserves identities and composition and
sends each generator $T_u$ to $T_{g\cdot u}$. It therefore maps
$M_Q$ into itself. Conjugation by $\sigma_{g^{-1}}$ gives the inverse,
so this map is an automorphism. It preserves idempotency and sends
$eM_Qe$ onto $e_gM_Qe_g$, carrying the identity $e$ to $e_g$ and
inverses to inverses. It consequently restricts to an isomorphism
$G_e\to G_{e_g}$. If $T_u(q)=q_u$ for every $q$, then
$\sigma_g(T_u(\sigma_g^{-1}(q)))=\sigma_g(q_u)$ for every $q$,
which proves the constant-write statement.
\end{proof}

The proposition says that a symmetry carries a write, its retained states, and their reversible rearrangements together; a constant record of $q_u$ becomes a constant record of $\sigma_g(q_u)$. Equivariance relates the update laws under transformed inputs. Tracking asks
a different question: whether a readout follows the transformation of the
represented world. The latter condition can force a group without specifying
a group action on all hidden states.

\begin{proposition}[Exact finite tracking forces a group]
\label{prop:semigroup-tracking}
In this proposition, $\mathcal W$ denotes a set of world configurations on which a
group $G$ acts. Suppose the admitted labels include every $h\in G$. Let
$D\subseteq Q$ be finite and nonempty, with $T_h(D)\subseteq D$ for every
$h$, and let the readout $\chi:D\to \mathcal W$ be onto. If
\begin{equation}
 \chi(T_h(q))=h\cdot\chi(q)
 \qquad(q\in D,\ h\in G),
 \label{eq:semigroup-tracking}
\end{equation}
then the monoid $M_D$ generated by $T_h|_D$ contains an idempotent $e$ whose
corner group maps onto $G_{\mathcal W}$, the group of permutations of $\mathcal W$ induced by
$G$. Here the corner group is taken in $eM_De$, and acts faithfully on
$e(D)$.
\end{proposition}

In Eq.~\eqref{eq:semigroup-tracking}, updating the internal state and then reading it gives exactly the transformed world configuration. The notation $T_h|_D$ means restriction to the invariant domain $D$. The conclusion says that exact finite tracking requires a reversible subsystem rich enough to reproduce every represented world transformation, even if some hidden-state updates erase information.

The readout induces an onto homomorphism from $M_D$ to $G_{\mathcal W}$; finite group
lifting then gives the stated group \citep[Proposition~3.1.1]{RhodesSteinberg2009}. The induced
group $G_{\mathcal W}$ can be a proper quotient of $G$, and only a nontrivial $G_{\mathcal W}$
forces a nontrivial group. Tracking also permits $e=\mathrm{id}_D$; it
does not require an information-erasing write. The conclusion concerns the
restricted monoid $M_D$. If $Q$ is finite, restriction from the monoid
generated on $Q$ to $D$ permits another group lifting, yielding a group in
$M_Q$. For infinite $Q$, that ambient conclusion is not automatic.

Receiving a new world configuration at every step imposes a different
requirement. Constant writes can record the supplied configuration without
retaining a nontrivial group. Equation~\eqref{eq:semigroup-tracking} instead
requires updating a current record from the transformation alone, for every
state in the domain and every finite input sequence. It does not require
equal numbers of hidden states for different readout values or global
hidden-state equivariance.

\paragraph{Division and admissible comparison.}
For an emulator with state set $Q_{\mathrm E}$, operation labels $b\in\mathcal B$, and updates
$R_b:Q_{\mathrm E}\to Q_{\mathrm E}$, let $M_{\mathrm E}$ be its generated update monoid. The target
$(Q,\{T_u\})$ \emph{divides} this emulator if there are a domain
$D_E\subseteq Q_{\mathrm E}$, an onto map $\rho_E:D_E\to Q$, and a fixed finite
emulator operation sequence $w_u$ for each target label $u$, satisfying
\begin{equation}
 R_{w_u}(D_E)\subseteq D_E,
 \qquad \rho_E\circ R_{w_u}=T_u\circ\rho_E\quad\hbox{on }D_E.
 \label{eq:semigroup-division}
\end{equation}
Here $R_{w_u}$ is the composition obtained by applying the entries of $w_u$
in their listed order. The first condition returns completed emulator operations to the comparison domain; the second says that decoding their result gives the target update of the decoded starting state. The correspondence extends to all finite input
sequences. Only completed target-operation boundaries must return to $D_E$;
intermediate emulator instructions may leave it.

An exact admissible comparison satisfying Eq.~\eqref{eq:interventions}
gives this division when its state correspondence is onto and valid on a
common domain returned to itself by every fixed supported counterpart.
The map $\rho_E$ is the emulator's coarse-graining followed by its
correspondence with the target's retained states. A counterpart may be a
whole supported protocol, counted as one operation. If the emulator labels
denote lower-level instructions, its finite implementation over those
instructions is an additional requirement. Approximate agreement or
agreement only up to a fixed test horizon does not imply this exact
all-sequences comparison.

\begin{proposition}[Finite division preserves group quotients]
\label{prop:semigroup-division}
If $Q_{\mathrm E}$ is finite and $(Q,\{T_u\})$ divides $(Q_{\mathrm E},\{R_b\})$ through
Eq.~\eqref{eq:semigroup-division}, every group contained in $M_Q$ is the
image, under an onto group homomorphism, of a group contained in $M_{\mathrm E}$.
\end{proposition}

In words, every reversible action group in the target must be obtainable from a reversible group in a finite exact emulator by identifying elements that have the same target effect. The emulator's group may contain additional distinctions.

To keep the domain restriction explicit, let $L\subseteq M_{\mathrm E}$ be generated
by the completed maps $R_{w_u}$. Restriction gives an onto homomorphism
$L\to L|_{D_E}$, and the readout gives an onto homomorphism
$L|_{D_E}\to M_Q$. Finite group lifting applies to their composite. The
restricted monoid $L|_{D_E}$ need not itself be a submonoid of $M_{\mathrm E}$.
The lifted group can be larger than its target: a cyclic group of order four
can map onto one of order two. The standard group-lifting theorem applies to the preimage of each target group \citep[Proposition~3.1.1]{RhodesSteinberg2009}; \citet{RuffiniWP0004v060} supplies the formalization used here.

\paragraph{The coarsest coarse-graining fixes a common action.}
\label{app:canonical-action}
For fixed source dynamics, admitted inputs, clock, and selected content $c$,
Proposition~\ref{prop:coarsest-content} gives the coarsest coarse-graining
$\rho_*:\mathcal X\to Q_*$ with exact closure and retention of $c$. Its retained updates generate an
update monoid $M_*$. Every onto exactly closed coarse-graining
$\rho:\mathcal X\to Q$ retaining $c$ factors as $\rho_*=g\circ\rho$,
where $g:Q\to Q_*$ is onto and preserves each update. It therefore induces
an onto homomorphism $M_Q\to M_*$: two input sequences acting identically
on $Q$ must act identically on $Q_*$. This is the generated-action result
of \citet{RuffiniWP0004v060}. We call this action on $Q_*$, with its input
labels and retained content, the \emph{canonical action} of the coarsest
coarse-graining; it is unique up to relabeling. If $Q$ is finite, every
group in $M_*$ is the image of a group in $M_Q$. Proposition~\ref{prop:semigroup-division}
extends this requirement to every finite exact emulator of that description.

For a pure tracker on $D$, take only the group labels $h\in G$ as inputs and the
onto readout $\chi:D\to \mathcal W$ as content. Equation~\eqref{eq:semigroup-tracking}
implies that equal readouts remain equal after every input sequence; the
empty sequence gives the converse. Thus the coarsest coarse-graining identifies
exactly the states with equal readout: $Q_*$ is isomorphic to the represented
configuration set $\mathcal W$, and $M_*$ to its permutation group $G_{\mathcal W}$. This
identification requires tracking throughout the declared invariant domain,
but not finiteness. In a finite finer description, a local group need only
map onto $G_{\mathcal W}$; it can be larger. The canonical action therefore isolates
structure required by the selected content and operations, while a finer
description can retain additional organization.

\paragraph{The symmetry core is the reversible part of the canonical action.}
\label{app:symmetry-core-definition}
For declared content $c$, define the \emph{symmetry core} as the group
$M_*^\times$ of updates whose inverses also belong to the generated update
monoid $M_*$. The following proposition identifies this group and the remaining
updates when observations overwrite the tracked content.

\begin{proposition}[Canonical tracking with observation writes]
\label{prop:tracking-symmetry-core}
Let a group $G$ act on a set $\mathcal W$ with at least two elements,
and let $\chi:D\to\mathcal W$ be onto. The admitted updates are precisely
maps $T_g:D\to D$ for every $g\in G$ and $O_w:D\to D$ for every
$w\in\mathcal W$, satisfying
\[
\chi(T_gq)=g\cdot\chi(q),\qquad \chi(O_wq)=w
\quad(q\in D).
\]
Thus $D$ is invariant under every admitted update.
Let $Q_*$ be the state space of the coarsest coarse-graining retaining
$\chi$ with exact closure, and let $G_{\mathcal W}$ be the permutation
group induced by the action of $G$. Then $[q]\mapsto\chi(q)$ identifies
$Q_*$ with $\mathcal W$. Under this identification, the generated update
monoid is
\[
M_*=G_{\mathcal W}\cup\{\operatorname{const}_w:w\in\mathcal W\},
\qquad \operatorname{const}_w(v)=w.
\]
Its units are exactly $G_{\mathcal W}$, and its idempotents are exactly
the identity and the constant maps. No finiteness assumption is required.
\end{proposition}

\begin{proof}
Equal readouts remain equal after each admitted update and hence after every
input sequence. Conversely, the empty sequence distinguishes different
readouts. The coarsest coarse-graining therefore identifies exactly states
with equal readout; surjectivity of $\chi$ gives $Q_*\cong\mathcal W$.
The displayed union is closed under composition: permutations compose
within $G_{\mathcal W}$, and composition involving a constant map remains
constant. All listed maps are admitted updates, so they exhaust the generated
action. Since $|\mathcal W|>1$, constants are not invertible; the units are
exactly $G_{\mathcal W}$. Constants are idempotent, and an idempotent
permutation is the identity.
\end{proof}

Here $O_w$ records the supplied configuration $w$, $[q]$ is the class of internal states sharing the readout of $q$, and $v$ in $\operatorname{const}_w(v)$ ranges over $\mathcal W$. The two update rules either transform the existing record or replace it with an observation. The proposition says that every sequence of these operations reduces to one of two effects on the retained content: a world transformation or a complete overwrite. Only the transformations are reversible when at least two record values are possible.

The states in $D$ may include all modeling, valuation, and planning variables; the quotient identifies states with the same tracked configuration $\chi(q)$, so it isolates the Modeling Engine's world-tracking role without assuming an autonomous Modeling Engine. Retaining additional content under the same admitted updates may distinguish further states, whereas admitting different operations, including policy-dependent updates, requires checking closure and the generated action again.

The proof and Lean formalization are shared with \citet{RuffiniWP0004v060}; Section~\ref{app:verification} gives the declarations. No computability assumption is made: ODE evolution and state-setting maps also qualify, while digital approximation is H2's separate question. World transformations are symmetries when they preserve the model's defining constraints. Unlike Krohn--Rhodes decomposition of finite systems, the proposition classifies this tracking action directly and asserts no cascade decomposition for arbitrary infinite systems.

\paragraph{Observation writes are logical erasures at the retained grain.}
\label{app:tracking-erasure}
For a fixed observation $w$, the map $\operatorname{const}_w$ merges every
previous record value. The overwritten value cannot be recovered from the
new record alone. This is the loss of recoverability addressed by the
reconstruction accounts in the Good Algorithmic Regulator Theorem (GART) and \emph{Pattern, Persist!}
\citep{ruffiniGoodRegulator2026,ruffiniPatternPersistWP0216_2026}.
Under a complete reversible realization, distinctions lost from this
register remain in complementary degrees of freedom or correlations.
The underlying observation update $O_w$ may therefore retain the old value even
though its readout is constant. The proposition classifies the retained
action; it does not require the full physical dynamics to erase distinctions.
Landauer's principle concerns the thermodynamic cost of implementing reset
under specified physical and statistical conditions \citep{Landauer1961}. The algebraic
classification supplies neither a heat value nor an erased-bit count.

\paragraph{Different systems can share the same canonical description.}
\label{app:shared-canonical-systems}
A \emph{canonical description} comprises the states, labeled updates, and
content retained by a coarsest coarse-graining. Construct it separately
for the world, agent, and emulator.
If their marked states give equal selected content after every admitted
input sequence, their reachable canonical descriptions are isomorphic
(Corollary~\ref{cor:shared-minimal}). The comparison uses fixed counterparts
of inputs and supported interventions on invariant domains; the isomorphism
carries updates, content, and marking. Their full organizations need not
map onto one another. A two-state world, a four-state agent reporting
parity, and a two-state emulator share the same canonical two-state action,
although only the agent retains four-state phase. More generally, exact
prediction identifies the predictor's reachable canonical description with the
reachable world reduced at the predicted content \citep{RuffiniWP0004v060}.
For deterministic transition systems, related history-to-world quotient isomorphisms were established under strong connectedness by \citet{Weinstein2024InternalModel}; the comparison here uses reachable parts.
Richer content or additional inputs or interventions can refine the canonical
description; agreement must then be established for those added tests too.

\begin{figure}[htbp]
\centering
\includegraphics[width=\textwidth]{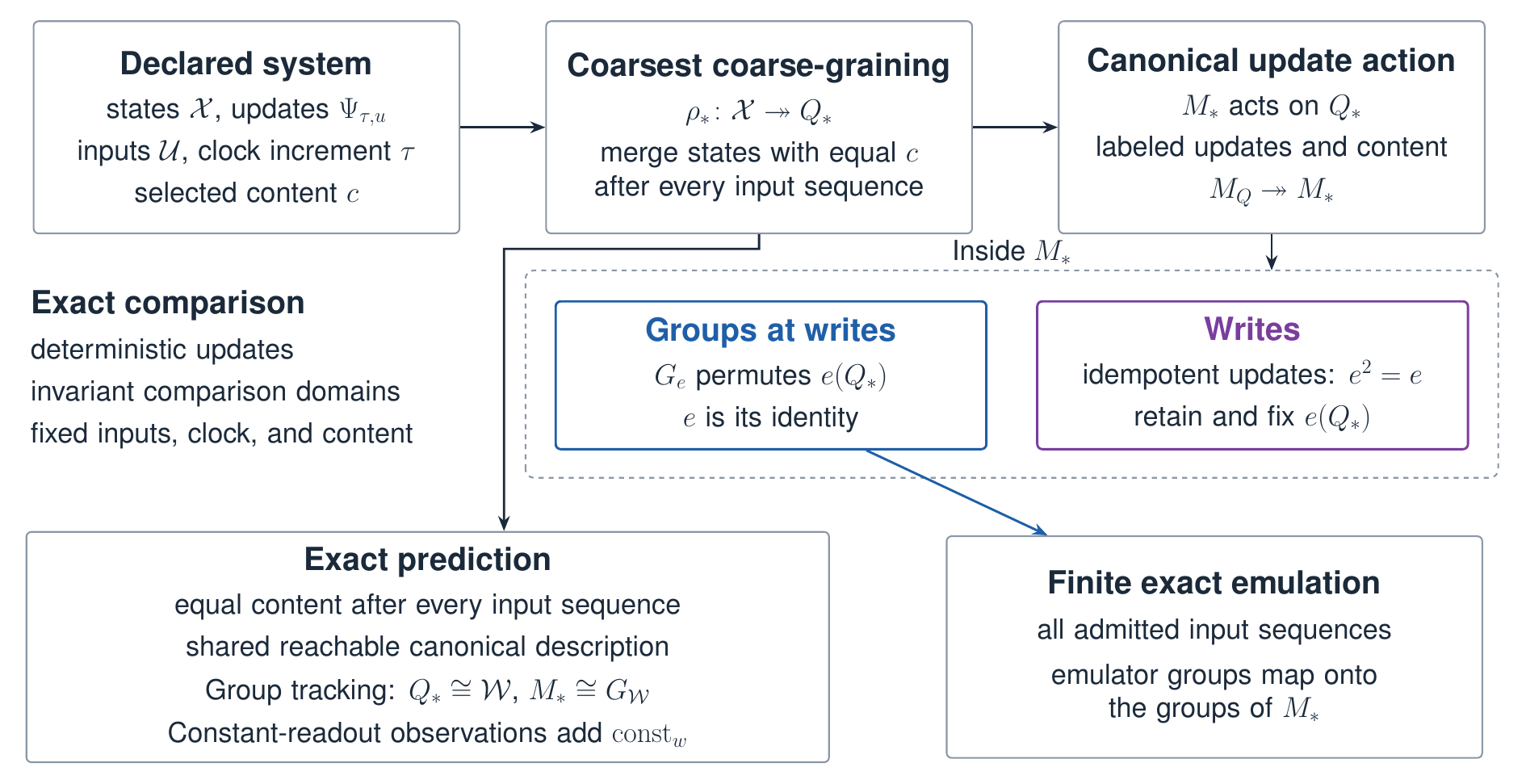}
\caption{From declared content to a shared update action. The upper row
constructs the coarsest coarse-graining with exact closure retaining content $c$,
its retained state set $Q_*$, and its generated update monoid $M_*$
\citep{Moore1956SequentialMachines,Nerode1958,hartmanisStearns1966,Weinstein2022Enactivist}.
Every onto closed content-preserving description $Q$ induces an onto map
$M_Q\to M_*$. The unboxed ``Exact comparison'' lists the fixed conditions.
The arrow into the dashed frame locates writes and groups inside $M_*$:
purple denotes idempotent writes $e$, which fix their images, and blue
denotes their groups $G_e$, which permute $e(Q_*)$. The identity is a write.
The lower-left ``Exact prediction'' box applies the construction separately
to systems with equal content after every admitted input sequence from
corresponding initial states: their reachable canonical descriptions are
isomorphic (Corollary~\ref{cor:shared-minimal}; \citealp{Weinstein2024InternalModel}).
Its group-tracking case takes precisely the labels $h\in G$ as inputs and an onto readout
$\chi:D\to\mathcal W$ with $\chi(T_hq)=h\cdot\chi(q)$ on an invariant
domain $D$. Then $Q_*\cong\mathcal W$ and $M_*\cong G_{\mathcal W}$,
the induced permutation group. If the only added inputs are observations
$O_w$ with $\chi(O_wq)=w$ for every $q\in D$ and $w\in\mathcal W$,
the canonical action also contains all constant maps $\operatorname{const}_w$.
These are its nonidentity writes when $|\mathcal W|>1$; its reversible
updates form the symmetry core $M_*^\times=G_{\mathcal W}$
(Proposition~\ref{prop:tracking-symmetry-core}).
The lower-right box and blue arrow state the finite-emulation consequence:
exact division over all admitted input sequences guarantees emulator groups
mapping onto the groups of $M_*$, possibly larger than their images
(Proposition~\ref{prop:semigroup-division}; \citealp{RhodesSteinberg2009}).}
\label{fig:semigroup-core}
\end{figure}

Figure~\ref{fig:semigroup-core} connects this canonical action to writes,
tracking, and the finite-emulation requirement.

\paragraph{Persistent patterns and form.} This algebra offers a temporal connection to \textit{Pattern, Persist!}: a pattern persists when a compact description of its organization remains reusable across changing observations \citep{ruffiniPatternPersistWP0216_2026}. A flame illustrates persistence through material turnover: continuing combustion and transport sustain a recognizable organization. When the retained state determines each admitted update, the supported updates and their finite compositions, including the identity, form a monoid. Updates that can be undone by another supported sequence form its group of units; when they preserve the model’s defining relations, they constitute a symmetry core. This suggests an algebraic analog of Aristotelian form: the persisting organization represented by its states, relations, and transformation action. The group describes its reversible variation, while irreversible renewal and repair may help sustain it. Persistence alone need not yield a nontrivial group, and reproducing an organization does not establish continuation of the same individual process.

\paragraph{Consequences for finite emulators and reports.}
A monoid is \emph{group-free}, or \emph{aperiodic}, when all its contained groups are trivial.
Proposition~\ref{prop:semigroup-division} excludes exact finite-state
emulation of a nontrivial cyclic counter or group tracker by a group-free
update monoid. The Krohn--Rhodes theorem gives the complementary
decomposition of finite transformation systems into cascades of group and
reset components \citep{KrohnRhodes1965}.
At the level of a system's update monoid $M$, this has the schematic form
\[
M \prec A_0 \wr G_1 \wr A_1 \wr \cdots \wr G_k \wr A_k .
\]
The $G_i$ are groups, supplying reversible operations. The $A_i$ are
aperiodic monoids---containing no nontrivial subgroups---which can
themselves be emulated by cascades of reset components. The wreath
product $\wr$ describes hierarchical coupling: one component can
control the updates of another. The relation $M\prec S$ means that
$M$ is a homomorphic image of a subsemigroup of $S$.
The $G_i$ can be chosen simple, each dividing $M$. They can all be cyclic exactly when every subgroup of $M$ is solvable; a nonsolvable subgroup requires at least one nonabelian simple $G_i$ \citep{Esik1999Cascade}.
A cascade of aperiodic
components remains aperiodic \citep[Corollary~4.1.47]{RhodesSteinberg2009}.
Each component applies an admitted update to its own state; the external
input and earlier components select that update. This condition concerns the complete update
monoid: feedback that reads a bit, sets it if zero, and resets it if one
realizes a toggle, although each primitive write erases the previous bit.
The obstruction therefore cannot be inferred from a list of hardware
memory elements. Krohn--Rhodes complexity counts the least number of group
layers, allowing aperiodic layers between them; a divisor's complexity
cannot exceed its source's \citep[Section~4.3]{RhodesSteinberg2009}. This is not a measure
of description length.

A report that overwrites a record while preserving its source variables is
a write. Its content-sensitive use is a further operation, whose
composition with writes can change the available groups. In the companion
paper's record-and-receiver example, admitting use gives 16 updates, eight
globally reversible, and groups of order two at nonidentity writes.
Bypassing use leaves four updates, two globally reversible, and trivial
groups at the nonidentity writes \citep{RuffiniWP0004v060}. The thermostat
of Section~\ref{app:thermostat} provides a related control on record use,
but its accumulating report update is not an idempotent write. These
examples compare specified operations; their experiential interpretation
requires the feature assignment and preservation conditions of H1.

\paragraph{World symmetries and the limits of the finite result.}
The tracking condition continues the symmetry-and-compression program of
\emph{Structured Dynamics} and \emph{Compositional Symmetry}
\citep{ruffiniStructuredDynamicsAlgorithmic2023,ruffiniStructuredDynamicsEntropy2025,ruffiniCompositionalSymmetry2025}.
For generative models defined by Lie groups, \emph{Structured Dynamics}
argues that tracking sensory configurations requires agent dynamics to
mirror the transformations generating those configurations. That smooth
tracking argument appeared in the December 13, 2023 bioRxiv preprint and
the January 2025 journal article. The history-to-world quotient result of
\citet{Weinstein2024InternalModel}, posted in June 2024, concerns deterministic
transition systems. These are distinct settings for relating world structure
to a tracking system. Equation~\eqref{eq:semigroup-tracking}
specifies an exact readout requirement, from which a group follows for
finite tracking states. This group can differ from the canonical symmetry
core: its action need only reproduce that core after the retained readout.
The same intertwining condition defines equivariant representations of groups \citep{HigginsEtAl2018} and monoids \citep{DeanAlonsoMondragon2025}, with representation maps running from world to agent.
Hidden-state equivariance, attraction to a tracking
set, and bounds on readout error are separate conditions. A contracting
smooth update can remain injective at every finite time; an idempotent
limiting map requires further assumptions. The smooth examples motivate
the finite construction without supplying instances of its theorem.

Finite state space and arbitrary sequence length matter. An unbounded
counter $n\mapsto n+1$ on the nonnegative integers, read modulo four, tracks
a four-state cycle although its additive update monoid has no nontrivial
group. Conversely, finite unfolding can reproduce a specified finite
horizon (Proposition~\ref{prop:unfolding}); the exact group obstruction
concerns preservation over all admitted finite sequences. Proposition~\ref{prop:tracking-margin} below extends the group obstruction to uniformly accurate emulation of separated target states. A proposed hierarchy of predictive
records likewise does not automatically give a holonomy cascade with
matching group layers. For an experiential feature assigned to tracked organization,
the finite theorem constrains exact emulators of that organization;
it does not establish that the feature requires the assignment.

In the proposition below, a reading is a value of the selected content. If two histories end in the same emulator state, a common continuation produces a single emulator reading. That reading cannot be within $\delta$ of two target readings more than $2\delta$ apart, where $\delta$ is the allowed emulation error.

\begin{proposition}[Uniformly accurate readings determine an exact transition quotient]
\label{prop:tracking-margin}
Fix corresponding initial states of a deterministic target and emulator, the same admitted inputs, and a common metric for their readings. Suppose the readings differ by at most $\delta\ge0$ after every finite input sequence, including the empty one. For each pair of distinct states in the target's reachable minimal quotient (Proposition~\ref{prop:coarsest-content}), suppose some common continuation makes their readings differ by more than $2\delta$. Then the reachable emulator states map onto this target quotient by a unique map preserving the initial state and commuting with each update. The emulator's update monoid maps onto the target quotient's update monoid. If the emulator has finitely many states, then for each group in the target quotient's monoid, some group in the emulator's update monoid maps onto it by a group homomorphism.
\end{proposition}
\begin{proof}
Assign to each reachable emulator state the target class reached by the same input history. If two histories end in that emulator state, every common continuation gives the same emulator reading. The two target readings must then lie within $2\delta$ of one another for every continuation. By the separation hypothesis the histories reach the same target class, so the assignment is well defined. Appending an input shows that it commutes with each update. Every target class arises from a history, and that history fixes the image of the corresponding emulator state for any map preserving updates and the initial state.

If two words act identically on the reachable emulator states, they also act identically on every target class, since the state map is onto. Equality of emulator actions on the whole state space implies equality on its reachable states. Sending the action of each word to its target action therefore defines the claimed onto monoid homomorphism. Proposition~\ref{prop:semigroup-division} gives the finite group statement.
\end{proof}

Two systems can share the transitions of an idealized target. If each deterministic system satisfies the hypotheses of Proposition~\ref{prop:tracking-margin} for that target, each has its own map onto the target quotient, its decoding. After the same input sequence the decoded states agree, and the triangle inequality bounds the distance between the two systems' readings by $2\delta$. Setting $\delta=0$ makes the readings equal. At $\delta=0$ the definition of the minimal quotient supplies the separation condition, since each pair of distinct classes has a distinguishing continuation. This recovers the exact comparison in Corollary~\ref{cor:shared-minimal}.

The quotient recovers the target transitions exactly. The emulator's own readings may still differ by $\delta$. For the four-heading tracker of main Figure~\ref{fig:tracking-monoid}, neighboring headings are $90^\circ$ apart, so a uniform angular error below $45^\circ$ suffices. Decoding to the nearest heading recovers all four rotations and all four overwrites.

To recover the four rotations alone, an error strictly below $90^\circ$ under repeated turns suffices. Suppose the world turns a quarter turn at a time and the emulator's heading is always off by less than $90^\circ$. A finite emulator must sooner or later return to a state it has been in, say $p$ turns after an earlier visit, and it is then in that state again $2p$ turns after that visit. Unless $p$ is a multiple of four, at one of these two moments the world faces the direction opposite to the one it faced at that visit, while the emulator shows the same heading as it did then. No heading lies less than $90^\circ$ from both of two opposite directions. So $p$ is a multiple of four, and the emulator's state determines the number of turns modulo four, even if its cycle lasts eight or twelve turns. Each turn adds one to this number modulo four. The update monoid of such a finite emulator therefore contains a group that maps onto the four rotations. At exactly $90^\circ$ this fails, because an emulator that only remembers whether the number of turns is odd or even is never off by more than that. With turns and observations both admitted, an error below $45^\circ$ after every sequence guarantees recovery of all eight updates.

The strict separation matters. A target alternating between readings $0$ and $2\delta$, with $\delta>0$, can be tracked to error $\delta$ by one state reading $\delta$.

A finite horizon can still force a minimum memory size. Suppose $N$ histories of length $t$ are pairwise distinguishable by more than $2\delta$ using continuations of at most $H-t$ inputs. An emulator accurate to $\delta$ through tick $H$ needs at least $N$ states at tick $t$. Merging any two would give the same emulator reading on their distinguishing continuation. This bounds memory even where finite unfolding can reproduce the target without its group action.

For a continuous example, let one input turn a circle-valued heading by an irrational fraction of a revolution. Repeating that input eventually brings any finite deterministic emulator into a cycle of some length $p$. At a fixed phase of the cycle its reading is constant, while the true headings sampled every $p$ ticks are dense on the circle. Their angular distance from that reading has supremum $\pi$. A finite emulator therefore cannot maintain any uniform angular error below $\pi$ over arbitrarily long runs of this input.

Proposition~\ref{prop:tracking-margin} allows the emulator's readings to drift within the stated error $\delta$ after every finite input sequence. By contrast, comparing systems that agree only in distribution requires a criterion for their laws conditional on retained histories, which this proposition does not supply. For an experiential feature, H1 also requires that the systems compared realize its constitutive organization in corresponding states or histories. The recovered transitions supply one part of that comparison.

\subsection{Recovery of a dynamical law from arithmetic programs}\label{app:recovery}

\begin{figure}[htbp]
\centering
\resizebox{0.72\textwidth}{!}{\begin{tikzpicture}[
  font=\sffamily\fontsize{9.5}{11.5}\selectfont,
  levelbox/.style={draw=ink!30,fill=ink!3,rounded corners=2pt,line width=.55pt,
    align=center,inner sep=6pt},
  levelarrow/.style={-{Stealth[length=1.8mm,width=1.25mm]},draw=ink!65,line width=.7pt},
  targetarrow/.style={-{Stealth[length=1.8mm,width=1.25mm]},draw=bcomblue,line width=.85pt}
]
\node[levelbox,draw=bcomblue,fill=bcomblue!5,text width=12.0cm,minimum height=14mm] (target) at (7.3,2.8)
  {\textbf{Shared dynamical target}\\[4pt]
   $(q_0,u_{[0,t]},t)\longmapsto(q(t),o(t))$\\[4pt]
   $\dot q=f(q,u)$};
\node[levelbox,text width=5.6cm,minimum height=15mm] (euler) at (3.6,.25)
  {\textbf{Euler}\\[4pt]One slope evaluation\\[4pt]$q'=q+hk_1$};
\node[levelbox,text width=5.6cm,minimum height=15mm] (rk) at (11.0,.25)
  {\textbf{RK4}\\[4pt]Four coupled slope evaluations\\[4pt]
   $q'=q+\tfrac{h}{6}(k_1+2k_2+2k_3+k_4)$};
\node[levelbox,text width=5.6cm,minimum height=10mm] (pe) at (3.6,-1.75)
  {Euler program variants\\[4pt]$P_{\rm E}^{(1)},\ P_{\rm E}^{(2)},\ldots$};
\node[levelbox,text width=5.6cm,minimum height=10mm] (pr) at (11.0,-1.75)
  {RK4 program variants\\[4pt]$P_{\rm RK}^{(1)},\ P_{\rm RK}^{(2)},\ldots$};
\draw[levelarrow] (pe.north)--(euler.south);
\draw[levelarrow] (pr.north)--(rk.south);
\draw[targetarrow] (euler.north)--(euler.north |- target.south);
\draw[targetarrow] (rk.north)--(rk.north |- target.south);
\node[font=\sffamily\fontsize{9}{11}\selectfont,text=ink!80,inner sep=1pt] (tolerance)
  at (7.3,1.58) {Recover the shared vector field};
\end{tikzpicture}}
\caption{Shared dynamical evolution and method-specific structure. The target maps initial state $q_0$, input history $u_{[0,t]}$, and modeled time $t$ to retained state $q(t)$ and declared output $o(t)$; $f$ is the ODE vector field. The diagram includes driven targets; the extractor formalized here recovers autonomous fields $f_P(q)$. Blue arrows recover the common vector field from each method's one-step map in the zero-step limit. Iteration approximates the corresponding evolution within a specified accuracy and domain. The methods retain different stage relations: $h$ is the step and $k_i$ are slope evaluations at the prescribed stage states and inputs. Gray arrows associate program variants with their chosen Euler or RK4 stage structure; superscripts distinguish program descriptions. H1 allows common experiential aspects associated with shared relations and further aspects associated with the additional structure.}
\label{fig:shared-evolution}
\end{figure}
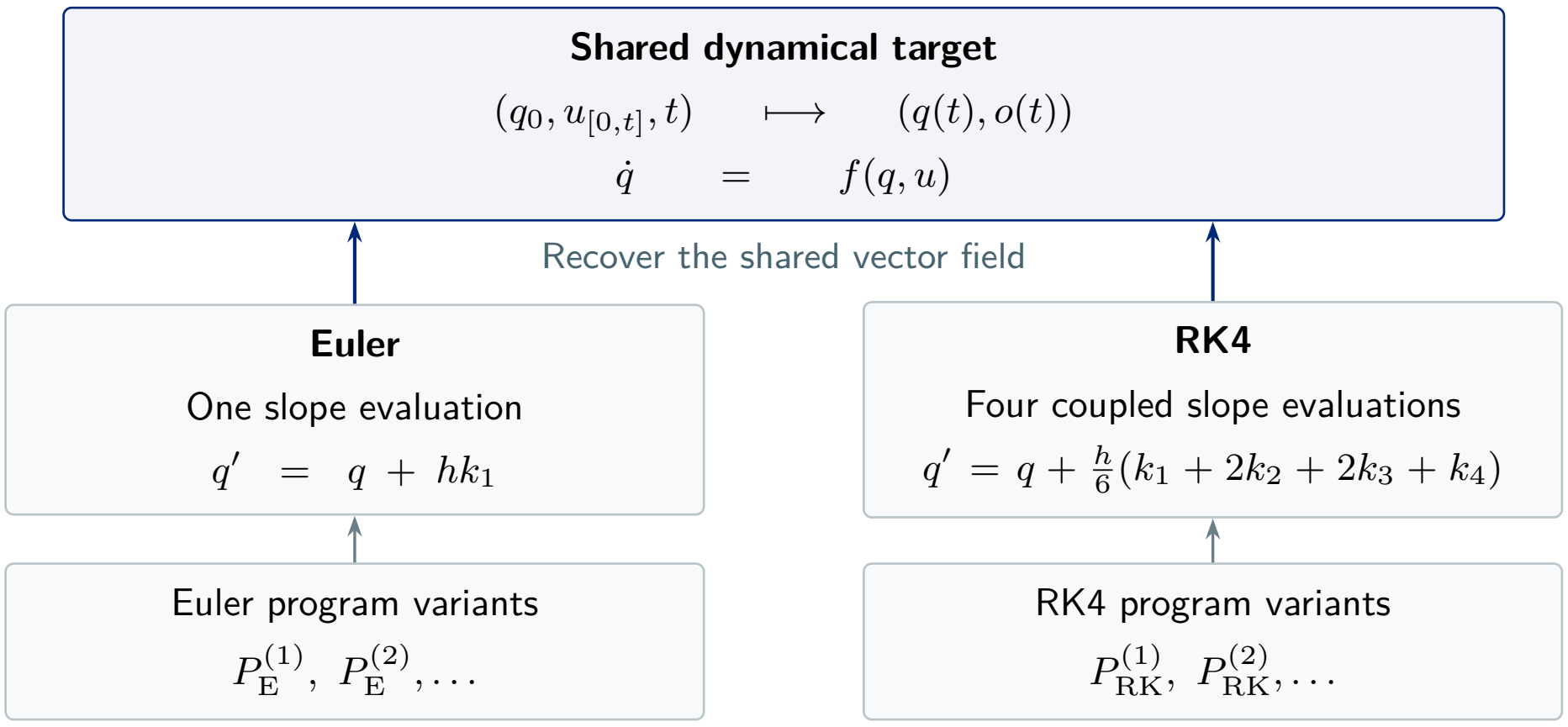

The declared arithmetic class permits recovery of a limiting differential law from numerical implementations. The extractor checks zero-step identity and independence of the step derivative from unretained inputs. Figure~\ref{fig:shared-evolution} distinguishes this shared law from the algorithms and programs realizing it.

\subsubsection{A declared interface makes recovery well posed}

Recovery first requires a declaration of what the program updates and which argument denotes elapsed time. Let $q\in\R^d$ be the retained state, $h\in\R$ the simulated time increment, and $a\in\R^m$ any auxiliary inputs, with $d$ and $m$ their respective dimensions. A program $P$ returns a new retained state
\begin{equation}
  F_P(h,q,a)\in\R^d.
\end{equation}
Thus $F_P$ is the state returned by program $P$ after one declared time step, given the starting state and auxiliary inputs. The extractor is supplied with the input and output slots specifying $q$, the role and units of $h$, and the boundary of one completed update. It is not told the vector field, solver name, or stage structure.

Our program class consists of finite, straight-line expressions over rational constants and the components of $(h,q,a)$, using addition, subtraction, multiplication, and division by nonzero rational constants. Their mathematical semantics are polynomial maps. Bounded loops may be unrolled into this class; arbitrary branches, memory operations, and unbounded loops are outside the implemented extractor.

For compiled floating-point instructions, accepted arithmetic operations are interpreted over the reals, and encoded finite constants are interpreted as exact rationals. This \emph{real-arithmetic interpretation} differs from execution with IEEE rounding; Section~\ref{app:precision} states the condition relating them.

Every such program has the exact decomposition
\begin{equation}\label{eq:decomposition}
 F_P(h,q,a)=A_P(q,a)+h B_P(q,a)+h^2 R_P(h,q,a),
\end{equation}
where $A_P$, $B_P$, and $R_P$ are polynomial maps: $A_P$ and $B_P$ are the zero-step value and the coefficient of the term linear in $h$, and $h^2R_P$ contains all terms of second and higher order. The decomposition separates what the program does at zero elapsed time, its leading response to a small step, and higher-order corrections. The first two coefficients are obtained by propagating truncated polynomials through the program. We call $(A_P,B_P)$ its first jet in the step parameter.

An ODE interpretation requires $A_P(q,a)=q$. A closed limiting law additionally requires $B_P(q,a)$ to be independent of $a$. These are separate checks. When both hold, write $B_P(q,a)=f_P(q)$ and define the recovered dynamical core in this declared coordinate system as
\begin{equation}\label{eq:generator-core}
 \mathcal D_P=(\R^d,f_P),\qquad \dot q=f_P(q).
\end{equation}
The pair $\mathcal D_P$ specifies the retained state space and its vector field; $\dot q$ is change per unit modeled time. The equation says that the leading update rate depends only on retained state. Restricted operating domains, permitted interventions, and additional relations must accompany this object when they are part of the intended structural comparison.

\subsubsection{The extraction is finite and the generator is unique}

Only the constant and linear coefficients in $h$ are needed for the recovery checks. We therefore represent each intermediate expression by a pair $(v_0,v_1)$ of polynomials in $(q,a)$, meaning $v_0+h v_1$ with terms of order $h^2$ discarded. The entries give its value and step derivative at zero. Rational constants $c$, state coordinates $q_j$ ($j=1,\ldots,d$), and the step parameter are initialized as $(c,0)$, $(q_j,0)$, and $(0,1)$; auxiliary coordinates are initialized like state coordinates. Addition and negation act componentwise. Multiplication follows by expanding
\[
 (v_0+h v_1)(w_0+h w_1)
 =v_0w_0+h(v_1w_0+v_0w_1)+h^2v_1w_1.
\]
The last term cannot change the value or derivative at $h=0$. Retaining the first two coefficients gives
\begin{equation}\label{eq:jetproduct}
 (v_0,v_1)(w_0,w_1)
   =(v_0w_0,\ v_1w_0+v_0w_1).
\end{equation}
The first component multiplies the zero-step values; the second is the product rule, adding each factor's derivative multiplied by the other factor's value. These coefficient pairs are the first jets, or dual numbers, of forward automatic differentiation \citep{BaydinAD2018}. One traversal of the finite arithmetic graph produces $A_P$ and $B_P$; its cost depends on the size of the intermediate polynomial expressions.

\begin{proposition}[Recovery in the declared arithmetic semantics]\label{prop:recovery}
The first-jet construction returns the value and step derivative of every expression in the stated grammar at $h=0$. Consequently, if $A_P(q,a)=q$ and $B_P(q,a)=f_P(q)$, then
\begin{equation}\label{eq:recovery}
 \lim_{h\to0}\frac{F_P(h,q,a)-q}{h}=f_P(q).
\end{equation}
The vector field satisfying this equality is unique for the specified state coordinates and clock.
\end{proposition}

\begin{proof}
The initial pairs give the value and derivative of constants, state coordinates, and $h$ at zero. Addition and negation preserve that interpretation, and division by a nonzero rational constant is multiplication by its reciprocal. Equation~\eqref{eq:jetproduct} is the product rule, so structural induction establishes the interpretation for every expression. Equivalently, polynomial expansion gives~\eqref{eq:decomposition}. Under the two checks, its difference quotient is $f_P(q)+hR_P(h,q,a)$, which tends to $f_P(q)$. A limit has a unique value.
\end{proof}

The limit divides the state increment by elapsed time: shrinking the step recovers one unique instantaneous rate in the declared coordinates. On accepted programs in a fixed chart, define $P\equiv_1 Q$ when $f_P=f_Q$, meaning that programs $P$ and $Q$ share this rate law. This is an equivalence relation. Exact rational polynomial normal forms provide an effective equality test in this restricted class. They supply a canonical expression for the vector field in the chosen coordinates, not a canonical program or algorithm. Infinitely many programs belong to one class: adding $h^2R(h,q,a)$ for a polynomial remainder $R$ leaves the extracted generator unchanged whenever the zero-step and closure checks remain satisfied.

For example, Euler and fourth-order Runge--Kutta updates for scalar decay, denoted by $F_{\rm E}$ and $F_{\rm RK}$, are
\begin{equation}
 F_{\rm E}(h,q)=(1-h)q,\qquad
 F_{\rm RK}(h,q)=\BeginAccSupp{method=escape,ActualText={(}}\left(\EndAccSupp{}1-h+\frac{h^2}{2}-\frac{h^3}{6}+\frac{h^4}{24}\BeginAccSupp{method=escape,ActualText={)}}\right)\EndAccSupp{}q.
\end{equation}
Both yield the pair $(q,-q)$: zero elapsed time leaves the state unchanged, and the initial decay rate is minus the current state. They share the recovered generator while differing in their finite-step maps.

\FloatBarrier

\subsubsection{A nonlinear example recovered from compiled code}

Compiled Euler and RK4 programs yield the same nonlinear vector field under the declared real-arithmetic interpretation. The independently specified reference system is
\begin{equation}\label{eq:system}
 \dot x=-x+y^2,\qquad \dot y=-2y.
\end{equation}
Here $x$ and $y$ are the two retained state components, and dots denote their derivatives with respect to modeled time $t$: $y$ decays at rate two, while $x$ decays at rate one and receives the nonlinear drive $y^2$. The extractor receives the state interface $q=(x,y)$ but not these equations; the tests use them as ground truth. Initial state $(x_0,y_0)$ at $t=0$ gives the exact solution
\begin{equation}\label{eq:solution}
 y(t)=y_0e^{-2t},\qquad
 x(t)=e^{-t}\BeginAccSupp{method=escape,ActualText={[}}\left[\EndAccSupp{}x_0+\frac{y_0^2}{3}(1-e^{-3t})\BeginAccSupp{method=escape,ActualText={]}}\right]\EndAccSupp{}.
\end{equation}
The formulas give each component at time $t$: exponential decay of $y$ drives the additional term in $x$. Substitution into~\eqref{eq:system} verifies the differential equation and initial condition.

The Euler source is the following C function; the fourth argument is an auxiliary input used by the controls.
\begin{lstlisting}[language=C]
typedef struct { double x, y; } State;
State euler(double x, double y, double h, double aux) {
    return (State){x+h*(-x+y*y), y-2*h*y};
}
\end{lstlisting}
\paragraph{From C to LLVM instructions.}
Clang translates source text into LLVM IR, an intermediate representation with explicit operation arguments and temporary results. Optimization transforms this representation before translation into processor-specific machine code. The symbolic analysis uses the intermediate representation; separately compiled machine code supplies the numerical checks. The files \texttt{solvers\_O1.ll} and \texttt{solvers\_O2.ll} contain the instructions used in the experiment. Here \texttt{-O1} and \texttt{-O2} name compiler optimization settings, not orders of numerical accuracy.
Differentiating LLVM instructions has precedent in Enzyme \citep{MosesChuravyEnzyme2020}.

The declared interface identifies the first three arguments as $x$, $y$, and $h$. In the compiled function they are named \texttt{\%0}, \texttt{\%1}, and \texttt{\%2}; these names carry no mathematical meaning by themselves. The following instructions are the actual portion of the Euler output that computes the next $x$ value. The fourth argument, \texttt{\%3}, is the auxiliary input $a$ and is unused here.
\begin{center}\small
\begin{tabular}{@{}ll@{}}\toprule
LLVM instruction & Real-arithmetic interpretation\\\midrule
\texttt{\%5 = fmul double \%1, \%1} & $v_5=y^2$\\
\texttt{\%6 = fsub double \%5, \%0} & $v_6=y^2-x$\\
\texttt{\%8 = fmul double \%2, \%6} & $v_8=h(y^2-x)$\\
\texttt{\%9 = fadd double \%0, \%8} & $v_9=x+h(y^2-x)$\\\bottomrule
\end{tabular}
\end{center}
The symbols $v_j$ denote the mathematical values of the temporary results \texttt{\%j}. The instructions \texttt{fmul}, \texttt{fsub}, and \texttt{fadd} mean floating-point multiplication, subtraction, and addition; \texttt{double} specifies the binary64 numeric type. For extraction we assign the corresponding exact real operations. The instructions omitted from this excerpt compute the second output and package both outputs for return.

The coefficient calculation can now be followed without recognizing an integration method. The expression $y^2-x$ has pair $(y^2-x,0)$, while $h$ has pair $(0,1)$. Their product has pair $(0,y^2-x)$. Adding $x$, whose pair is $(x,0)$, gives $(x,y^2-x)$. Thus the first returned state has zero-step value $x$ and step derivative $y^2-x$. Repeating the calculation for the second returned state gives $(y,-2y)$. The ODE has been recovered from the operations and the supplied argument roles.

\paragraph{The same calculation applies to RK4.}
The RK4 source computes four stage vectors $k_1,\ldots,k_4$, each a slope evaluation of the vector field at a trial state. Writing $f(x,y)=(-x+y^2,-2y)$ only to describe the source, these stages are
\begin{align}
 k_1&=f(q), & k_2&=f(q+\tfrac h2 k_1),\\
 k_3&=f(q+\tfrac h2 k_2), & k_4&=f(q+h k_3).
\end{align}
The first slope is evaluated at the starting state, the next two at successive half-step trials, and the last at a full-step trial. The resulting update $F_{\rm RK}(h,q)=q+\tfrac h6(k_1+2k_2+2k_3+k_4)$ advances the state using their weighted average.
At $h=0$, all four stages have value $f(q)$, so the first jet of the update is $(q,f(q))$. This derivation does not require the stages to be present as recognizable subroutines in the compiled code.

After the compiler inlines and transforms the functions, the extractor reads scalar arithmetic instructions and the aggregate return without source variable names. It accepts the documented grammar and stops on unsupported instructions. For both \texttt{-O1} and \texttt{-O2}, it returns
\begin{equation}
 A_P(x,y,a)=(x,y),\qquad B_P(x,y,a)=(-x+y^2,-2y)
\end{equation}
for Euler and RK4, whose optimized arithmetic instruction counts are 7 and 44. These coefficients state that both programs leave the state unchanged at zero step and have exactly the reference system's initial rate, independent of $a$. The recovered field therefore survives differences in solver stages and instruction organization.

Extending the extraction from LLVM's intermediate representation, which supplies the instruction semantics, to machine-code binaries would require a decompilation stage; Ghidra's normalized dataflow representation offers one candidate (its \href{https://ghidra.re/ghidra_docs/api/ghidra/app/decompiler/DecompInterface.html}{DecompInterface} with the \texttt{normalize} analysis mode).

\subsubsection{Coordinate changes preserve a common dynamical structure}

Different coordinate formulas can describe the same recovered dynamics; an invertible state map supplies the comparison. Let $\phi$ be a differentiable invertible state transformation with differentiable inverse, and write $z=\phi(q)$. For a fixed auxiliary input, abbreviate the update as $F(h,q)$ and its recovered generator as $f$. If the update is represented in the new coordinates as
\begin{equation}
 \widetilde F(h,z)=\phi(F(h,\phi^{-1}(z))),
\end{equation}
the program first decodes $z$ to $q$, applies the original update, and re-encodes the result. The chain rule then gives the transformed generator
\begin{equation}\label{eq:push}
 g(z)=D\phi(\phi^{-1}(z))f(\phi^{-1}(z)).
\end{equation}
Here $g$ is the field in the new coordinates and $D\phi$ is the Jacobian, which converts the original velocity into the velocity of the transformed coordinates. The resulting vector fields describe conjugate flows wherever the solutions exist, with the same clock. This is the appropriate equivalence when coordinate changes are admitted.

The linear test uses $z=x+y$, $w=x-y$. The recovered field is
\begin{align}
 \dot z&=\tfrac14(z-w)^2-\tfrac32 z+\tfrac12 w,\\
 \dot w&=\tfrac14(z-w)^2+\tfrac12 z-\tfrac32 w.
\end{align}
Applying the inverse coordinate transformation recovers~\eqref{eq:system} exactly. This also illustrates why an apparent dependency graph needs a declared state factorization: the original $y$ equation depends only on $y$, whereas both transformed components generally depend on both $z$ and $w$.

The nonlinear test uses the global polynomial diffeomorphism
\begin{equation}
 z=x,\qquad w=y+x^2,\qquad x=z,\quad y=w-z^2.
\end{equation}
The first two formulas encode the old state as $(z,w)$; the last two recover $(x,y)$, so no state information is discarded. The extracted field is
\begin{equation}\label{eq:nonlinear}
 \dot z=-z+(w-z^2)^2,\qquad
 \dot w=-2w+2z(w-z^2)^2.
\end{equation}
These are the original rates expressed through the nonlinear coordinates; the extra term in $\dot w$ accounts for the change of $x^2$ included in $w$. We recover the field from two programs: RK4 in the original coordinates followed by re-encoding, and Euler applied directly to~\eqref{eq:nonlinear}. Their finite-step maps differ, but their extracted generators agree. Pulling the recovered field back through the supplied inverse map gives~\eqref{eq:system}.

The first comparison supplies the coordinate maps as witnesses. We then hide their coefficients and search declared finite families, comparing the extracted fields with each other without supplying the reference ODE. For a candidate $\phi$, the exact polynomial test is
\begin{equation}
 g(\phi(q))=D\phi(q)f(q).
\end{equation}
For invertible integer matrices whose entries lie between $-2$ and $2$, the search recovers the linear encoding. It also returns another valid encoding related by the original system's symmetry $y\mapsto-y$. In the family $\phi_c(x,y)=(x,y+cx^2)$ with $c\in\{-2,-1,0,1,2\}$, it recovers $c=1$ as the sole match. Recovery is therefore effective within the specified finite families, with symmetry-related encodings possible.

\subsubsection{The executable checks distinguish positive and negative cases}

The accepted programs recover corresponding generators, while the controls distinguish changed laws from failed acceptance conditions. Native-code comparisons separately assess numerical error. The run passes 465 assertions, including 400 native-code comparisons. At the sampled points, the largest absolute discrepancy between native binary64 output and evaluation of the recovered full polynomial is $5.55\times10^{-16}$. The compiler is Apple Clang 21.0.0; both builds keep arithmetic scalar and disable fused multiply-add contraction. Table~\ref{tab:integration-errors} reports their integration errors against the reference trajectory.
\begin{table}[ht]\centering\small
\begin{tabular}{@{}lrr@{}}\toprule
Implementation & Error at $h=1/160$ & Observed order\\\midrule
Euler & $1.356\times10^{-3}$ & 1.003\\
RK4 & $4.452\times10^{-11}$ & 4.015\\
Extra $h^2$ work & $1.721\times10^{-3}$ & 1.009\\
Linear encoding of RK4 & $4.452\times10^{-11}$ & 4.015\\
Nonlinear encoding of RK4 & $4.452\times10^{-11}$ & 4.015\\
Euler in nonlinear coordinates & $1.750\times10^{-3}$ & 1.005\\
\bottomrule\end{tabular}
\caption{Native-code integration to final time $T=1$ from $(x_0,y_0)=(0.7,0.8)$. Error is the maximum component error against the exact solution, after decoding transformed states. Order is $\log_2(E_{80}/E_{160})$, where $E_n$ is the error after $n$ steps; it measures how rapidly error decreases when the step is halved. The extra-work auxiliary input is fixed at $a=0.3$.}
\label{tab:integration-errors}
\end{table}

Table~\ref{tab:generator-controls} summarizes the extraction outcomes for the programs and controls.

\begin{table}[ht]
\centering\small
\begin{tabularx}{\linewidth}{@{}lX@{}}\toprule
Program or control & Extraction outcome\\\midrule
Euler; RK4 & Same field $(-x+y^2,-2y)$; different finite-step maps.\\
Linear encoding & Different coordinate formula; exact pullback to the original field.\\
Nonlinear encoding & Same transformed field as independently integrated transformed Euler.\\
Extra $h^2$ work & Same limiting core; auxiliary input still affects finite steps.\\
Replace $y^2$ by $7y^2$ & Different vector field detected.\\
Replace $h$ by $2h$ & Twice the original vector field; clock change detected.\\
Add a step-independent offset & Fails $F_P(0,q,a)=q$; no finite generator under this interface.\\
Add $ha$ to the first component & First-order auxiliary dependence; no closed two-state core.\\
State-dependent branch & Rejected as outside the implemented grammar.\\\bottomrule
\end{tabularx}
\caption{The controls distinguish shared generators, changed laws, and failures of the acceptance conditions.}\label{tab:generator-controls}
\end{table}

The auxiliary-input control shows why limiting closure and finite-step closure must be distinguished. For the extra-work example,
\begin{equation}
 F_{\rm extra}(h,q,a)=q+h f(q)+h^2(xy+a,x^2).
\end{equation}
Here $q=(x,y)$ and $f$ is the reference field of Eq.~\eqref{eq:system}. The extra term changes a finite step but, after division by $h$, vanishes as the step shrinks if $a$ stays bounded. The limiting core is independent of $a$ for fixed $a$, uniformly on bounded auxiliary sets. At nonzero $h$, the retained update is not closed without specifying $a$. Allowing $a$ to grow as $1/h$ would change the limiting law.

A separate full-polynomial execution of each accepted arithmetic graph checks the first-jet interpreter. Native shared-library calls are then compared with these polynomials at randomized finite inputs.

\subsubsection{Recovery and faithful approximation have different obligations}
\label{app:precision}

The first-jet calculation is exact for the declared arithmetic semantics. To infer that repeated program updates approximate the recovered ODE, one also needs an operating domain, a time horizon, and stability conditions. For accepted polynomial updates, with $A_P=q$ and $B_P=f(q)$ in Eq.~\eqref{eq:decomposition}, the remainder is bounded on compact sets. If the exact trajectory and numerical states remain in a common compact region up to final modeled time $T$, and the auxiliary inputs remain bounded, then
\begin{equation}
 F_P(h,q,a)=q+h f(q)+O(h^2)
\end{equation}
uniformly there: the difference from the leading Euler step is bounded by a constant times $h^2$ throughout that region. The polynomial field is locally Lipschitz. Fix one state-space norm and a sufficiently small positive step $h$. Let $L>0$ give a uniform Lipschitz bound $1+Lh$ for the numerical update on the comparison region and admitted auxiliary inputs: one update amplifies state differences by at most this factor. Let $C\geq0$ bound its one-step defect against the exact flow by $Ch^2$. Let $e_n$ be the norm of the difference between the numerical state after $n$ steps and the exact state at time $nh$, starting from the same initial state. Then
\begin{equation}
 e_{n+1}\le(1+Lh)e_n+Ch^2,\qquad
 e_n\le\frac{C}{L}(e^{LT}-1)h\quad(nh\le T).
\end{equation}
The recurrence adds the new local defect to the amplified previous error; the second inequality bounds their accumulation over the whole horizon. For $L=0$, the bound is $CT h$. Thus halving the step halves this first-order error bound under the same assumptions; higher-order methods can give sharper bounds. This convergence bound combines consistency with the stated compact-domain and stability assumptions \citep{DriscollBraun2017} (online edition, Euler's method, consistency and convergence, equations 170--174).

Let $\widehat F_{P,\eta}$ denote an implementation at precision setting $\eta$, with per-step arithmetic error bounded by $\delta(h,\eta)$ relative to the mathematical update on the operating domain. Its difference quotient differs from the ideal one by at most $\delta(h,\eta)/|h|$. A joint limit with
\begin{equation}
 \delta(h,\eta(h))=o(h)
\end{equation}
preserves the recovered generator. Here $\eta(h)$ selects the precision used at step $h$, and $o(h)$ means that the arithmetic-error bound divided by $|h|$ tends to zero: arithmetic error must vanish faster than the time step. Fixed binary64 arithmetic does not justify sending $h$ to zero indefinitely: sufficiently small increments round away. The symbolic extractor avoids numerical differencing, but its interpretation still requires this distinction between the ideal law and a finite-precision realization.

Backward error analysis supplies method-dependent modified equations whose formal series need not converge \citep{HairerLubich1997}; only the leading generator is compared here, and higher-order terms remain available for a finer equivalence.

\paragraph{Recovery through composition operators.}
\label{app:koopman-generator}
For the ideal update $F_P(h,q,a)$ and a differentiable real-valued observable $\phi$, define the composition operator $\mathcal K_{P,h,a}\phi=\phi\circ F_P(h,\cdot,a)$: it evaluates the observable after the update. Here $\phi$ is an observable, rather than the coordinate map used earlier. If $F_P(0,q,a)=q$ and $F_P(h,q,a)=q+hf(q)+o(h)$, the chain rule gives the right derivative at zero step,
\[
\left.\partial_h(\mathcal K_{P,h,a}\phi)(q)\right|_{h=0^+}
=D\phi(q)f(q)=\mathcal L_f\phi(q).
\]
Here $D\phi(q)$ is the derivative of the observable, $\partial_h$ differentiates with respect to step size, and $\mathcal L_f\phi=D\phi\,f$ is its Lie derivative along the vector field. The equation says that the observable's initial rate of change is the same under the numerical update and exact flow \citep{Koopman1931}. Their finite-step operators generally differ, and the numerical maps need not satisfy the flow composition law. Writing exact Koopman evolution as $e^{t\mathcal L_f}$ denotes the generated semigroup on a suitable function space; a convergent power-series expansion requires further regularity assumptions. The arithmetic and domain qualifications above still apply.

\paragraph{Extensions beyond the implemented grammar.}
The same generator criterion applies beyond the implemented polynomial grammar, and the Runge--Kutta family shows how much stage organization it leaves free. For an autonomous ODE with continuous vector field $f$, an $s$-stage Runge--Kutta method is specified by its Butcher tableau: a matrix $A=(a_{ij})$ of stage coefficients, with $a_{ij}$ coupling stage $j$ into stage $i$, and a vector $b=(b_i)$ of averaging weights \citep{ButcherNumericalODE2003}. Its stage derivatives (slopes) $k_i$ and update are
\begin{equation}
 k_i=f\!\left(q+h\sum_{j=1}^{s}a_{ij}k_j\right),\quad i=1,\dots,s,\qquad
 F(h,q)=q+h\sum_{i=1}^{s}b_i k_i.
\end{equation}
Each slope is evaluated at a trial state assembled from stage slopes, and their weighted combination advances the state. Explicit methods have $a_{ij}=0$ for $j\geq i$ and evaluate the stages in succession; implicit methods solve the stage equations jointly. Euler has $s=1$, $a_{11}=0$, and $b_1=1$; RK4 has $s=4$, $a_{21}=a_{32}=\tfrac12$, $a_{43}=1$, and $b=(\tfrac16,\tfrac13,\tfrac13,\tfrac16)$. For a time-dependent field the stages also receive the times $t+c_ih$ with $c_i=\sum_ja_{ij}$; the same first-order argument recovers $f(t,q)$.

At $h=0$ every stage equation reduces to $k_i=f(q)$. On a stage branch continuous at $h=0$, the update therefore has first jet $(q,\sum_ib_if(q))$: the zero-step check holds for every tableau, and the consistency condition $\sum_ib_i=1$ gives $(F(h,q)-q)/h\to f(q)$ \citep{ButcherNumericalODE2003}. In words, when the weights sum to one, the averaged slope has the correct zero-step limit. For differentiable autonomous $f$ the coefficients $a_{ij}$ first enter at order $h^2$, through $k_i'(0)=c_i\,f'(q)f(q)$, which is why the first-jet calculation for RK4 needed no stage structure. Explicit methods have this limit by successive substitution; implicit methods require a suitable local solution branch, for example under the usual smoothness conditions. Higher-order accuracy changes the remaining terms, not the recovered field. The same reasoning applies to any Taylor, splitting, or exponential update satisfying $F(h,q)=q+hf(q)+o(h)$.

Finite-iteration approximations of implicit methods can also meet the criterion within the polynomial grammar. Suppose the field $f$ and initial stage guesses in $(h,q,a)$ are polynomials with rational coefficients, and the tableau has constant rational coefficients with weights summing to one. Unrolling a fixed positive number of complete fixed-point iterations then gives a polynomial update. After the first iteration every stage equals $f(q)$ at $h=0$, so the update has first jet $(q,f(q))$. The compiled instructions and interface must also satisfy the prototype's supported format. Finite iteration can change the method's order and stability even when it preserves this first jet.

For scalar decay the stage equations are linear, and every tableau gives $F(h,q)=R(-h)\,q$ with stability function
\begin{equation}
 R(z)=1+z\,b^{\top}(I-zA)^{-1}\mathbf 1,
\end{equation}
where $\mathbf 1$ is the vector of ones and $I$ the identity. For consistent tableaux, $R(0)=1$ and $R'(0)=b^{\top}\mathbf 1=1$, so the update returns $q$ at zero step with step derivative $-q$. Explicit methods give polynomials: Euler has $R(z)=1+z$, and an explicit $s$-stage method of order $s\leq4$ has $R(z)=\sum_{k=0}^{s}z^k/k!$, which for $s=4$ is the RK4 update $F_{\rm RK}$ above. Implicit methods generally give rational functions: backward Euler has $R(z)=1/(1-z)$, so $F(h,q)=q/(1+h)$, and implicit midpoint has $R(z)=(1+z/2)/(1-z/2)$, so $F(h,q)=(1-h/2)q/(1+h/2)$. These rational updates illustrate the general criterion but lie outside the prototype grammar, which allows division only by nonzero rational constants.

A multistep method instead reads a history. For example, the two-step Adams--Bashforth update is
\begin{equation}
 F(h,q,q_{\rm prev})=q+\frac{h}{2}[3f(q)-f(q_{\rm prev})].
\end{equation}
Its difference quotient tends to $f(q)$ along compatible histories with $q_{\rm prev}\to q$. Holding an arbitrary previous state fixed would retain an extra dependence and fail the one-state criterion. Adaptive solvers likewise need an explicit accepted time increment; controller state and rejected trials belong to the implementation comparison when they affect the behavior or organization being compared. These extensions describe the scope of the limiting comparison, not additional capabilities of the executable extractor.

\paragraph{Affine reductions commute with Runge--Kutta updates.}
\label{app:rk-reductions}
Let $\rho(x)=\mathsf R x+d$ be an affine state map, with $\mathsf R$ a linear map and $d$ a constant offset vector, and let $f$ and $g$ be the full and reduced vector fields. Suppose $\mathsf R f(x)=g(\rho(x))$ throughout the admitted domain. Here $x$ denotes the full state, and the equality says that projecting its velocity gives the reduced velocity. Fix the same $s$-stage tableau, with coefficients $a_{ij}$ and weights $b_i$, and the same step size $h$ for both systems. If $k_i$ are full-system stage derivatives, their projections $\ell_i=\mathsf R k_i$ satisfy
\[
\ell_i
=\mathsf R f\!\left(x+h\sum_{j=1}^{s}a_{ij}k_j\right)
=g\!\left(\rho(x)+h\sum_{j=1}^{s}a_{ij}\ell_j\right).
\]
The first equality uses the full stage equations; the second uses closure and linearity. Thus $\ell_i$ solve the reduced stage equations. Linearity also gives
\[
\rho\!\left(x+h\sum_{i=1}^{s}b_i k_i\right)
=\rho(x)+h\sum_{i=1}^{s}b_i\ell_i.
\]
Projecting the full update therefore gives the reduced update with the projected stages; this is the preservation of affine-related vector fields by Runge--Kutta methods \citep{McLachlanBSeries2016}. No invertibility of $\mathsf R$ or consistency condition on the weights is needed for these identities. All stage evaluations must lie where the closure identity holds. Explicit methods select their stages successively, so commutation follows without further choices. Implicit methods require compatible stage selection; locally unique branches through the zero-step stages suffice. These identities concern exact arithmetic; finite-precision execution requires separate error bounds. For the spring's center-of-mass reduction, with position $R$ and velocity $V$ from Section~\ref{app:closure}, every consistent Runge--Kutta method also gives the exact retained free motion $(R+hV,V)$, independently of its error in the discarded vibration.

For smooth vector fields, a Runge--Kutta method has a formal B-series indexed by rooted trees, which encode compositions of derivatives of the field \citep{McLachlanBSeries2016}. Its coefficients describe numerical behavior across vector fields and dimensions without determining stage dependencies, storage, or code. The one-node coefficient is $\sum_i b_i$; matching the exact-flow coefficients for all trees with at most $p$ nodes gives formal order at least $p$. Distinct tableaux can share the same B-series, as duplicate stages illustrate. For scalar linear decay, branched-tree elementary differentials vanish and only chain trees survive, so the stability function retains only part of the tree data. This formal numerical agreement is distinct from the algorithmic and program comparisons of Section~\ref{sec:yanofsky}.

\subsubsection{Identification requires states, a clock, and a step family}

Recovery depends on the supplied interface. It uses parameterized updates near $h=0$: a map sampled at one time does not generally determine its generator. On the plane, both zero dynamics and rotation with angular velocity $2\pi/\Delta$ have the identity as their time-$\Delta$ map for any specified $\Delta>0$.

The family must also cover the admitted state domain. Treating state coordinates as variables supplies information absent from one execution trace: the fields $(-x+y^2,-2y)$ and $(-x+7y^2,-2y)$ generate the same trajectory from every initial state with $y=0$ while differing elsewhere.

Even with this coverage, the clock fixes the rate of the recovered dynamics. Replacing $h$ by $2h$ gives $2f$; the orbits as unparameterized curves may agree while temporal organization changes. Admitting time-rescaling equivalence is therefore an additional choice.

The state declaration selects memory locations, an update boundary, and permitted coordinate transformations. Component interventions, memory access, and reporting relations can further restrict these choices. Discovering an undeclared interface remains a separate identification problem; finite-step and finite-precision fidelity require the conditions in Section~\ref{app:precision}.

\subsection{Finite unfolding preserves the chosen horizon map}
\label{app:unfolding}

Finite unfolding preserves the input--output map over a chosen horizon. To state the construction, let a deterministic recurrent system have state space $S$, input space $\mathcal U$, output space $\mathcal Y$, initial state $s_0\in S$, update $H:S\times\mathcal U\to S$, and readout $o:S\to\mathcal Y$. For inputs $u_0,u_1,\ldots$, the state follows $s_{t+1}=H(s_t,u_t)$, with $t$ a nonnegative integer. Evolving parameters on which the update depends must be included in the state.

\begin{proposition}[Finite-horizon unfolding]
\label{prop:unfolding}
For every nonnegative integer $n$, there is an acyclic layered computation taking $(u_0,\ldots,u_{n-1})$ to $o(s_n)$.
\end{proposition}

\begin{proof}
The initial layer supplies $s_0$. Layer $t$ receives the input $u_t$, applies $H$ to $s_t$ and $u_t$, and passes $s_{t+1}$ to the next layer. After $n$ updates, the readout is $o(s_n)$. Edges connect successive layers only.
\end{proof}

Thus $n$ recurrent updates can be replaced by $n$ successive computational layers with no backward edges, while preserving the final output for the same $n$ inputs. Each layer may operate on an arbitrary state space, so the proposition specifies a finite-horizon map while leaving gate counts, memory, physical resources, and precision open. A device limited to the first $n$ inputs fails a query depending on the next input, as the checked echo-system counterexample shows. Continued input access permits an ongoing feedforward service; the required depth depends on the task.

The unfolding argument challenges differing experiential assignments to recurrent and feedforward realizations with identical input--output evidence \citep{doerigUnfoldingArgumentWhy2019}. A feature assignment based only on the computed function cannot distinguish its implementations. Our earlier response concerned continued input supported by a state-maintaining program, beyond a fixed unrolling's chosen horizon \citep{ruffiniAlgorithmicStructureExperience2022}. Added internal interventions likewise require separate response checks. Hanson and Walker distinguish finite-state, component-state, and circuit descriptions when analyzing consciousness predictions \citep{hansonFormalizingFalsificationTheories2021}. Their hierarchy concerns descriptive levels rather than classes of computable functions; comparing implementation resources requires a separate cost model.

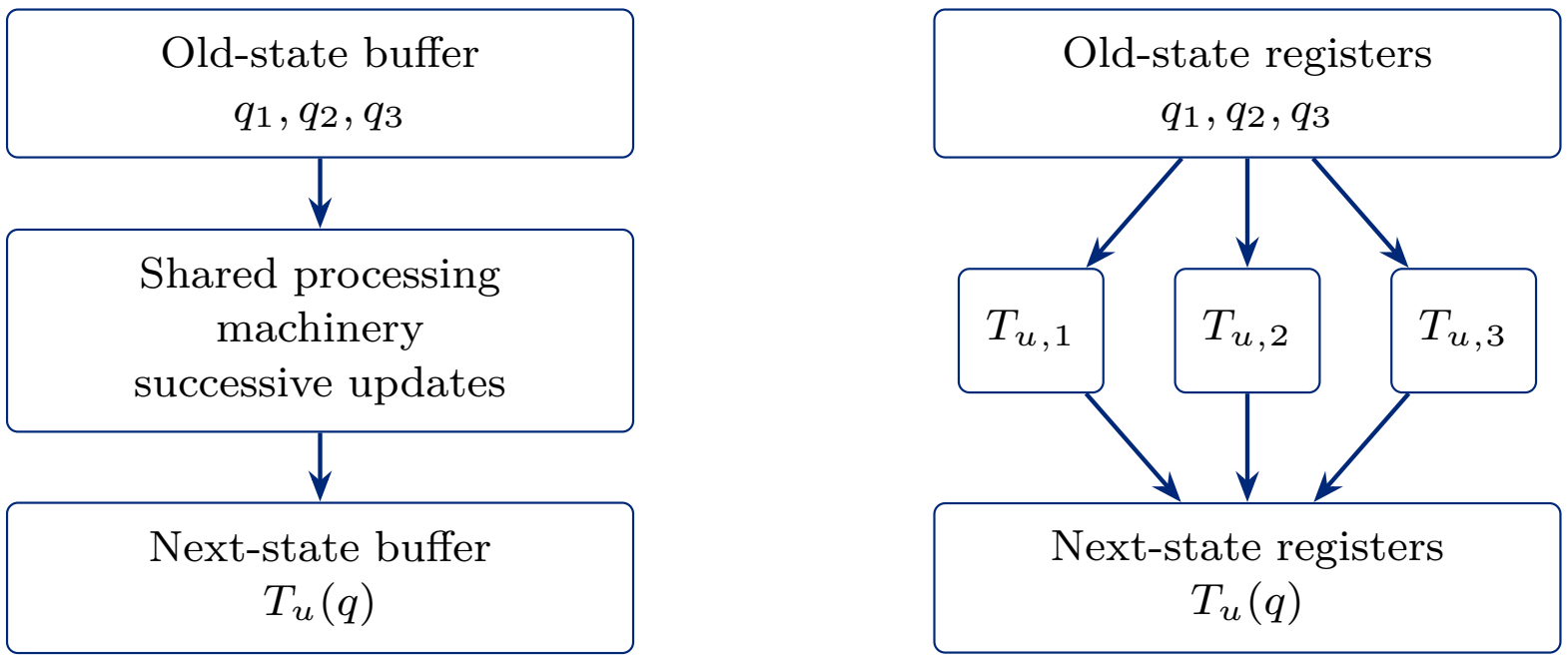
\begin{figure}[htbp]
\centering
\resizebox{0.6\textwidth}{!}{\begin{tikzpicture}[b/.style={draw=bcomblue,rounded corners=2pt,align=center,font=\small,minimum height=.8cm,inner sep=5pt},a/.style={-{Stealth[length=2mm]},thick,bcomblue}]
\node[b,text width=3.7cm] (s0) at (-3,2) {Old-state buffer\\$q_1,q_2,q_3$};
\node[b,text width=3.7cm] (proc) at (-3,.4) {Shared processing machinery\\successive updates};
\node[b,text width=3.7cm] (s1) at (-3,-1.2) {Next-state buffer\\$T_u(q)$};
\draw[a] (s0)--(proc);\draw[a] (proc)--(s1);
\node[b,text width=3.7cm] (d0) at (3,2) {Old-state registers\\$q_1,q_2,q_3$};
\node[b] (d1) at (1.6,.4) {$T_{u,1}$};\node[b] (d2) at (3,.4) {$T_{u,2}$};\node[b] (d3) at (4.4,.4) {$T_{u,3}$};
\node[b,text width=3.7cm] (d4) at (3,-1.2) {Next-state registers\\$T_u(q)$};
\draw[a] (d0)--(d1);\draw[a] (d0)--(d2);\draw[a] (d0)--(d3);
\draw[a] (d1)--(d4);\draw[a] (d2)--(d4);\draw[a] (d3)--(d4);
\end{tikzpicture}}
\caption{Two execution architectures can realize the same checkpoint transition. Here $T_{u,i}$ is component $i$ of the update $T_u$. Boxes summarize machinery rather than an IIT unit decomposition; wiring, clock, and background details are suppressed. The example establishes operational agreement, not equality or inequality of integrated information.}
\label{fig:mechanisms}
\end{figure}

A separate comparison holds the checkpoint update fixed while varying its implementing mechanism. Consider a recurrent three-bit system with binary input $u$ and synchronous update
\begin{equation}
T_u(q_1,q_2,q_3)=(q_2,q_3,q_1\mathbin\oplus q_2\mathbin\oplus u),
\label{eq:threebit}
\end{equation}
where $\oplus$ is exclusive OR. Dedicated components can compute outputs into separate next-state registers. A stored-program device can instead read the old values, compute outputs successively, and commit a separate buffer. At each completed update, both implement $T_u$ for every state and input. Interventions on component values at these checkpoints reveal identical next-state dependencies mediated by different machinery.
The state-transition graph connects complete states by updates and is identical in both realizations.
For component spaces $Q_i$ and factorization $Q=\prod_iQ_i$, the component-dependency graph records whether changing one component can alter another's next value. It is also identical here, although systems with isomorphic state-transition graphs can differ in it (main Section~\ref{sec:constitutive-biology}).
The mechanism graph records the storage, processors, clocks, and interactions that carry those updates, and it may differ. Agreement at checkpoints does not establish agreement under every microscopic intervention, and it does not establish that the update mechanisms are independent. The same distinctions apply to neural realizations, where a neuron can participate in several circuits.
Figure~\ref{fig:mechanisms} shows shared and dedicated machinery for this update. It complements the distinction between a retained transition structure and the mechanisms carrying it: disjoint storage, component-wise intervention correspondence, and independent update mechanisms are separate requirements.

\FloatBarrier

\section{Internal reporting and human structured experience}\label{app:reporting}

The self-model criterion below includes implicit organization; the reporting conditions and predictive thermostat specify preservation of internally used content. The temporal hypotheses of main Section~\ref{sec:subjective-duration} are developed separately from the broader attribution of structured experience under H0.

\subsection{Agency and regulation}
\label{app:agency}

Pattern-persistence analysis identifies what survives time and disturbance through a reusable submodel, connecting with Dennett's economical account of real patterns \citep{ruffiniPatternPersistWP0216_2026,dennett1991realpatterns}. A compressive pair can help locate the boundary, but its grain must retain the selected relations: an average rhythm may omit its restoring circuit, and orientation coordinates may omit recognition after occlusion.

A flame or organism can persist through material turnover \citep{AristotleMetaphysicsVIII,DupreNicholson2018}. Relighting can reproduce a flame's pattern without continuing its process; learning a lemma changes a mathematician's computational state without ending the person. A proposed continuation must receive the required memories, procedures, or notebooks, with prescribed forgetting allowed (Section~\ref{app:handoff}). H1 assigns shared experiential features to correspondingly marked instances of the relevant organization without settling personal identity.

A physical state, an observer's model, a bounded pattern description, and an internally used self-model are distinct objects. Closure concerns whether retained state determines its evolution; regulation concerns maintenance or recovery after disturbance. Neither implies the other. Modeling, valuation, and response selection may be implicit, distributed, or explicit; agency supplies neither a consciousness classifier nor a universal survival requirement.

\paragraph{An informational criterion for self-modeling.}\label{app:self-models}
The functional examples in main Section~\ref{sec:hypotheses} use model content about the agent to guide prediction or action. To include implicit realizations, we propose a broader structural, informational criterion. Write $\operatorname{SM}_{g,b,\epsilon}(A)$ for the statement \emph{agent $A$ has an informational self-model at grain $g$, relative to background $b$ and coding tolerance $\epsilon$}. This is a true-or-false criterion, not a numerical score. Fix an admissible agent boundary and grain $g$ (the level of description), a reference background $b$ (information supplied in advance), and a nonnegative integer coding tolerance $\epsilon$ in bits.

The finite descriptions concern realized program organization: rules, parameters, and bindings at the chosen grain. Current sensory values remain arguments, rather than being substituted for the modeling program; learned parameters remain part of its description. Let $\mathrm{ME}_A$ denote $A$'s Modeling Engine and $\mathcal P_g(\mathrm{ME}_A)$ the set of programs realized by its admissible parts at grain $g$. Each candidate $p$ includes a specified realization, and $A_{\neg p}$ describes the remaining program organization at that grain, excluding the part realizing $p$. The criterion is
\begin{equation}
\operatorname{SM}_{g,b,\epsilon}(A)
\quad\Longleftrightarrow\quad
\exists p\in\mathcal P_g(\mathrm{ME}_A):
I_K(p:A_{\neg p}\mid b)>\epsilon.
\label{eq:informational-self-model}
\end{equation}
In words, $A$ has an informational self-model exactly when some modeling program shares more than $\epsilon$ bits of algorithmic information with the rest of the same agent, after the declared background is supplied. Here $K(x\mid b)$ is the length in bits of a shortest prefix-free program producing the finite description $x$ given $b$; $K(x,y\mid b)$ describes the pair jointly. For any such descriptions $x,y$, $I_K(x:y\mid b)=K(x\mid b)+K(y\mid b)-K(x,y\mid b)$ is their conditional mutual algorithmic information: the description length saved by describing them together instead of separately. All lengths use one fixed optimal machine and joint-encoding convention. Equivalent formulations agree up to coding terms \citep[Section~2.1]{JanzingScholkopf2010}.

The background must not remove substantive self-related information without declaration. The tolerance accounts for coding terms, not an experiential threshold. Setting $\epsilon=0$ tests literal positivity for the fixed conventions, but zero versus nonzero is not invariant under a change of description language.

Excluding the realizing part avoids a component's automatic overlap with the whole. The remainder is specified within the intact organization; it is not the result of physically removing machinery or deleting source code. Coincident current input values alone do not establish this structural information relation. A qualifying program may be implicit or distributed and need not explicitly describe a self, regulate the agent, or produce reports. Information shared with other ME parts qualifies: duplicated world models can meet this broad definition without explicitly representing the agent.

An idealized memoryless thermostat supplies a limiting example outside both AR (agents with internal reports) and AS (agents with self-models) at a specified structural control grain. Let its ME contain only the identity map $m(T)=T$, which passes the sensed temperature $T$ through unchanged, and a generic interface, with a separate comparator and switch implementing $u_t=\mathbf 1[T_t<\theta]$. Here $t$ indexes observations, $T_t$ is current sensed temperature, $\theta$ the fixed setpoint, and $u_t$ the heating command. The indicator $\mathbf 1[\cdot]$ is one when its condition holds and zero otherwise: heating is switched on exactly when the temperature is below the setpoint. The ME contains no setpoint or other controller-specific parameter and retains no past inputs or outcomes.

Suppose every admissible modeling part $p$, including implicit parts, has $K(p\mid b)\leq B$ for a fixed generic description-length bound $B$ in bits. Let $c$ bound the coding cost of extracting the remainder from its joint description with $p$. The usual projection inequality gives $I_K(p:A_{\neg p}\mid b)\leq K(p\mid b)+c\leq B+c$: a part cannot share more information than its own description contains, apart from the stated coding allowance. If the predeclared tolerance satisfies $\epsilon\geq B+c$, no candidate meets Eq.~\eqref{eq:informational-self-model}. This needs the bound for every admissible part, not just the complete identity map; $O(1)$ means a bounded coding term and does not specify whether a given tolerance covers it. The thermostat then has neither internal reports nor an informational self-model at this grain. Equality $T_t=\theta$ concerns current values and changes neither the modeling program nor this classification. Other decompositions or grains require their own assessment.

\paragraph{Regulation and model content.}
A regulatory task supplies an objective, and the system's responses define an action policy. The Good Algorithmic Regulator Theorem identifies when model content is also required. Suppose the uncontrolled output is computable from the initial world under the declared comparison. If regulation substantially reduces an output's algorithmic complexity and its uncontrolled counterpart can be reconstructed from the regulated output and initial regulator with little additional information, the regulator must already contain substantial information about its world \citep{ruffiniGoodRegulator2026}.

Agency, experiential attribution, and reporting capacity concern different relations. A chair can admit a weak agent description at a suitable grain without this establishing structured internal reports \citep{ruffiniPatternPersistWP0216_2026}. These descriptions are not interchangeable when selecting an experiential feature to compare.

The organization includes support for these roles, including delegated or environmental regulation \citep{ruffiniPatternPersistWP0216_2026}. Memory, processor, instructions, and communication paths can jointly support a computer agent, whose boundary need not be its processor. Cellular regulation and brain-wide access can likewise support coexisting experiential aspects at different grains under KT.

\paragraph{Language-model agents.}
Welfare research distinguishes models, personas, conversation instances, and forward passes as candidates for assessment \citep{Long2026StudyingAIWelfareEmpirically,BeckmannButlin2026Persona}. A forward pass evaluates the network; its architecture, weights, and decoding rule specify token updates executed by the serving hardware. Prompts and supporting files can specify goals or a persona and may supply content for self-modeling. The agent boundary includes the interacting processes that support modeling, valuation, and action selection, as described in main Section~\ref{sec:agent-relations}.\footnote{Universality constructions establish programmability for specified transformer architectures with recurrence or memory, under stated precision and resource assumptions \citep{PerezAttentionTuring2021,GiannouLoopedTransformers2023}. Programmability alone does not establish that these agent roles are implemented.}

A conversation's context and attached records mark the organization's current state or history. Content-sensitive reuse can extend across sessions through operations incorporating earlier records into later contexts or learned parameters. Interventions test whether those valuations and records influence subsequent planning.

\subsection{Internal reports and their preservation}\label{app:reports}
\paragraph{Reports, communicative preparation, and record formats.}
Earlier KT work associated SE with successful comparison of encompassing compressive models and data, proposing model-guided perception \citep{ruffiniAlgorithmicInformationTheory2017,ruffiniAITFoundationsStructured2022}. Reports are compressed representations of past inputs or agent states, including modeling, valuation, and planning results. A retained forecast, for example, is current model content representing an earlier model output about a future event. The represented source and its time reference are specified at the declared grain; production and use may occur within one sampled interval. A current sensory signal is not an internal report merely because physical transmission takes time.

The 2022 account also distinguished experience from reportability and treated reports to other agents or internal memory as evidence in neurophenomenological investigation \citep{ruffiniAITFoundationsStructured2022}. \citet{shadlenConsciousNonconsciousThought2026} proposes that conscious thought prepares knowledge for potential communication to another mind or oneself through theory of mind and narrative organization, while allowing a minimal experiential aspect before reportability. Our hypothesis about temporal experience instead concerns internal reporting of a represented past, whether or not that content is prepared for outward communication. An explicit self-model is not required for every experiential feature, and reporting is not required for SE generally.

Reports may be verbal or nonverbal: drawings, gestures, stored neural patterns, and works of art can carry selected information. A color word groups perceptually distinguishable shades; color naming has been modeled as efficient lossy compression of perceptual meanings \citep{zaslavskyEfficientCompressionColor2018}. This differs from losslessly encoding the resulting text. Linguistic and nonverbal records can both support subsequent modeling and communicate selected aspects of experience.

\paragraph{Current valuation and phenomenal valence.}
The OF output is a computational quantity; KT associates phenomenal valence with the realized valuation it expresses. A current output guiding action is not automatically a report under the past-content definition; retaining or transmitting its representation for subsequent use supplies one. Under the valence assignment, an agent can suffer at low valence without memory or self-report. For a fixed agent context, let $\nu(V)$, a value in an open interval, represent the proposed valence associated with OF output $V$. Valence ranking follows objective-function ranking; numerical zero and sign are conventional. Recoding $V'=V+\zeta$ for fixed $\zeta$ preserves the assignment when $\nu'(V')=\nu(V'-\zeta)$: shifting the numerical origin changes neither the ordering nor the assigned valence. Primes here label the recoded quantities. Preserving the full valuation process also requires transporting its comparisons and downstream uses. Changing the valuation while fixing its interpretation or uses can change valence; action-choice agreement alone does not settle the comparison. The minus sign in the thermostat's quadratic objective (Section~\ref{app:thermostat}) supplies no independent evidence for the valence assignment.

\paragraph{Supported reporting operations.}
Preserving internal reporting requires preserving both encoded content and the operations that produce and use it. Let $\mathcal X$ be the source state space, $Q$ its retained reporting-state space, and $\rho:\mathcal X\to Q$ the coarse-graining. Abbreviate source evolution $\Psi_{\tau,u}$ under input protocol $u$ as $\Psi_u$ at a fixed interval $\tau$. The index $j$ labels supported reporting operations $O_j:\mathcal X\to\mathcal X$, including their effects on receiving states. They can produce, transmit, or use current reports, or write, retrieve, and reuse persistent records. Require reduced evolution $T_u$ and reporting operations $\overline O_j$, both mapping $Q$ to itself, satisfying
\begin{equation}
\rho\circ\Psi_u=T_u\circ\rho,
\qquad
\rho\circ O_j=\overline O_j\circ\rho.
\label{eq:report-operation-closure}
\end{equation}
Each equality says that acting on the source and then retaining its reporting state gives the same result as acting directly on the retained state. The selected-content descriptor must also satisfy Eq.~\eqref{eq:descent}, so the retained distinctions remain recoverable. A readout $o:\mathcal X\to Y$, with output space $Y$, instead requires $o=\overline o\circ\rho$ for a reduced readout $\overline o:Q\to Y$: retained state alone must determine the output. Operation arguments may index the family; for a partial operation, its enabling domain must also be a union of $\rho$-fibers on the admitted state domain, so source states merged by $\rho$ agree on whether it is enabled. Controls, durations, and scheduling states enter the retained description when relevant, since biological operations need not be instantaneous. Internally generated signals belong to retained state or an explicitly modeled coupled interface.

When the fiber condition of Eq.~\eqref{eq:closure-fibers} holds for each supported operation, it also preserves admitted compositions: $\rho\circ O_k\circ O_j=\overline O_k\circ\overline O_j\circ\rho$. Here $j,k$ label consecutive operations: applying $j$ and then $k$ has the same retained effect in both descriptions. The same rule covers interleaved evolution; operations already represented as controlled evolution inherit its consistency. If a content descriptor factors through $\rho$, its value agrees across descriptions after each operation; the signature declares which relations among those values to preserve. Approximate comparisons need both operation and evolution error bounds over the declared compositions and horizons. These conditions alone establish neither content-sensitive causal use nor an experiential assignment.

When writing or reuse depends on the agent's state, its access policy belongs to the retained organization and its current access conditions to the marking. An emulation must preserve these dependencies as well as the record contents.

These conditions connect with earlier implementation accounts. Chalmers requires reliable transitions across possible states and inputs; his combinatorial-state automata also specify components and their causal dependencies, which must enter the comparison when the proposed experiential feature depends on them \citep{Chalmers1996Rock,Chalmers2011}. For finite-state, discrete-time, deterministic systems, Kanai and Ma require supported states and dynamical closure, comparing the resulting structures by isomorphisms that preserve transitions, interventions, and readouts \citep[Defs.~9--11]{KanaiMa2026}.

\paragraph{Algorithmic information in reports.}
Shared algorithmic information describes the relation between report content and its source; the preceding conditions specify how the report is produced and used.

Let $s_t$ encode the selected agent state immediately before report production at time $t$, and let $r$ encode the resulting report, as described in Section~\ref{sec:internal-use}. Both encodings are finite; for extended production, $s_t$ may encode the declared source history. The fixed background $C$ specifies grain, precision, and coding conventions without supplying the report itself. Conditional prefix complexity $K(\cdot\mid C)$ is shortest program length in bits given $C$, for one fixed optimal machine; $K(r,s_t\mid C)$ describes the pair jointly. Their shared algorithmic information is
\[
I_K(r:s_t\mid C)=K(r\mid C)+K(s_t\mid C)-K(r,s_t\mid C).
\]
This is the description length saved by describing report and source together instead of separately. When $K(r\mid C)>0$, the normalized descriptor $I_K(r:s_t\mid C)/K(r\mid C)$ concerns the fraction of the report's information shared with its source, rather than the fraction of the source reported. Its interpretation holds up to coding terms, so the value is not exactly confined to $[0,1]$; constants limit its interpretation for short records, and exact values are uncomputable.

Here let $\epsilon\in[0,1]$ be the allowed unshared fraction, distinct from the coding tolerance in Eq.~\eqref{eq:informational-self-model}. A fraction at least $1-\epsilon$ implies, by the prefix-complexity chain rule \citep{ShenUspenskyVereshchagin2017},
\[
K(r\mid s_t,C)\leq\epsilon K(r\mid C)+O(\log L),
\qquad L=K(r,s_t\mid C)+2.
\]
The left side is the shortest additional description of the report when its source is supplied. The right side allows an $\epsilon$ fraction of the report's original description length plus a coding overhead $O(\log L)$, meaning a term bounded by a constant times the logarithm of the positive length scale $L$. Thus a fraction near one bounds the relative additional description needed; it need not provide a uniformly short decoder across reports. The operational slice is the specified production map or channel, not a shortest program inferred afterward. An exact copy gives high shared information up to the coding terms. A finite-duration record can depend on its prior contents and writing history, so its informativeness must be assessed at the declared precision and over the appropriate source history. Section~\ref{app:geometry} gives an orientation example.

\subsection{A predictive thermostat retains and reuses forecasts}
\label{app:thermostat}

The thermostat supplies an explicit internal consumer for a stored forecast. Interventions distinguish causal reuse from retention alone, a recoding preserves the reporting operations, and a contraction bound controls errors in approximate emulation.

\begin{figure}[t]
\centering
\includegraphics[width=\textwidth]{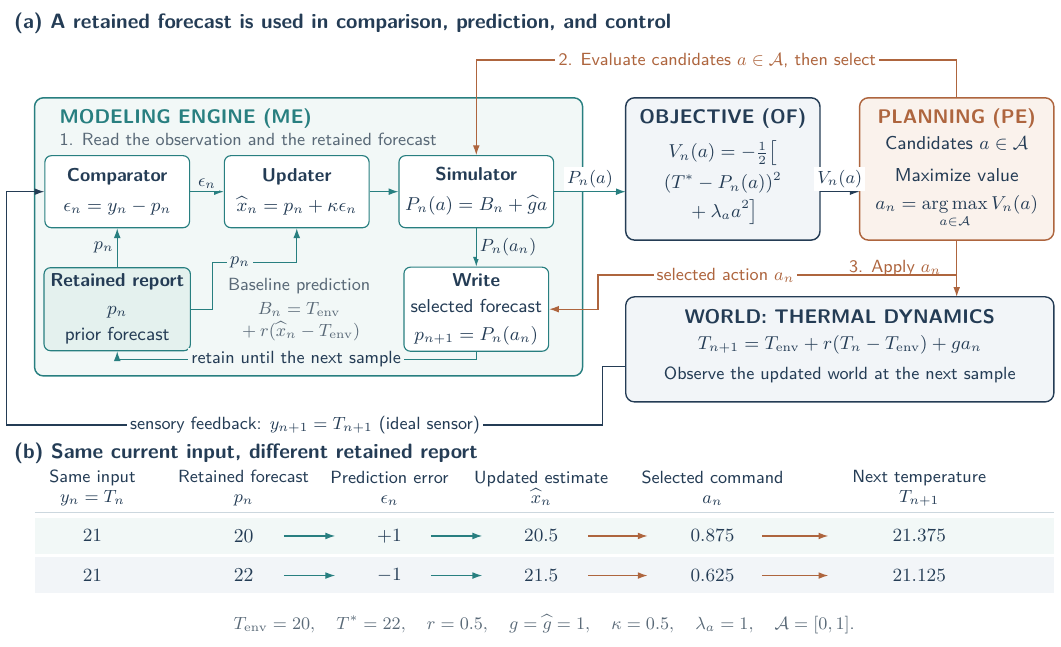}
\caption{A retained forecast with an internal consumer. (a) The ME compares the prior forecast with current input, updates its estimate, and predicts action consequences. The OF evaluates candidates; the PE selects the command that changes the room and determines the next stored forecast. Arrows distinguish model operations (teal), action selection (brown), and other signal paths (navy). (b) At the stated parameters, changing only the record changes the action and next temperature. The comparison concerns admitted record interventions, not every nominal trajectory.}
\label{fig:thermostat}
\end{figure}

The predictive thermostat below retains the preceding cycle's forecast of room temperature (cf. main Section~\ref{sec:thermostat}) and has a closed coupled state $z_n=(T_n,p_n)$: room temperature $T_n$ and that forecast $p_n$. The controller, record, sensor, and heater interface form the agent; the room supplies its environment. The controller alone is driven by the sensor reading $y_n=T_n$. The sample index $n$ labels observations separated by a specified clock interval $\Delta>0$; each command $a_n\in[0,1]$ is held throughout that interval.

For fixed ambient temperature $T_{\rm env}$, thermal relaxation rate $\lambda_{\rm th}>0$, and heating coefficient $\beta_{\rm th}>0$, the plant is sampled exactly:
\begin{equation}
\begin{gathered}
\dot T=-\lambda_{\rm th}(T-T_{\rm env})+\beta_{\rm th}a,
\qquad
T_{n+1}=T_{\rm env}+r(T_n-T_{\rm env})+ga_n,\\
r=e^{-\lambda_{\rm th}\Delta},\qquad
g=\frac{\beta_{\rm th}}{\lambda_{\rm th}}(1-r).
\end{gathered}
\label{eq:thermo-plant}
\end{equation}
Here $T$ is temperature in continuous time, the dot denotes its time derivative, and $a$ is the held heating command. Temperature relaxes toward the ambient value while heating adds to it. The sampled equation gives the exact change over one interval: $r$ is the fraction of the initial temperature difference that remains, and $g$ is the temperature increment from a unit command. Thus $\lambda_{\rm th}$ has units of inverse time, $\beta_{\rm th}$ temperature per time, and $g$ temperature; $a$ and $r$ are dimensionless. All temperatures use the same unit and reference.

\paragraph{Modeling, valuation, and selection.}
The matched controller uses the plant's $r$ and $g$, a fixed correction gain $0<\kappa<1$, desired temperature $T^*$, and effort weight $\lambda_a\geq0$ with units of temperature squared. Its complete normal-cycle update is
\begin{equation}
\begin{aligned}
\epsilon_n&=y_n-p_n,&
\widehat x_n&=p_n+\kappa\epsilon_n,\\
B_n&=T_{\rm env}+r(\widehat x_n-T_{\rm env}),&
P_n(a)&=B_n+ga,\\
V_n(a)&=-\tfrac12[(T^*-P_n(a))^2+\lambda_a a^2],&
a_n&=\operatorname{clip}_{[0,1]}
 \![\frac{g(T^*-B_n)}{g^2+\lambda_a}],\\
T_{n+1}&=T_{\rm env}+r(T_n-T_{\rm env})+ga_n,&
p_{n+1}&=P_n(a_n).
\end{aligned}
\label{eq:thermo-controller}
\end{equation}
Clipping leaves values in $[0,1]$ unchanged, sends values below zero to zero, and sends values above one to one. Within the ME, $\epsilon_n$ is the Comparator's prediction error, $\widehat x_n$ the updated temperature estimate, $B_n$ its zero-heating forecast, and $P_n(a)$ the Simulator's forecast for candidate command $a$. The update corrects the old forecast toward the current reading, then predicts the effect of each candidate. The OF assigns $V_n(a)$ to the modeled candidate $(P_n(a),a)$, penalizing squared temperature error and effort. The Planning Engine (PE) selects its unique maximizing command, since the value is strictly concave: $V_n''=-(g^2+\lambda_a)<0$, where the double prime denotes the second derivative with respect to $a$. Finally, the selected command changes room temperature and its forecast replaces the old record. Prediction error $\epsilon_n$ differs from the goal discrepancy $T^*-P_n(a)$. The effort penalty is not a thermal-energy formula, and no optimal-estimation claim is made for $\kappa$. Denote this map from the present pair $(T_n,p_n)$ to the next pair by $F$.

The stored forecast $p_n$ and updated estimate $\widehat x_n$ belong to the thermostat's current model, while the ME operations that update and use them remain fixed in this example; Figure~\ref{fig:thermostat} denotes the matched heating gain by $\widehat g=g$. The old forecast is read before replacement; candidate valuation precedes action selection. An analytic rule can select the action without enumerating candidates; the comparison here also retains the stated intermediate operations and interventions.

\paragraph{Supported interventions distinguish retention from use.}
Let $s_n,w_n,b_n\in\{0,1\}$ control internal reading, writing, and outward access. Replace the relevant operations by
\begin{equation}
\begin{gathered}
(\epsilon_n,\widehat x_n)=
\begin{cases}
(y_n-p_n,\ p_n+\kappa(y_n-p_n)),&s_n=1,\\
(\bot,\ y_n),&s_n=0,
\end{cases}\\
p_{n+1}=\begin{cases}P_n(a_n),&w_n=1,\\p_n,&w_n=0,\end{cases}
\qquad
o_n=\begin{cases}p_n,&b_n=1,\\\bot,&b_n=0.\end{cases}
\end{gathered}
\label{eq:thermo-gates}
\end{equation}
Here a gate value of one enables its operation and zero blocks it; $o_n$ is the outward output and $\bot$ an absent value. Bypassing the internal read uses the current reading directly and evaluates neither record-dependent operation. Outward access reads the old record without affecting the update. Blocking writing retains a stale record, whose original forecast timing no longer matches the normal cycle. Write $F_{s,w}$ for the state update with read and write gates fixed at $s,w$. These gates must be supported by the realization; post hoc labels on an unchanged trajectory do not implement them.

For $T_{\rm env}=20$, $T^*=22$, $r=\kappa=1/2$, $g=1$, and $\lambda_a=1$, normal reading and writing give
\begin{equation}
F(21,20)=(21.375,21.125),\qquad
F(21,22)=(21.125,21.375).
\label{eq:thermo-contrast}
\end{equation}
The two initial states have the same room temperature and different stored forecasts; the commands are respectively $0.875$ and $0.625$ (Figure~\ref{fig:thermostat}b), producing different next temperatures. Thus the projection $\rho(T,p)=T$, which discards the record, cannot define an autonomous closed update on a domain containing both states. Read bypass instead gives command $0.75$ and successor $(21.25,21.25)$ in both cases. From $(21,20)$, blocking the first write leaves the first temperature unchanged; after normal operation resumes, the second temperature is $21.515625$, compared with $21.375$ when writing continued.

These contrasts are admitted by record interventions or initialization. In the noiseless matched system, $p_0=T_0$ implies $p_n=T_n$ thereafter: an initially correct forecast stays correct, and temperature alone determines the update on that invariant subset. The numerical states lie in the invariant square $[20,22]^2$. More generally, $I^2$ is invariant under all three gates for $I=[T_{\rm env},T_{\rm env}+g/(1-r)]$, meaning that both temperature and forecast stay in this interval. The estimate is in $I$, and each plant or forecast update lies between $T_{\rm env}$ and $T_{\rm env}+rg/(1-r)+g$. If commands are externally prescribed, the room also closes in $T$ conditional on those commands.

\paragraph{Recoding preserves the declared operations.}
For numerical temperatures in the chosen units, define the invertible recoding $\phi(T,p)=(T,c)$ with stored code $c=2p+7$. The recoded controller internally decodes $p=(c-7)/2$, writes the next code $c'=2P_n(a_n)+7$ when enabled, and otherwise retains $c$. For any admitted increment $q$, the record intervention $p\leftarrow p+q$ becomes $c\leftarrow c+2q$; outward access decodes the same content. Let $\widetilde F_{s,w}$ be the recoded state update with the same gates. Then
\begin{equation}
\widetilde F_{s,w}\circ\phi=\phi\circ F_{s,w}.
\label{eq:thermo-recoding}
\end{equation}
Updating and then recoding gives the same state as recoding first and using the recoded update. Comparator, Updater, Simulator, valuations, and selected commands therefore correspond, with the same sampling clock. This algebraic comparison requires the decoder and transported operations within the realization; it does not demonstrate transfer to another physical carrier.

\Needspace{6\baselineskip}
\paragraph{Contraction supplies a structural error bound.}
\begin{proposition}[Thermostat contraction]
\label{prop:thermo-contraction}
For the matched, noiseless update~\eqref{eq:thermo-controller} with fixed parameters and normal reading and writing, $F$ is globally $r$-contracting in the following norm of a state difference $\Delta z=(\Delta T,\Delta p)$:
\begin{equation}
\|\Delta z\|_*=
\max\{|\Delta T|,|\Delta T-\Delta p|\}.
\label{eq:thermo-norm}
\end{equation}
\end{proposition}
The norm compares two runs using the larger of the absolute temperature difference and the absolute forecast-error difference. The proposition says that one update leaves at most $r<1$ times their previous discrepancy. In the proof, primes denote next-sample values and $\Delta$ before a state variable denotes the difference between two runs. The symbol $K$ there is a dimensionless gain factor, unrelated to program complexity; $d$ is the slope of clipping between the two candidate arguments.
\begin{proof}
Set $\delta=T-p$, $\eta=r(1-\kappa)$, $K=g^2/(g^2+\lambda_a)$, and $c_0=(1-r)T_{\rm env}$. Subtracting the two state updates gives $\delta'=\eta\delta$, including saturated commands. Also,
\begin{equation}
T'=c_0+rT+g\operatorname{clip}_{[0,1]}
\![\frac{g(T^*-c_0-rT+\eta\delta)}{g^2+\lambda_a}].
\label{eq:thermo-transformed}
\end{equation}
For two states, monotonicity and the unit Lipschitz bound of clipping give a secant factor $d\in[0,1]$ such that
\begin{equation}
\Delta T'=r(1-Kd)\Delta T+Kd\eta\Delta\delta,
\qquad \Delta\delta'=\eta\Delta\delta.
\label{eq:thermo-secant}
\end{equation}
Since $0<K\leq1$ and $0<\eta<r$, all coefficients are nonnegative. The first row sums to $r-Kd(r-\eta)\leq r$, and the second to $\eta<r$. The maximum norm in $(T,\delta)$ proves the claim.
\end{proof}

Equations~\eqref{eq:thermo-transformed}--\eqref{eq:thermo-secant} express the same update using temperature and forecast error $\delta=T-p$. The ambient contribution is $c_0$, while $\eta$ is the factor retaining forecast error. Clipping can flatten a response but cannot amplify it; the nonnegative coefficients then bound each new difference by $r$ times the previous maximum.

For an emulation with state $\widetilde z_n$, write $\widetilde z_{n+1}=F(\widetilde z_n)+e_n$, where $e_n$ is its additive update error at the same sampling interval. Let $\varepsilon_{\rm step}$ bound that error, $\|e_n\|_*\leq\varepsilon_{\rm step}$, and let $E_n=\|\widetilde z_n-z_n\|_*$ be the discrepancy from the exact state $z_n$. After $N$ updates, iteration gives
\begin{equation}
E_N\leq r^NE_0+
\varepsilon_{\rm step}\frac{1-r^N}{1-r}.
\label{eq:thermo-perturbation}
\end{equation}
The initial error $E_0$ decays geometrically, while accumulated step errors contribute the bounded second term. This concerns state discrepancy over duration $N\Delta$, not experiential discrepancy. Recoding requires transporting this norm; changing $\Delta$ changes $r$, $g$, and the error budget. Frozen writing or altered model parameters are not covered. With sensor error $\nu_n$ in $y_n=T_n+\nu_n$, modeled heating gain $\widehat g$, and additive plant disturbance $d_n$, normal operation instead gives
\begin{equation}
\delta_{n+1}=\eta\delta_n-r\kappa\nu_n+(g-\widehat g)a_n+d_n,
\label{eq:thermo-mismatch}
\end{equation}
so the next physical forecast error is the attenuated old error plus contributions from sensor error, heating-gain mismatch, and plant disturbance. It differs from the Comparator's error computed from the sensor reading.

Lean checks the contraction, policy, recoding, and error bounds; executable checks reproduce the intervention contrasts. This thermostat realizes the proposed record-and-reuse core. A human comparison requires identifying the relevant organization beyond this thermostat example. The example does not identify a sufficient organization for temporal experience: source attribution and further temporal relations remain candidates (Section~\ref{sec:subjective-duration}).

\subsection{Subjective duration from internally used change}\label{app:subjective-duration}
The duration hypothesis in main Section~\ref{sec:subjective-duration} concerns activity between two events represented by the agent, which may themselves be marked by internal reports. The proposed feature is how much time seems to elapse, distinct from the sense of continuing to be. Producing or revising reports, using earlier records to update other model contents, and evaluating counterfactual continuations can contribute different amounts. Let $c$ be an increasing reference-clock reading, and let $c_a,c_b$ mark the endpoints of the interval $I=[c_a,c_b]$ between these events. A candidate internal duration signal $s_{\rm dur}(I)$ is
\begin{equation}
 s_{\rm dur}(I)=B(I)+\alpha U(I)+\beta P(I),\qquad
 \alpha,\beta\ge0.
 \label{eq:subjective-duration}
\end{equation}
The signal adds baseline activity $B(I)$, a weighted amount of model updating $U(I)$, and a weighted count of internally used counterfactual evaluations $P(I)$. The nonnegative coefficients $\alpha,\beta$ set their contributions; this is a proposed relation, not an established law. Prespecify disjoint sets of evidence- or retrieval-driven update events $\mathcal U_I$ and internally used counterfactual evaluations $\mathcal P_I$. For represented states $q_i^-,q_i^+\in Q$ before and after update $i$, with $Q$ the retained state space of the selected organization, define
\begin{equation}
 U(I)=\sum_{i\in\mathcal U_I}w_i\,d_Q(q_i^+,q_i^-),
 \qquad P(I)=\sum_{j\in\mathcal P_I}v_j.
 \label{eq:duration-events}
\end{equation}
Here $d_Q$ measures change in modeled content, beliefs, or records, and $w_i,v_j\ge0$ are specified weights for update $i$ and evaluation $j$. The first sum adds weighted sizes of represented changes; the second adds the weights of the counterfactual evaluations actually used. Planning contributes only through retained consequences: a simulation or planning loop enters $P(I)$ when its use leaves a trace in the selected organization, such as an updated plan, value, or count, and contributes nothing otherwise. A stressful interval therefore lengthens the signal only when it increases such evaluations and $\beta>0$. The metric or divergence must be transported with permitted changes of coordinates. Event boundaries and weights are fixed independently of solver steps and duration judgments; a planning event is not counted again as an update. The nonnegative term $B(I)$ accumulates other specified activity within the agent, in the same signal units. The coefficients supply units and relative weights; setting $B(I)=0$ assigns the entire signal to updating and planning.

A stricter report-count hypothesis uses $s_{\rm dur}(I)=\gamma N_R(I)$, where $N_R(I)$ counts specified report-creation or revision events between the endpoints whose outputs enter subsequent modeling, and $\gamma>0$ sets the unit. The hypothesis makes the signal proportional to that count, with $\gamma$ a fixed contribution per event. This restricted model assumes equal contributions and omits internally used changes that create no new report. Copying a record or subdividing a numerical update adds no event unless it changes the selected agent organization. Reused, cached, and parallel operations require an accounting rule fixed before fitting. These measures do not quantify algorithmic novelty: repeated, compressible activity can still contain distinct represented events.

\begin{figure}[htbp]
\centering
\includegraphics[width=\textwidth]{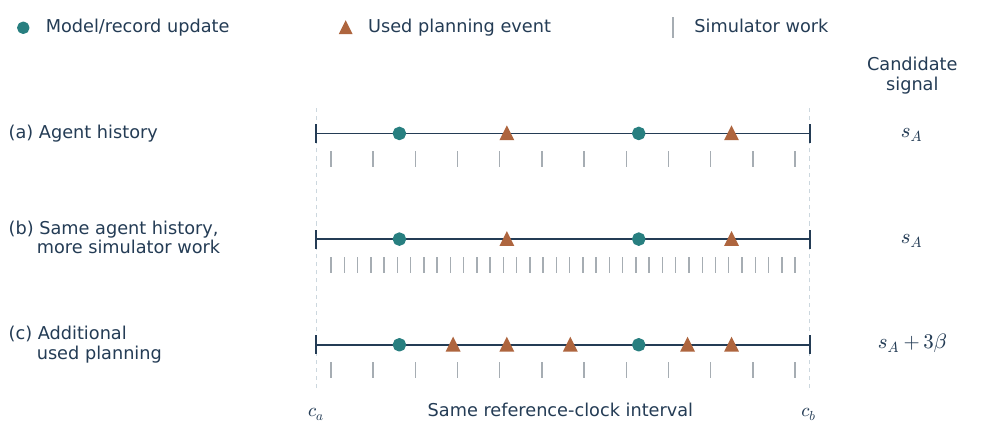}
\caption{Agent activity and simulator work in the proposed duration signal. Teal circles denote specified model or record updates, orange triangles denote internally used counterfactual evaluations, and gray ticks denote simulator operations. All rows span the same reference-clock interval. (a) The selected agent history gives signal $s_A$ under Eq.~\eqref{eq:subjective-duration}. (b) Extra simulator work leaves that history and its signal unchanged. (c) With the same $B$ and $U$, three additional planning events of unit weight increase the signal by $3\beta$. The diagram illustrates the model's conditional predictions, not a measured experiential effect.}
\label{fig:duration-events}
\end{figure}

\begin{figure}[htbp]
\centering
\includegraphics[width=\textwidth]{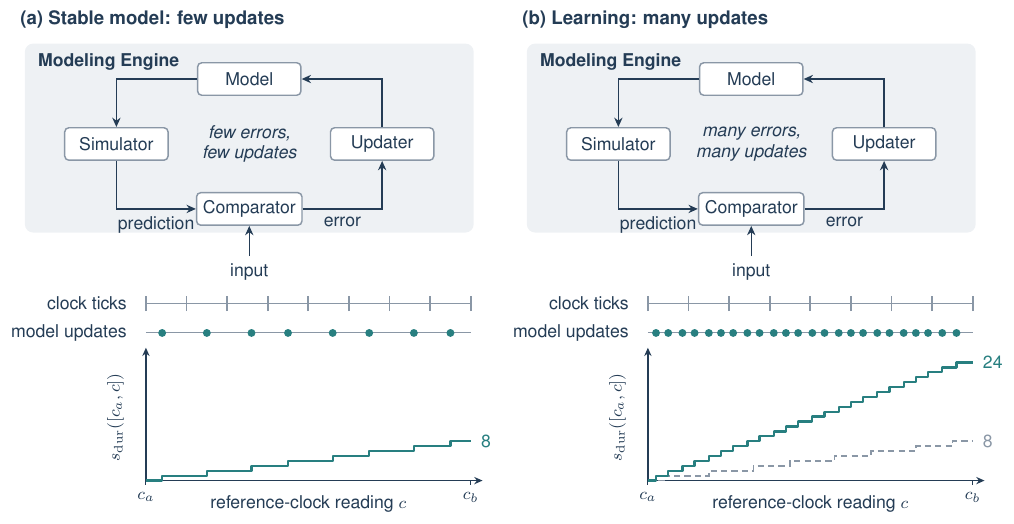}
\caption{Model updating in the proposed duration signal. Gray ticks mark reference-clock readings and teal dots mark retained model updates. In this example, the model undergoes 8 updates in (a) and 24 during learning in (b), over the same interval $[c_a,c_b]$. Each update contributes the same positive increment, with baseline and planning contributions set to zero in Eq.~\eqref{eq:subjective-duration}. The curves accumulate these increments as $s_{\rm dur}([c_a,c])$; the dashed curve repeats (a). The final signal is three times larger in (b). Applying this hypothesis to childhood requires testing the assumed increase in retained updating and its relation to duration judgments. Schematic; no data.}
\label{fig:learning-duration}
\end{figure}

Figure~\ref{fig:duration-events} contrasts additional activity within the agent with extra work performed only by its simulator. Figure~\ref{fig:learning-duration} applies the accumulation rule to learning: over the same reference interval, more retained updates give a larger signal.

The reference clock labels the interval; it does not supply subjective duration independently of the agent's activity. If the baseline activity has a rate $r_{\rm base}(c)\ge0$ relative to this clock, then $B(I)=\int_{c_a}^{c_b}r_{\rm base}(c)\,dc$. A constant rate $r_{\rm base}=r_0$ gives $B(I)=r_0(c_b-c_a)$ as a special case. The rate must correspond to an internally realized process: if that activity stops while the reference clock advances, its contribution is zero. Under a smooth clock reparameterization $\widetilde c=\phi(c)$ with $\phi'(c)>0$, the corresponding rate satisfies $\widetilde r_{\rm base}(\phi(c))=r_{\rm base}(c)/\phi'(c)$, leaving the accumulated contribution unchanged. The event-based quantities $U(I)$ and $P(I)$ likewise concern the same agent history under either parameterization.

Duration judgments require an independently calibrated readout of $s_{\rm dur}$. Prospective and retrospective timing differ in whether timing is anticipated during the interval; reporting delay is a separate factor. Retrospective estimates require a specified reconstruction from records available at recall, so forgetting can change a later judgment without changing the intervening activity. Felt passage, temporal resolution, and continuity of self-experience are distinct outcomes. Attention, arousal, retention, and report access require controls.

Accumulation of salient perceptual changes provides a precedent in a visual-classification model \citep{roseboomPerceptualClassificationTime2019} and predicts trial-by-trial duration biases from visual-cortex activity \citep{shermanSubjectiveTimeBrain2022}. A predictive-processing model also incorporates attention and episodic memory \citep{fountas2022}. These studies motivate the change and memory components; they do not establish the proposed planning contribution or the report-count hypothesis. Compare the prespecified positive planning contribution with $\beta=0$, and test the equal-contribution report count against the weighted model on held-out data.

\subsection{Incomplete closure and agency}\label{app:leaky-agency}

Omitted variables can affect modeling, valuation, and record updates, leaving several next states possible for an agent and an observer restricted to the same retained state and input. This incomplete closure differs from limited prediction of exactly closed dynamics. A conditional transition law can nevertheless close exactly; omitted influences can also produce memory (Section~\ref{sec:approx-preservation}). Even with deterministic closure and a supplied state, an agent may lack the time or memory to compute a prediction before acting. Undecidability is different again: no uniform algorithm answers every open-ended question in a sufficiently expressive family, such as whether a specified event ever occurs. This does not preclude finite-horizon simulation under the paper's effective-evolution assumptions. Algorithmic-emergence results further constrain discovery of compressive models \citep[Sections~3 and~8.1]{ruffiniAlgorithmicEmergence2026}.

These unresolved influences motivate the proposed connection to experienced uncertainty or openness of choice in main Section~\ref{sec:leaky-agency}. For an account of felt openness based on a self-model, representations of alternatives and authorship are further candidate relations. Equation~\eqref{eq:weak-coupling} illustrates omitted causal influence without indeterministic physics. Schurger and colleagues model how spontaneous fluctuations affect the timing of self-initiated movement, rather than the origin of felt freedom \citep{Schurger2012Accumulator}. Testing the proposed connection requires relating omitted influences to action selection, self-prediction, and agency reports; prediction error, unpredictability, and experienced choice remain distinct.

Agent operations may suppress or tolerate unresolved influences. An agent that learns its informational limits can represent possible continuations while retaining useful probabilistic predictions. It can remain responsive to represented reasons and objectives without complete access to the influences on its decisions. Comparing this proposed feature therefore includes how those influences enter valuation, planning, and records, with the relevant state or history marked.

\subsection{Relation to access, higher-order, and self-model theories}
\label{app:theory-comparison}

The proposed reporting organization intersects several theories without reproducing their criteria. Global neuronal workspace accounts emphasize widespread availability of content to multiple consumer processes \citep{Mashour2020}; an internal report as defined here requires content-sensitive use but need not be globally broadcast. Higher-order theories connect consciousness of a first-order state to an appropriate representation of that state \citep{Brown2019}. A report about the world need not have this higher-order content. Self-model theory concerns the organization of phenomenal self-representation \citep{Metzinger2003}, whereas attention-schema theory specifically proposes a model of attention \citep{Graziano2015}. Neither is equivalent to every self-model admitted by the broader informational criterion above. \citet{Dehaene2017} distinguish global availability from self-monitoring; these are candidate operations to examine, rather than direct equivalents of our AR and AS classes. Recurrent-processing accounts distinguish visual experience from mechanisms required for wider access and report \citep{Lamme2006}, providing a further comparison for the separation of experience and reporting. Under H0, the listed organizations concern particular experiential features rather than prerequisites for all SE. The preservation framework asks which of their proposed relations must be retained for a specified feature and how to compare their realization under changes of grain, implementation, and state or history.

\subsection{Amnesia constrains hypotheses about temporal experience}
\label{app:amnesia}

Tulving associates episodic recollection with autonoetic awareness, the experience of oneself in subjective time \citep{Tulving2002}. The hypothesis about temporal experience here concerns internally used representations of a past at a specified timescale, which need not be episodic recollections. K.C.'s profound autobiographical episodic-memory impairment therefore constrains, rather than settles, the hypothesis \citep{Rosenbaum2005}. Preserved temporal concepts and future-regarding decision capacities show that episodic recollection can dissociate from other temporal abilities \citep{Craver2014}; these capacities should not be identified with the targeted feeling of continuity without further evidence. C.W.'s repeated assertions of having only just awakened, and his rejection of earlier diary entries as records of prior consciousness, supply a different constraint \citep{Wilson2008}. They document retrospective beliefs under severe amnesia, not the absence of experience when those entries were written. Neither case establishes elimination of all relevant internally used past-directed representations, including short-timescale information. The proposed necessity test must therefore specify record type and timescale, distinguish recollection and temporal knowledge from experienced continuity, and assess whether preserved or reconstructed content could still support the feature. These cases motivate such distinctions without establishing sufficiency of any retained memory system.

\section{Emulation targets and sources of structure}\label{app:comparison}

The transformation examples below specify how neural trajectories, learned representations, and experiential similarity judgments can be compared. Table~\ref{tab:evidence-targets} records the relations and limitations supported by each cited study.

\subsection{Geometric relations require specified transformations}
\label{app:geometry}

Fekete and colleagues connect experience to trajectory-space geometry and topology, requiring component, state, and transition correspondences across possible initial states and inputs under specified environmental conditions \citep{FeketeVanLeeuwenEdelman2016}. The selected transformation class therefore determines which aspects of such a comparison are retained.

A homeomorphism preserves topology; an isometry, or a coordinate change transporting the metric, preserves distances, angles, and curvature. Conjugacy preserves fixed points, periodic orbits, and other dynamical relations under the specified clock. Symmetry and hierarchy require maps respecting actions and relations between levels. Accordingly, an invariant set stays within itself under evolution, a conserved quantity stays constant along a trajectory, and a structural invariant is unchanged by an allowed redescription.

Comparing a generative model's latent space, a neural attracting set, a quotient, or a reconstructed manifold requires explicit maps and the corresponding closure and support conditions. Equivariance alone does not imply conservation. For smooth dynamics $\dot x=F(x,u)$, let $x$ denote the state, $F$ its velocity field, $u$ the input, and $p$ a smooth readout with derivative $Dp$. A regular level $p(x)=c$, the states sharing a fixed readout value $c$, is invariant along existing solutions if $Dp(x)F(x,u)=0$ throughout that level for every admissible input value. This condition says that evolution does not change the readout, so a trajectory starting on the level stays there. With state dimension $n$ and derivative rank $r$, the level has dimension $n-r$: fixing $r$ locally independent readout values leaves that many fewer degrees of freedom. Attraction and small residual dimension need further assumptions.

Exact closure can discard topology. Let two angles modulo $2\pi$ have dynamics $\dot\theta_1=u_1$ and $\dot\theta_2=u_2$. Here $u_1,u_2$ are angular-velocity inputs. Their state space is a torus. Projection onto $\theta_1$ gives the closed circle dynamics $\dot\theta_1=u_1$ while reducing the number of independent loops from two to one. By contrast, an invertible re-embedding of a circle preserves its topology. Thus an admissible reduction need not retain every invariant of the source.

Topology also leaves dynamics open. On the same circle, $\dot\theta=0$ retains an initial angle and $\dot\theta=1$ continuously rotates it. The flows cannot be conjugate because the first fixes every point and the second fixes none. Moreover, a circle of possible contents does not identify the current content. A comparison of particular experiences must include the marked state or trajectory, readout, and relevant inputs and interventions.

\paragraph{Orientation, records, and access.}\label{sec:orientation}

For the orientation comparison in main Section~\ref{sec:orientation-tests}, consider an agent viewing an oriented object that is briefly hidden. A minimal model distinguishes its current orientation estimate $\theta$ from a separately writable record $\mu$, which can retain an earlier orientation after the estimate changes. The model separates retention, recording, and outward access, but includes no downstream predictor or action selector that uses the record:
\begin{equation}
\dot\theta=u(t),\qquad
\dot\mu=\gamma w(t)\sin(\theta-\mu),\qquad \gamma>0.
\label{eq:orientation-model}
\end{equation}
Both variables are angles modulo $2\pi$, and $t$ is modeled time. The input $u$ updates the estimate, the control $w\in\{0,1\}$ enables writing, and $\gamma$ sets the writing rate. During occlusion, setting $u=0$ retains the estimate, while $w=0$ freezes the separate record. With writing enabled and a fixed estimate, the record approaches it except from the antipodal unstable equilibrium. In the agent interpretation, which identifies functional roles implicit in the dynamics, $\mu$ models the tracked content and the sine term acts as a Comparator, so these equations describe a modeling-and-recording subsystem.

Separate readouts reveal what each grain retains. An immediate judgment reads $(\cos\theta,\sin\theta)$; delayed recall reads $(\cos\mu,\sin\mu)$ when external access $b\in\{0,1\}$ is enabled and returns a missing-output symbol otherwise. Keeping only $\theta$ gives a closed description sufficient for the immediate judgment. Recall also requires $\mu$: identical current estimates can accompany different records. Holding $\theta$ through occlusion already preserves information, while $\mu$ adds a separately writable record. Changing $b$ controls external access without changing either state.

The writing law reads $\mu$ to update the record, but no downstream prediction or action process consumes it. Studying that further reuse requires an additional operation. An extension could make the record affect $\theta$, potentially breaking the orientation-only closure, or affect another modeling state while leaving that projection closed under evolution and reuse. In the latter case, closure survives but the projection still discards the record distinctions and their use. For the narrower feature of experienced orientation continuity, one hypothesis assigns the feature to marked $\theta$ dynamics and treats $\mu$ as supporting later recollection; another makes internal reuse of $\mu$ necessary. Comparing them requires the extension and evidence that separates experiential change from changed reporting.

A quantitative orientation example related to main Section~\ref{sec:orientation-tests} contrasts topology with flow. Let $\theta_*$ be the fixed preferred orientation, $\kappa>0$ the drift rate, and $\delta(t)=\theta(t)-\theta_*\in(-\pi,\pi)$ the signed angular displacement. Then $\dot\delta=-\kappa\sin\delta$ gives
\begin{equation}
\tan\frac{\delta(t)}{2}=e^{-\kappa t}\tan\frac{\delta(0)}{2}.
\label{eq:orientation-bias}
\end{equation}
The transformed displacement $z=\tan(\delta/2)$ obeys $\dot z=-\kappa z$: it decays exponentially from its initial value at time zero. Thus every initial displacement in this interval approaches zero; the excluded antipodal point is an unstable equilibrium. Close to zero, $\delta(t)\approx e^{-\kappa t}\delta(0)$ says that the angular error itself decays approximately exponentially. The unperturbed law retains every initial point, while the perturbed law has one stable and one unstable equilibrium. Their common circle topology thus coexists with different flows and delay-dependent predictions. Interpreting this drift as perceptual bias adds the stated correspondence between $\theta$ and perceived orientation.

\subsection{Dynamical and learned comparisons preserve different relations}
\label{app:evidence-table}

The following constructions distinguish predictive-state closure, composition, and embedding relations. Table~\ref{tab:evidence-targets} also catalogs the connectomes and neuron-resolved models discussed in main Section~\ref{sec:comparison-targets}.

\paragraph{Spatial relations and learned transformations.}
Sensorimotor constructions recover aspects of spatial organization without a prescribed sensory encoding. From the relation between motor outputs and sensory inputs, an algorithm attached to an unknown body in an unknown world recovers the dimension of the rigid group of physical space and its subgroups \citep{philipona2003,philipona2004}. A naive agent recovers spatial topology and metric from the displacements it can compensate, within the limits of its sensors and degrees of freedom \citep{laflaquiere2018}. Pooling over transformed templates constructs invariant representations under specified assumptions \citep{anselmiUnsupervisedInvariant2016}. LieGG and related methods extract approximate symmetry generators from trained networks \citep{Moskalev2022-qf,dehmamy2021,yang2024,hu2025,otto2023}; related methods recover conservation laws from trajectories \citep{kaiser2018,liuTegmark2021}. These results distinguish constructed invariances, empirically extracted relations, and conditional recovery claims. Their use as realized comparison signatures depends on support in the system's readouts, transformations, or dynamics.

\paragraph{Predictive closure from observation histories.}
LLMs learn from speech and written records. Speech recording samples and quantizes sound; transcription retains linguistic content. Tokenization can preserve text exactly, although the full pipeline maps distinct neural and bodily histories to the same sequence. Pooled records capture corpus regularities rather than one person's neural dynamics.

For sequence prediction at fixed trained parameters, let $w$ be an admitted token history and $E(w)$ its retained predictive state under encoding $E$. Prompts, position, accessible memory, and other update requirements belong in this state or its conditioning. For a next token $y$, let $wy$ denote concatenation, $p$ the source next-token law, $\widehat p$ the learned law, and $U$ the state update. Total-variation distance $d_{\rm TV}$ is the largest absolute difference between the two laws' probabilities for any set of next tokens; the dot below ranges over possible next tokens. With nonnegative prediction tolerance $\varepsilon_{\rm pred}$, the closure target is
\begin{equation}
\begin{gathered}
d_{\rm TV}\!\left(p(\cdot\mid w),\widehat p(\cdot\mid E(w))\right)\leq\varepsilon_{\rm pred},\\
E(wy)=U(E(w),y).
\end{gathered}
\label{eq:predictive-closure}
\end{equation}
The first line bounds disagreement in next-token probabilities. The second says that the retained state can be updated from its current value and the new token, without recovering discarded history. Both requirements must hold over the declared histories and continuations. Keeping the full history makes recursive updating trivial; predictive accuracy remains a separate requirement. At zero error the two requirements reproduce finite continuation laws. Next-token loss trains toward this sufficiency \citep{deletangLanguageModelingCompression2024a}, but average accuracy does not establish the uniform bound; held-out continuations, omitted-history tests, and horizon-dependent errors assess it.

\paragraph{Descriptions of composition.}
Multiscale compression offers another route. \citet{elmoznino2026compositional} assign minimum-description-length (MDL) models to hierarchical data and define conditional novelty as \(C_v=K(m_v\mid m_{v_1},\ldots,m_{v_k})\), where \(m_v\) is the selected model at node \(v\), \(v_1,\ldots,v_k\) are its \(k\) children, and \(K\) is conditional prefix Kolmogorov complexity under fixed coding conventions. Thus \(C_v\) counts the extra description bits needed to specify the parent model once its child models are supplied. We propose applying MDL to operational programs: component models, interfaces, composition rules, and reduction maps constitute the candidate structure, annotated by conditional complexities. Maps must satisfy declared closure and preservation of admitted operations; an algorithm class additionally requires invariance under the chosen program equivalence.

\paragraph{Relations extracted from embeddings.}
Shared relations need not include a predictive law. In Huh and colleagues' neighborhood comparison \citep{huhPlatonicRepresentationHypothesis2024}, let $\mathcal D$ index matched observations and let $\varphi_A(x),\varphi_B(x)$ be the embeddings of observation $x\in\mathcal D$ in models $A,B$. Declared distances and neighborhood sizes define relations $R_A,R_B$, linking each observation to its selected neighbors. The structures $\Struct_A=(\mathcal D,R_A)$ and $\Struct_B=(\mathcal D,R_B)$ consist of the same indexed items with each model's neighborhood links. Comparing their overlap asks whether the models regard the same items as neighbors, despite different embedding dimensions and coordinates. Distance agreement is stronger; update and intervention correspondences require dynamical comparisons.

\begingroup
\footnotesize
\renewcommand{\arraystretch}{1.1}
\begin{longtable}{@{}>{\raggedright\arraybackslash}p{.22\textwidth}>{\raggedright\arraybackslash}p{.36\textwidth}>{\raggedright\arraybackslash}p{.36\textwidth}@{}}
\caption{Comparison targets and their evidential scope. No entry by itself establishes an experiential correspondence.}\label{tab:evidence-targets}\\
\toprule
Study & Object and finding or theoretical role & Scope in the present comparison \\
\midrule
\endfirsthead
\multicolumn{3}{l}{\textit{Table~\thetable\ continued}}\\
\toprule
Study & Object and finding or theoretical role & Scope in the present comparison \\
\midrule
\endhead
\bottomrule
\endfoot
\multicolumn{3}{@{}l}{\emph{Connectomes and neuron-resolved models}}\\
\citet{CookWholeAnimalConnectomes2019,Dorkenwald2023-ms,BergMaleCNS2026}
& Electron-microscopy connectomes map individual neurons and synapses in both adult sexes of \emph{C. elegans}, the adult female fly brain, and the male fly central nervous system, respectively.
& These anatomical maps constrain candidate dynamics; their functional validation is a further comparison, developed through the worm and fly examples in main Section~\ref{sec:comparison-targets}.\\
\citet{BillehMouseV1Model2020}
& Mouse V1 models compare compartmental and point-neuron descriptions against visual responses.
& The comparison tests two neuron-resolved modeling grains against responses; anatomy and dynamics remain distinct constraints.\\
\citet{MICrONSFunctionalConnectomics2025}
& MICrONS links anatomy and function in sampled mouse visual cortex.
& Correspondence concerns the sampled tissue and measured responses.\\
\midrule
\multicolumn{3}{@{}l}{\emph{Dynamical and experiential relations}}\\
\citet{castaldoRosettaStone2026,clusellaComparisonExactHeuristic2023}
& Neural-mass models connected by reduction, coordinate changes, and regime approximations; NMM2 approaches a static-transfer description with slow synapses and inputs.
& These connections preserve different information. Resonant and oscillatory responses can differ outside the approximation regime.\\
\citet{ruffiniStructuredDynamicsEntropy2025,ruffiniCompositionalSymmetry2025}
& Compositional transformations represented by Lie pseudogroups; exact tracking of static input restricts trajectories to a readout level set.
& Regularity and invariance are needed for an invariant manifold; attraction needs convergence. Changing inputs require tracking analysis. Symmetry alone gives neither conservation nor attraction.\\
\citet{ruffiniCrossFrequencyCoupling2026}
& Laminar-model comparison through prediction errors evaluated by signal-envelope coupling and gated by slower envelope-envelope coupling.
& A candidate neural realization of comparison, requiring an empirical mapping to the proposed agent role.\\
\citet{chaudhuriIntrinsicAttractorManifold2019,gardnerToroidalTopologyPopulation2022}
& Ring and toroidal structures reconstructed from neural populations.
& Reconstruction does not alone identify a latent model, attracting set, or closed quotient. Timing, transients, access, and stability remain separate requirements.\\
\citet{Moskalev2022-qf}
& Matrix Lie-group generators estimated from network derivatives on sampled inputs, with measured invariance.
& A specified transformation class, narrower than general Lie pseudogroups.\\
\citet{anselmiUnsupervisedInvariant2016}
& Pooling responses over transformed templates constructs invariant representations under the specified transformation and pooling assumptions.
& A construction for acquiring invariances, distinct from a measurement of correspondence between independently trained models.\\
\citet{Maheswaranathan2019Universality}
& Task-trained recurrent networks show similar fixed-point transition graphs, limit cycles, and local linearized dynamics across architectures.
& Graph comparisons omit detailed transients and geometry and exclude networks with nonmodal fixed-point counts (less than 10\%). Systematic local dynamical differences remain; no global conjugacy is established.\\
\citet{kawakitaMyRedYour2025}
& Similarity judgments for 93 colors aligned without color labels using Gromov--Wasserstein transport. Matches exceed chance within typical and atypical groups and are near chance between groups.
& Stimulus identities evaluate matches; the relations are report-derived. Testing H1 needs supporting neural relations and an independently constrained report model.\\
\citet{RobinsonMotionGeometry2026}
& Correlations between human visual-motion dissimilarity judgments and mouse V1 response distances for corresponding grating conditions, with mice awake or under light isoflurane.
& Item correspondences are supplied; label-free alignment is proposed as future work. The anesthesia result establishes neither the presence nor the absence of experience.\\
\citet{LeeYoungzieGlobalPhenomenal2026,OizumiBundleQualia2026}
& Mathematical descriptions distinguish relations within an experience, relations between whole experiences, and symmetry actions.
& Each choice specifies a different candidate signature. Invariant agreement constrains correspondence rather than establishing an experiential assignment.\\
\midrule
\multicolumn{3}{@{}l}{\emph{Predictive organization and human-task models}}\\*
\citet{schrimpf2021neural,goldstein2022shared}
& Linear readouts of language-model representations predict measured neural responses during comprehension.
& A constraint on the brain--model correspondence at the readout level; common closed dynamics require further evidence.\\
\citet{Doerig2025VisualLLM}
& Linear encoding maps from LLM caption embeddings predict visually evoked brain responses. Separate brain-to-embedding decoders support caption retrieval.
& Encoding and decoding are fitted maps with different directions. The result identifies recoverable scene-related information, without establishing an isometry or common closed dynamics.\\
\citet{liBLIP2022,rombachLatentDiffusion2022}
& Learned conditional image--language relations support captioning and generation.
& The comparison retains task-defined content. A completed task and a generator's internal denoising iteration are different steps.\\
\citet{deletangLanguageModelingCompression2024a}
& The relation between prediction and text compression motivates next-token learning as a route to predictive sufficiency.
& Our uniform closure target, Eq.~\eqref{eq:predictive-closure}, requires tests beyond average loss, including held-out continuations, omitted-history contrasts, and horizon-dependent errors.\\
\citet{shaliziComputationalMechanicsPattern2001,ShaliziMoore2025}
& Causal states group histories by their future-observation laws. Exactly sufficient recursive representations map to this common predictive organization.
& The source process and admitted histories must agree. Approximate comparisons specify continuation-law and update tolerances; intervention claims require corresponding tests.\\
\citet{shaiBeliefStateGeometry2024}
& Transformer activations represent beliefs about a known hidden generator, including information about longer futures.
& Controlled generator tasks support examination of predictive internal variables.\\
\citet{liEmergentWorldRepresentations2023}
& Interventions test the predictive use of learned board-state representations in Othello sequences.
& Evidence for internal use in a controlled task; no neural correspondence is established.\\
\citet{doshiTheoryPlatonicRepresentations2026}
& A belief-propagation predictor explains transformer similarity patterns across synthetic languages sharing a hidden grammatical hierarchy.
& Preprint; the setting is controlled, and similarity is distinguished from coordinate alignment.\\
\midrule
\multicolumn{3}{@{}l}{\emph{Representational agreement and operational transfer}}\\
\citet{huhPlatonicRepresentationHypothesis2024}
& Neighborhood agreement within vision and across vision--language representations.
& Cross-modal comparisons use paired image--caption data. Agreement concerns selected relations expressed in model-specific coordinates.\\
\citet{Wang2025Perceive}
& Mutual nearest-neighbor overlap compares text-only LLMs with vision and audio encoders on matched caption--sensory samples. Sensory prompts improve modality-specific alignment of activations averaged during generation.
& The improvement does not hold for single-pass embeddings. The comparison concerns sampled neighborhood relations. The 2025 preprint is listed by its authors as forthcoming in NeurIPS 2026.\\
\citet{balestrieroPlatonicRepresentationTheorem2026}
& For a finite world with injective renderings and a common symmetric positive-pair distribution, population minimizers share a spectral embedding of the normalized positive-pair kernel, up to an orthogonal transformation per modality. The objective uses squared-error prediction, an identity predictor, and centered hard-whitened embeddings; the kernel has an eigengap after the retained nonconstant directions (Theorem~1, Proposition~1).
& October 2026 preprint. These are population optima under the stated objective and common marginal, not a guarantee of training convergence; the experiments do not meet all theorem assumptions. The result identifies representational relations, without establishing update or intervention correspondence. A next-token model with a linear softmax head permits invertible linear changes of embedding coordinates compensated in the head (Proposition~4).\\
\citet{Yao2024PartialViews}
& Shared latent blocks are identifiable up to smooth invertible transformations from jointly observed partial views. Population objectives combine alignment with entropy maximization.
& Theorems~3.2 and 3.8 assume smooth invertible view mappings and a smooth latent density positive on the admitted space, with specified dimensional or selector conditions. Recovery allows entanglement within blocks; the result does not concern arbitrary independently trained encoders.\\
\citet{groegerAristotelianRepresentations2026,youStructureOverGeometry2026}
& Calibration for width and layer selection removes several convergence trends; neighborhood agreement persists. The latter preprint also finds spanning-tree agreement with weaker distance convergence.
& Relations concern sampled items. Agreement depends on the metric, calibration, and relation selected.\\
\citet{jhaUniversalGeometryEmbeddings2025}
& Translations learned from unpaired text-embedding samples recover corresponding content in tested model pairs, with access to a reference encoder.
& A static translation, distinct from a correspondence of the models' state updates.\\
\citet{huangCrossModelTransferability2025}
& Linear maps fitted to paired hidden states transfer concept-steering vectors; target behavior changes in the intended direction for most tested combinations.
& Paired alignment and intervention evidence concern the tested concepts, model pairs, and operations.\\
\citet{yuRepresentationAlignmentGeneration2025}
& Weak baseline alignment between diffusion transformers and a visual encoder increases with size and training; an alignment regularizer strengthens it and improves generation.
& Spontaneous overlap and deliberately induced alignment are separate results.\\
\citet{schnausSharedGeometryRosetta2026}
& An orthogonal map of unpaired text and image embeddings lets mapped captions condition an image-trained generator.
& November 3, 2026 revision (v3): coarse categories and scenes align more strongly than fine within-category distinctions; paired examples improve detail.\\
\end{longtable}
\endgroup

\subsection{Constructing agents from neural models}\label{app:neurosynthetic}

The agents proposed in main Section~\ref{sec:neurosynthetic-ai} turn the agent-to-brain mapping into a perturbable neural model. The tentative anatomical assignments below specify what such a construction must support.

\paragraph{Tentative assignments.}
The MDD account assigns the agent roles to distributed, overlapping systems \citep{ruffiniAlgorithmicAgentPerspective2024}: modeling, including comparison, updating, and simulation, to hippocampal, posterior cingulate, precuneus, and cerebellar systems; valuation to hypothalamic, amygdalar, orbitofrontal, and ventral striatal circuitry; and planning to prefrontal cortex and cortico-striato-thalamo-cortical loops. These are hypotheses about where operations are realized, not a parcellation: a region can serve several roles, and a role can span several regions. A population-level WBM that omits subcortical and neuromodulatory variables may therefore close as neural dynamics while lacking the states the roles need; those variables then enter the retained state, combining anatomical scales as in main Section~\ref{sec:biological-grain}.

\paragraph{What a construction includes.}
A construction includes anatomically differentiated populations and relevant subcortical structures, with recurrent coupling capable of supporting operations such as predictive coding. Sensory and motor interfaces close the loop through a real or virtual environment and supply counterparts to the admitted inputs and outputs of main Section~\ref{sec:closure}. Plasticity, neuromodulation, and timescales are chosen for target operations rather than fit to activity statistics. For the proposed human reporting organization, the construction also includes world- and self-models and pathways that make selected contents of modeling, valuation, and planning into internally usable reports. The case of temporal experience also includes persistent records and their writing, retrieval, and content-sensitive reuse.

The numerical solver advances the neural model; the agent's modeling and planning must run within the retained organization, so recovering the solver's generator (main Section~\ref{sec:recovery}) does not identify the agent. Symmetries and conserved quantities carried over from the data can constrain fitting and reduce parameter degeneracy \citep{ruffiniStructuredDynamicsEntropy2025,borgqvist2022}. Changing the solver clock preserves a proposed experiential feature only when internal history and the relevant body--world timing relations remain matched.

\paragraph{What the construction tests.}
Each assignment predicts how changing retained content or its read pathway, at fixed current input, changes prediction, valuation, or action. The record interventions of main Section~\ref{sec:orientation-tests} test these dependencies; outward narratives and investigator-readable logs alone do not establish internal use. A successful intervention establishes a structural relation; its experiential interpretation requires the supporting feature--structure assignment and H1, with experiential stability for approximate comparisons.

\section{Biological and computational objections}
\label{app:biology}

Brain emulation faces distinct questions about closure, effective approximation, experiential preservation, and practical feasibility. A target grain must support dynamics to the declared accuracy; H2 concerns effective approximation of those dynamics, while H1 concerns preservation of experiential features when the relevant realized organization is preserved. Time, memory, energy, and measurement precision constrain feasibility. Table~\ref{tab:candidates} separates retained source relations, additional implementing structure, and world interfaces for candidate emulators. Additional dynamics affecting retained variables must enter the model or its error bounds.

\begin{table}[htbp]
\centering\small
\renewcommand{\arraystretch}{1.14}
\setlength{\tabcolsep}{4pt}
\begin{tabularx}{\textwidth}{@{}>{\raggedright\arraybackslash}p{0.13\textwidth}>{\raggedright\arraybackslash}p{0.14\textwidth}YYY@{}}
\toprule
Candidate & Grain & Shared structure to establish & Omitted source / additional emulator structure & World interfaces \\
\midrule
Digital WBM / twin & Population, cellular, subcellular, or multiscale variables & Retained evolution law and responses to inputs, approximated within the declared tolerance & Omitted: source distinctions discarded by the reduction. Additional: numerical stages, program and storage organization, hardware dynamics. & Declared inputs and readouts; virtual body and environment or robotic coupling, with specified timing \\
\addlinespace
Analog WBM / twin & The same neural grains, mapped to physical dynamical variables & Retained law and selected coupling and timing relations, realized through device dynamics & Omitted: source distinctions discarded by the reduction. Additional: device dynamics and supporting circuitry outside the retained description. & Physical signal interfaces; virtual environment or robot, with calibrated rates and delays \\
\addlinespace
Language model & Tokens, with the context or history needed for prediction & Approximate continuation laws and predictive-state updates; further learned relations where established & Omitted: neural and bodily distinctions absent from the token description. Additional: learned architecture, internal operations, hardware dynamics. & Token input and output; optional tools, virtual-body interactions, or robotic coupling \\
\addlinespace
Perceptual or generative model & Pixels, patches, or other selected sensory variables, together with conditioning tokens & Conditional distributions, representational relations, and transformations of retained content & Omitted: source distinctions absent from the task representation. Additional: model architecture, inference or generation procedures, hardware dynamics. & Images, descriptions, or other sensory channels; optional virtual or physical feedback \\
\addlinespace
In-situ component replacement & Selected circuit, cellular, or subcellular states and interactions & Local evolution and coupling to the surrounding system & Omitted: source component details outside the selected role. Additional: replacement-device organization and its supporting mechanisms. & Neural, biochemical, and bodily exchanges within the host organism \\
\addlinespace
Biological replica or organoid & Selected cellular, tissue, or network organization & Dynamics, connectivity, and regulatory relations at the chosen grain & Omitted: source distinctions outside the selected description. Additional: the preparation's organization and history beyond the matched structure. & Stimulation and readout; bodily and environmental coupling determined by the preparation \\
\bottomrule
\end{tabularx}
\caption{Candidate realizations, their grains, and their world interfaces. The shared column states targets to establish, with closure, realization, and accuracy assessed on a declared domain. Omitted source details are not required by the comparison; they are not thereby proved absent or different in the emulator. World interfaces include exchanges across the chosen boundary and their timing. For the reporting hypothesis, the shared structure must also include the internal reports and their use, including retention and reuse where relevant, specified in main Section~\ref{sec:reports}.}
\label{tab:candidates}
\end{table}

Oscillatory neural networks illustrate analog computation through collective dynamics \citep{csaba_coupled_2020,todri-sanialComputingOscillatorsTheoretical2024}. Examples include phase-locked-loop models for pattern recognition, experimental ring circuits, and spin-torque networks that classify encoded vowels through synchronization \citep{hoppensteadtPatternRecognition2000,rietman_analog_2003,romeraVowelRecognition2018}. Amplitude modulation and cross-frequency coupling can implement prediction-error evaluation \citep{ruffiniCrossFrequencyCoupling2026}.

\subsection{Closed reductions and isomorphisms compare different objects}

Section~\ref{app:structure} distinguishes a closed reduction from an isomorphism. A closed reduction can merge source states while preserving their retained evolution under the admitted inputs; an isomorphism compares the retained structures through a bijection preserving the declared relations. Thus a computer's physical dynamics can support a discrete machine description whose program approximates a continuous neural model. A finite device has bounded storage; an ideal Turing machine allows unbounded growth. Neither supplies a bijection between finite configurations and all exact continuum states. Numerical comparison instead uses encoded approximations to retained states, with the relations, discrepancies, and domain specified.

\subsection{Turing approximation requires effective data and a uniform procedure}

H2 requires a uniform procedure, not merely the existence of close approximations. A real-valued quantity is Turing computable when one algorithm supplies a rational approximation at any requested positive rational error tolerance; for an evolution law, the procedure must work from the declared descriptions of initial conditions and inputs. Continuous data may be supplied by procedures that return increasingly accurate approximations. The state space, norm, horizon, and accessible outputs belong to the problem specification. For stochastic dynamics, the target may be a transition law or an observable distribution; reproducing the same individual random history is a different requirement.

Every real number, including a noncomputable one, has arbitrarily close rational approximations; what can fail is a uniform method for finding them from the available data. A finite horizon and nonzero tolerance therefore do not establish H2. A recorded history also leaves responses to untested initial states, inputs, and interventions undetermined.

For continuous, finite-dimensional ODEs on an effectively specified open domain, a unique solution is computable: computable equations and a computable initial state that determine exactly one solution yield a computable solution throughout its existence interval \citep{CollinsGraca2008}. Effective local Lipschitz bounds are one route to this conclusion \citep{GracaZhongBuescu2009}. Without uniqueness, computability can fail: Pour-El and Richards construct a computable right-hand side whose initial-value problem has several solutions, none of them computable on any closed time interval \citep{PourElRichards1979}. Every Lipschitz ODE, and more generally every model whose initial-value problems have unique solutions, lies outside the reach of that counterexample. These are sufficient conditions, not a definition of all computable dynamics. Uniform guarantees over a family of neural states and inputs require the corresponding effective control of that family. Chaotic sensitivity can demand increasingly accurate data and greater numerical resources as the horizon grows; it does not, by itself, make a well-posed, effectively specified finite-horizon problem noncomputable. A feasible error bound remains a separate question from computability in principle.

Noncomputability is not confined to infinite-time questions. The Pour-El--Richards wave example discussed by Weihrauch and Zhong has computable initial amplitude but a continuous, noncomputable amplitude at time one. Their analysis also establishes computability of wave propagation for specified differentiability and Sobolev representations \citep{WeihrauchZhong2002}. Thus the representation of the initial data, the regularity class, and the readout matter. Conversely, a computable trajectory need not yield an algorithm for every question about its future: Gra\c{c}a and colleagues construct analytic ODE examples with noncomputable maximal existence intervals \citep{GracaZhongBuescu2009}. Neither result licenses a blanket inference from continuity to hypercomputation.

\subsection{Super-Turing computation depends on the resources the model admits}

Here \emph{super-Turing computation}, or \emph{hypercomputation}, means computing a specified function that no Turing machine computes under the corresponding input and output convention. A standard example would be deciding, for every encoded program and input, whether that program halts. The claim concerns one procedure over the whole input family. Faster solutions to computable problems, unpredictable trajectories, and a continuum of possible states do not establish it. A physical claim must additionally explain how inputs are prepared and outputs obtained with the stated reliability \citep{Piccinini2011PhysicalCT}.

Seth lists ``post-quantum super-Turing'' computation among possible forms of computational biological naturalism without specifying a model or a function beyond Turing computation \citep[Sect.~5.3]{sethConsciousArtificialIntelligence2025}. Blum and Blum challenge both the analog and quantum suggestions in their commentary \citep{BlumBlumSeth2026}. The neural-network example makes the extra resource explicit.

In the recurrent saturated-linear model of Siegelmann and Sontag, rational weights yield Turing-equivalent computation, whereas unrestricted real weights permit more \citep{siegelmannComputationalPowerNeural1995,SiegelmannSontag1994}. In polynomial time, real-weight networks recognize exactly $\mathrm{P/poly}$: the languages decided by a polynomial-time Turing machine given a polynomial-length advice string depending only on input length. Such advice need not be computably generated and can encode undecidable answers.

Their finite-run truncation result shows how this information enters the computation. With suitably modified output units, a number of parameter and state bits proportional to the run length suffices to preserve the binary answers, while the internal real-valued states are approximated \citep[Lemma~4.2]{SiegelmannSontag1994}. A Turing machine supplied with those parameter approximations can reproduce the answers. With computable weights, the approximations can themselves be generated algorithmically, though possibly at substantial cost. Super-Turing power in this model therefore requires noncomputable parameter information accessible at increasing precision across the task family.

Noise limits this power in specified models. Maass and Orponen show that discrete-time analog systems with fixed bounded finite-dimensional state space, their piecewise equicontinuous noise kernels, and a fixed reliability margin recognize only regular languages over a finite input alphabet, those recognized by finite-state automata \citep{MaassOrponen1998}. An indefinitely extensible memory lies outside these assumptions, which do not cover every noisy physical system. This gives a model-specific restriction, not a general derivation of the physical Church--Turing thesis from finite energy or biological noise. A neural hypercomputation proposal must explain how its required distinctions survive preparation, dynamics, and readout errors.

Other proposals invoke different resources. Relativistic examples use spacetime structures in which an observer can receive information from an infinite computation within finite proper time \citep{Hogarth1992Eternity}. Their physical applicability raises questions about spacetime, signaling, and observation, rather than only the precision of a neural weight. Such proposals prevent reducing every hypercomputation claim to one infinite-precision argument. By contrast, appropriately specified polynomial ODE models characterize conventional polynomial-time computation when cost is measured by trajectory length \citep{Bournez2017}. Continuous evolution is compatible with ordinary computability as well as with mathematical models that admit stronger resources.

\subsection{Randomness and quantum speedup require separate comparisons}

Randomness changes the target from a deterministic output to a distribution or a success criterion. In a classical machine with effectively specified transition probabilities, a known finite time bound, and an acceptance probability separated from one half by a fixed positive margin, enumeration of the finite computation tree determines the answer to sufficient accuracy. The cost can be large. An infinite random sequence may itself be noncomputable, but producing such a sequence is not a method for answering a prescribed noncomputable decision problem. Noncomputable probabilities or additional oracle access would change the assumptions.

Standard quantum computation likewise separates computability from efficiency. A finite circuit with computably specified gates and initial state has classically approximable output probabilities, potentially at substantial cost. In the uniform model with polynomial-time-computable transition amplitudes, Bernstein and Vazirani establish $\mathrm{BQP}\subseteq\mathrm{PSPACE}$ \citep{BernsteinVazirani1997}. Here $\mathrm{BQP}$ denotes decision problems solvable in quantum polynomial time with bounded error, and $\mathrm{PSPACE}$ those solvable classically using memory bounded by a polynomial in input length. The inclusion says that every problem in the first class is in the second; it bounds classical memory, not necessarily runtime. It asserts neither the absence of quantum advantages nor the physical interchangeability of quantum systems and their classical simulations. If an experiential hypothesis requires quantum relations such as entanglement, whether a classical implementation realizes those relations belongs to the structural comparison. Computability of their predicted statistics does not settle it.

\subsection{Finite local information yields computable response families}
\label{app:gandy-conditional}

Uniformly bounded information capacity in complete local states excludes noncomputable total response tasks for the deterministic mechanisms specified below. The argument connects an established AIT characterization of response families with a finite-alphabet simulation result; it establishes neither the physical packing premise nor H1 or H2. A dedicated treatment develops this synthesis and its extension to reliably accessible information \citep{ruffiniPhysicalComputationFiniteInformation2026}.

Fix an optimal conditional prefix machine and write $K(x\mid z)$ for its minimum program length in bits producing the finite string $x$ given background $z$; $K(x)$ omits that background. Integer and tuple conditions use fixed effective binary encodings. For a total binary task $f:\mathbb N\to\{0,1\}$, which assigns an answer to every nonnegative integer input, let $A_f=f(0)f(1)\cdots$ and let $A_f{\upharpoonright}n$ be its first $n$ answers. Define $\mathcal J(f)$ as the worst-case description length of these finite answer tables when their length is supplied. Meyer's characterization gives
\begin{equation}
\mathcal J(f):=\sup_{n\geq1}K(A_f{\upharpoonright}n\mid n),
\qquad f\text{ computable}\ \Longleftrightarrow\ \mathcal J(f)<\infty.
\label{eq:ait-response-complexity}
\end{equation}
This says that the task is computable exactly when one finite description-length budget suffices for every finite answer table, regardless of its length. The table-generating program may vary with $n$; its length must remain uniformly bounded. The plain-complexity result is attributed to Meyer by \citet{Loveland1969}; see also \citet{DurandShenVereshchagin2002}. Its prefix version follows because plain complexity is bounded above by prefix complexity plus a constant, while a computable sequence has a fixed prefix-generating program. Thus noncomputability implies $\forall B\in\mathbb N\,\exists n:\ B<K(A_f{\upharpoonright}n\mid n)<\infty$: every proposed finite bit budget $B$ is exceeded by some answer table, although each individual table has a finite description. These complexities need not grow monotonically or linearly. Conditioning on $n$ matters; this criterion differs from $K$-triviality, which bounds unconditional prefix complexity by $K(n)+O(1)$.

The physical hypothesis is finite algorithmic-information packing in bounded spacetime, expressed here as a local-state capacity premise. Fix a bounded cell $R$, one finitely specified local resource budget $b$, and its set $S(R;b)$ of admissible complete causal states. A faithful finite-string coding $s\mapsto\sigma_D(s)$ assigns distinct codes to distinct states $s$; $D$ specifies the coding. The finite descriptions $D$ and $b$ contain no oracle. Let $\mathcal I_{\rm alg}(R;b)$ denote the worst-case conditional description complexity among these state codes, and require
\begin{equation}
\mathcal I_{\rm alg}(R;b):=\sup_{s\in S(R;b)}K(\sigma_D(s)\mid D,b)<\infty.
\label{eq:ait-local-packing}
\end{equation}
The inequality requires one finite bit bound for every admissible complete state of the cell, with the coding and budget already supplied. It is stronger than requiring a finite description of each state separately. Completeness includes parameter information and every local distinction affecting subsequent behavior. The alphabet, coding, and budget are fixed across inputs and stages. With this injective coding and optimal machine, uniform boundedness is equivalent to finiteness of the state family.

Consider a classical mechanism with \textbf{(a)} one homogeneous deterministic rule; \textbf{(b)} a fixed finite neighborhood and ordinary finite-stage execution before each recognized answer; and \textbf{(c)} effective preparation, neighborhood construction, completion, and readout, with all supplied information and assistance accounted for. Every input must eventually receive a recognized answer at a finite stage, and every recognized answer must equal $f$ on that input. A lattice realization starts with finite support against a quiescent background. Writing $S$ for $S(R;b)$, Eq.~\eqref{eq:ait-local-packing} makes this local alphabet finite: finitely many bounded-length programs yield only finitely many codes. With $r$ sites in each neighborhood, the fixed rule $\delta:S^r\to S$ maps their $r$ current states to the site's next state. It is a finite table, hence computable. Effective iteration and search for a recognized correct answer then compute $f$. This is a finite-alphabet instance of the Gandy approach \citep{gandyChurchsThesisPrinciples1980,ArrighiDowek2012}.

A finite description $m$ specifies the table and the preparation, geometry, and readout algorithms. A fixed interpreter runs the first $n$ inputs and concatenates their answers, giving the paper bound
\begin{equation}
K(A_f{\upharpoonright}n\mid n)\leq K(m)+O(1)
\quad\text{for every }n.
\label{eq:ait-response-bound}
\end{equation}
The same mechanism description suffices to generate every requested initial answer table. Here $K(m)$ measures the bits needed to specify that description, and $O(1)$ is a fixed coding-and-interpreter overhead independent of $n$. Runtime and global memory may grow with input; no stopping-time bound need be known. For a fixed faithful coding, (a)--(c), and these reporting conditions, this gives
\begin{equation}
f\text{ noncomputable}\ \Longrightarrow\ \mathcal I_{\rm alg}(R;b)=\infty.
\label{eq:ait-packing-contrapositive}
\end{equation}
In words, a mechanism computing a noncomputable task under these other assumptions cannot have one finite description-length bound covering all admissible complete cell states. This is the coded-state case of failure of the packing hypothesis. If no faithful finite-string coding exists, as for a continuum of complete states, the representation premise fails and $\mathcal I_{\rm alg}$ is undefined. When the coding exists, Eq.~\eqref{eq:ait-packing-contrapositive} concerns unbounded capacity among admissible local states, which need not be reached by the computation. Each code remains finite, and the answer tables need not coexist in memory. The local premise does not confine the whole computation to one bounded spacetime region. Completed supertasks change (b).

Physical information bounds motivate the premise without establishing it. Bekenstein's entropy bound concerns finite systems at fixed size and energy in the weak-gravity regime \citep{Bekenstein1981}; it constrains distinguishable-state capacity, rather than the complexity of an exact causal state. Margolus and Levitin bound the time to an orthogonal state for isolated unitary evolution in terms of mean energy above the ground state \citep{MargolusLevitin1998}. This temporal bound has a different scope from storage capacity. A finite-dimensional quantum Hilbert space still contains a continuum of exact pure states, which the assumed injective finite-string coding does not encode. Arrighi and Dowek obtain quantum computability with finite-dimensional cells over a finite extension of the rationals, homogeneous unitary evolution with bounded propagation, and quiescence with finite initial support \citep{ArrighiDowek2012,ArrighiDowek2013}. The complete-causal-state premise in Eq.~\eqref{eq:ait-local-packing} and the exclusion of completed supertasks therefore require separate justification.

\subsection{Experiential preservation requires realization and stability}

The modest physical Church--Turing thesis states that every physically computed function is Turing computable and requires an independent criterion of physical computation \citep{Piccinini2011PhysicalCT}. It does not by itself settle H1 or H2. Defining ``computes'' as ``Turing-computes'' makes it tautological; a criterion based on physical organization makes it substantive. Richards and Ag\"uera y Arcas classify a process as computation when its describing functions are Turing computable \citep{RichardsAgueraLife2026}. Seth contests the inference from mathematical describability to physical instantiation \citep[Sects.~R3.2--R3.3 and notes~5--6]{SethStuffMatters2026}.

The realization conditions in main Section~\ref{sec:closure} include supported states, evolution, clocks, inputs, interventions, and the interpreting apparatus's information and computation (Section~\ref{app:handoff}). They require closure but do not presuppose a Turing algorithm. Biological naturalism can therefore challenge H1 within ordinary computability by identifying a relation required for the feature and absent from the emulator.

The feature-stability condition of Eq.~\eqref{eq:approx-preservation} connects structural errors to experiential tolerances. Continuity at the target lets sufficiently small structural error meet a specified experiential tolerance; a coarse category in an experiential report may instead remain stable within a margin from its decision boundary. H2 supplies neither this dependency nor the required relations. A claim that exact continuity is necessary must identify the feature and explain why arbitrarily accurate discrete approximations fail to preserve it.

Biological variability motivates measuring experiential tolerances, not assuming digital preservation. Report resolution limits communicated distinctions without fixing their generating dynamics: a binary judgment can require a complicated process. The grain and supporting organization conjectured by C1 require identification and measured tolerances for the targeted human experiential features; nonverbal internal records and their use are among the candidate supporting relations.

Under the structured-experience premise (H0), a computability limitation constrains Turing emulation at the chosen grain without removing experiential aspects from other admissible coherent organizations.

\subsection{Biological exclusion requires necessity and absence}

To exclude a marked artificial system, a proposed relation must be necessary for the specified experiential feature and absent from that system. Let $A$ range over systems with the relevant state or history marked. Write $H_e(A)$ for the claim that $A$ has the specified feature and $R_B(A)$ for its realization of the proposed biological or physical relation. Then
\begin{equation}
[(\forall A,\ H_e(A)\Rightarrow R_B(A))\land\neg R_B(A_*)]
\quad\Longrightarrow\quad \neg H_e(A_*),
\label{eq:biological-exclusion}
\end{equation}
where $A_*$ is the marked artificial system. Necessity requires evidence beyond biological correlation; excluding all nonbiological systems also requires absence throughout that class. A system realizing $R_B$ is not excluded by this argument, but meeting a necessary condition does not establish the feature.

If another substrate preserves all specified relations in $\Sigma_e$, including those supplied by metabolism, biological exclusion requires an additional indispensable substrate-dependent property and evidence for its relevance. Adding unspecified properties after contrary results removes empirical force.

The proposed biological requirements differ across accounts. \citet{AruLarkumShine2023} emphasize embodied inputs, thalamocortical organization, and the processes sustaining living agents, while leaving software consciousness open. Godfrey-Smith argues that modeling neural rhythms need not make them rhythms of the machine itself; he also allows that alternative hardware could sustain the relevant organization \citep{godfreysmith2026rhythms}. \citet{MilinkovicAru2026} propose hybrid dynamics, coupling across physical scales, and metabolic embedding as constitutive, without restricting consciousness to biological tissue. Coarse-grainings can retain relations across physical scales, independently of what is called hardware or software. The comparison must establish whether the emulator realizes the couplings and responses to inputs and interventions proposed to constitute the experiential feature. Continuous variables alone do not establish a non-Turing dependency. Whether their ionic carriers, metabolic roles, or other relations are indispensable remains a feature-specific necessity claim.

Seth proposes that biological variational inference and thermodynamic self-maintenance are descriptions of the same physical process, whereas optimizing a variational objective in software need not instantiate that identity \citep[Sects.~R3.7 and R5.1]{SethStuffMatters2026}. This specifies a candidate constitutive relation beyond predictive performance. An emulation claim must identify whether the chosen grain retains that relation and whether the candidate realizes it; an exclusion claim must additionally establish its necessity for the experiential feature.

\paragraph{Additional assumptions in biological and no-go arguments.}
Tononi and Koch's simulation analogy rests on IIT's attribution to the implementing system's intrinsic cause--effect structure \citep{tononiConsciousnessHereThere2015}. Their argument allows the computer its own experiential properties while denying that simulation guarantees the target's IIT structure, a distinction developed for model stored-program computers by \citet{Findlay2025}. This does not exclude shared organization under other declared comparisons. Main Section~\ref{sec:constitutive-biology} distinguishes the shared dynamical, algorithmic, and program relations from additional implementing relations. Under H1, the experiential comparison concerns the features assigned to the preserved organization; it does not assume IIT's criterion of experiential identity.

In a numerical voltage-clamp example, \citet{GidonAruLarkum2025} show that replay can preserve an ongoing voltage trajectory while changing responses to alternative inputs. Their challenge concerns whether altering this counterfactual organization changes experience when the trajectory persists. Our framework represents that difference through the admitted inputs and interventions; the disputed premise is which altered relations the experiential feature requires. The study models neuronal signals rather than measuring experience.

Kleiner and Ludwig's no-go theorem for conscious AI on verified processors adds \emph{dynamical relevance}: a conscious system evolves differently from the prediction of a reference theory \citep{kleinerCaseNeuronsNogo2024}. H1 assigns experiential features to realized organization without requiring that additional difference; closure does not refute their conditional theorem. Their argument that empirical testing requires dynamical relevance raises the evidential issue addressed in main Section~\ref{sec:evidence}: independently constrained structural and report models leave observationally indistinguishable assignments unresolved.

Blum and Blum use biological requirements to guide artificial-consciousness research, while Richards and Ag\"uera y Arcas treat life processes as computational \citep{BlumBlumSeth2026,RichardsAgueraLife2026}. Kleiner asks what distinguishes living systems; Klatzmann and Doerig separate constitutive biology from biology enabling information processing \citep{KleinerBiologicalNaturalism2026,KlatzmannDoerigBiology2026}. These proposals require the candidate relations and their supporting dynamics to be specified. Searle's causal-powers objection likewise requires more than a software--biology label \citep{searle1980minds,SearleBiologicalNaturalism2007}.

\section{Testing the preservation hypotheses}
\label{app:evidence}

Intervention results can reflect changes in experience, access, memory, or reporting. Tests of a proposed correspondence must distinguish these explanations. The precedents below motivate comparisons of first-person observations, neural measurements, and matched model perturbations, with independently constrained report-generation models.

\subsection{Intervention precedents and proposed structural tests}
\label{app:interventions}

Pharmacology supplies precedents for separating experiential judgments from other responses under intervention. Under anesthesia, behavioral unresponsiveness can coexist with subsequently reported experience: Sarasso et al.\ obtained vivid dream reports after ketamine, whereas participants gave no experiential reports after propofol or xenon \citep{sarassoConsciousnessComplexityUnresponsiveness2015}.

Katlowitz et al.\ report recordings during surgery in seven patients, with propofol as the main intravenous anesthetic and bispectral-index values between 45 and 60 \citep{katlowitzPlasticityLanguageAnaesthetized2026}. Hippocampal oddball discrimination increased over approximately ten minutes while tone-identity encoding decreased. Speech responses encoded semantic and grammatical information, contextualized words, and were modulated by surprisal; several unit-level speech measures were comparable to those in a separate awake cohort. No contemporaneous experiential report was obtained, and no patient later reported explicit memory of intraoperative events. The authors infer preserved sensory integration with potentially impaired consolidation, without directly establishing consolidation failure. They also note that decoding upcoming words need not demonstrate active prediction beyond contextualization.

The authors describe these results as processing without conscious awareness. These findings distinguish preserved processing from later explicit recall; they establish neither absence of SE nor presence or absence of the internally reused reports hypothesized here. Under KT, lack of later recall does not remove experiential attribution to a coherent realized organization. This evidence concerns propofol and the sampled hippocampal organization, not anesthesia or unresponsive states generally.

Alcohol studies distinguish stimulating, rewarding, and sedating subjective effects; caffeine studies measure arousal and mood alongside attention and memory \citep{kingAlcoholResponses2011,childsSubjectiveCaffeine2006}. Citalopram offers another dissociation: a controlled study found changes in emotional perception and memory without significant changes in rated mood or anxiety \citep{harmerAffectivePerceptionMemory2004}. These findings motivate measuring the targeted experiential feature separately from responsiveness, task performance, and recall.

Receptor-informed and personalized laminar models reproduce aspects of LSD-related imaging and serotonergic alpha suppression and gamma enhancement \citep{decoWholeBrainMultimodalNeuroimaging2018,gendraRestoringOscillatoryDynamics2026}. They provide examples for the neural-model comparison proposed in main Section~\ref{sec:cross-system-tests}.

Brain stimulation adds control over where and when an intervention is applied, complementing pharmacology's molecular targets. Biophysical models guide transcranial targeting; the affected organization must be assessed at the network level \citep{ruffiniTargetingBrainNetworks2018}. In a mapping study of 1,537 sites in 67 implanted participants, the type and frequency of stimulation-evoked effects varied with intrinsic network membership \citep{foxIntrinsicNetworkArchitecture2020}. Stereo-electroencephalography (SEEG) patients permit direct stimulation through implanted contacts, simultaneous or interleaved recordings, and reports of evoked changes. Studies have linked anterior precuneus stimulation to altered bodily self-experience and mid-thalamic stimulation to visceral, emotional, and somatosensory reports \citep{lyuCausalEvidenceBodilySelf2023,pantisMidthalamusStimulation2026}. These findings help test whether the proposed relation lies in a local circuit or in its interactions with other regions.

A structural test specifies the candidate relation, its neural implementation, and the predicted experiential change before intervention. Table~\ref{tab:intervention-precedents} pairs published findings with proposed tests of these relations, including transcranial direct current stimulation (tDCS), repetitive transcranial magnetic stimulation (rTMS), and deep brain stimulation (DBS).
\par\vspace{2mm}
\begin{table}[ht]\centering\small
\begin{tabularx}{\linewidth}{@{}>{\raggedright\arraybackslash}p{.18\linewidth}YY@{}}\toprule
\textbf{Intervention} & \textbf{Empirical precedent} & \textbf{Proposed structural test}\\\midrule
\textbf{tDCS}\par Access to perceptual content
& Sdoia et al.\ found changes in target reports during an attentional-blink task under prefrontal tDCS relative to sham \citep{SdoiaConsciousAccessTDCS2019}.
& Predict which access or retention relation changes. Compare target discrimination, experienced clarity, confidence, and delayed report; test whether the model explains their dissociation.\\[8pt]\midrule
\textbf{rTMS}\par Monitoring remembered content
& Ye et al.\ found that precuneus rTMS selectively impaired metacognitive efficiency for temporal-order memory judgments relative to perceptual judgments \citep{YePrecuneusMetacognition2018}.
& Test whether the intervention changes access to a memory's reliability while preserving other retained distinctions. Measure accuracy and confidence separately; add a prespecified attribution measure where the hypothesis concerns remembered ownership.\\[8pt]\midrule
\textbf{DBS}\par Evoked recollection
& Hamani et al.\ reported stimulation-evoked autobiographical recollections in one implanted patient, with on/off differences in recollection performance \citep{HamaniFornixMemory2008}.
& In clinically supervised implanted-patient studies, relate measured engagement of memory networks to predicted changes in recall, vividness, and self-attribution. Distinguish experienced recollection from independently verified accuracy.\\[8pt]\midrule
\textbf{SEEG stimulation}\par Bodily self-experience
& Lyu et al.\ combined recordings, neuroimaging, and stimulation in nine implanted patients. Stimulation at anterior precuneus sites elicited changes in bodily and spatial self-experience \citep{lyuCausalEvidenceBodilySelf2023}.
& Predict which relation supports a specified experiential feature, such as self-location. Compare stimulation sites, their measured connectivity, and reports while assessing changes in sensation, arousal, memory, and access.\\[8pt]\midrule
\textbf{Psychedelics}\par Self-related and temporal organization
& Siegel et al.\ paired repeated functional imaging with subjective measures in seven participants. Psilocybin altered network organization, with individual changes related to reported experience; task context also affected neural changes \citep{siegel_psilocybin_2024}.
& In supervised studies, predict changes in self-boundaries or temporal relations from a specified model perturbation. Compare experienced changes with neural organization while distinguishing context, expectation, retention, and report-generation effects.\\\bottomrule
\end{tabularx}
\caption{Published intervention effects and proposed tests of candidate structural relations.}
\label{tab:intervention-precedents}
\end{table}
\par\vspace{3mm}
An investigator participating as a subject can communicate selected first-person evidence through reports. Repeated baselines, appropriate sham or comparison conditions, and replication across participants constrain its interpretation. A null experiential result requires evidence that the intended circuit and proposed relation changed; an altered report may instead reflect content, access, memory, or communication. These tests concern a particular correspondence, without making reporting necessary for experience generally. Investigator participation belongs within the relevant supervised research setting; intracranial measurements and interventions concern participants implanted for clinical or approved clinical-research reasons.

A learned-model comparison could fit correspondences among human judgments, neural or WBM states, and learned representations of a red triangle and blue circle, then test above--below swaps on held-out scenes. Texture changes probe omitted detail. An internal-use claim also requires transporting perturbations through the fitted map and independently testing their effects. Color alignment and concept-intervention transfer provide partial precedents \citep{kawakitaMyRedYour2025,huangCrossModelTransferability2025}; controls must distinguish shared relations from task success or common inputs.

\subsection{Controls for model and evidence comparisons}
\label{app:evidence-dependence}

The orientation example in Section~\ref{app:geometry} illustrates controls on both the realized organization and the evidence used to infer experience. Orientation modulo $\pi$ and heading modulo $2\pi$ both form circles but have different task labels. Orientation modulo $\pi$ identifies opposite directions as the same axis, while heading modulo $2\pi$ distinguishes them. The geometry and estimator must therefore be fixed before testing whether retained-state separation predicts graded errors, or whether perturbations produce the predicted recovery or loss during the blank delay. Input geometry, movement, arousal, sampling density, and decoder leakage require controls. Varying reporting demands at fixed inputs helps distinguish interpretations of the retained states. Persistence and recovery tests assess state maintenance, which embedding geometry alone cannot show. Readout maps, model classes, timing, inputs, interventions, and accuracy criteria must likewise be fixed before evaluation; compression claims use the certificate of Section~\ref{app:pair-cost}.

These controls distinguish predictions of experiential change from predictions of reporting change. A memory perturbation can impair retrieval while sparing earlier perceptual organization. Conversely, structural change without the predicted experiential evidence challenges a correspondence when its evidence model predicts sensitivity. Explaining the result by measurement or reporting failure requires independent support. Approximation errors likewise need assessment for each experiential feature near thresholds and over long intervals. Guaranteed output agreement from a preserved reporting mechanism provides no independent test of H1, the structural-preservation hypothesis.

For the necessity hypothesis for temporal experience, interrupting one storage or reuse pathway tests that dependency, not necessarily elimination of the relevant past-directed reporting. The content and temporal scale must be specified, the pathway's engagement established, and alternative routes preserving or reconstructing the content checked. Restoring the pathway provides a further test of specificity. Persistence of temporal experience after a well-supported elimination of the relevant reporting would challenge the hypothesis, provided the evidence remains informative despite the intervention. Outward silence alone cannot establish elimination. The necessity claim alone gives no quantitative prediction for subjective duration after a partial disruption; such predictions require a specified assignment, such as the model in Section~\ref{app:subjective-duration}.

Table~\ref{tab:tests} compares these controls with the predictive thermostat of main Section~\ref{sec:thermostat} and Supplementary Section~\ref{app:thermostat}. There $T$ denotes room temperature, $p$ its retained forecast, and $c$ an alternative record code obtained by doubling the forecast and adding seven. This invertible relabeling preserves the forecast when the decoder and its uses are transported with it.

\begin{table}[htbp]
\centering\small
\renewcommand{\arraystretch}{1.1}
\begin{tabularx}{\textwidth}{@{}>{\raggedright\arraybackslash}p{.20\textwidth}YY@{}}
\toprule
Comparison & Established or proposed structural test & Experiential inference and limits \\
\midrule
Record contrast & In the thermostat, vary $p$ at fixed $T$; compare the next command and temperature. & Establishes content-sensitive use, not experience from behavior alone. \\
Read, write, and outward access & Bypass the internal read, hold the record, or block its outward readout separately. & Distinguishes lost use, updating, and availability. Sufficiency alone does not predict loss under disruption. \\
Exact recoding & Transport the record, decoder, operations, interventions, and clock under $c=2p+7$. & H1 predicts preservation of the assigned feature; no physical carrier transfer is demonstrated. \\
Orientation continuity & Identify a human record-to-model pathway; interrupt reuse while validating the marked orientation dynamics and retrieval. & Compare a fixed orientation-only assignment with a reuse-necessary assignment; constrain report generation independently. \\
Approximate emulation & Bound per-step state error in the thermostat's declared norm under ordinary operation. & A dynamical bound requires an additional feature-stability assumption to bound experiential error. \\
\bottomrule
\end{tabularx}
\caption{Structural controls and their conditional experiential interpretations. The thermostat supplies a complete consumer and exact intervention comparisons; the human study requires identification and validation of the corresponding relations.}
\label{tab:tests}
\end{table}
\FloatBarrier

Agreement on all declared outputs and measurements under every admitted input and intervention leaves candidates indistinguishable through that evidence. A richer experiment may distinguish them; undeclared operations cannot defeat stipulated equivalence. Biological and artificial replacements face the same tests of proposed constitutive relations.

Kleiner and Hoel distinguish data used to predict experience from data used to infer it \citep{kleinerFalsificationConsciousness2021}. Their independence condition permits specified changes in prediction data with inference data fixed; strict dependence makes prediction data a fixed function of inference data throughout their larger possible-data domain. Lenient dependency satisfies neither condition. These relations concern classes of data and interventions, not sample correlations. A content, retention, and reporting model must declare its admissible variations before its dependency can be assessed.

For artificial agents, admissible variations depend on whether the system is an isolated forward computation or includes persistent records, tools, and control loops. Fine states with the same declared macrostate can be varied under a fixed external input protocol, leaving action selection within the agent. This tests how unresolved influences affect model updates, valuations, choices, and reused records. These comparisons require independently constrained structural and report-generation models; their interpretation also faces the constraints on self-report evidence stated in main Section~\ref{sec:evidence}.

Activation perturbations provide concrete tests of these dependencies. Concept-injection experiments distinguish detecting an internal change from identifying its content \citep{LindseyIntrospectiveAwareness2026,LedermanMahowaldIntrospection2026}. Compare no injection with matched unrelated injections, and distinguish steering restricted to input processing from steering continued during report generation: the latter may help produce the named content. Changes to intermediate representations can also propagate into subsequent reasoning \citep{GurneeWorkspace2026}, while steering emotion-related representations during option presentation can change selection \citep{SofroniewEmotionConcepts2026}. The tested relations differ: anomaly detection, content identification, and later content-sensitive use. Matched perturbation strength, unrelated questions or tasks, and preserved task competence help distinguish these effects. A direction named for an emotion does not thereby identify an objective function or its phenomenal counterpart. Each experiment constrains an operational comparison; a human--emulator correspondence additionally requires a supported map between the relevant operations and interventions.

\section{Verification and reproducibility}
\label{app:verification}
\begingroup\raggedright

All eighteen numbered propositions, both corollaries, and the indistinguishability definition have Lean counterparts, with the AIT deductions conditional on the named standard coding and information laws described below. Table~\ref{tab:lean-propositions} identifies the declarations. The formalization checks the stated mathematical implications; H0, H1, H2, C1, physical applicability, and experiential assignments remain hypotheses.

\begin{table}[htbp]
\centering\small
\renewcommand{\arraystretch}{1.15}
\begin{tabularx}{\linewidth}{@{}p{.32\linewidth}Y@{}}
\toprule
Statement & Principal Lean declarations \\
\midrule
Definition~\ref{def:content-indistinguishable}: indistinguishability & \ktait{KTAIT.IS.MinimalRealization.Indist} \\
Corollary~\ref{cor:content-refinement}: finer tests & \ktait{more\_operations\_refine}; \ktait{richer\_descriptors\_refine} \\
Corollary~\ref{cor:shared-minimal}: shared reachable quotient & \ktait{reachable\_quotient\_iso} \\
\ref{prop:coarsest-content}: coarsest coarse-graining with closure and content retention & \ktait{future\_equivalence\_greatest}; \ktait{coarsest\_factorization} \\
\ref{prop:fiber-relabeling}: representative invariance & \ktait{unique\_reduced\_iff\_representative\_invariant}; \ktait{flow\_closure\_iff\_normalizes} \\
\ref{prop:symmetry-quotient}: symmetry quotient & \ktait{symmetry\_quotient} \\
\ref{prop:symmetry-coding}: orbit-table description & \ktait{equivariant\_update\_count}; \ktait{equivariant\_update\_code\_bound} \\
\ref{prop:fixed-grain-error}: prediction error floor & \ktait{deterministic\_error\_floor}, \ktait{weak\_retained\_minimax} \\
\ref{prop:boundary}: boundary agreement & \ktait{parity4\_boundary\_eq\_parity2}; \ktait{parity4\_not\_internal\_iso} \\
\ref{prop:common}: common semantics & \ktait{common\_semantics\_bound} \\
\ref{prop:nearprograms}: finite-output programs & \ktait{near\_minimal\_programs} \\
\ref{prop:semigroup-nonunits}: finite irreversibility & \ktait{unit\_iff\_bijective}; \ktait{irreversible\_ideal} \\
\ref{prop:semigroup-corner}: group at a write & \ktait{corner\_group\_faithful}; \ktait{group\_identity\_unique} \\
\ref{prop:semigroup-equivariance}: equivariant writes & \ktait{generatedConjugation}; \ktait{cornerGroupCongr}; \ktait{writes\_orbit} \\
\ref{prop:semigroup-tracking}: exact tracking & \ktait{tracking\_factor\_surjective}; \ktait{tracking\_forces\_group} \\
\ref{prop:semigroup-division}: finite emulation & \ktait{division\_lifts\_group}; \ktait{division\_factor\_surjective} \\
\ref{prop:tracking-symmetry-core}: canonical tracking with observation writes & \ktait{tracking\_canonical}; \ktait{group\_observation\_generated}; \ktait{group\_observation\_units} \\
\ref{prop:tracking-margin}: recovery under a margin & \ktait{approximate\_emulation\_factor}, \ktait{approximate\_emulation\_update\_monoid\_onto} \\
\ref{prop:tracking-margin}: four-heading example & \ktait{quarter\_turn\_period}, \ktait{quarter\_turn\_lifts\_group}, \ktait{quarter\_turn\_sharp} \\
\ref{prop:recovery}: generator recovery & \ktait{recovery\_with\_auxiliary\_inputs}; \ktait{recovered\_vector\_field\_unique} \\
\ref{prop:unfolding}: finite unfolding & \ktait{finite\_unfolding}; \ktait{unfolding\_layers\_eq\_state} \\
\ref{prop:thermo-contraction}: thermostat contraction & \ktait{thermostat\_contraction} \\
\bottomrule
\end{tabularx}
\caption{Lean declarations for the numbered statements and the four-heading example. The \texttt{lean\_proofs/} folder accompanying the supplement records namespaces, assumptions, dependency audits, and build instructions.}
\label{tab:lean-propositions}
\end{table}

The KTAIT proofs use Lean~4.31.0 and mathlib~v4.31.0 at commit \href{https://github.com/giulioruffini/KTAIT/tree/c6c8b6f0861f43a734938ff2ffab838d2e6cba7a}{\texttt{c6c8b6f0861f}} on the public repository's main branch. The repository at that pin includes the modules, dependency manifest, and toolchain pin. The full project build and dependency audits use only Lean's foundational axioms; no proof gaps or custom global axioms occur in these results.

The boundary, common-semantics, and unfolding proofs remain in \texttt{KTAIT/IS/}. Internal isomorphism implies trace equality by \ktait{boundary\_eq\_of\_iso}. The open-horizon limitation uses \ktait{depth\_bounded\_ignores\_late\_input} and \ktait{no\_fixed\_unfolding\_covers\_all\_horizons}. The witnesses \ktait{common\_semantics\_does\_not\_give\_structure} and \ktait{equal\_complexity\_is\_not\_shared\_information} concern abstract information frames, not physical systems.

For Proposition~\ref{prop:fixed-grain-error}, \ktait{deterministic\_error\_floor} proves the minimax identity for arbitrary successor sets in an extended metric, and \ktait{diameter\_le\_twice\_radius} and \ktait{radius\_le\_diameter} give the diameter bounds. The weak-coupling declarations prove the finite-sum solution and its exact minimax error at each horizon. For Proposition~\ref{prop:tracking-margin}, \ktait{approximate\_emulation\_factor} constructs the marked decoder, and \ktait{decoder\_unique} proves uniqueness from the initial state and updates alone. The module also proves the onto monoid map, finite group lifting, the sharp separation threshold, and the finite-horizon memory bound. The circle example is \ktait{irrational\_rotation\_error}. For the four-heading example, \texttt{KTAIT/QuarterTurn.lean} proves the period and group results under repeated turns. Its two-state sharpness proof covers the turn alone. The variant with observation writes and the order of its largest group remain outside the formalization. The accompanying proof bundle includes the four source modules and their axiom audit at KTAIT commit \href{https://github.com/giulioruffini/KTAIT/tree/c6c8b6f0861f43a734938ff2ffab838d2e6cba7a}{\texttt{c6c8b6f0861f}}.

\paragraph{Finite semigroup structure.}
The modules \texttt{SemigroupCore.lean} and \texttt{SemigroupTracking.lean} prove the finite irreversibility, corner-group, equivariance, tracking, and division statements of Section~\ref{app:semigroup-core}. Finite group lifting and exact readout tracking are general proofs. The companion paper supplies separate Python checks of its finite tables and examples; these counts and the external Krohn--Rhodes theorem are not additional Lean declarations.

\paragraph{Canonical tracking with observations.}
In \texttt{CanonicalPrediction.lean}, \ktait{tracking\_canonical} identifies
indistinguishability with equality of tracked content. The declarations
\ktait{group\_observation\_generated} and
\ktait{group\_observation\_idempotents} characterize the generated action
and its writes. Finally, \ktait{group\_observation\_group\_isUnit} and
\ktait{group\_observation\_units} identify its reversible part with the
induced world group, assuming at least two represented configurations.
These statements prove Proposition~\ref{prop:tracking-symmetry-core}
without a finite-state assumption.

\paragraph{Coarsest coarse-grainings with exact closure and content retention.}
The quotient construction for the coarsest coarse-graining reuses the companion formalization \citep{RuffiniWP0004v060} in \texttt{OperationalAlgebra.lean}: \ktait{future\_equivalence\_greatest}, \ktait{future\_equivalence\_stable}, and \ktait{future\_equivalence\_content}. The same module's \ktait{more\_operations\_refine} and \ktait{richer\_descriptors\_refine} prove Corollary~\ref{cor:content-refinement}. The module \texttt{IS/MinimalRealization.lean} constructs the quotient updates and readout, extends the greatest-relation statement to an arbitrary stable relation, and specializes \texttt{ClosureInvariance}'s factorization theorem and \texttt{ComputationCores}'s \ktait{observable\_conjugacy} to the quotient. Its \ktait{reachable\_quotient\_iso} gives Corollary~\ref{cor:shared-minimal}. The finite partition-refinement construction is proved in \ktait{finite\_refinement\_computes\_future}; separate checks in \texttt{code/} compute the counter and three-bit classes. The spring sampling argument uses the displayed analytic solution and determinant rather than a general Lean observability theorem.

\paragraph{AIT assumptions and source reconstruction.}
The common-semantics result takes the stated data-processing, self-information, and pair-symmetry inequalities as premises. \texttt{NearMinimalPrograms.lean} adds its normalized consequence and the report-fraction inequality. For Proposition~\ref{prop:nearprograms}, the conditional coding theorem bounds the mass of the actual bounded program family. Lean checks the resulting count, a staged enumeration without repetitions, the parsed deficit/index code, and reconstruction in both directions. A named universal-simulation law supplies the fixed decoder overhead. These are deductions from explicit AIT interfaces, rather than a construction of optimal prefix complexity from first principles.

Executable checks complement these proofs on the selected examples. Python code uses exact rational arithmetic and finite enumeration for the spring reductions and failure cases, register handoff and decoder counterexample, two-bit factors, finite counter quotient, three-bit checkpoint update, a finite-dimensional Fourier identity, and the weak-coupling bound on specified rational examples. Two public repositories hold the code: the Lean proof sources are at \url{https://github.com/giulioruffini/KTAIT}, commit \href{https://github.com/giulioruffini/KTAIT/tree/c6c8b6f0861f43a734938ff2ffab838d2e6cba7a}{\texttt{c6c8b6f0861f}}, and the executable checks, with their run instructions and recorded results, are in the companion repository at \url{https://github.com/giulioruffini/WP0215-brain-simulation-preservation}, commit \texttt{aa220e0406f0}.

The generator checks distinguish the arithmetic transformation from its implementation and compiler interface. The KTAIT module \lean{ProgramGenerator.lean} defines the arithmetic expression language and a recursive syntax-to-syntax first-jet transformation, with the following results:
\begin{itemize}
\item \lean{jet\_value} and \lean{jet\_derivative}: the pair semantics return the value and derivative at zero for every expression.
\item \lean{symbolic\_jet\_correct} and \lean{symbolic\_generator\_sound}: the extracted expressions have those semantics for all state assignments.
\item \lean{recovery\_with\_auxiliary\_inputs} and \lean{recovered\_vector\_field\_unique}: separate state and auxiliary coordinates satisfy the stated difference-quotient limit under the supplied zero-step and independence conditions, and that vector field is unique.
\item \lean{decay\_common\_core}: explicit Euler and RK4 expression trees for scalar decay share $(q,-q)$.
\end{itemize}
These expression-language results quantify over every expression in the stated grammar, whereas executable tests cover selected programs and inputs. The proofs use no custom axioms or proof gaps. The LLVM parser, compiler, polynomial normalization implementation, nonlinear coordinate calculations, convergence argument, and IEEE error bounds lie outside this Lean module. The parser and compiler are tested; coordinate identities are checked with exact rational arithmetic; and the convergence assumptions and floating-point condition are stated above.

The generator proofs use the same KTAIT pin. The companion repository includes \texttt{program\_core/code/recover.py}, its C inputs and test runner, LLVM fixtures, exact comparison results, and the Lean provenance record. Running \texttt{python3 program\_core/code/run\_demo.py} regenerates the executable evidence with Clang available. The cited Koopman reformulations and Runge--Kutta affine-reduction calculation are derived in the text and are outside this Lean audit; they add no numbered proposition.

\paragraph{Informational self-models.}
\texttt{InformationalSelfModel.lean} checks the conditional exclusion in Section~\ref{app:self-models}. A fixed joint-description projection law and a uniform complexity bound on all admissible modeling parts bound their shared information with the remainder. When the declared integer tolerance covers that bound, \ktait{no\_informational\_self\_model} excludes every candidate. The admissible decomposition, its complexity bound, and the tolerance are premises of this result.

\paragraph{Whole-function bounds.}
\texttt{WholeFunctionPrograms.lean} checks the certified reconstruction in Eq.~\eqref{eq:wholeprogramdistance}: an actual source-string scan, permanent marks, class coverage, and parsed global and local descriptors establish the two decoding statements. Named fixed-compiler laws then yield \ktait{certified\_reconstruction} and \ktait{certified\_near\_minimal}. The certificate stream is computable and its equivalence relation is assumed sound for whole partial functions, including domains.

For Eq.~\eqref{eq:wholeprogramcount}, \texttt{WholeFunctionTree.lean} checks the threshold tree, disjoint contributor sets for incompatible prefixes, its finite-antichain width, and admission of every target prefix. The standard effective bounded-width tree-labeling theorem is a named premise, rather than re-proved in Lean. With fixed stream-decoder compilation, \ktait{whole\_function\_real\_log\_bound} gives an explicit logarithmic multiplicity bound.

\paragraph{Symmetry, closure, and coding.}
\texttt{ClosureInvariance.lean} checks the general representative-invariance and flow-normalizer equivalences, the arbitrary group-action quotient, and the indicator characterizations of forward and two-sided closure on paired states. It also checks content factorization and composition of retained operations. \texttt{ClosureExtensions.lean} constructs finite stochastic quotients, proves their evolution laws for every initial distribution and finite iterate, and records the ordering facts for content-preserving equivalences.

\texttt{SymmetryCompression.lean} reconstructs equivariant updates from orbit tables and proves the $n^k$ count. \texttt{FiniteTableCode.lean} supplies the literal binary encoder, parser, exact length, and conditional prefix-freeness at width $\lceil\log_2n\rceil$. Named fixed-interpreter and orbit-decoder laws give the conditional description bound for the supplied presentation. Applying the same table coder to the orbit-label space gives the quotient-table bound. Orbit representatives and the presentation are given; the theorem does not discover them. The finite-permutation and symbolic QIF checks remain in \texttt{symmetry\_closure/}. The cited continuum, Lorentzian-manifold, and attraction theorems retain their literature-based status.

\paragraph{Predictive thermostat.}
\texttt{PredictiveThermostat.lean} checks contraction of the actual saturated controller, the finite-horizon additive-error bound, the uniquely maximizing clipped policy, and preservation of the declared square under every gate setting. It also checks forecast-error recurrences, record recoding, outward-access independence, and the numerical intervention contrasts. The continuous-time sampling derivation and physical implementation of the gates are outside this module. The standard-library script \texttt{thermostat/verify\_thermostat.py} retains the executable checks and their recorded results; they complement the general proofs.

\paragraph{Conditional finite-information result.}
Section~\ref{app:gandy-conditional} uses a separate project, \texttt{WP0215Hypercomputation}, in the \texttt{finite\_packing/} folder of the companion repository. It is pinned to Lean~4.35.0, the AIT library at commit \nolinkurl{aa2a9d32e0cc9e8284b4776fc8556199e7036a39}, and mathlib at \nolinkurl{56a005855ea17e0b0958f73ec801ae140b0a1679}. It is not part of the KTAIT commits cited above. The source uses mathlib's partial-recursive \texttt{Computable} and minimum-program-length complexity. The upstream \texttt{condK} is plain conditional complexity; \texttt{KP} has the prefix interpretation under \texttt{IsOptimalPrefixConditional}. Meyer's reverse implication is proved upstream and imported, rather than assumed. Table~\ref{tab:packing-verification} maps the mathematical claims to their formal declarations.

\begin{table}[ht]
\centering\footnotesize
\renewcommand{\arraystretch}{1.15}
\begin{tabularx}{\linewidth}{@{}>{\raggedright\arraybackslash}p{.30\linewidth}Y@{}}
\toprule
Checked claim & Declaration in \texttt{WP0215Hypercomputation.lean} \\
\midrule
Computability iff uniformly bounded conditional prefix complexity & \nolinkurl{WP0215.AIT.computable_iff_bounded_prefix_complexity} \\
Arbitrarily large, finite answer-table complexities & \nolinkurl{WP0215.AIT.noncomputable_implies_arbitrarily_large_finite_prefix_complexity} \\
Bounded packing implies a finite alphabet & \nolinkurl{WP0215.finite_of_finitePacking} \\
Finite local rules are primitive recursive & \nolinkurl{WP0215.Dynamics.local_rule_primrec} \\
Effective search for a recognized correct answer & \nolinkurl{WP0215.Dynamics.computable_of_effective_observation} \\
Finite-alphabet evolution and its radius-one instance & \nolinkurl{WP0215.Dynamics.finite_local_machine_computable}; \nolinkurl{WP0215.Dynamics.radiusOne_machine_computable} \\
Packing bounds answer-table complexity & \nolinkurl{WP0215.LocalDecisionModel.bounded_answer_complexity_of_finitePacking} \\
Noncomputability requires unbounded local capacity, separately and jointly with response complexity & \nolinkurl{WP0215.LocalDecisionModel.noncomputable_requires_unbounded_local_information}; \nolinkurl{WP0215.LocalDecisionModel.noncomputable_requires_unbounded_response_and_local_information} \\
\bottomrule
\end{tabularx}
\caption{Theorems supporting the conditional argument. Their physical interpretation requires the assumptions stated in Section~\ref{app:gandy-conditional}.}
\label{tab:packing-verification}
\end{table}

Computable preparation, neighborhood assembly, and readout remain premises. Every input eventually receives a recognized answer at a natural-number stage, and every recognized answer is correct. Unbounded search needs no supplied runtime bound. \texttt{LocalDecisionModel} uses an effective \texttt{Primcodable} state representation, whereas the code measuring $K$ need only be injective. The latter establishes finiteness; the former supports computation.

The generic neighborhood assembly can be nonlocal. The radius-one theorem supplies a concrete expanding finite-row process; interpreting it as finite-support evolution on an infinite lattice additionally requires a quiescent blank, $\delta(\mathrm{blank},\mathrm{blank},\mathrm{blank})=\mathrm{blank}$. That realization correspondence is not formalized. Lean proves existence of a uniform answer-table bound. The separate KTAIT declaration \ktait{answer\_prefix\_complexity} checks the quantitative accounting in Eq.~\eqref{eq:ait-response-bound}: an actual partial-recursive generator constructs the answer prefix, and a general conditional-map coding premise supplies a constant uniform across model descriptions and prefix lengths. Only the selected model must answer every input. Spacetime, energy, entropy, quantum states, and neural dynamics are absent from this formal model.

Both \texttt{lake build WP0215Hypercomputation} and \texttt{lake env lean WP0215Hypercomputation.lean} were reproduced on October~28, 2026. The original 628-line source has SHA-256 \nolinkurl{24d0d2361aedf5e17a2efdb5a199faead3f1740a7676f3162662f144d7e8bfc1}. Its 16 axiom audits and five additional dependency audits report only \texttt{propext}, \texttt{Classical.choice}, and \texttt{Quot.sound}. The \texttt{finite\_packing/} folder includes the pinned project, a fresh audit log, and a claim-to-proof audit.

\par\endgroup

\bibliographystyle{wp0215-compact}
\begingroup\raggedright
\bibliography{references}
\endgroup